\documentclass[10pt,a4paper]{article}
\usepackage[T1]{fontenc}
\usepackage{lmodern}
\usepackage[hmargin=24mm,vmargin=23mm]{geometry}
\usepackage{amsmath,amssymb,graphicx,booktabs,array,xcolor}
\definecolor{linkink}{HTML}{264C80}
\usepackage[colorlinks,allcolors=linkink,bookmarksnumbered=true]{hyperref}
\usepackage{bookmark}
\hypersetup{
  pdftitle={Exponential Lifetime Advantage of Secret Links in Adversarial Quantum Memory},
  pdfauthor={Qiwei Zhang and Weijian Liu}
}

\newlength{\colroom}
\allowdisplaybreaks[1]
\makeatletter
\renewcommand{\@makecaption}[2]{%
  \vskip\abovecaptionskip
  \small\noindent\textbf{#1.}\enspace #2\par
  \vskip\belowcaptionskip}
\makeatother
\begin{document}
\begin{center}
{\LARGE\bfseries Exponential Lifetime Advantage of Secret Links\\[3pt]
in Adversarial Quantum Memory\par}
\vspace{0.9em}
{\large \href{https://orcid.org/0009-0007-0746-1941}{Qiwei Zhang}$^{1}$
and \href{https://orcid.org/0009-0004-4771-2539}{Weijian Liu}$^{2,\dagger}$\par}
{\small $^{1}$University of Melbourne, Melbourne, VIC, Australia\qquad
$^{2}$Georgia Institute of Technology, Atlanta, GA, USA\par
$^{\dagger}$Correspondence to \href{mailto:weijian.liu.dev@gmail.com}{Weijian Liu}.}
\end{center}

\setlength{\abovedisplayskip}{7pt plus 2pt minus 2pt}
\setlength{\belowdisplayskip}{7pt plus 2pt minus 2pt}
\setlength{\abovedisplayshortskip}{3pt plus 2pt}
\setlength{\belowdisplayshortskip}{4pt plus 2pt}
\begin{abstract}\noindent
A long-range gate can move a qubit out of a region under attack. Yet a record of the gate tells the adversary where to strike next. Here we determine how the delay in releasing these records limits the lifetime of a quantum memory. A controller privately installs a matching of at most $s$ extra pairs on a square grid of $N$ qubits. After each layer a causal adversary may corrupt $b$ sites, where $b/N$ is a sufficiently small fixed fraction. For one logical qubit, $s\to\infty$ and $s=o(N)$, the optimal lifetime is $\exp(\Theta(s))$ layers without reports, $\Theta(s/\log s)$ with a one-layer delay and $\Theta(1)$ with immediate reports. We fix the entanglement fidelity in $(1/2,1)$ after averaging over private choices for each attack. The model assumes a common ideal public encoder, ideal recovery and reliable private classical control. Fresh Pauli masks allow the controller to reuse the same hidden sites, while a moving cut bounds the number of crossings that survive disclosure. Even with adaptive gates, storing one qubit for $\lceil(1/2+\delta)N/b\rceil$ layers at fixed $\delta>0$ requires a linear-size expander in the graph of possible links between constant-size tiles.
\end{abstract}

\section{Introduction}
\hypertarget{intro}{}%
Consider an adversary that sweeps a square array of qubits one column at a time, guarding the boundary to prevent nearest-neighbor gates from carrying qubits back into the cleared region. A long-range gate can cross in one step. By the time the adversary chooses its next faults, does it know where the qubit landed?

For a fixed encoding \cite{bib-1,bib-2}, geometry constrains the logical width $k$ and code distance $d_{\rm code}$. Local commuting projectors on $N$ qubits in two dimensions obey $kd_{\rm code}^2=O(N)$ \cite{bib-3}. To exceed this scale by a diverging factor, planar stabilizer codes with unit minimum separation need $\Omega(\max\{k,d_{\rm code}\})$ long check interactions \cite[Theorem 1.2]{bib-4}. Related bounds apply to adding logical qubits at fixed surface-code distance \cite{bib-5}. Constraints on syndrome extraction depth and workspace \cite{bib-6,bib-7} motivate layouts with long couplings \cite{bib-8}, extra local workspace \cite{bib-9} or a hierarchy of codes \cite{bib-10}.

How often a memory can reuse a link depends on the noise. Threshold theorems cover local circuit noise \cite{bib-11}, long-range correlations \cite{bib-12} and gate errors bounded in diamond norm \cite{bib-13}. Under local stochastic noise, even a line supports positive-rate storage \cite[Theorem 1.1]{bib-14}. For fixed prime local dimension at least five, Breuckmann, Golowich and Vazirani compile universal circuits that tolerate adversarial corruption of $N/2^{O(\sqrt{\log N})}$ of the $N$ qudits per step \cite[Theorem 1.1]{bib-15}. Here a causal adversary with persistent quantum memory can corrupt $b$ sites after each layer, repeatedly targeting any port it identifies.

\emph{How long can a quantum memory reuse a single secret matching of long-range links?}

The controller draws a secret matching of at most $s$ extra pairs on the $N$-qubit grid from a public distribution. With delay $d$, the adversary learns which pairs were used in layer $t-d$ just before choosing faults in slot $t>d$. Only this reporting rule varies across the last three rows of \hyperref[table-1]{Table~\ref*{table-1}} (\hyperlink{corollary-1}{Corollary~1}).

\begin{table}[!htbp]
\centering
\caption[Table 1]{\textbf{Optimal lifetime of one logical qubit.} Fix $b/N$ sufficiently small and entanglement fidelity in $(1/2,1)$. Take $s\to\infty$, $s=o(N)$. Only the first row has a public matching. Exact recovery gives $\Theta(1)$ layers throughout.}
\label{table-1}
\small
\setlength{\tabcolsep}{4pt}
\setlength{\colroom}{\dimexpr\linewidth-2\tabcolsep\relax}
\renewcommand{\arraystretch}{1.20}
\begin{tabular}{@{}>{\raggedright\arraybackslash}p{0.71\colroom}>{\raggedright\arraybackslash}p{0.29\colroom}@{}}
\toprule
\noindent\textbf{Information available when choosing faults in slot $t$} & \textbf{Lifetime in layers} \\
\midrule
The entire matching before storage & $\Theta(1)$ \\
All uses through layer $t$ & $\Theta(1)$ \\
All uses through layer $t-1$ & $\Theta(s/\log s)$ \\
No reports of use & $\exp(\Theta(s))$ \\
\bottomrule
\end{tabular}
\end{table}

\noindent\textbf{Model assumptions.} We assume a common ideal public encoder, ideal final recovery and reliable, instantaneous private classical computation and communication between layers. Gates take one layer regardless of distance, and faults can hit idle qubits and correction workspace. For each attack the entanglement fidelity averaged over private choices must be at least $1-\varepsilon$. The tolerable fault fractions are asymptotic existence bounds.

\begin{figure}[!htbp]
\centering
\includegraphics[width=\linewidth,height=.53\textheight,keepaspectratio]{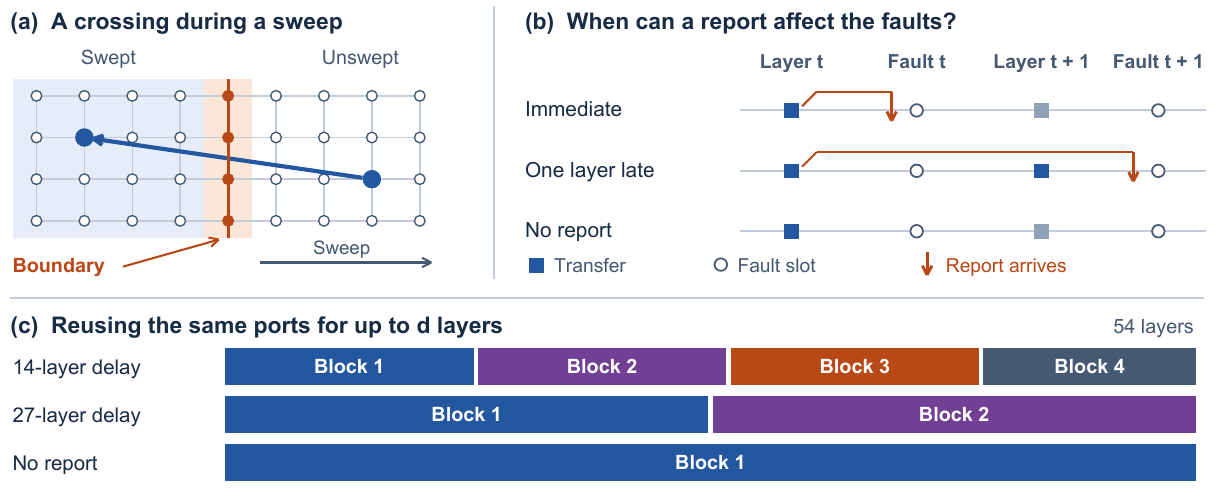}
\caption[Figure 1]{\textbf{How a report limits reuse.} (a) A long gate (blue) carries a qubit across the guarded boundary (orange) into the swept region. (b) The report of a gate in layer $t$ arrives before the indicated fault slot. A one-layer delay leaves time for a second transfer. (c) Each color marks one block of ports. The rows show 54 layers with delays of 14 and 27 layers and with no reports. The cost in \eqref{eq-2} includes redundancy and the finite grid size.}
\label{fig-1}
\end{figure}

A sweep takes order $N/b$ layers, so at fixed fault fraction the adversary gets order $T$ attempts in $T$ layers. At positive error the block size scales as $M_0=k+\log(T/\varepsilon)$, a width also found in the optimal spacetime cost $TM_0$ for independent flagged erasures \cite[Theorem 1]{bib-16} and in protocols with noisy syndrome extraction \cite[Corollary 3.3]{bib-17}. Here disclosure determines how often the block must be replaced (\hyperref[fig-1]{Figure~\ref*{fig-1}}).

\noindent\textbf{Main contributions.} Take $b=\lceil\beta N\rceil$, $1\le k\le\rho_0N$ and $0\le\varepsilon\le\varepsilon_0<1/2$ with fixed $\varepsilon_0$ and sufficiently small positive constants $\beta,\rho_0$.

\begin{itemize}
\item \textbf{Lifetime and disclosure.} For $\varepsilon>0$ and $d\ge1$, the optimal installation uses $\Theta(\min\{N,\lceil T/d\rceil M_0\})$ pairs, with $d\ge T$ giving the no-report case. Immediate reports, public lists or exact recovery require $\Theta(N)$ pairs (\hyperlink{theorem-1}{Theorems~1} and \hyperlink{theorem-2}{2}). For fixed $0<\delta\le1/4$, these laws hold from $T=\lceil(1/2+\delta)N/b\rceil$ at positive error and $\lceil(1/4+\delta)N/b\rceil$ at zero error (\hyperlink{short-time}{Corollary~2}). For $T\ge\lceil4N/b\rceil$ and $\varepsilon>0$, a \hyperlink{one-message}{single disclosure} of $\ell$ bits before storage replaces $M_0$ by $M_0+\ell$ when no later reports arrive.
\item \textbf{Hardware across runs.} Even for one qubit, the graph of possible links between constant-size tiles must contain a linear-size vertex expander (\hyperlink{theorem-4}{Theorem~4}). For the fixed duration and budget of \hyperlink{short-catalog}{Proposition~1}, introducing reports with a one-layer delay raises the required number of candidate pairs from $\Theta(N)$ to at least $N^{1+\Omega(1)}$.
\item \textbf{Installation randomness.} For a single disclosure, \hyperlink{theorem-5}{Theorem~5} gives a minimum support size of order $Z_*=2^\ell TN/(s\varepsilon)$ and an infimum of $(1-\varepsilon/(1-2^{-k})+o(1))\log_2 Z_*$ bits for the Shannon entropy as $s,Z_*\to\infty$.
\item \textbf{Feedback at lower fault fractions.} When $L=N/b$ grows and there are no reports, testing local routes before choosing pairs can reduce peak demand by a factor of order $\log L/\log\log L$ over advance reservations. This gain is optimal and occurs at high precision (\hyperlink{theorem-6}{Theorem~6} and \hyperlink{gain}{Corollary~3}).
\item \textbf{Restricted inputs.} Moving the input out of a vulnerable region can set the peak (\hyperlink{escape}{Proposition~2} and \hyperlink{theorem-7}{Theorem~7}). In \hyperlink{sec-9-3}{Section~9.3}, storing one qubit from any region of area $F$ chosen after fabrication takes $\Theta(N^2/F)$ candidate pairs, compared with $\Theta(N)$ for a known region.
\end{itemize}

\noindent\textbf{Proof ingredients.} Our lower bounds count surviving wires across a moving cut. Random guards intercept hidden crossings, four simultaneous sweeps give a Singleton bound for exact recovery, and separators constrain the graph of possible links. To build the memory we route a reversible partial decoder for a quantum Tanner code through a quotient graph, with all workspace exposed to faults (\hyperlink{theorem-3}{Theorem~3}). Without reports, averaging over fresh Pauli masks makes the distribution of Pauli paths independent of placement, so the controller can reuse hidden ports or choose pairs after local Bell tests.

\noindent\textbf{Organization.} After stating the link and lifetime laws in \hyperlink{model}{Section~2}, we derive lower bounds in \hyperlink{cuts}{Section~3} and construct the memory in \hyperlink{sec-4}{Sections~4} and \hyperlink{paths}{5}. \hyperlink{reports}{Section~6} studies disclosure and \hyperlink{hardware}{Section~7} connects it to wiring and randomness. We compare fixed links, reservations and feedback in \hyperlink{variable}{Section~8}, treat restricted inputs in \hyperlink{ports}{Section~9} and discuss timing and open problems in \hyperlink{discussion}{Section~10}.

\section{Storage model and optimal link counts}
\hypertarget{model}{}%
The hardware is a square grid of $N=m^2$ sites with one qubit per site. Time is discrete. Each \textbf{tick} consists of a quantum layer followed by a fault slot. A layer applies quantum instruments to disjoint sets of one or two wires. Two-wire instruments may use grid edges and the extra pairs available in that tick. All take one layer regardless of distance or crossings. The $N$ wires include the correction workspace. Idle wires face the same faults as active ones.

We use natural logarithms, write $[x]_+=\max\{x,0\}$ and use $\asymp$ and $\lesssim$ for equality and inequality up to constant factors. \hyperref[table-2]{Table~\ref*{table-2}} collects the main notation.

\begin{table}[!htbp]
\centering
\caption[Table 2]{\textbf{Notation for the storage experiment.} The unit of time is one quantum layer followed by one fault slot.}
\label{table-2}
\small
\setlength{\tabcolsep}{4pt}
\setlength{\colroom}{\dimexpr\linewidth-2\tabcolsep\relax}
\renewcommand{\arraystretch}{1.20}
\begin{tabular}{@{}>{\raggedright\arraybackslash}p{0.28\colroom}>{\raggedright\arraybackslash}p{0.72\colroom}@{}}
\toprule
\noindent\textbf{Symbol} & \textbf{Meaning} \\
\midrule
$N=m^2$, $k$, $T$ & Physical sites, logical qubits and storage ticks \\
$b$, $L=N/b$ & Fault budget per slot and number of slots to spend $N$ faults ($b>0$) \\
$s$ & Allowed number of extra pairs, counted as in \hyperref[table-3]{Table~\ref*{table-3}} \\
$F_{\mathrm{e}}$, $\varepsilon$, $\epsilon_\diamond$ & Entanglement fidelity, allowed infidelity and half diamond distance \\
$M$, $D$ & Virtual block size and, in Sec.~5, candidate cells per wire \\
$J=T/L$, $R=\log(J/\varepsilon)$ & Duration in sweep units and the reliability parameter for variable fault budgets \\
$U$, $F$, $P_U$ & Public input region, its area and the size of its grid edge boundary \\
$d$, $s_d$ & Reporting delay and minimum number of installed pairs at that delay \\
$A,\Delta$ & Number of possible extra pairs and maximum candidate degree in the catalog \\
\bottomrule
\end{tabular}
\end{table}

\subsection{When the controller commits to a pair}
\hypertarget{sec-2-1}{}%
\noindent\textbf{Link allowances.} The integer $s\ge0$ counts only extra pairs. It bounds each execution, including every realization of the controller's randomness. A matching has at most $\lfloor N/2\rfloor$ pairs.

\begin{itemize}
\item A \textbf{public matching} fixes at most $s$ disjoint pairs for the entire run. A \textbf{public list} specifies up to $s$ candidates per tick. All lists are public in advance. Candidates may share endpoints, and the controller privately selects a disjoint subset.
\item A \textbf{secret matching} fixes at most $s$ disjoint pairs for all $T$ ticks. The controller samples it privately before encoding, independently of the input.
\item A \textbf{private schedule} reserves at most $s$ disjoint pairs per tick before storage begins. Unused reservations count. A \textbf{private switch} chooses locations adaptively and pays for the maximum number of pairs actually used in any tick.
\end{itemize}

All five controllers may adapt operations to earlier outcomes within these constraints. Write $s_{\mathrm{fix}},s_{\mathrm{pub}},s_{\mathrm{sec}},s_{\mathrm{pre}},s_{\mathrm{pr}}$ for the respective minimum allowances. Repeating a matching gives a schedule. The resulting inclusions imply
\[
s_{\mathrm{pr}}\le s_{\mathrm{pre}}\le s_{\mathrm{sec}}\le s_{\mathrm{fix}},
 \qquad s_{\mathrm{pr}}\le s_{\mathrm{pub}}\le s_{\mathrm{fix}}.
\]

\noindent\textbf{Information and control.} Every quantum register retained by the controller occupies a site. The wires may be entangled. Each instrument uses a fresh local environment, initially independent of the others. For fixed classical choices and outcomes, each layer's branch map factors over its instruments. Between ticks, private classical computation, communication and storage are instantaneous and reliable. The controller has fresh randomness.

The adversary knows the protocol, the public connections, the encoder and its location, the horizon $T$ and the law of the private choices. In the absence of reports it learns about an execution only through its own fault instruments. The installation, operations, outcomes, masks and reset environments remain private to the controller.

In all our constructions the controller chooses the entire layer before it starts. The converses also allow a measurement result to control operations on unused wires later in the same layer. This distinction matters for \hyperlink{cat}{loading} and \hyperlink{adaptive-switch}{route selection}.

\noindent\textbf{Endpoints of the run.} One ideal public isometry encodes the input for all private draws. The first fault follows layer one. After the last fault an ideal global recovery acts on the wires using the clock and the controller's record. The protocol fixes both maps independently of the attack. Neither operation counts toward $T$.

\begin{figure}[!htbp]
\centering
\includegraphics[width=\linewidth,height=.53\textheight,keepaspectratio]{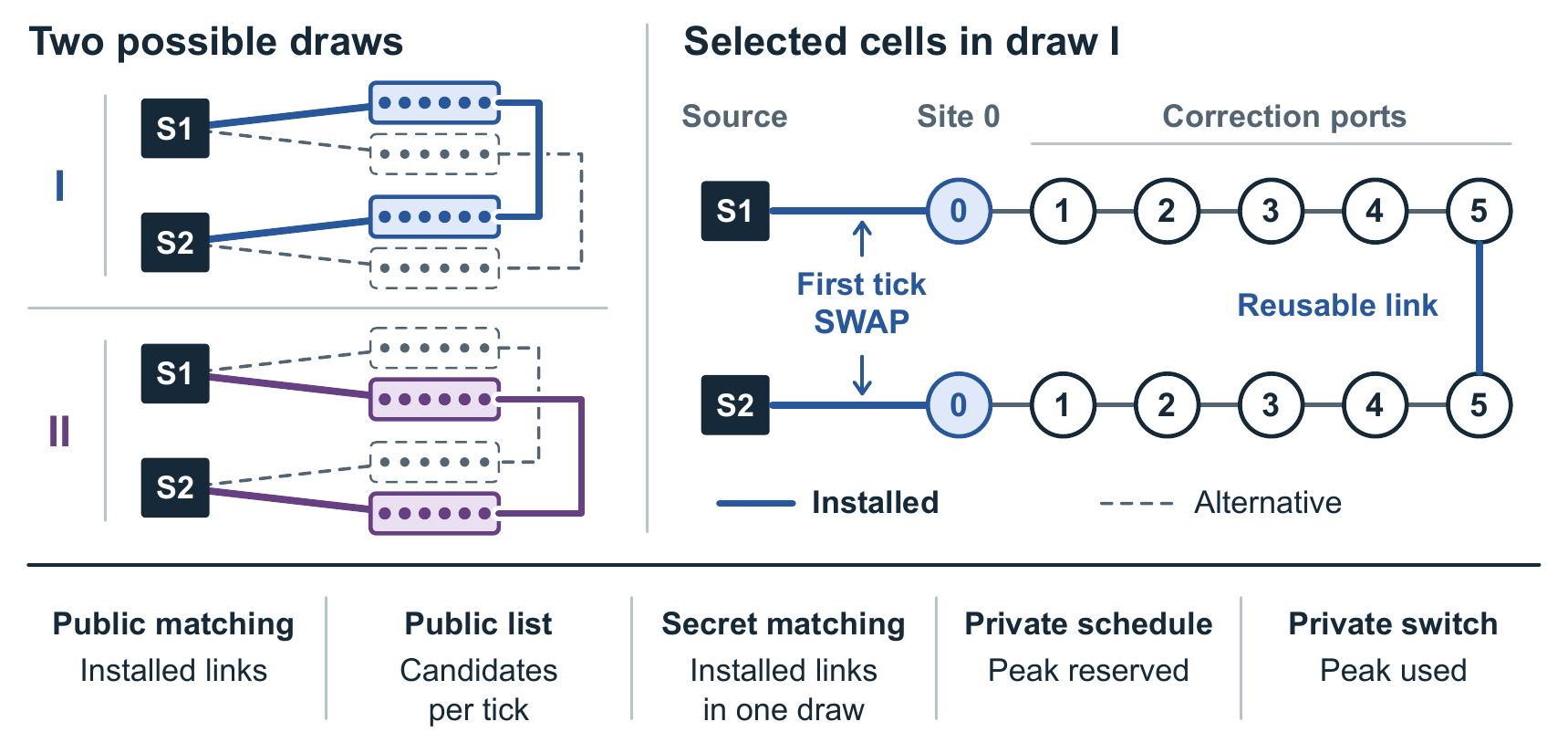}
\caption[Figure 2]{\textbf{One installation for loading and repeated correction.} Left, the same public sources $S_1,S_2$ feed different cells in two draws (blue and purple). Solid lines are installed pairs and dashed lines are alternatives. Right, a SWAP loads site 0 of each cell before the first fault. Thin lines are grid edges. Ports 1 through 5 can each connect to a different neighbor of the virtual wire. Bottom, the resource charged to each architecture.}
\label{fig-2}
\end{figure}

\hyperref[fig-2]{Figure~\ref*{fig-2}} shows two draws with the same public sources. The first layer moves each encoded wire to its selected cell. The correction gates use other sites in that cell, so the loading and correction pairs together form a matching.

\subsection{What the adversary observes and how fidelity is measured}
\hypertarget{sec-2-2}{}%
\noindent\textbf{Faults.} The site budget $b$ is an integer with $0\le b\le N$. We use $L=N/b$ only for $b>0$. In each slot the adversary may act jointly on up to $b$ wires and a persistent quantum memory of arbitrary finite dimension. All constructions also tolerate the larger class of instruments with Kraus operators
\begin{equation}
E_{\nu j}=\sum_{\operatorname{wt}(P)\le b}P\otimes B_{\nu jP},
 \qquad \sum_{\nu,j}E_{\nu j}^\dagger E_{\nu j}=I.
\label{eq-1}
\end{equation}

Here $P$ ranges over phase-free tensor Paulis, weight counts nonidentity factors, $\nu$ labels the adversary's observed outcome and $j$ a Kraus index. The coefficients act on the adversary's memory and may depend on its record at the beginning of the fault operation. A coherent sum can involve more than $b$ sites overall. The adversary's initial memory and classical record are jointly independent of the input, reference and controller's private choices before any specified disclosure. For general outcome spaces the sums over outcomes denote integrals as in \hyperlink{sec-a}{Appendix~A}.

For the baseline lower bounds it suffices to test deterministic Pauli sequences fixed before the run. In the \hyperlink{leakage}{disclosure variant} the sequence may depend on the initial message. The \hyperlink{reports}{delayed-report experiment} permits the adversary to react to reports as they arrive.

\noindent\textbf{Accuracy.} Fix a causal attack rule $\mathcal A$ and a private random tape $\omega$, including the configuration draw. Let $\mathcal N_{\mathcal A,\omega}$ be the logical channel after recovery, averaging over all measurement records without postselection. Write $\mathcal N_{\mathcal A}=\mathbb E_\omega\mathcal N_{\mathcal A,\omega}$. Store half of a maximally entangled state with an untouched $k$-qubit reference. For its normalized projector $\Phi_k$ we require
\[
F_{\mathrm{e}}(\mathcal N_{\mathcal A})
 =\operatorname{Tr}\big[\Phi_k(\mathrm{id}\otimes\mathcal N_{\mathcal A})(\Phi_k)\big]
 \ge 1-\varepsilon
 \quad\text{for each }\mathcal A.
\]

The order of quantifiers is essential. The adversary fixes a rule before the draw and may react to information as it arrives. By linearity, $F_{\mathrm e}(\mathcal N_{\mathcal A})=\mathbb E_\omega F_{\mathrm e}(\mathcal N_{\mathcal A,\omega})$, so rare draws may fail. Full disclosure would allow the rule to select a different attack for every matching.

Our constructions meet the stronger requirement $\epsilon_\diamond=\tfrac12\|\mathcal N_{\mathcal A}-\mathrm{id}\|_\diamond\le\varepsilon$ for this same averaged channel. It bounds the trace distance for every input with a reference. In particular the Bell test gives $1-F_{\mathrm e}\le\epsilon_\diamond$. At zero error the Choi matrix fixes the channel to be the identity.

\noindent\textbf{Reports.} For a secret matching and integer delay $d\ge0$, tick $t$ proceeds in three steps.

\begin{enumerate}
\item The controller completes the quantum layer.
\item If $t-d\ge1$, the adversary receives the list of extra pairs used in layer $t-d$, identified by their unordered endpoints. It sees empty lists and every repeated use.
\item The adversary chooses and applies the fault instrument for slot $t$, using its memory and the reports received through this slot.
\end{enumerate}

Reports omit grid operations, unused links, gate parameters, outcomes and masks. Let $s_d$ be the minimum installation allowance under this rule at the prescribed fidelity. If $d\ge T$, no report arrives before recovery and $s_d=s_{\mathrm{sec}}$. For $d=0$ the adversary sees the current uses before choosing the current fault. Future uses remain undisclosed.

\subsection{Optimal link counts at a fixed fault fraction}
\hypertarget{sec-2-3}{}%
\noindent\hypertarget{theorem-1}{}\textbf{Theorem 1 (optimal link counts).} There exist absolute constants $\beta_0,\rho_0>0$. Fix $0<\beta\le\beta_0$ and $0<\varepsilon_0<1/2$. For sufficiently large $N=m^2$, take $b=\lceil\beta N\rceil$, $1\le k\le\rho_0N$ and $T\ge\lceil4N/b\rceil$. In the absence of reports, \hyperref[table-3]{Table~\ref*{table-3}} gives the minimum allowances uniformly for $0<\varepsilon\le\varepsilon_0$. At $\varepsilon=0$ all five minima are $\Theta(N)$.

\begin{table}[!htbp]
\centering
\caption[Table 3]{\textbf{Optimal numbers of extra pairs without reports (Theorem 1).} A matching counts installed links over the entire run. Lists, schedules and switches count peak candidates, reservations and uses, respectively. The constants may depend on $\beta$ and $\varepsilon_0$.}
\label{table-3}
\small
\setlength{\tabcolsep}{4pt}
\setlength{\colroom}{\dimexpr\linewidth-6\tabcolsep\relax}
\renewcommand{\arraystretch}{1.20}
\begin{tabular}{@{}>{\raggedright\arraybackslash}p{0.21\colroom}>{\raggedright\arraybackslash}p{0.22\colroom}>{\raggedright\arraybackslash}p{0.25\colroom}>{\raggedright\arraybackslash}p{0.32\colroom}@{}}
\toprule
\noindent\textbf{Resource} & \textbf{Commitment} & \textbf{Public information} & \textbf{Minimum allowance} \\
\midrule
Public matching $s_{\mathrm{fix}}$ & Fixed pairs & All pairs & $\Theta(N)$ \\
Public lists $s_{\mathrm{pub}}$ & Fixed lists & All lists & $\Theta(N)$ \\
Secret matching $s_{\mathrm{sec}}$ & One draw & Matching law & $\Theta(\min\{N,k+\log(T/\varepsilon)\})$ \\
Private schedule $s_{\mathrm{pre}}$ & Advance reservations & Schedule law & $\Theta(\min\{N,k+\log(T/\varepsilon)\})$ \\
Adaptive switch $s_{\mathrm{pr}}$ & During storage & Selection rule & $\Theta(\min\{N,k+\log(T/\varepsilon)\})$ \\
\bottomrule
\end{tabular}
\end{table}

The adaptive switch needs enough crossings in each sweep (\hyperlink{cuts}{Section~3}). One secret matching can supply all of them, using the \hyperlink{theorem-3}{correction circuit} and the \hyperlink{paths}{hidden layout}. The bound on $T$ allows a full sweep. For $bT$ sufficiently small compared with $N$, the initial code and final recovery alone suffice.

\smallskip
\noindent\hypertarget{theorem-2}{}\textbf{Theorem 2 (cost of delayed reports).} Use the parameter range of \hyperlink{theorem-1}{Theorem~1} and set $W=\lceil4N/b\rceil$. Uniformly for integer delays $d\ge0$ and $0<\varepsilon\le\varepsilon_0$, the installation cost is
\begin{equation}
s_d\asymp_{\beta,\varepsilon_0}
 \begin{cases}
 N,&d=0,\\[2mm]
 \displaystyle\min\left\{N,\left\lceil T/d\right\rceil
 \big(k+\log(T/\varepsilon)\big)\right\},&d\ge1.
 \end{cases}
\label{eq-2}
\end{equation}

At zero error $s_d=\Theta_\beta(N)$ for every $d$. The lower bound permits classical feedback within a layer. For each choice of parameters, a single protocol with parallel layers achieves $\epsilon_\diamond\le\varepsilon$ at every prescribed tick up to $T$ against attacks of the form \eqref{eq-1} with reports.

For $d\ge1$ the two factors in \eqref{eq-2} have different origins. A block of order $k+\log(T/\varepsilon)$ wires carries the input with enough redundancy to survive $T$ layers. The controller can reuse its ports for order $d$ layers. When $d\ge T$, the same block lasts until recovery. At $d=1$ our construction transfers the state to fresh sites at every tick. Once $\lceil T/d\rceil$ blocks would occupy a constant fraction of the grid, a public exact memory attains the same order of cost.

\subsection{From a link budget to a lifetime}
\hypertarget{lifetime}{}%
\noindent\hypertarget{corollary-1}{}\textbf{Corollary 1 (optimal lifetime).} Fix $0<\varepsilon<1/2$ and sufficiently small $\beta>0$ as in \hyperlink{theorem-1}{Theorems~1} and \hyperlink{theorem-2}{2}. Let $s\to\infty$ with $s=o(N)$. Denote the longest feasible horizon with at most $s$ installed pairs by $T_d$ for delay $d$ and by $T_\infty$ without reports. The protocol may depend on the horizon.

There are constants $\gamma>0$ and $0<c<C$ depending only on $\beta,\varepsilon$ such that, uniformly for $1\le k\le\gamma s$ and integers $d\ge1$,
\begin{equation}
\min\!\left\{e^{cs},\frac{c ds}{k+\log(e+ds)}\right\}
 \le T_d\le
 \min\!\left\{e^{Cs},\frac{C ds}{k+\log(e+ds)}\right\}.
\label{eq-3}
\end{equation}

A public matching, public lists or immediate reports ($d=0$) give lifetime $\Theta(1)$. Without reports a secret matching, a private schedule and a private switch all give $\exp(\Theta(s))$ lifetime. These conclusions hold also when one protocol for the chosen horizon must meet the target separately at every fixed prefix.

To see the inversion, put $h(T)=k+\log(T/\varepsilon)$. Below the linear cap, \eqref{eq-2} imposes two conditions up to constants, $h(T)\lesssim s$ and $T h(T)\lesssim ds$. The first sets the exponential ceiling. The second limits how often the controller can move to fresh sites. \hyperlink{sec-d-8}{Appendix~D.8} proves \eqref{eq-3} uniformly in $d$.

For one logical qubit, take $d=\lceil s^a\rceil$ with $a\ge0$ fixed. Then \eqref{eq-3} gives $T_d=\Theta(s^{1+a}/\log s)$. More generally, in the width range of Corollary~1, $T_d=\exp(\Theta(s))$ holds precisely when $\log d=\Omega(s)$. Necessity follows from $T_d\le Cds$. Conversely, the lower bound in \eqref{eq-3} is nondecreasing in $d$. Substitute $d=\lceil e^{a s}\rceil$ for a sufficiently small fixed $a>0$.

\noindent\textbf{Dependence on width.} At one layer of delay, \eqref{eq-3} gives $T_1=\Theta(s/(k+\log s))$. Increasing the logical width to $k=\Theta(s)$ in this range leaves only a bounded lifetime. At zero error even $T_\infty$ stays bounded. For $k=\Theta(N)$ in the rate range of Theorem~1, positive tolerance still requires $\Theta(N)$ pairs for $T\ge W$.

\section{Lower bounds from a moving cut}
\hypertarget{cuts}{}%
A sweep separates the input from the recovered state by a cut in spacetime. The difficulty is the order of play. A crossing in layer $t$ can require a fault in slot $t-1$, before the adversary knows that the gate will be used. We first count the quantum wires that can survive the cut and then estimate the probability that the adversary guesses the requisite sites.

\subsection{One sweep}
\hypertarget{sec-3-1}{}%
Order the grid by columns, from top to bottom within a column. For a prefix $I$, let $\partial I$ be the sites in $I$ with a grid neighbor outside $I$. Then $|\partial I|\le m$. If the last column is filled down to row $j$, only its first $j$ sites and the last $m-j$ sites of the preceding column can contribute.

Number the ticks of a window of length $\ell$ locally from $1$ to $\ell$. Start with $I_0=\varnothing$ and choose nested prefixes $I_1,\ldots,I_\ell$ in advance. In slot $t$ completely depolarize the sites in
\[
(I_t\setminus I_{t-1})\ \cup\ \partial I_{t-1}.
\]

The first set advances the cut. The second prevents the part already swept from receiving the input again through grid gates.

An extra gate crosses the cut in layer $t$ if exactly one endpoint lies in $I_{t-1}$. Let $C_t$ collect these \textbf{inside} endpoints, with $C_1=C_{\ell+1}=\varnothing$. To close a crossing, cut the incoming segment of its inside wire in slot $t-1$ and the outgoing segment in slot $t$. Thus it suffices to depolarize $C_t\cup C_{t+1}$ in slot $t$. With public lists we can include all listed crossings, whether used or idle. With private choices the containment of the required sites in the attack sets will be an event checked on the realized history.

\smallskip
\noindent\hypertarget{lemma-1}{}\textbf{Lemma 1 (surviving indices).} Consider a sweep by single-site depolarizations, with no quantum memory carried across the cut by the attack. Refine the history by fixing the classical records and all Kraus labels, using rank-one Kraus operators for the depolarizations. If all extra crossings are closed, at most $u=N-|I_\ell|$ binary quantum indices connect input to output across the cut. If $g$ crossings lack one or both guards, at most $r=u+2g$ indices remain, with $g\le s(\ell-1)$. The branch contributes at most $\min\{1,2^{r-k}\}$ times its Bell-input probability to the recovered entanglement fidelity.

A rank-one Kraus operator ends one quantum wire and starts another. On a fixed branch the two segments share no quantum index. Expanding the remaining $r$ binary indices gives at most $2^r$ product terms, which bounds the Schmidt rank and hence the Bell overlap \cite{bib-18}. \hyperlink{sec-a-2}{Section~A.2} gives the gate assignment and the count.

For public lists, guarding the ordinary boundary costs at most $m$ faults and guarding the extra crossings costs at most $2s$. The remaining faults advance the cut. Allowing for the two ends of the interval, fidelity above $1/2$ requires
\begin{equation}
b\le \frac{N-k}{T}+(1-1/T)(m+2s).
\label{eq-4}
\end{equation}

For a public matching, each link adds at most one site to the boundary, so $m+s$ replaces $m+2s$ (\hyperlink{sec-a-2}{Appendix~A.2}). At zero error \eqref{eq-4} holds even for private adaptive choices. On a common fault-free trajectory, exact correction extends to the linear span of the admissible Pauli patterns. We can then mark the crossings on that trajectory (\hyperlink{sec-i-3}{Appendix~I.3}). At fixed fault fraction, $N/T\le b/4$ and $m=o(b)$ give $s=\Omega(N)$ for public choices and for every exact memory.

\noindent\textbf{Private choices.} Assume $F_{\mathrm{e}}>1/2$ for every attack. For $b\ge m$, advance by $b$ sites in the first slot and $b-m$ thereafter, stopping at the end of the order. Leave extra gates unguarded. Each crossing contributes at most two indices, so every $1\le\ell\le T$ gives
\begin{equation}
k\le [N-\ell b+(\ell-1)m]_+ +2s(\ell-1).
\label{eq-5}
\end{equation}

For $\ell=\lceil4N/b\rceil$ in Theorem~1, the first term vanishes for large $N$. We conclude $s\ge1$ and $s=\Omega_\beta(k)$. The same argument bounds the fidelity at finite $N$ by
\[
\min_{\text{fixed Pauli patterns}} F_{\mathrm{e}}
 \le \min\{1,2^{[N-\ell b+(\ell-1)m]_++2s(\ell-1)-k}\}.
\]

For one logical qubit this count gives only a constant. Repeated sweeps recover the dependence on the target error and the duration.

\subsection{Repeated sweeps against a private switch}
\hypertarget{sweeps}{}\hypertarget{sec-3-2}{}%
Suppose $64m\le b\le N$, set $L=N/b$, $\ell=\lceil4L\rceil$, and assume $T\ge\ell$. Let $J_0=\lfloor T/\ell\rfloor$. Use $J_0$ consecutive disjoint windows of length $\ell$. At the start of each, begin a new sweep. Balance the increments so all $N$ sites are swept with at most $\lceil N/\ell\rceil$ new sites per tick. In each slot also depolarize an independent, uniformly chosen set $H_t$ of $r_0=\lfloor b/2\rfloor$ wires. Overlap with the ordinary sweep is allowed. The cost is at most $\lceil N/\ell\rceil+m+r_0\le b$ for large $N$.

Call a window \textbf{covered} when $C_t\cup C_{t+1}\subseteq H_t$ throughout it, with $C_t$ now formed from the actual extra gates. A covered window leaves no quantum indices. By Lemma~1 and the rank-one representation,
\[
\overline F_{\mathrm{e}}\le 2^{-k}+(1-2^{-k})\Pr(\text{no covered window}).
\]

Here the bar denotes averaging over the sampled sets. Coverage depends only on those sets and the processor's classical record, including its private choices.

\smallskip
\noindent\hypertarget{lemma-2}{}\textbf{Lemma 2 (hidden guards).} For $s\le b/128$ and all sufficiently large $N$,
\begin{equation}
\Pr(\text{no covered window})\le
 \exp\!\left[-\tfrac12 J_0\left(\frac{r_0}{16N}\right)^{2s\ell}\right].
\label{eq-6}
\end{equation}

The dependence of later crossings on earlier damage is the main difficulty in \hyperlink{lemma-2}{Lemma~2}. A direct product of unconditional guessing probabilities would ignore that dependence. Instead, fix a processor trajectory and compare the subnormalized maps for successful guesses to a common experiment that samples fewer sites. This gives the stronger bound $(1-\eta)^{J_0}$ with $\eta=[4^{-2s}\binom{r_0}{2s}/\binom N{2s}]^\ell$. A \hyperlink{unused-pauli-sites}{conditional sampling argument} handles a variable number of crossings in \hyperlink{sec-d-2}{Section~D.2}. \hyperlink{sec-a-3}{Section~A.3} combines \eqref{eq-6} with \eqref{eq-5} to obtain, for $0<\varepsilon\le\varepsilon_0<1/2$,
\begin{equation}
s_{\mathrm{pr}}\ \ge\ c_1
 \min\left\{b,\ \max\left\{1,\frac{k}{L},
 \frac{\log(T/(L\varepsilon))}{L\log(eL)}\right\}\right\}.
\label{eq-7}
\end{equation}

The constant $c_1>0$ can depend on $\varepsilon_0$. The term $k/L$ counts the crossings needed in one sweep. The logarithm in the numerator counts repeated chances to close them. At fixed $\beta$, $L$ is bounded, and \eqref{eq-7} proves the private lower bound in Theorem~1. The same attack applies to a private schedule and a secret matching.

\subsection{How early can secrecy help?}
\hypertarget{sec-3-3}{}%
The sweep in Section~3.2 spends most of its budget on guards. A channel that cuts a wire at lower average cost lets the adversary finish sooner. The critical time scale also depends on whether the recovery must be exact. Even if the processor can choose its pairs privately after measurements, four simultaneous sweeps give the spacetime Singleton bound
\begin{equation}
b\le\min\left\{\frac{N-k}{4},\ \frac{N-k}{4T}
       +2(1-1/T)(5\sqrt N+s)\right\}.
\label{eq-8}
\end{equation}

On an arbitrary interaction graph, replace $\sqrt N$ in \eqref{eq-8} by the pathwidth $p$ of the ordinary graph. This is the minimum, over vertex orders, of the largest inside prefix boundary (\hyperlink{sec-i-1}{Appendix~I.1}). Four sweeps create at most five boundaries in that order. On a common fault-free trajectory, exact correction of all Pauli histories turns two disjoint unions of swept regions into correctable erasures of the same isometry. The Singleton argument then gives the factor $1/4$ (\hyperlink{theorem-i-1}{Theorem~I.1}). For $T=1$ this recovers $k+4b\le N$. At large $T$ the single sweep in \eqref{eq-4} is sharper.

At positive error we use a rank-one Kraus representation of complete dephasing. Complete dephasing cuts a wire, yet its Pauli realization applies $Z$ only half the time. For public lists, set $g=p+2s$, an upper bound on the number of guards per tick. At fixed fidelity above $1/2$, $T=o(N)$ and $b\ge g$, the binomial estimate of \hyperlink{proposition-i-3}{Proposition~I.3} gives
\[
 \frac{k}{N}\le 1-H_2\!\left(\min\!\left\{\frac12,\frac{(b-g)T}{N}\right\}\right)+o(1),
\]
where $H_2$ is the binary entropy in bits. In particular a sweep can exclude positive rate well before it has spent one fault per site. A finite-size estimate is needed to exclude even a single logical qubit.

\smallskip
\noindent\hypertarget{short-time}{}\textbf{Corollary 2 (short durations).} Fix $0<\delta\le1/4$. Use the hypotheses of \hyperlink{theorem-1}{Theorem~1} and \hyperlink{theorem-2}{Theorem~2}, with their common $\beta_0<1/4$ and the smaller width range. The link counts in \hyperref[table-3]{Table~\ref*{table-3}} and \eqref{eq-2} hold with their duration conditions replaced by
\[
\begin{array}{ll}
 T\ge\lceil(1/2+\delta)N/b\rceil,&0<\varepsilon\le\varepsilon_0,\\
 T\ge\lceil(1/4+\delta)N/b\rceil,&\varepsilon=0 .
 \end{array}
\]

In the second line all costs are $\Theta(N)$. Constants and the starting size may also depend on $\delta$.

For one qubit at $T_0=\lceil3/(4\beta)\rceil$ and fidelity $0.99$, a public matching or immediate reports require $\Theta_\beta(N)$ installed links. With no reports or a one-layer delay the cost falls to $\Theta_\beta(1)$. Exact recovery requires $\Theta_\beta(N)$ in every case. \hyperlink{hardware}{Section~7} compares the hardware needed across runs.

Dephasing batches of about $N/T$ sites leaves room for random guards as soon as $T$ exceeds $N/(2b)$ by a fixed factor. \hyperlink{short-proof}{Appendix~J} controls the probability of exceeding the fault budget and extends the argument to hidden crossings. The exact case follows directly from \eqref{eq-8}.

\section{Positive-rate storage with a faulty correction circuit}
\hypertarget{sec-4}{}%
To attain the converse we need a circuit that can correct faults while its own workspace is under attack. On the full array this circuit gives the public memory. Running it on $M$ virtual wires instead gives a block small enough to hide in \hyperlink{paths}{Section~5}.

Expander codes permit constant space overhead \cite{bib-19}, and good quantum low-density parity-check (LDPC) codes combine positive rate with linear distance \cite{bib-20,bib-21,bib-22}. A memory can reuse its check couplings over many rounds \cite{bib-23}. We need the correction circuit, including its workspace, to fit on a grid augmented by just one matching.

\smallskip
\noindent\hypertarget{theorem-3}{}\textbf{Theorem 3 (exact memory with one public matching).} Let $N$ be a sufficiently large square and $0\le s\le N$. Set
\[
P=\min\{N,m+s\},\qquad d_{\rm route}=\min\{m,N/\max(1,s)\}.
\]

There are absolute constants $\rho,\tau,c,\zeta,C_0>0$ and a public matching of at most $s$ extra pairs supporting a memory of period $\ell\le C_0d_{\rm route}$. For $1\le k\le\rho N$ a single terminal recovery, given the clock phase, recovers the logical input exactly after any finite number of ticks against \eqref{eq-1} with $b\le\lfloor cP\rfloor$. More generally, a slot allowance $b_j$ may depend on earlier observed outcomes, provided that along every history the allowances sum to at most $\zeta N$ in each aligned period, including a final partial period.

The initial data may lie in the span of the encoded block under Paulis of weight at most $t=\lfloor\tau N\rfloor$. The target is then the initial logical marginal defined in \hyperlink{sec-b-6}{Sec.~B.6}, including its correlations with any reference. At each completed boundary the data return to this radius. Exact recovery also holds on average at a bounded causal stopping time based on the adversary's record and private instruments, with no extra access to the processor or reference. The recovery receives the clock phase. All correction hardware fits on the $N$ sites. A deterministic polynomial-time algorithm computes the layout and schedule from $N,s$ alone.

The circuit uses a clock, one-wire gates $\mathsf H,X,Z,\operatorname{diag}(1,e^{\pm i\pi/4})$, controlled NOT, SWAP and reset to zero. The circuit computes the syndrome and the correction reversibly on the array. The full interaction graph on physical sites has degree at most five. For $s=N$ the period is bounded by a constant, and the memory tolerates a positive fraction of faulty wires in every layer.

\hyperlink{sec-b}{Appendices~B} and \hyperlink{sec-c}{C} give the construction and routing proof. The following estimates explain why a constant number of decoding steps per period suffices.

\noindent\textbf{Partial correction.} Single-shot correction uses a single round of syndrome measurements to control the residual error \cite{bib-24,bib-25}. For quantum Tanner codes, Gu \emph{et al.} \cite[Theorem 4.20]{bib-26} analyze parallel updates with noisy syndromes. In the present circuit even the registers that compute the correction can be corrupted. We apply the exact-syndrome estimate to the ideal part of the circuit and propagate the new faults separately. This separation also appears in the spacetime analysis of Bharti \emph{et al.} \cite[Lemma 3.2]{bib-17}.

In an ideal correction round the decoder forms two local estimates of the data error. Their disagreement is the \emph{mismatch}. Parallel updates reduce its weight by a factor of at most $31/35$ per sweep. \hyperlink{sec-b-3}{Section~B.3} derives this contraction from the local improvement criterion of Gu \emph{et al.} \cite[Theorem 4.10]{bib-26}, originating in Leverrier and Z\'{e}mor \cite[Theorem 12]{bib-27}. For an incoming Pauli of weight $v\le t$, a fixed number of sweeps leaves reduced weight at most $v/8$ in each Pauli sector. Thus the residual has a representative of weight at most $v/4$.

Each period begins with a reset of the scratch wires. The remaining layers are unitary. For a complete period, conjugate each new fault through the remaining ideal gates to the end. The unitary depth before routing is a constant $g$. Within each simulated layer a wire label participates in at most one nonrouting gate. A one-wire operator therefore spreads to at most $F=2^g$ wires through any unitary subinterval, forward or backward. For the order of operations in \hyperlink{sec-b-4}{Sec.~B.4}, at most $F_{\mathrm{data}}\le F$ of these are data wires, as proved in \hyperlink{sec-b-5}{Sec.~B.5}. Every term of the resulting operator expansion has a data representative satisfying
\begin{equation}
v_{\mathrm{next}}\le v/4+F_{\mathrm{data}}\sum_j b_j.
\label{eq-9}
\end{equation}

\noindent\textbf{Stopping during correction.} At an interior stop, undo the executed unitary prefix on all wires, including any unfinished routing. Conjugation now moves each new fault back to the output of the reset. The data weight bound becomes $v+F_{\mathrm{data}}\sum_j b_j$, with the sum over executed slots including the reset slot. With $\zeta=3\tau/(4F_{\mathrm{data}})$, \eqref{eq-9} keeps a completed period within radius $t$, and an inverted prefix stays within radius $2t$. At a period boundary simply omit the inversion. In either case the same data decoder acts on the radius-$2t$ span. \hyperlink{sec-b-6}{Section~B.6} proves the factorization for almost every refined history and the marginal identity after averaging.

\noindent\textbf{Why a single matching suffices.} The code uses a large graph with vertices indexed by group elements. A smaller quotient groups these vertices so that every group needs only a bounded number of neighboring groups for the entire decoder. Lay each group along a grid path. Assign a distinct port on the path to each neighbor, then join corresponding ports once. Within a path the same wire can serve as both workspace and port. For $s>m$, there are $\Theta(s)$ paths, each of length $O(N/s)$. For $s\le m$, ordinary grid routing takes $O(m)$ ticks per disjoint layer. \hyperlink{sec-c}{Appendix~C} proves the routing time and support bounds. This gives $\ell P\le2C_0N$, so $c\le\zeta/(2C_0)$ is sufficient.

\noindent\textbf{Exact storage for arbitrary duration.} Let $b_{\mathrm{fix}}$ and $b_{\mathrm{adapt}}$ denote the largest per-layer budgets permitting one exact protocol to run indefinitely with a public matching and a private switch, respectively. For $0\le s\le N$ and $1\le k\le\rho N$, Theorem~3 and the limit $T\to\infty$ in \eqref{eq-4} give, for an absolute $c_->0$,
\[
c_-(\sqrt N+s)\le b_{\mathrm{fix}}\le b_{\mathrm{adapt}}\le\sqrt N+2s.
\]

The upper bound holds already at $k=1$, while the construction works at positive rate.

\noindent\textbf{The public tradeoff.} Let $b_{\max}$ denote the largest tolerable per-tick budget for a prescribed duration $T\ge1$. For $1\le k\le\rho N$ the following estimate holds for both public architectures at $0\le\varepsilon<1/2$ and for all five architectures at $\varepsilon=0$.
\begin{equation}
b_{\max}(N,k,T,s,\varepsilon)
 =\Theta\!\left(\min\{N,m+s+N/T\}\right).
\label{eq-10}
\end{equation}

The converse follows from \eqref{eq-4} and $b\le N-k$. For achievability, use the periodic memory if $P\ge N/T$. Otherwise leave the encoded block idle. A budget $b\le\tau N/(2T)$ then gives total error weight at most $\tau N/2$ (\hyperlink{sec-b-6}{Section~B.6}). Since $\min\{N,m+s+N/T\}\le2\max\{P,N/T\}$, the two protocols prove \eqref{eq-10}. This gives the public entries and the exact case of \hyperlink{theorem-1}{Theorem~1}. With $\lceil b/c\rceil$ pairs the same public memory supplies the cap for all private constructions when $b\le cN/2$.

\section{Reusing a secret matching}
\hypertarget{paths}{}%
The public circuit of \hyperlink{theorem-3}{Theorem~3} can tolerate a constant fraction of faults on a smaller virtual block. The controller hides that block by sampling its physical locations before the first fault. For the analysis we can fix a sequence of Pauli faults first and then count the layouts on which it damages too many virtual wires. To justify the reversal we need a common law for the sequence, even when the adversary retains a quantum memory.

\subsection{A common distribution of Pauli paths}
\hypertarget{sec-5-1}{}%
Private randomness is useful in adversarial communication \cite{bib-28,bib-29} and quantum authentication \cite{bib-30,bib-31,bib-32}. Dulek and Speelman \cite[Section 5]{bib-33} analyze simultaneous encryptions that reuse a code key with fresh Pauli pads. Our secret is a physical placement. An adversary can revisit the same wire many times and carry a quantum memory from one visit to the next.

Set $Q_0=I$. At each tick $j$ draw a fresh uniform tensor Pauli $Q_j$ on all $N$ wires, including idle sites \cite{bib-34}. Implement the intended layer $\mathcal C_j$ as
\[
\operatorname{Ad}_{Q_j}\circ\mathcal C_j\circ\operatorname{Ad}_{Q_{j-1}^\dagger},
 \qquad \operatorname{Ad}_U(X)=UXU^\dagger .
\]

Fold these local changes of frame into the disjoint instruments, including resets and identities. At a stop after slot $u$ the decoder first removes $Q_u$. The frame changes therefore cost no extra layer.

\smallskip
\noindent\hypertarget{lemma-3}{}\textbf{Lemma 3 (Pauli paths).} Fix a causal attack satisfying \eqref{eq-1} in the baseline experiment. Let $a$ contain the placement and the private random tape of the intended circuit, sampled independently of the masks, input and initial adversary state. The circuit may adapt to its own outcomes. For each $a$ and each prefix, averaging the masks gives a mixture of the intended circuits with one tensor Pauli of weight at most $b$ inserted per fault slot. The path law is common to all $a$ and all inputs, including inputs entangled with a reference.

In the intended frame, a mask conjugates the slot operator in \eqref{eq-1}. Each Pauli coefficient thus acquires a sign. Averaging over the mask cancels the cross terms between different Paulis and leaves product Kraus operators $P\otimes B_{\nu jP}$. For a fixed sequence of these labels the processor has total trace one after we sum over its records. The path probability therefore depends only on the initial adversary state and the $B$ operators (\hyperlink{sec-a-5}{Appendix~A.5}).

\noindent\textbf{Conditioning on a path.} Fixing a path leaves the placement law unchanged. Measurement-dependent gate choices may still depend on that path. When reports are determined by $a$ alone, the same proof gives a weaker statement. The path probability through a slot depends on $a$ only through reports received by that slot. A longer path can reveal addresses still hidden at that time. In \hyperlink{reports}{Section~6} we will stop the path at the last slot before the relevant disclosure.

\noindent\hypertarget{mask-cost}{} Uniform masks use $2N$ fresh bits per tick. Two words in \eqref{eq-1} differ on at most $2b$ sites, so joint uniformity on every set of at most $\min\{2b,N\}$ sites suffices. For $1\le b\le N$ the cost of these cancellations is $\Theta(b\log(eN/b))$ bits per tick (\hyperlink{sec-a-4}{Sec.~A.4}). Limited independence also saves bits in route selection. On a fixed Pauli path, only $O(b)$ elementary edges in a preparation round can carry a defective Bell pair. All other edges pass with certainty, so $t$-wise independent test choices with $t=O(b)$ suffice. Including masks, layout, tests and scheduling, the constructions without reports in Sections 5, 8 and 9 use at most $O(Tb\log(eL))$ private fair bits in total (\hyperlink{private-bits}{Section~E.10}).

\subsection{Sampling the sites of a protected block}
\hypertarget{sec-5-2}{}%
Give each of $M$ virtual wires a pool of $D$ candidate cells. Each cell is a connected set of sites and all $MD$ cells are disjoint. Select one cell independently and uniformly per pool. For a fixed set $U$ of sites let $X_U$ count selected cells meeting $U$.

\smallskip
\noindent\hypertarget{lemma-4}{}\textbf{Lemma 4 (sampling).} For $1\le h\le M$,
\begin{equation}
\Pr(X_U\ge h)\le\binom Mh\left(\frac{|U|}{MD}\right)^h
 \le \left(\frac{e|U|}{Dh}\right)^h.
\label{eq-11}
\end{equation}

Indeed, if $p_i$ is the hit probability in pool $i$, then $\sum_i p_i\le |U|/D$. A union bound over $h$-subsets gives the elementary symmetric sum of degree $h$ in the $p_i$. At fixed sum it is largest for equal entries, since averaging any two increases their product while preserving their sum. This proves \eqref{eq-11}.\nobreak\hspace{.45em}$\square$

\subsection{A loading port and five correction ports}
\hypertarget{installation}{}\hypertarget{sec-5-3}{}%
Use \hyperlink{theorem-3}{Theorem~3} on a sufficiently large square of $M\le N/16$ virtual wires with allowance $M$ and $k\le\rho M$. Follow a snake path along successive grid rows. The first $M$ sites are public sources holding this encoded block, including scratch. Initialize all other sites to zero. This is one public isometry for every draw. Split the remaining path into pools of six-site cells as in \hyperref[fig-2]{Fig.~\ref*{fig-2}}, taking
\[
D=\left\lfloor\frac{N-M}{6M}\right\rfloor
 \quad\text{cells per pool},\qquad MD\ge N/16 .
\]

Select the cells before encoding. Join each source to site zero of its selected cell. Assign its at most five virtual neighbors distinct ports among sites one through five, and join the corresponding ports for each virtual edge. Omit extra links where grid edges suffice. Every endpoint occurs at most once, so at most $M+5M/2$ extra pairs form a single matching.

In tick one swap all sources into the selected cells. The first fault thus acts after the data have left the sources. For each unitary virtual layer allow five ticks of parallel local SWAPs to move each paired wire to its port, one tick for the gates, then five ticks to undo the permutations. Single-wire gates act on unmoved wires. Pad with idles so the group boundaries are independent of placement. A scratch reset layer takes one tick. Use the masks of Lemma~3 throughout.

Fix a Pauli path. For each group, including the loading tick as a separate group, let $U$ be the union of its fault supports. At a stop partway through a group, count just the executed slots and complete the group ideally in recovery.

Each unitary group implements the virtual gates and restores the spectator labels. Conjugate each new fault through the remaining gates of its group. A hit in a selected cell can affect only its virtual wire and that wire's sole partner, since the other operations are local permutations or single-wire gates. Hits outside the selected cells act only on spectators. The combined error therefore acts on at most $2X_U$ virtual wires and possibly auxiliary systems. Expanding on those wires gives \eqref{eq-1} even for non-Clifford gates. A reset incurs at most $X_U$ new errors after the reset. The loading slot introduces at most $X_U$ initial deviations. If stopped there, use the direct data decoder at virtual time zero (\hyperlink{sec-b-6}{Sec.~B.6}).

Set $\theta=\min\{c/2,\tau,1/4\}$ and $h=\lfloor\theta M\rfloor+1$. If $X_U<h$ in each group, the loading error has weight at most $\lfloor\tau M\rfloor$ and each virtual layer incurs weight at most $\lfloor cM\rfloor$. \hyperlink{theorem-3}{Theorem~3} then gives the identity logical channel. This holds for each such draw and path after summing all processor outcomes. The decoder uses only the clock and the controller's record.

At any fixed stop $1\le u\le T$ there are at most $u$ groups and $|U|\le11b$ in each. By \hyperlink{lemma-3}{Lemma~3} the original placement law applies to each fixed path. Use \eqref{eq-11} and sum over the groups, without conditioning on earlier successes. If $p_u$ is the probability of any violation, the recovered channel satisfies
\[
\mathcal N_{\mathcal A}^{(u)}=(1-p_u)\,\mathrm{id}+\mathcal B_u ,
 \qquad \mathcal B_u^\dagger(I)=p_u I .
\]

Indeed the good event selects whole channels by draw and path, independently of the input. The remaining completely positive map $\mathcal B_u$ is $p_u$ times a channel when $p_u>0$. It follows that
\begin{equation}
\tfrac12\|\mathcal N_{\mathcal A}^{(u)}-\mathrm{id}\|_\diamond
 \le p_u\le u\left(\frac{176e b}{\theta N}\right)^h .
\label{eq-12}
\end{equation}

Take $\beta_0$ small enough that $176e\lceil\beta N\rceil/(\theta N)\le1/2$ for large $N$. Choose the least square $M$ above the fixed inner cutoff and at least $\max\{k/\rho,\theta^{-1}\log_2(T/\varepsilon)\}$. Then \eqref{eq-12} gives error at most $\varepsilon$ at every fixed prefix of this same protocol, in particular at the required final tick. If $M>N/16$, then $k+\log(T/\varepsilon)=\Omega(N)$ and the public exact memory gives the linear cap. This proves the private upper bounds in \hyperlink{theorem-1}{Theorem~1}.\nobreak\hspace{.45em}$\square$

The estimate in \eqref{eq-12} explains the exponential lifetime. Every fixed path spoils only an exponentially small fraction of the placements per group. Once the adversary sees a used pair, it can target that pair regardless of the mask.

\section{Delayed reports of used links}
\hypertarget{reports}{}%
Suppose the adversary learns at tick $t+1$ where the data went in layer $t$. The controller gets one more layer before that information can influence a fault. Suppose the transfer in layer $t$ was a SWAP. The state now occupies the receiving endpoint. Since a matching gives that endpoint only one distant partner, how can the controller move on in a single layer?

\begin{figure}[!htbp]
\centering
\includegraphics[width=\linewidth,height=.53\textheight,keepaspectratio]{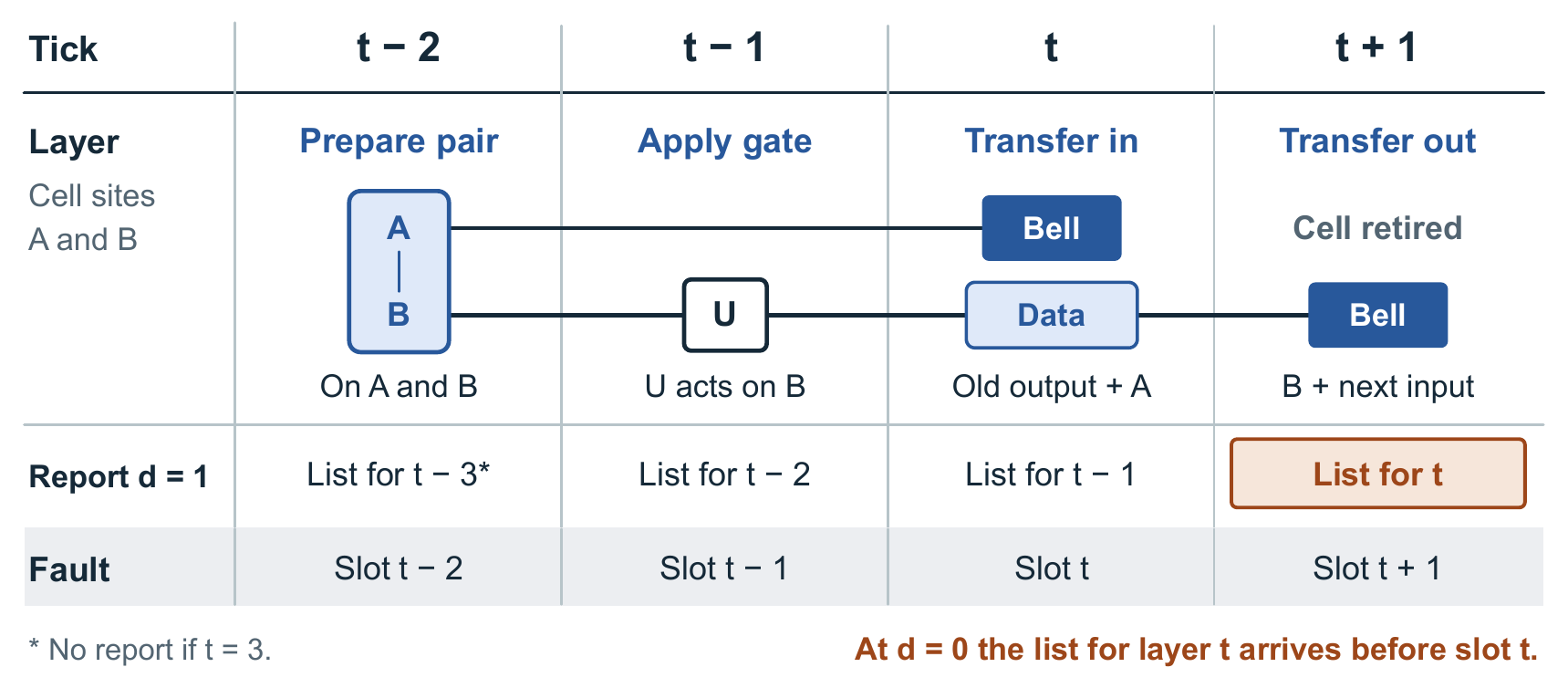}
\caption[Figure 3]{\textbf{Transfer with a one-layer reporting delay.} Read each column from top to bottom. The controller prepares a Bell pair on $A,B$ at $t-2$, applies $U$ to $B$ at $t-1$ and measures the previous output with $A$ at $t$ (dark boxes). In the absence of faults the transfer implements $UP$, with $P$ determined by the Bell outcome. The controller folds $UP^\dagger U^\dagger$ into the next measurement or recovery. The next transfer finishes before the layer-$t$ list arrives at $t+1$ (orange). For $d=0$ the same list arrives before fault slot $t$. The diagram shows $3\le t<T$. The first transfer uses Bell pairs in the public encoding (\hyperlink{gate-transfer}{Section~D.5}).}
\label{fig-3}
\end{figure}

\noindent\textbf{A transfer with separate input and output ports.} Prepare a Bell pair on two adjacent sites $A,B$ of the destination cell. The incoming link ends at $A$ and the outgoing link starts at $B$. A Bell measurement of the old output with $A$ transfers the state to $B$, ready for the next layer. For gate teleportation, apply $U$ in advance to the output halves of one or two such pairs \cite{bib-35}. The outcome then specifies a Pauli $P$ and the transferred state carries $UP$ in place of $U$. The correction is $UP^\dagger U^\dagger$, which can be absorbed into the next measurement for the one-qubit gates and Clifford two-qubit gates of the memory. \hyperref[fig-3]{Figure~\ref*{fig-3}} shows the timing.

\noindent\textbf{Why the delay multiplies the cost.} Divide the run into intervals of at most $d$ ticks, with new cells for each interval. The controller chooses all cells and installs all links before encoding. If an interval begins at $r$ and ends at $u$, the reports available through slot $u$ concern layers at most $u-d<r$. Thus, given the earlier assignments, a Pauli history \emph{through slot $u$} leaves the new cells uniformly distributed among the remaining choices. Applying the sampling bound to this prefix gives the same order of block size as in \hyperlink{paths}{Section~5}. For $d\ge14$ we take intervals of $1+13\lfloor(d-1)/13\rfloor$ ticks, shortening the last as needed, so that a transfer and an integral number of virtual layers fit. For $1\le d<14$ a transfer every tick costs at most a constant factor more (\hyperlink{fresh-cells}{Sections~D.4}--\hyperlink{sec-d-6}{D.6}).

For the converse, consider a pair first used at tick $r$. The adversary guards both endpoints starting in slot $r+d$. Since closing a crossing can also require a guard in the preceding slot, only uses through tick $r+d$ can escape. There are at most $d+1$ such uses per pair. With $J_0=\lfloor T/W\rfloor$ disjoint sweeps, at least half the windows contain at most $2(d+1)s/J_0$ early uses each. Random guards attack every window, so the adversary need never predict which windows these will be. The conditional probability estimate in \hyperlink{sec-d-2}{Appendix~D.2} yields the width and reliability costs in \eqref{eq-2}. When $d=0$, clearing every tile touched by a reported gate closes the cut in a single sweep (\hyperlink{sec-d-3}{Appendix~D.3}).

For example, with $k=1$, $T=N$, fixed positive tolerance below $1/2$ and $d=\lceil N/\log N\rceil$, we obtain $s_d=\Theta((\log N)^2)$. One logarithm counts intervals and the other protects against failure over the whole run. The same order of installation cost suffices if the adversary chooses when to halt using its reports and private quantum memory. The half diamond guarantee then applies to the channel averaged over stopping outcomes (\hyperlink{causal-stop}{Proposition~D.1}).

\noindent\hypertarget{one-message}{}\textbf{A single disclosure.} Suppose instead that the adversary can choose any function of the matching with at most $2^\ell$ values and learn the value before storage, with no subsequent reports. Under the positive-error hypotheses of \hyperlink{theorem-1}{Theorem~1}, the optimal allowance is
\[
 \Theta_{\beta,\varepsilon_0}\!\left(\min\{N,k+\log(T/\varepsilon)+\ell\}\right).
\]

Designing for error $\varepsilon/2^\ell$ covers all possible messages by a union bound. Conversely, the message can select the most damaging of $2^\ell$ predetermined attack schedules (\hyperlink{leakage}{Corollary~E.4}). Thus a single disclosure adds to the redundancy of one block. Successive reports identify new endpoints as the state moves, making the set of possible next destinations relevant. In classical networks with churn, the time at which an adversary learns the topology affects the maintenance of a routing overlay \cite[Sec. 1.3 and Lemma~8]{bib-36}. Here the destinations are constrained by a matching installed before the first tick.

\section{Hardware and randomness for a secret matching}
\hypertarget{hardware}{}%
Two laboratories can install the same number of pairs in every run and have quite different memories. One might draw from a short list of matchings, the other from all matchings supported by its wiring. The \textbf{catalog} is the public graph of possible extra pairs. We write $A$ for its edge count and $\Delta$ for its maximum degree. A sweep first constrains the geometry of this graph. Repeated sweeps put separate lower bounds on the number of edges and the randomness used to select them.

\subsection{Expansion is necessary even for one logical qubit}
\hypertarget{sec-7-1}{}%
For a static quantum LDPC code, separators in the connectivity graph constrain the distance \cite[Theorem 16]{bib-37}, and expansion is necessary for good code parameters \cite[Proposition 1]{bib-38}. A memory may change its encoding after every measurement. Nevertheless, a sweep constrains the graph of all gates it could use, even at logical width one.

\smallskip
\noindent\hypertarget{theorem-4}{}\textbf{Theorem 4 (expansion of the catalog).} Fix $0<\beta<1/4$, $0<\delta\le1/4$ and $b=\lceil\beta N\rceil$. Allow the controller to choose disjoint extra gates adaptively from the catalog. Suppose it stores $k\ge1$ qubits against every prescribed Pauli sequence and achieves either

\begin{itemize}
\item $F_{\mathrm e}\ge1-\varepsilon_0$ for fixed $0<\varepsilon_0<1/2$ at $T\ge\lceil(1/2+\delta)N/b\rceil$, or
\item exact recovery at $T\ge\lceil(1/4+\delta)N/b\rceil$.
\end{itemize}

For sufficiently large $N$, partition the grid into square tiles of a suitable constant side length, shortening the boundary tiles as needed. Join two distinct tiles whenever a catalog pair connects them. The resulting graph contains an induced subgraph on $\Omega(N)$ tiles with maximum degree $O(1+A/N)$ and constant vertex expansion. Every set $S$ of at most half the vertices of this subgraph has at least $c|S|$ distinct neighbors outside $S$ in the subgraph, for some $c>0$ independent of $N$.

\emph{Proof idea.} Include the entire catalog in the ordinary interaction graph. A vertex order with small prefix boundaries would let the adversary finish a sweep too soon. The bounds of \hyperlink{sec-3-3}{Section~3.3} therefore force linear pathwidth. Now set aside the grid seams and the tiles with exceptionally many neighbors. They occupy too few sites to account for this pathwidth. If all large induced subgraphs of the remaining tile graph had small separators, ordering the separators first and recursing on the pieces would give just such a narrow order (\hyperlink{sec-k-3}{Appendix~K.3}).

Expansion concerns the choices available across runs. Each installation can still be a matching. A bounded-degree catalog with $A=\Theta(N)$ can meet the short-duration bound. The time at which a use is reported determines whether this remains possible.

\subsection{Exposed endpoints and the number of possible destinations}
\hypertarget{sec-7-2}{}%
\noindent\hypertarget{short-catalog}{}\textbf{Proposition 1 (catalog cost of a one-layer delay).} Let $b=\lceil\beta N\rceil$ with $\beta>0$ fixed and sufficiently small. Store one logical qubit for $T_0=\lceil3/(4\beta)\rceil$ ticks at entanglement fidelity at least $0.99$, with unrestricted public encoding. Fix a sufficiently large integer installation allowance $s$ independent of $N$. Both reporting rules below admit a secret matching with this allowance. Put $n=T_0-\lceil5/(8\beta)\rceil$ and $p=\lfloor(s-1)/n\rfloor$. For large $N$, the minimum catalog sizes obey
\begin{equation}
 A_{\infty}^{\min}=\Theta_\beta(N),\qquad
 A_1^{\min}=\Omega_{\beta,s}\!\left(N^{1+1/p}\right),\qquad p\ge1.
\label{eq-13}
\end{equation}

Here $A_{\infty}^{\min}$ and $A_1^{\min}$ minimize the number of candidate pairs without reports and with a one-layer delay, respectively. The first bound is attainable with bounded degree. In the second case even the average degree diverges.

\emph{Proof.} With no reports, a sweep can dephase each new batch together with the inside boundary of the grid and catalog. The binomial estimate \eqref{eq-i-16} gives $A\ge(2\beta/3)N-O_\beta(\sqrt N)$. For the upper bound, draw a hidden entry from a public table of permutations of cell addresses. Each additional row introduces at most one new partner per correction port. A constant number of rows suffices at this duration and accuracy (\hyperlink{theorem-k-3}{Theorem~K.3}).

With a one-layer delay the adversary can start from the reported endpoints and follow every candidate route in the catalog. It guards the grid seams and the tiles of highest degree, then sweeps the array by tick $\lceil5/(8\beta)\rceil$. If the remaining graph has small enough degree, the adversary can erase the entire radius-$p$ neighborhood of the reported endpoints in each of the next $n$ slots. To escape in a given slot, the controller needs a first use across each of the $p+1$ boundaries at distances $0$ through $p$. If a pair was used by the end of the sweep, at most $s-1<n(p+1)$ first uses remain. Otherwise the first slot has an empty set of reported endpoints and zero crossings of these boundaries. In either case one cut closes. \hyperlink{fixed-shells}{Appendix~K.8} gives the degree estimate, the budget truncation and the resulting lower bound. The protocol of \hyperlink{reports}{Section~6} attains constant installation cost.\nobreak\hspace{.45em}$\square$

\noindent\textbf{Longer runs.} How many destinations per site suffice when the state must keep moving? For $k\ge1$ and $0<\varepsilon\le\varepsilon_0<1/2$, write $M_0=k+\log(T/\varepsilon)$ and $W=\lceil4N/b\rceil$. For $d=1$, $T\ge W$ and $1\le s\le c_\beta N$ with $c_\beta$ sufficiently small, \eqref{eq-k-3} of \hyperlink{theorem-k-6}{Theorem~K.6} gives
\[
 s\log(2+A/N)\gtrsim_{\beta,\varepsilon_0} T M_0\log(NT/s).
\]

For longer delays the reported endpoints may be several hops behind the data. The corresponding bound \eqref{eq-k-4} counts intervals of $W-1+d$ ticks.

\begin{figure}[!htbp]
\centering
\includegraphics[width=\linewidth,height=.53\textheight,keepaspectratio]{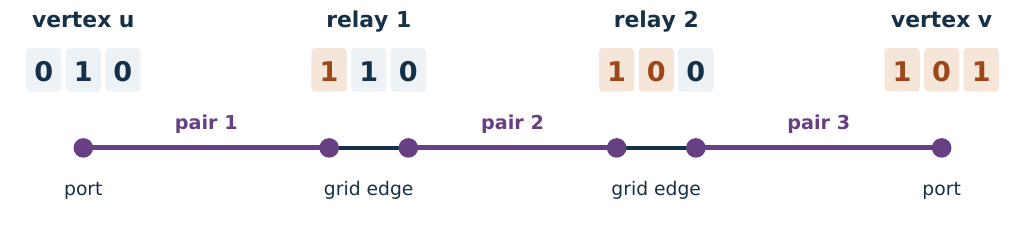}
\caption[Figure 4]{\textbf{Changing one address digit per hop.} The route from $010$ to $101$ copies the destination digits (orange) from left to right. Purple segments mark installed pairs. At each relay a grid edge (thin dark line) joins distinct entry and exit sites. Each of the eight labels has two possible successors per hop. This gives at most sixteen candidate pairs per hop, or forty-eight in all, compared with sixty-four for a direct connection.}
\label{fig-4}
\end{figure}

\noindent\textbf{Relays with delayed reports.} Split each address into $r$ digits and change one digit per hop (\hyperref[fig-4]{Figure~\ref*{fig-4}}). The controller samples the routes in advance, excluding choices that would reuse a relay cell. Fresh Bell pairs at the relays let it perform all $r$ Bell measurements in parallel. Fix an integer $r\ge1$ and take $\beta\le\gamma/r$ and $TM_0\le c_r N$ with $c_r$ sufficiently small. Equation \eqref{eq-k-5} gives one protocol for all $d\ge1$ with
\[
 s\le CrTM_0,\qquad A\le CN(N/M_0)^{1/r},\qquad
 \Delta\le C(N/M_0)^{1/r}.
\]

For a transfer in tick $t$, a report can identify the old address by slot $t$. The relay halves face faults only in slot $t-1$, before reports can reveal either address. To bound hits on the destination we fix the addresses through $t-1$ and the Pauli path through slot $t$. For relays we stop both histories one tick earlier. Each gate has at most two inputs and two outputs. An edge coloring of the bipartite multigraph between successive layers therefore splits the routes into two classes, with no shared source or destination gate within a class (\hyperlink{sec-k-8}{Appendix~K.8}). Against every causal attack, the averaged channel has half diamond error at most $\varepsilon$ even if the adversary decides when to stop (\hyperlink{causal-stop}{Proposition~D.1}).

For fixed $d\ge1$, $T\ge W-1+d$ and $TM_0=o(N)$, take $s$ to be a sufficiently large constant multiple of $TM_0$. The lower bound forces $A/N$ to grow at least as a positive power of $N/M_0$, while the relay construction suffices with power $1/r$. Thus the optimal $\log(2+A/N)$ has order $\log(N/M_0)$. The exact exponent of $N/M_0$ remains open.

\subsection{A polynomial lifetime without reports}
\hypertarget{sec-7-3}{}%
Even when the controller can keep returning to the same ports, a sparse catalog limits the number of places where those ports can hide. In the positive-error range of \hyperlink{theorem-1}{Theorem~1}, take $s\le b/128$ and $u=\log(T/\varepsilon)$. A sweep that searches neighborhoods in the catalog gives (\hyperlink{theorem-k-1}{Theorem~K.1})
\[
 s\log(2+u)\log(2+A/N)\gtrsim_{\beta,\varepsilon_0} u\min\{\log T,\log N\}.
\]

Thus for $T\ge N^\alpha$ with fixed $\alpha>0$, a linear catalog requires $s=\Omega((\log N)^2/\log\log N)$. Conversely, $s=O(\log N)$ requires $A\ge N\exp(\Omega(\log N/\log\log N))$. \hyperref[table-4]{Table~\ref*{table-4}} compares the lower bound with two ways to wire a memory of polynomial lifetime.

\begin{table}[!htbp]
\centering
\caption[Table 4]{\textbf{Candidate pairs for a polynomial lifetime.} One logical qubit, $T=N^2$, $\varepsilon=N^{-3}$, $s=\lceil K\log N\rceil$ with $K$ sufficiently large, fixed small fault fraction and no reports.}
\label{table-4}
\small
\setlength{\tabcolsep}{4pt}
\setlength{\colroom}{\dimexpr\linewidth-4\tabcolsep\relax}
\renewcommand{\arraystretch}{1.20}
\begin{tabular}{@{}>{\raggedright\arraybackslash}p{0.24\colroom}>{\raggedright\arraybackslash}p{0.5\colroom}>{\raggedright\arraybackslash}p{0.26\colroom}@{}}
\toprule
Result & Catalog size $A$ & Scope \\
\midrule
Direct wiring in Section~5.3 & $\Theta(N^2/\log N)$ & Count for the full virtual grid with independent addresses \\
Theorem K.1 & $A\ge N\exp\!\bigl(\Omega(\log N/\log\log N)\bigr)$ & Necessary for every installation law \\
Theorem K.2 with $r=2$ & $O(N^{3/2}/\sqrt{\log N})$ & Achievable with one relay per virtual edge \\
\bottomrule
\end{tabular}
\end{table}

\begin{samepage}
Without reports, the controller can reuse the route in \hyperref[fig-4]{Figure~\ref*{fig-4}} every time it needs the same virtual edge. The relay cells, like the two endpoint ports, stay in place throughout the run. With $M_*=\min\{N,k+\log(T/\varepsilon)\}$, \hyperlink{theorem-k-2}{Theorem~K.2} achieves
\[
 s=O_r(M_*),\qquad A=O_r\!\left(N(N/M_*)^{1/r}\right),
\]
for a fixed integer $r\ge1$ and $\beta\le\gamma/r$ with an absolute $\gamma>0$. Parallel Bell measurements along the path keep the simulation time at 17 ticks per virtual unitary layer. Longer paths consume more sites and reduce the tolerable fault fraction.\par
\end{samepage}

The effect on lifetime depends on precision. Take $k=1$ and $s=\lceil K\log N\rceil$ with $K$ sufficiently large. Without a catalog restriction, the memory can run for at least $N^2$ ticks at $\varepsilon=N^{-3}$. With $A=O(N)$, its optimal lifetime at this accuracy is $\Theta(1)$, even if a few sites can reach many partners. At fixed $\varepsilon\in(0,1/2)$ the corresponding upper bound is $N^{o(1)}$. The sharper sweep in \hyperlink{theorem-k-5}{Theorem~K.5} groups the neighborhoods by the radius needed to separate them.

\subsection{How much randomness must the installation contain?}
\hypertarget{sec-7-4}{}%
The same catalog can support matching distributions of very different entropies. If a small set of matchings carries appreciable probability, the adversary can assign each of them to a sweep and guard all its endpoints during that sweep. We allow the \hyperlink{one-message}{one-time disclosure} of $\ell$ bits, with $\ell=0$ for full secrecy.

\smallskip
\noindent\hypertarget{theorem-5}{}\textbf{Theorem 5 (support and entropy of the installation).} Fix sufficiently small $\beta>0$, $0<\delta\le1/4$ and $0<\varepsilon_0<1/2$. Take sufficiently large $N=m^2$, $b=\lceil\beta N\rceil$, $k\ge1$, $0<\varepsilon\le\varepsilon_0$ and
\[
 T\ge w=\lceil(1/2+\delta)N/b\rceil,\qquad
 C\bigl(k+\ell+\log(T/\varepsilon)\bigr)\le s\le c_*N,
\]
for sufficiently large $C$ and sufficiently small $c_*>0$ depending only on the fixed parameters. Let $\mathsf M$ be the installed matching and put $Z_*=2^\ell TN/(s\varepsilon)$ and $H_0=\log_2 Z_*$. Consider protocols with unrestricted public encoding and no reports of use that achieve $F_{\mathrm e}\ge1-\varepsilon$ for every allowed disclosure function and attack. The minimum support size is
\begin{equation}
 \min |\operatorname{supp}\mathsf M|=\Theta_{\beta,\delta,\varepsilon_0}(Z_*).
\label{eq-14}
\end{equation}

If $s,H_0\to\infty$, the infimum of the Shannon entropy in bits is
\begin{equation}
 \inf H_{\rm bits}(\mathsf M)=
 \left(1-\frac{\varepsilon}{1-2^{-k}}+o(1)\right)H_0 .
\label{eq-15}
\end{equation}

The two optimizations count only the draw of $\mathsf M$. The constructions also meet the half diamond error criterion at each prescribed prefix.

\emph{Why does the coefficient depend on fidelity?} In each sweep the adversary can cover order $N/s$ installations. Over all windows and possible messages this accounts for order $2^\ell TN/s$ likely draws. A covered draw has Bell overlap at most $2^{-k}$, up to the exponentially small cost of enforcing the fault budget. Hence the total probability of these draws is at most $\alpha+o(1)$, where $\alpha=\varepsilon/(1-2^{-k})$. The remaining mass must be spread over many matchings.

The controller can approach this limit by installing the empty matching on a fraction of runs approaching $\alpha$. In those runs it measures the physical qubits in the computational basis before the first fault and records the logical parities. The resulting logical channel is complete dephasing, with infidelity exactly $1-2^{-k}$. In the other runs a permutation table gives high-accuracy quantum storage using the same public encoder. Optimizing the error assigned to the table sharpens \eqref{eq-15} to
\[
 \inf H_{\rm bits}(\mathsf M)
 =(1-\alpha)\bigl(H_0+\log_2(1+\varepsilon H_0)\bigr)+O(1),
\]
when $s\ge C'(k+\ell+\log(T/\varepsilon)+\log_2(1+\varepsilon H_0))$ for sufficiently large $C'$ (\hyperlink{entropy-additive}{Corollary~K.1}). Thus at fixed positive error and growing $H_0$ a second term of order $\log H_0$ survives. \hyperlink{sec-k-7}{Appendix~K.7} proves both bounds.

\section{Installation, scheduling and feedback at lower fault fractions}
\hypertarget{variable}{}%
A switch gains little from changing the endpoints if the adversary can sweep the grid in a constant number of layers. When $L=N/b$ grows, the controller has time to spread a correction round across several batches. A fixed matching serves them through the same ports. A private schedule can move the ports from batch to batch, and a switch can test local routes before committing to a pair.

\hyperref[table-5]{Table~\ref*{table-5}} isolates the gain from this last choice. At inverse-polynomial error even one reserved pair per layer suffices in the example. At higher precision the adaptive switch saves a factor of order $\log L/\log\log L$. \hyperlink{gain}{Corollary~3} bounds the gain for all widths and durations in this regime.

\begin{table}[!htbp]
\centering
\caption[Table 5]{\textbf{When does feedback save links?} Store one qubit for $T=N$ layers with $b=\lfloor N^{4/5}\rfloor$, $L=N/b$, no reports and unrestricted public encoding. Entries give asymptotic orders. A matching counts all installed pairs. A list, schedule or switch counts the peak number of candidates, reservations or uses per layer, respectively.}
\label{table-5}
\small
\setlength{\tabcolsep}{4pt}
\setlength{\colroom}{\dimexpr\linewidth-8\tabcolsep\relax}
\renewcommand{\arraystretch}{1.20}
\begin{tabular}{@{}>{\raggedright\arraybackslash}p{0.225\colroom}>{\raggedright\arraybackslash}p{0.2\colroom}>{\raggedright\arraybackslash}p{0.17\colroom}>{\raggedright\arraybackslash}p{0.235\colroom}>{\raggedright\arraybackslash}p{0.17\colroom}@{}}
\toprule
\noindent\textbf{Infidelity $\varepsilon$} & \textbf{Public matching or lists} & \textbf{Secret matching} & \textbf{Private schedule} & \textbf{Adaptive switch} \\
\midrule
$N^{-2}$ & $N^{4/5}$ & $1$ & $1$ & $1$ \\
$\exp(-N^{3/5}\log L)$ & $N^{4/5}$ & $N^{3/5}$ & $N^{2/5}\log L/\log\log L$ & $N^{2/5}$ \\
\bottomrule
\end{tabular}
\end{table}

\smallskip
\noindent\hypertarget{theorem-6}{}\textbf{Theorem 6 (dependence on the fault budget).} There are positive absolute constants $C,\beta_0,\rho_0$, with $C\ge128$ sufficiently large and $\beta_0,\rho_0$ sufficiently small, for which the following statements hold. Take sufficiently large $N=m^2$,
\[
C\sqrt N\le b\le\beta_0N,\qquad
 1\le k\le\rho_0N,\qquad L=N/b,\qquad T\ge C L.
\]

Fix $0<\varepsilon_0<1/2$. For $0<\varepsilon\le\varepsilon_0$ write
\begin{equation}
\begin{aligned}
 J&=T/L,\quad R=\log(J/\varepsilon),\quad
 k_0=\min\{k,b\},\quad y=L\sqrt{R/N},\\
 A_{\rm batch}&=\max\{1,(k+R)/L\},\qquad
 S(u)=\min\{b,\max\{1,k/L,u\}\}.
 \end{aligned}
\label{eq-16}
\end{equation}

For each row of \hyperref[table-6]{Table~\ref*{table-6}}, the minimum allowance is $\Theta(S(u))$ with $S$ from \eqref{eq-16}. The constants may depend on $\varepsilon_0$. At $\varepsilon=0$ every minimum is $\Theta(b)$.

\begin{table}[!htbp]
\centering
\caption[Table 6]{\textbf{Optimal costs without reports as the fault budget varies (Theorem 6).} For each row compare $u$ with the width cost $k/L$ and the minimum of one pair, then cap the result at $b$. The matching counts all installed links. A schedule counts peak reservations and a switch counts peak use.}
\label{table-6}
\small
\setlength{\tabcolsep}{4pt}
\setlength{\colroom}{\dimexpr\linewidth-2\tabcolsep\relax}
\renewcommand{\arraystretch}{1.20}
\begin{tabular}{@{}>{\raggedright\arraybackslash}p{0.42\colroom}>{\raggedright\arraybackslash}p{0.58\colroom}@{}}
\toprule
\noindent\textbf{Resource} & \textbf{Reliability term $u$} \\
\midrule
Public matching $s_{\mathrm{fix}}$ or public lists $s_{\mathrm{pub}}$ & $b$ \\
Secret matching $s_{\mathrm{sec}}$ & $R/\log(e+L\min\{1,R/k_0\})$ \\
Private schedule $s_{\mathrm{pre}}$ & $R/(L\log(e+y))$ \\
Adaptive private switch $s_{\mathrm{pr}}$ & $\max\{\min\{b/L^2,R/L\},R/(L\log(eL))\}$ \\
\bottomrule
\end{tabular}
\end{table}

Write $H$ and $P_*$ for $\max\{1,k/L,u\}$ in the secret matching and private schedule rows, respectively. The width cost comes from \eqref{eq-5}. There are order $J$ sweeps in a run, each a new opportunity to destroy the stored entanglement. When $L$ is fixed, all three private rows recover Theorem~1 over the common range of durations.

\noindent\textbf{When feedback helps.} The reserved and adaptive peaks agree up to constants whenever $R=O(N^{1/3})$, in particular for polynomial $T$ and $1/\varepsilon$. If $R\le k+L$, the width and unit terms suffice. Otherwise $y^2\le R^3/N=O(1)$, so $R/L=O(b/L^2)$ and both reliability terms have order $R/L$. At much higher precision the peaks can separate, as \hyperref[table-5]{Table~\ref*{table-5}} illustrates.

\smallskip
\noindent\hypertarget{gain}{}\textbf{Corollary 3 (largest gain from feedback).} Under the hypotheses of Theorem~6,
\[
\frac{s_{\mathrm{pre}}}{s_{\mathrm{pr}}}
 \lesssim \frac{\log(eL)}{\log(e+\log(eL))}.
\]

This order is attained along a family with $L\to\infty$.

\emph{Proof.} Write $d_L=\log(eL)$. Applying a common floor and cap to two positive numbers moves their ratio toward one. Before applying either, the ratio of the scheduled to the adaptive reliability term is, using $R/L=y^2 b/L^2$,
\[
\frac{\min\{\max\{1,y^2\},d_L\}}{\log(e+y)}.
\]

For $y\le1$ this ratio is bounded. On $1\le y\le\sqrt{d_L}$ the function $y^2/\log(e+y)$ increases. Above $\sqrt{d_L}$ the numerator stays at $d_L$. The maximum thus has order $d_L/\log(e+d_L)$.

For the first row of \hyperref[table-5]{Table~\ref*{table-5}}, $R\sim(14/5)\log N$, so both switching costs are bounded. For the second, $R\sim N^{3/5}\log L$ and $y^2\sim\log L$. Neither the lower cutoff nor the cap affects the private costs. Substitution gives the three private costs in the table and a peak ratio of order $\log L/\log\log L$.\nobreak\hspace{.45em}$\square$

\subsection{Loading a secret site without a long-range gate}
\hypertarget{cat}{}\hypertarget{sec-8-1}{}%
A direct relocation would cost $M$ simultaneous pairs for $M$ virtual wires. We can avoid this peak by distributing the input across the candidate sites before storage begins. Put $D=\lfloor N/M\rfloor$ sites in each of $M$ disjoint pools. For each virtual wire use the public isometry
\[
|0\rangle\longmapsto |0\rangle^{\otimes D},\qquad
 |1\rangle\longmapsto |1\rangle^{\otimes D}.
\]

Apply the tensor product of these isometries to the encoded virtual block with its workspace. The public encoding map is independent of the chosen locations. For a superposition this is a cat state, with the phase shared across the pool.

For switching, sample one survivor uniformly and independently in each pool. For a \hyperlink{installed-construction}{fixed installation}, choose one candidate path uniformly per group, with the wires of a group sharing that choice. Measure all other sites in the $X$ basis in layer one. If $a$ is the parity of the minus outcomes, the branch map from the virtual qubit to its survivor is $2^{-(D-1)/2}Z^a$. This identity holds on inputs entangled across pools and with the reference. The three-site readout occurs in open-destination teleportation \cite{bib-39}. A related parity measurement localizes entanglement in anonymous transmission \cite[Protocol 2]{bib-40}.

The controller may wait until the next layer to apply $Z^a$. Mask the survivor before the first fault, remove the mask at the start of the next layer and fold the correction into that layer, or into recovery when $T=1$. On each path in Lemma~3 the correction commutes through the first fault up to a sign. Thus loading takes one parallel tick. The price of this parallel loading step is the area occupied by the public input (\hyperlink{ports}{Section~9}).

\subsection{Sharing a switch across a virtual layer}
\hypertarget{sec-8-2}{}%
Set $Q=\lfloor\eta L\rfloor$ for a small fixed $\eta>0$ and give each virtual layer $Q$ ticks. Split its gates into batches of at most $\lceil M/(2Q)\rceil$ pairs. A hit can affect only the selected wire and its sole partner in the layer. With $\theta$ and $h$ as in \hyperlink{installation}{Section~5.3}, the \hyperlink{batch-proof}{basic schedule} gives
\begin{equation}
\epsilon_\diamond\le
 \left(1+\left\lceil\frac{T-1}{Q}\right\rceil\right)
 \left(\frac{2eQb}{\theta N}\right)^h
 \le C_3 J\,2^{-\theta M},
\label{eq-17}
\end{equation}
for an absolute $C_3$, using $Q\ge\eta L/2$ and $J\ge1$. This counts the loading tick and the actual number of virtual layers in physical time.

Choose the smallest admissible square $M$ above $\max\{k/\rho,\theta^{-1}\log_2(C_3J/\varepsilon)\}$. Then $M\asymp k+R$ and the peak is $O(A_{\rm batch})$ if $M\le N$. For $M>N$, $k+R=\Omega(N)$ and the public memory supplies the cap $O(b)$.

\hyperlink{lemma-g-1}{Lemma~G.1} improves the precision term by encoding each waiting wire on several hidden sites and privately scheduling a short interval for decoding, operating and re-encoding. \hyperlink{sec-g-5}{Section~G.5} attains the peak $O(\min\{b,P_*\})$.

\subsection{Choosing the next pair after a local test}
\hypertarget{adaptive-switch}{}\hypertarget{sec-8-3}{}%
How much of a switch's advantage comes from choosing \emph{where} to act after seeing a measurement? A private schedule identifies all the tiles that could contain an endpoint. Even a partial prediction limits the attainable precision.

Consider the tiles and disjoint windows of \hyperlink{feedback}{Section~E.9}, writing $w\asymp L$ for the window length. Before the first fault in each window, a predictor may use the controller's past record and independent private tape to name at most $2sw$ tiles. The adversary never sees the prediction. Count a miss whenever either endpoint of an extra gate lies outside those tiles. Suppose the predictor guarantees at most $aw$ misses in each window on every continuation, with $0\le a\le s$. For $1\le s\le b/128$ in the positive-error regime of \hyperlink{theorem-6}{Theorem~6}, Eq. \eqref{eq-e-12} of \hyperlink{proposition-e-5}{Proposition~E.5} gives
\[
 R\lesssim sL\log(e+L\sqrt{s/b})+aL\log(eL).
\]

A private schedule has $a=0$, even if some reservations go unused. In the high-precision row of \hyperref[table-5]{Table~\ref*{table-5}}, the optimal adaptive peak $s\asymp N^{2/5}$ gives $L\sqrt{s/b}\asymp1$. The first term is then $O(N^{3/5})$, whereas $R\sim N^{3/5}\log L$. Hence $a=\Omega(s)$. A predictor that misses only $o(sw)$ gates in every window would rule out this peak.

\begin{figure}[!htbp]
\centering
\includegraphics[width=\linewidth,height=.53\textheight,keepaspectratio]{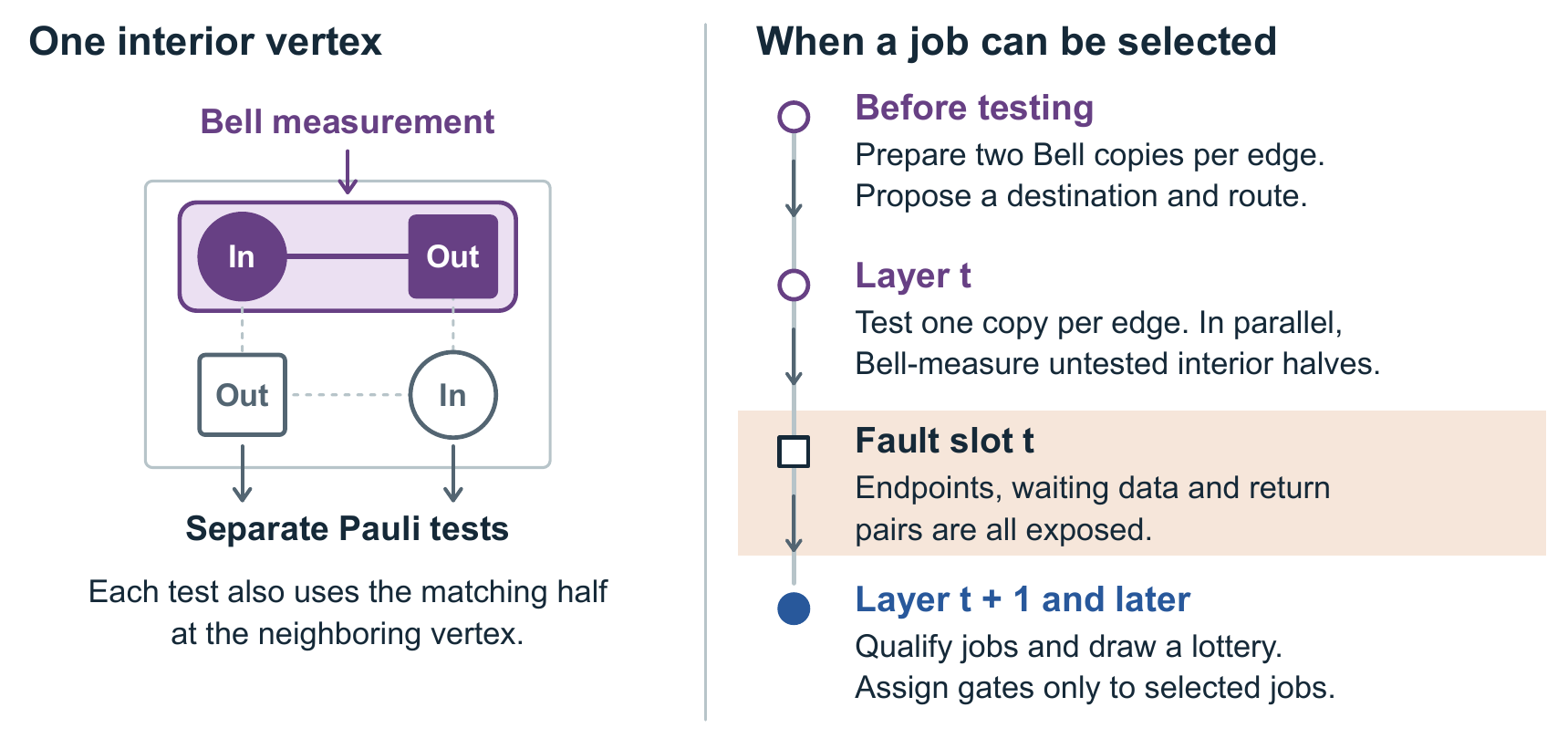}
\caption[Figure 5]{\textbf{Selection after a route test.} Left, circles and squares denote incoming and outgoing Bell halves. The controller tests one copy per edge in a random Pauli basis (white sites) and Bell-measures adjacent untested halves (filled sites). Right, the test in layer $t$ is followed by a fault slot (orange). In layer $t+1$ the controller selects jobs using the test outcomes. Their long-range gates run later in the round.}
\label{fig-5}
\end{figure}

The switch in \hyperref[fig-5]{Figure~\ref*{fig-5}} makes its choices in two stages. Before the test it proposes a route for each gate to bring the encoded operands to short segments for correction and decoding. The surviving Bell halves face a fault slot. In the next layer the controller uses the test outcomes to choose which jobs to serve.

On a fixed Pauli path, if either Bell copy has a nontrivial Bell label, the random test flags that edge with probability at least $1/3$. Since a passing edge may retain a defective copy, \hyperlink{adaptive}{Appendix~H} bounds the joint probability of passing with too many defects. To count endpoint faults we fix all proposals and test choices, then average over the lottery that selects jobs from the eligible proposals. The estimate in \hyperlink{lemma-h-1}{Lemma~H.1} then gives the \hyperlink{combine-peaks}{adaptive peak} in Table~6.

\subsection{Repeated use of a fixed port}
\hypertarget{sec-8-4}{}%
A fixed port exposes the same endpoints on every use. The adversary can exploit this by sweeping a random collection of squares last. If they contain all endpoints, only the last few layers can contribute crossings (\hyperlink{lemma-e-2}{Lemma~E.2}).

For the construction, a \hyperlink{installed-construction}{single hidden path per group} suffices when $k\le b$. For $k>b$ the \hyperlink{sec-f}{wide groups} store waiting batches on independently chosen rows and bring one batch at a time to the port.

\hyperlink{inverse}{Section~E.5} chooses the group sizes. The \hyperref[eq-e-13]{schedule} and \hyperlink{combine-peaks}{feedback} bounds settle the two switching rows. Equations \eqref{eq-4} and \eqref{eq-10} supply the public and exact cases, completing the proof of Theorem~6.\nobreak\hspace{.45em}$\square$

\section{The cost of a restricted input region}
\hypertarget{ports}{}%
The \hyperlink{sec-8-1}{loading step in Section~8.1} uses the area of the array to save links. Confine the encoder to a small region and this tradeoff becomes visible in the first layer. Even with immediate classical feedback, the memory must move the input out before the adversary can erase the region.

Let $U$ be a public set of $F$ sites. The common public isometry now encodes into $U$ and leaves a fixed product state elsewhere. After encoding, all $N$ sites are available. Write $s_{\mathrm{pr}}(U)$, $s_{\mathrm{pre}}(U)$ and $s_{\mathrm{sec}}(U)$ for the restricted minima, allowing the value $+\infty$. Let $P_U$ count grid edges with exactly one endpoint in $U$, and let $U^+$ consist of $U$ and its grid neighbors. The first attack below uses only the immediate neighborhood. A longer sweep can exploit a small boundary even when the source is too large to erase in one tick.

\subsection{The first layer and a finite-time cut}
\hypertarget{sec-9-1}{}%
\noindent\hypertarget{escape}{}\textbf{Proposition 2 (escape from the source).} For $1\le k\le F$ and $1\le b\le N$ put $L=N/b$ and $r=\min\{s,F\}$. If $b\ge |U^+|$, every private design admits a predetermined Pauli attack with $F_{\mathrm{e}}\le\min\{1,2^{r-k}\}$. In particular $r\ge k$ is necessary for fidelity above $1/2$. If $F\le b/8$, we also have
\begin{equation}
\varepsilon\ \ge\ \tfrac12(4L)^{-(r-k+1)} \qquad (r\ge k).
\label{eq-18}
\end{equation}

These assertions hold for every $T\ge1$. A known fixed matching cannot achieve fidelity above $1/2$ if $b\ge |U^+|+F$, regardless of its size.

The adversary can depolarize $U^+$ after the first layer. On a refined history, each extra pair touching $U$ can put at most one output outside $U^+$. In a public matching even the distant mates can be erased in the same slot. For private links, sampling extra sites outside $U^+$ gives \eqref{eq-18}. \hyperlink{first-slot}{Sec.~E.7} gives the count.

\noindent\textbf{A source cut at arbitrary duration.} Suppose $b>m+P_U$. For any integer $1\le t_0\le T$, fidelity above $1/2$ requires
\begin{equation}
k\ \le\ [F-t_0(b-m-P_U)]_+ + (2t_0-1)s.
\label{eq-19}
\end{equation}

Start the sweep at $I_0=U^c$. Add sites of $U$ in column order at speed $b-m-P_U$, stopping at the end. The old inner boundary has size at most $m+P_U$ by the column order and the boundary of $U$. In the first layer each exterior product factor can be assigned to the side of its own gate. Thus a crossing has no incoming quantum index on its exterior leg. For a grid crossing the outgoing exterior leg is also cut by depolarizing $\partial I_0$ in slot one. An extra crossing can leave one outgoing index in that layer and two indices in each later layer. Applying Lemma~1 to the remaining segments gives \eqref{eq-19}. For any ordering of $U$ one may replace $m+P_U$ by a uniform bound below $b$ on $|\partial(U^c\cup V)|$ over its prefixes $V$.

\subsection{Transfer and storage costs}
\hypertarget{sec-9-2}{}%
\noindent\hypertarget{theorem-7}{}\textbf{Theorem 7 (input area).} In the positive-error regime of Theorem~6 suppose $R\le k$. Let $U$ be a public region of area $F$ with $C_*k\le F\le N$ and $P_U\le b/16$, where $C_*$ is a sufficiently large absolute constant. Put $\lambda=\max\{1,F/b\}$, $E=\log(1/\varepsilon)$ and
\[
H_U=\max\left\{1,\frac{k}{\lambda},
 \frac{E}{\log(e+\lambda\min\{1,E/k_0\})}\right\}.
\]

Then
\begin{equation}
\begin{aligned}
 s_{\mathrm{pr}}(U)&\asymp s_{\mathrm{pre}}(U)\asymp\max\{1,k/\lambda\},\\
 s_{\mathrm{sec}}(U)&\asymp\min\{b,\max\{H,H_U\}\}.
\end{aligned}
\label{eq-20}
\end{equation}

The boundary hypothesis includes every axis-aligned rectangle since $P_U\le4m$. The constants are uniform in the shape of $U$, including disconnected sets. A transfer occurs once and costs a reliability term governed by $E$. Storage incurs repeated risks governed by $R=E+\log(T/L)$. At $F=N$, $\lambda=L$ and $H_U\le H$, so \eqref{eq-20} agrees with Theorem~6.

To see the switching law, put $t_0=\lceil F/(b-m-P_U)\rceil$ in \eqref{eq-19}. The controller has only $O(\lambda)$ ticks to export $k$ qubits. Conversely, choose a block of order $k$ and spend a small constant fraction of $F/b$ ticks transferring it in batches from secret source sites to secret targets. For $F=O(b)$ a single parallel transfer suffices. The controller draws both the transfer pairs and the subsequent storage schedule before the first tick. \hyperlink{switch-source}{Sec.~E.7} bounds the faults during transfer and storage on the same Pauli path.

\noindent\textbf{Fixed ports.} Theorem~6 supplies the storage lower bound. To bound the cost of moving out of $U$, the attacker sweeps a randomly chosen part of $U$ \textbf{first}. When this part contains all installed endpoints in $U$, every later extra gate lies on the swept side. This reverses the order of the installation attack in \hyperlink{sec-8-4}{Sec.~8.4}. A partition by area and boundary cost ensures the argument works even if $U$ has holes. The \hyperlink{source-cut}{source cut} gives the term $H_U$ up to the cap.

For the upper bound, reserve a separate endpoint on each target group for a permanent connection to a source group. These links transfer the input in parallel, one wire per group at a time. The target groups then use their other ports to correct the data. The \hyperlink{source-construction}{source construction} proves both probability estimates, accounts for all workspace inside the grid and treats the cap by an exact construction confined to $U$ when $F/b$ is large.

\noindent\textbf{Varying the input area.} Write $z=N^{1/5}$ and take $b=\lfloor N^{4/5}\rfloor$, $k=\lfloor z\rfloor$, $T=N$ and $\varepsilon=N^{-2}$. Then $k\sim L\sim z$ and $E\asymp R\asymp\log N$. Since $\lambda\le L$, the source terms attain or dominate the corresponding storage terms up to constants. Substitution into \eqref{eq-20} gives \hyperref[table-7]{Table~\ref*{table-7}}.

\begin{table}[!htbp]
\centering
\caption[Table 7]{\textbf{Optimal private costs for a square source without reports.} Here $b=\lfloor N^{4/5}\rfloor$, $k=\lfloor z\rfloor$ with $z=N^{1/5}$, $T=N$ and $\varepsilon=N^{-2}$. Round areas to squares, taking the smallest square above $C_*k$ in the first row. Entries give orders up to constants.}
\label{table-7}
\small
\setlength{\tabcolsep}{4pt}
\setlength{\colroom}{\dimexpr\linewidth-6\tabcolsep\relax}
\renewcommand{\arraystretch}{1.20}
\begin{tabular}{@{}>{\raggedright\arraybackslash}p{0.23\colroom}>{\raggedright\arraybackslash}p{0.16\colroom}>{\raggedright\arraybackslash}p{0.29\colroom}>{\raggedright\arraybackslash}p{0.32\colroom}@{}}
\toprule
\noindent\textbf{Source area $F$} & \textbf{$\lambda$} & \textbf{Reserved or adaptive peak} & \textbf{Secret matching} \\
\midrule
$\asymp C_* k$ & $1$ & $z$ & $z$ \\
$N/\log N$ & $\asymp z/\log N$ & $\log N$ & $\log N$ \\
$N/\sqrt{\log N}$ & $\asymp z/\sqrt{\log N}$ & $\sqrt{\log N}$ & $\log N/\log\log N$ \\
$N$ & $\asymp z$ & $1$ & $\log N/\log\log N$ \\
\bottomrule
\end{tabular}
\end{table}

At area $N/\sqrt{\log N}$ the matching already attains the unrestricted order. A switch continues to benefit from additional area and reaches constant peak only for $F=\Omega(N)$. At the other extreme, for the smallest square in \hyperref[table-7]{Table~\ref*{table-7}}, Proposition~2 rules out storage with any known fixed matching.

At higher precision the controller may prefer to transfer a whole block immediately. For $F\ge C_*(k+\min\{b,H\})$ and the same boundary condition, the matching law in \eqref{eq-20} extends to all positive tolerances in Theorem~6 after replacing $H_U$ by $\min\{k,H_U\}$ (\hyperlink{source-precision}{Appendix~E.8}).

\subsection{Choosing the input region after fabrication}
\hypertarget{sec-9-3}{}%
The same source cut tells us how the timing of the choice of $U$ affects the catalog. Return to the one-qubit experiment of \hyperlink{short-catalog}{Proposition~1} without reports. A device wired for a particular region needs only $\Theta_\beta(N)$ candidate pairs. If the region will be announced after fabrication, the device must also serve the $F$ least connected sites. Their total degree is at most $2A F/N$. For small $F$, too few destinations would allow the adversary to erase every possible output of the first layer. This forces an additional factor of $N/F$ in the total wiring cost (\hyperref[table-8]{Table~\ref*{table-8}}).

\begin{table}[!htbp]
\centering
\caption[Table 8]{\textbf{Hardware for a secret matching without reports.} Store one qubit at $T_0=\lceil3/(4\beta)\rceil$ and fidelity $0.99$, with $F$ above the cutoff of Theorem~K.4.}
\label{table-8}
\small
\setlength{\tabcolsep}{4pt}
\setlength{\colroom}{\dimexpr\linewidth-4\tabcolsep\relax}
\renewcommand{\arraystretch}{1.20}
\begin{tabular}{@{}>{\raggedright\arraybackslash}p{0.33\colroom}>{\raggedright\arraybackslash}p{0.28\colroom}>{\raggedright\arraybackslash}p{0.39\colroom}@{}}
\toprule
Resource at $T_0$ for one qubit & $U$ known before wiring & Wiring must serve every $U$ of size $F$ \\
\midrule
Installed pairs per run & $\Theta_\beta(1)$ & $\Theta_\beta(1)$ \\
Possible pairs for the announced $U$ & $\Theta_\beta(N)$ & $\Theta_\beta(N)$ \\
All pairs the hardware must support & $\Theta_\beta(N)$ & $\Theta_\beta(N^2/F)$ \\
Maximum number of candidate partners at a site & $\Theta_\beta(N/F)$ & $\Theta_\beta(N/F)$ \\
\bottomrule
\end{tabular}
\end{table}

For achievability, a family of injections connects every sufficiently large set of sources to almost all of the candidate addresses in its target pool. Once $U$ is given, discard the entries of the permutation table that use inaccessible addresses. A constant fraction remains, enough to keep the error below the target. \hyperlink{theorem-k-3}{Theorems~K.3} and \hyperlink{theorem-k-4}{K.4} prove the two columns.

\section{Discussion}
\hypertarget{discussion}{}%
A memory can use the same physical link on every correction round. How often it can \emph{rely} on that link depends on what the faults reveal. A Pauli mask hides the state from a coherent probe, while a report of the gate identifies a place to attack. The difference has a direct cost. With a single disclosure of $\ell$ bits, one block of order $k+\log(T/\varepsilon)+\ell$ qubits suffices before saturation. Learning the endpoints after each use limits the number of layers for which the same ports can protect that block.

The moving cut relates these observations to hardware. An expanding graph of candidate connections is necessary even for a memory that changes its encoding and stores a single qubit. At high precision, linear catalog size alone already precludes long storage with a logarithmic installation. At lower fault fractions the controller has time to test routes, but a small input region can force it to use many pairs before any test result is available.

On a reconfigurable array, for example one of neutral atoms \cite{bib-41}, two latencies would help assess this regime. One is the time from a route measurement to the first gate whose location depends on its outcome. The other is the time until an observer can identify the endpoints. A Pauli correction can wait in a classical frame \cite{bib-42}, whereas the choice of location must precede the gate.

Two questions remain open even for one logical qubit. Can a linear catalog support an unbounded lifetime with $s=\Theta(\log N)$ and fixed infidelity in $(0,1/2)$? The sweep in \eqref{eq-k-2} gives a subpolynomial upper bound in this regime. And when $L$ grows, how much of the feedback gain survives delayed reports? A report of a selected gate reveals something about the routes that passed the local tests. A converse would have to account for that information as well as for the endpoints.

\noindent\textbf{Data and code availability.} The \href{https://github.com/wildfew/quantum-memory-links/blob/e024a40e5c42a5453bab300ad4fe8de230b531ce/checks/README.md}{verification programs and reproduction guide} accompany the arXiv source. The seven programs generate their own test cases. They check finite instances of the code geometry, routing, sampling and cut arguments, including 19,456 two-step transfer maps and 531,377 histories for the first-use count in \hyperlink{fixed-shells}{Appendix~K.8}.

\noindent\textbf{Author contributions.} Qiwei Zhang and Weijian Liu contributed jointly to this work. The authors used OpenAI GPT-6.3 Astra through Codex for drafting, editing and typesetting, bibliographic research, developing and checking proofs, searching for counterexamples, and preparing figures and verification code. The authors take full responsibility for the results, proofs, references, figures, code and final text.

\clearpage
\appendix
\numberwithin{equation}{section}
\section{Classical records, moving cuts and Pauli masks}
\hypertarget{sec-a}{}%
\hyperlink{sec-a}{Appendix~A} proves the cut and masking lemmas. For the exact memory, \hyperlink{sec-b}{Appendix~B} constructs the decoder and \hyperlink{sec-c}{Appendix~C} routes it. \hyperlink{sec-d}{Appendix~D} proves the delay and lifetime bounds. \hyperlink{sec-e}{Appendix~E} treats variable fault budgets and input transfer, with constructions for \hyperlink{sec-f}{wide blocks}, \hyperlink{sec-g}{advance reservations} and \hyperlink{sec-h}{route tests}. \hyperlink{sec-i}{Appendices~I} and \hyperlink{short-proof}{J} give the short-duration converses. \hyperlink{sec-k}{Appendix~K} analyzes the public catalog.

\subsection{Refined histories}
\hypertarget{sec-a-1}{}%
A refined history specifies the classical record and a Kraus index for each operation. We sum the unnormalized contributions of these histories. Discrete records give ordinary Kraus sums. For continuous records we use standard Borel outcome spaces, measurable choices based on earlier records and finite-dimensional quantum systems.

At a gate following history $x$, write $J_x(B)$ for the unnormalized Choi matrix of the operation associated with outcome set $B$ on an input of dimension $d'$. The probability kernel $\mu_x(B)=\operatorname{Tr}J_x(B)/d'$ dominates its matrix entries. Take refining finite partitions from a countable generator of the outcome space. On each atom $B$ use $J_x(B)/\mu_x(B)$ when the denominator is positive and zero otherwise. These matrix functions are jointly measurable in history and outcome. For each fixed $x$ they are bounded conditional expectations of the entrywise Radon--Nikodym derivative. Martingale convergence gives that derivative $\mu_x$-almost everywhere. Use the limit where it exists and zero elsewhere. The positive square root has columns that reshape to a measurable Kraus list. If the Choi measures are supported on the vectorized operator span in \eqref{eq-1}, the densities and their square roots have range in that same span.

Compose these kernels in physical order, including decisions within a layer, and use counting measure for the Kraus indices. A branch contributes its unnormalized map, with the trace of its output giving the probability density. Conditional laws are understood almost surely.

We use two representations of depolarization. Rank-one Kraus operators cut wires in Lemma~1, while independent uniform Paulis allow us to count attack sets in Lemma~2 and \hyperlink{sec-d}{Appendix~D}. At fixed sets and observed history, summing the hidden labels in either representation gives the same channel. Iteration therefore preserves every event determined by the sampled sets and observed records, even when later gates or reports depend on earlier outcomes.

\subsection{Proof of Lemma~1 and the one-sweep bounds}
\hypertarget{sec-a-2}{}%
\emph{Proof.} A single-site depolarization has Kraus operators $|a\rangle\langle b'|/\sqrt2$, $a,b'\in\{0,1\}$. Fixing the Kraus label ends one wire and starts another with no shared quantum index. Once all classical choices and observations have been fixed, draw the resulting circuit, including an identity on each idle wire. Put gates wholly inside $I_{t-1}$ on the output side and all other gates in layer $t$ on the input side.

For a crossing grid gate, the outgoing wire on its inside operand is depolarized at slot $t$. Its incoming wire was depolarized in the preceding slot since
\[
\partial I_{t-1}\subseteq(I_{t-1}\setminus I_{t-2})\cup\partial I_{t-2}.
\]

The two segments of the inside wire at a crossing extra gate are cut by the two guards for $C_t$. Both segments matter because the gate can exchange states. A site newly added to the prefix is cut at the slot when it changes sides. Put the incoming wires of the window on the input side and the terminal wires on the output side. The first layer lies entirely on the input side. This leaves at most $u$ indices at unswept sites and at most two more per unguarded crossing.

Expand the surviving indices in the computational basis. The branch map is a sum of at most $2^r$ outer products. Composition with the refined operations before the window and with the subsequent circuit and recovery cannot increase its rank. Thus on a Bell input the normalized nonzero branch has Schmidt rank at most $2^r$ across reference and output. Cauchy--Schwarz bounds its squared Bell overlap by $2^{r-k}$ \cite{bib-18}. Multiplying by the branch probability proves the claim.\nobreak\hspace{.45em}$\square$

The bound holds on each refined history, so the window used to certify it may vary from one history to another (\hyperlink{sec-a-1}{Sec.~A.1}). When the depolarization schedule is sampled independently of the processor, its channel is a mixture of predetermined Pauli sequences. By affinity, some sequence has fidelity at most the average.

\noindent\textbf{Public lists.} \hyperlink{theorem-i-2}{Theorem~I.2} with the column order $p\le m$ gives Eq. \eqref{eq-4}, including the case $b<m+2s$. A fixed matching can instead be included in the ordinary graph, adding at most $s$ to each boundary. At the duration in Theorem~1, $N/T\le b/4$ and $m=o(b)$ imply $s=\Omega(b)$. For $b\ge m+2s$, the prefix increments $b-(m+s)\mathbf{1}_{t>1}-s\mathbf{1}_{t<T}$ sum to $Tb-(T-1)(m+2s)$ before truncation at $N$.

\noindent\textbf{Exact recovery with private choices.} On almost every fault-free trajectory the same recovery corrects the linear span of all admissible Pauli patterns in the sense of \eqref{eq-i-4}. We can therefore take the actual pairs on that trajectory as the lists when choosing the marked wires. \hyperlink{sec-i-3}{Section~I.3} shows that some choice of rank-one projectors on these wires gives a nonzero multiple of an isometry. Its rank is $2^k$. Thus \eqref{eq-i-9} with $p\le m$ gives \eqref{eq-4} for every private architecture and every $T\ge1$.

For private choices and positive error, a sweep without extra guards leaves at most $[N-\ell b+(\ell-1)m]_+$ sites unswept when $b\ge m$. There are at most $s(\ell-1)$ extra crossings. If the unswept-site bound plus $2s(\ell-1)$ were below $k$, every branch would have overlap at most $1/2$. This proves Eq. \eqref{eq-5}.

\subsection{Proof of Lemma~2 and the reliability bound}
\hypertarget{sec-a-3}{}%
\emph{Proof.} We give a comparison of completely positive maps. Write $j=2s$ and
\[
\eta=\left(4^{-j}\frac{\binom{r_0}{j}}{\binom{N}{j}}\right)^\ell.
\]

Fix the incoming history and any state. In a window, fix a processor trajectory in the common reference measure of \hyperlink{sec-a-1}{Sec.~A.1}, without observing the Kraus labels of the attack. The required guards at slot $t$ are now fixed. Pad them deterministically to a set $V_t$ of size $j$. For this trajectory sum the unnormalized output maps over the attack sets $H_t$ that contain $V_t$ in every slot.

The trajectory likelihood is part of the unnormalized map. The sampling weight of all choices with $V_t\subseteq H_t$ throughout the window is therefore the original combinatorial factor $(\binom{r_0}{j}/\binom{N}{j})^\ell$. Couple the uniform law on such choices to independent uniform $(r_0-j)$-sets $B_t$ drawn from all $N$ sites. In each slot fill $B_t\cup V_t$ uniformly to size $r_0$ to obtain $H_t$. This is possible even when $B_t$ meets $V_t$, and symmetry under permutations preserving $V_t$ gives the desired uniform law on $H_t$. For complete depolarization $\mathcal D_S$ on a set $S$ we have
\[
\mathcal D_{H_t}\succeq_{\mathrm{CP}}4^{-j}\mathcal D_{B_t}.
\]

Indeed $H_t\setminus B_t$ has exactly $j$ elements. Its Pauli mixture contains the identity with probability $4^{-j}$, so the difference is completely positive. Compose these inequalities in chronological order with the ordinary sweep and the fixed trajectory operations. The resulting contribution to coverage dominates $\eta$ times the map on this trajectory with the smaller sets $B_t$ in place of $H_t$. The marginal law of the $B_t$ is common to all trajectories. Integration on the right therefore gives $\eta$ times a trace-preserving channel. Taking traces proves a conditional coverage probability of at least $\eta$ for every incoming state.

Iteration bounds the probability of no coverage by $(1-\eta)^{J_0}$. Since $j\le r_0/2$, the binomial ratio is at least $(r_0/(2N))^j$, so $\eta\ge (r_0/(8N))^{2s\ell}\ge d_0$, where $d_0=(r_0/(16N))^{2s\ell}$. This implies \eqref{eq-6}.\nobreak\hspace{.45em}$\square$

\noindent\hypertarget{unused-pauli-sites}{}\textbf{Unused sites in a Pauli sample.} Represent each extra depolarization by independent uniform Paulis on $H_t$, including identities. Write $P_t$ for the resulting word and $S_t$ for its support. Its likelihood given $H_t$ is $4^{-r_0}\mathbf{1}_{S_t\subseteq H_t}$. After fixing the words, all processor records have no additional dependence on the sampled sets. Thus the spare sets $H_t\setminus S_t$ remain conditionally independent uniform subsets of $[N]\setminus S_t$ of the specified sizes. Before conditioning these sizes are independent $\mathrm{Bin}(r_0,1/4)$ variables. Coverage itself uses only the sets and processor record. We sum out the Pauli labels before using the rank-one representation at the same sets to bound fidelity. A fixed Pauli word is reversible and supplies no rank-one cut.

For $0<\varepsilon\le\varepsilon_0<1/2$, the required fidelity and \eqref{eq-6} imply
\[
J_0d_0\le-2\log(1-2\varepsilon)
 \le 4\varepsilon/(1-2\varepsilon_0).
\]

For $s\le b/128$, use $r_0\ge b/3$, $\ell\le5L$ and $J_0\ge T/(2\ell)$. Taking logarithms gives
\[
 \log\!\frac{T}{L\varepsilon}
 \le 10sL\log(48L)+\log\!\frac{40}{1-2\varepsilon_0}.
\]

The sweep reaches the end of the grid, so \eqref{eq-5} gives $s\ge k/[2(\ell-1)]$ and hence $s\ge1$ by integrality. These bounds absorb the additive constant and give Eq. \eqref{eq-7}. For $s>b/128$ the term $b$ in the minimum suffices. At zero error a single window with positive coverage probability forces $s>b/128$. When $\beta$ is fixed, $L$ stays bounded, yielding the private lower bound in Theorem~1.

\subsection{Randomness for the Pauli masks}
\hypertarget{sec-a-4}{}%
Let $V_t=\sum_{j=0}^{\min(t,N)}3^j\binom Nj$. The cancellations in Lemma~3 can be implemented with $\lceil\log_2 V_{2b}\rceil$ fresh uniform bits per tick. Any mask law giving all these cancellations has min-entropy at least $\log_2 V_b$. For $1\le b\le N$ both quantities have order $b\log(eN/b)$ by the binomial bounds. This counts only the masks. Their keys remain independent of the installation and the scheduling coins.

Indeed, write a Pauli as two binary coordinates per site and let $D$ interchange the two coordinates at every site. For masks $Q$ the required mean signs are $\mathbb E(-1)^{Q^\top Dv}=0$ for every nonzero $v$ on at most $2b$ \textbf{sites}. Each such word is the sum of two words of weight at most $b$, by partitioning its support. By Fourier inversion this condition means joint uniformity of the Pauli symbols on every such set. See also the reduced-twirl criterion in Ref. \cite[Eq. (E1)]{bib-43}. Uniformity on subsets is also the property used by orthogonal arrays in decoupling constructions \cite{bib-44}.

Take a random binary matrix $G$ with $r=\lceil\log_2 V_{2b}\rceil$ rows, $2N$ columns and independent fair entries. The probability that some required $v$ has $GDv=0$ is at most $(V_{2b}-1)2^{-r}<1$. Fix a good matrix publicly and use $Q=G^\top a$ with a fresh uniform binary $r$-vector $a$. This is an existence argument for selecting $G$. The character indexed by each required $v$ is balanced. Conversely the $V_b$ characters indexed by Paulis of weight at most $b$ are orthonormal in $L^2$ of any such mask law $p$. Apply Bessel's inequality to the normalized indicator of an atom $q$ to obtain $V_b p(q)\le1$. Equivalently, apply Ref. \cite[Theorem 3.2]{bib-45} to the $V_b-1$ nonconstant characters, which are balanced and pairwise independent.

\subsection{The path law after Pauli averaging}
\hypertarget{sec-a-5}{}%
\emph{Proof.} Fix the intended tape $a$ and both parties' record labels. At slot $j$ the attack instrument is determined by the adversary's observed history $\nu_{<j}$, with quantum control included in its memory. The processor uses $a$ and its own record. Use the unnormalized operations of \hyperlink{sec-a-1}{Sec.~A.1}. Their scalar reference kernels are unchanged by input and output unitaries because these preserve the Choi trace. In the intended frame the adjacent changes of frame cancel, leaving $Q_j$ only in
\[
(Q_j^\dagger\otimes I) E_{\nu l}(Q_j\otimes I)
   =\sum_P\chi_{Q_j}(P)\,P\otimes B_{\nu lP},
\]
where $l$ is a Kraus index and $\chi_Q(P)$ is the commutation sign. At these labels the coefficients are fixed. Averaging the unnormalized maps thus uses the original independent mask laws. Orthogonality gives $\mathbb E[\chi_{Q_j}(P)\chi_{Q_j}(P')]=\mathbf{1}_{P=P'}$. Thus each slot reduces to the sum of the operations with Kraus operators $P\otimes B_{\nu lP}$, retaining $\nu$ and the quantum memory. This is the Pauli twirl \cite[Lemma 2.1]{bib-32}. For temporally correlated noise see also Refs. \cite[Sec. III]{bib-46} and \cite[Theorem 4]{bib-47}.

A refined path $\gamma_{\le u}$ lists $(\nu_j,l_j,P_j)$ through slot $u$. Only $\nu_j$ enters the adversary's classical record. Write $B_j$ for the indicated coefficient at history $\nu_{<j}$ and $\sigma$ for the initial adversary state. The product Kraus form separates the unnormalized memory factor from the processor circuit with the indicated Paulis. For fixed $\gamma_{\le u}$ the latter is trace preserving after summing all its own records, since every continuation uses a complete instrument and the adversary receives none of these records. Hence the path weight is
\[
w(\gamma_{\le u})=\operatorname{Tr}(B_u\cdots B_1\sigma B_1^\dagger\cdots B_u^\dagger).
\]

At each observed history, normalized partial trace over the wires in \eqref{eq-1} gives $\sum_{\nu,l,P} B_{\nu lP}^\dagger B_{\nu lP}=I$. Summing the last path label therefore gives the preceding prefix weight. These consistent laws have total mass one and are independent of $a$ and the input.\nobreak\hspace{.45em}$\square$

\section{Positive-rate storage with an exposed decoder}
\hypertarget{sec-b}{}%
\subsection{What one period must accomplish}
\hypertarget{sec-b-1}{}%
A period must reduce the error already present at its start and control the spread of faults introduced during correction. For the first task we prove a contraction for an ideal decoder. For the second we propagate the new faults through the routed circuit. An interruption reverses the direction of this propagation, so we bound the spread in both directions.

The proof of \hyperlink{theorem-3}{Theorem~3} also supplies the circuits for Appendices E--H, where the number of groups and the code length must be chosen separately. We use quantum Tanner codes \cite{bib-21,bib-27} on compatible Ramanujan graphs \cite{bib-48} and a fixed number of parallel decoding sweeps \cite{bib-26}. Reduction between levels of a common tower preserves the incidence labels. This lets us choose the block length and the number of routing groups separately while fixing every permanent connection (\hyperlink{sec-b-5}{Secs.~B.5--B.6} and \hyperlink{sec-c-2}{C.2}).

Consider Calderbank--Shor--Steane (CSS) blocks \cite{bib-49,bib-50} of length $n$, rate at least $R>0$ and distance at least $\delta n$, with bounded row and column weights. Write $H_Z$ for the checks detecting $X$ errors and $H_X$ for those detecting $Z$ errors. For either matrix $H$, let $S_H$ be the row space of the other and put $|x|_{\mathrm{red}}=\min_{v\in S_H}|x+v|$. We need a Boolean circuit $d_H$ defined on every syndrome string, with linear size, constant depth and bounded fan-in and fan-out. For some $\alpha>0$ independent of $n$, it must satisfy
\begin{equation}
|x+d_H(Hx)|_{\mathrm{red}}\le \tfrac18 |x|_{\mathrm{red}}
 \quad\text{if } |x|_{\mathrm{red}}\le\alpha n.
\label{eq-b-1}
\end{equation}

A second requirement concerns geometry. For every link allowance we must place the entire circuit, including its temporary registers, so that its gates can use a single matching. We choose the code length from the available area and the grouping of its wires from the link allowance.

\subsection{Compatible Ramanujan graphs}
\hypertarget{sec-b-2}{}%
Fix a sufficiently large prime $q\equiv3\bmod4$ with $q>17$ and set $D_0=q+1$. Primes in this class are unbounded, since $4P-1$ has a prime divisor in the class outside any finite list with product $P$. The local code conditions in \hyperlink{sec-b-3}{Section~B.3} determine how large $q$ must be. For $h\ge1$ define
\[
L_h=\mathbb F_q[u]/(u^h),\qquad
G_h=\operatorname{im}\bigl(\operatorname{SL}_2(L_h)\to\operatorname{PGL}_2(L_h)\bigr).
\]

We specialize the construction of Lubotzky, Samuels, and Vishne \cite[Theorem 7.1]{bib-48} with their parameters $d=2$, $e=r=1$, $s=h$. Thus $d$ is prime to $q$ and $q^e>4d^2+1$. To keep the edge labels compatible under reduction, we fix one prime polynomial for the whole tower.

\noindent\textbf{One prime for every level.} In $\mathcal R=\mathbb F_q[y,1/y,1/(1+y)]$ choose $y_0=\xi/(1-\xi)$ for a nonzero square $\xi\ne1$ in $\mathbb F_q$. Then $\mathcal R/(y-y_0)^h=L_h$ under $y=y_0+u$. The unit $y/(1+y)$ is a square at every level. Its residue is $\xi$, and a square root lifts one coefficient at a time because twice its constant term is nonzero. The determinant class of Proposition~6.7 of Ref. \cite{bib-48} therefore has order one. Together with Theorem~6.6 there, this identifies the congruence image with $G_h$.

We give the splitting and generating set explicitly. On the free rank-two $L_h$-module $\mathbb F_{q^2}[u]/(u^h)$ write $m_a$ for multiplication by $a$, and let $\sigma$ raise coefficients to the $q$th power and fix $u$. Choose $c_0$ of norm $1+y_0$ in the cyclic group $\mathbb F_{q^2}^{\times}$ and take $w^2=1+u/(1+y_0)$ with $w(0)=1$. Put
\[
z=m_{c_0w}\sigma,\qquad
S_h=\{[I-m_a z^{-1}]: a\in\mathbb F_{q^2}^{\times},\ a^{q+1}=1\}.
\]

Brackets denote projective classes. We have $z^2=(1+y)I$ and $zm_a=m_{\sigma(a)}z$. Let $A_h=\mathbb F_{q^2}[u]/(u^h)$ and choose $0\ne\theta\in\mathbb F_{q^2}$ of trace zero. For $a,b\in A_h$, the map $m_a+m_b\sigma$ takes the values $a+b$ and $(a-b)\theta$ on the $L_h$-basis $1,\theta$. Since $2\theta$ is a unit, every $L_h$-linear endomorphism has a unique such expression. This realizes the defining algebra of Ref. \cite{bib-48}, Secs.~4--5, compatibly with reduction. Conjugating $I-z^{-1}$ by $m_v$ gives the stated labels as $v/\sigma(v)$ runs over the norm-one subgroup. These are all the edge generators for $d=2$.

The map $T_a=m_a z^{-1}$ has trace zero in the same basis and $T_a^2=(1+y)^{-1}I$. Thus $\det(I-T_a)=y/(1+y)$ and $(I-T_a)(I+T_a)$ is this scalar times $I$. Inversion pairs the labels $a$ and $-a$. Uniqueness of the expression $m_a+m_b\sigma$ shows that no generator is scalar and distinct labels give distinct projective classes.

\noindent\textbf{Spectrum.} The group $G_h$ is generated by elementary transvections whose nonidentity images have order $q$. Indeed, the first column of a determinant-one matrix over a local ring contains a unit, so elementary elimination suffices. The signed swap and diagonal scalings follow from
\[
W(a)=E_{12}(a)E_{21}(-a^{-1})E_{12}(a),\qquad
W(a)W(-1)=\operatorname{diag}(a,a^{-1}),
\]
where $E_{ij}(a)$ adds $a$ times row $j$ to row $i$. Thus $G_h$ has no nontrivial homomorphism to $\mathbb Z/2$, since its generators have odd order. In particular the connected Cayley graph cannot be bipartite, as word parity would give such a homomorphism.

Theorem 6.2 of Ref. \cite{bib-48} gives the Ramanujan property. Its proof invokes the global Jacquet--Langlands correspondence for function fields via Ref. \cite{bib-51}. In degree two the proof of Theorem~1.2 there needs the transfer from the division algebra to $\operatorname{GL}_2$ preserving the component at the split tree place $y=0$. This is the inverse bijection in Theorem~3.2 of Badulescu and Roche \cite{bib-52}. In their Section~3.1, a uniformizer at the degree-one place $y-y_0$, with all other components one, gives an id\`{e}le of degree one. The projective representations have trivial central character and are therefore trivial on the subgroup it generates. Since the building is the $(q+1)$-regular tree and the quotient graph is nonbipartite, the adjacency norm on $\mathbf{1}^\perp$ is at most $2\sqrt q$. Inversion interchanges left and right multiplication, so the bound holds for both.

\noindent\textbf{Sizes and fibers.} Reduction $\pi_{hi}:G_h\to G_i$ for $1\le i\le h$ sends each label to the same label and is onto. At the special linear level the kernel of one step from $h+1$ to $h$ consists of $I+u^h X$ with $X$ traceless over $\mathbb F_q$. Elementary transvections lift under reduction. Since two is a unit and $L_h$ is local, scalar matrices of determinant one are precisely $\pm I$ at all levels. Counting the first column and then the second at level one gives
\[
|G_h|=\tfrac12 q(q^2-1)q^{3(h-1)},\qquad
|\pi_{hi}^{-1}(g)|=q^{3(h-i)}.
\]

For fixed $q$, one can scan $q^{4h}=O_q(|G_h|^{4/3})$ matrices, retain determinant-one representatives modulo sign and construct all reduction and multiplication tables in polynomial time in $|G_h|$.

\subsection{Quantum Tanner codes and partial correction}
\hypertarget{sec-b-3}{}%
\noindent\textbf{Local codes.} For binary codes $U,V$ of length $D_0$ write
\[
U\boxplus V=U\otimes\mathbb F_2^{D_0}+\mathbb F_2^{D_0}\otimes V
=(U^\perp\otimes V^\perp)^\perp.
\]

Fix $C_A,C_B$ of dimensions $D_0/4,3D_0/4$, respectively. These are integers since $q\equiv3\bmod 4$. We choose the codes and their duals to have distances at least $d_r D_0$. For both $(U,V)=(C_A,C_B)$ and $(C_A^\perp,C_B^\perp)$, every $x\in U\boxplus V$ must admit $x=c+r$ in the two indicated summands with
\[
|x|\ge\kappa_0 D_0\bigl(\#\text{ nonzero columns of }c+
                            \#\text{ nonzero rows of }r\bigr).
\]

Here $0<d_r,\kappa_0<1$ are fixed independently of $D_0$ and $h$. Such pairs exist for all sufficiently large admissible $D_0$ by Theorem~2.10 and Corollary~2.11 of the full version of Ref. \cite{bib-22}. To obtain the displayed inequality from the agreement condition there, start with any decomposition $x=c_0+r_0$ in the two summands and take the common tensor codeword $z\in U\otimes V$ supplied by that condition. Set $c=c_0+z$ and $r=r_0+z$. Over $\mathbb F_2$ we have $c+r=c_0+r_0=x$, and the two disagreement counts are precisely the numbers of nonzero columns of $c$ and nonzero rows of $r$. In Eq. (5) there one first takes $d_r$ small and then $\kappa_0$ small at both complementary rates. Dualization preserves uniform sampling at the complementary dimensions, so a union bound gives the simultaneous properties. Choose $D_0$ large enough also for the distance estimate below and Theorem~4.10 of Ref. \cite{bib-26} at parameter $1/36$. With rational lower bounds on $d_r,\kappa_0$, one pair and ordered bases can be fixed by exhaustive tests at this constant length.

\noindent\textbf{Four classes of vertices.} Use copies $A=B=S_h$. For $i,j\in\{0,1\}$ let $V_{ij}=G_h\times\{ij\}$. Put one qubit on each face $(g,a,b)\in G_h\times A\times B$, whose corners are
\[
(g,00),\quad(ag,01),\quad(gb,10),\quad(agb,11).
\]

At $v=(p,ij)$ its incident faces form an $A\times B$ array $Q(v)$ with base $g=a^{-j}p b^{-i}$. Thus each class partitions the faces and all corners use the same labels. This is the quadripartite construction of Ref. \cite[Secs. 2.4--2.6]{bib-27}. The four classes distinguish the corners even if $ag=gb$, allowing us to take $A=B$. Parallel diagonal edges correspond to distinct faces. Counting multiplicities, the diagonal incidence matrices are products of the left and right adjacency matrices, with norm at most $4q$ on $\mathbf{1}^\perp$.

Take a tensor basis of $C_A\otimes C_B$ for the $X$ checks at each $V_{00},V_{11}$ vertex and of $C_A^\perp\otimes C_B^\perp$ for the $Z$ checks at $V_{01},V_{10}$. An $X$ check and a $Z$ check have disjoint views or meet along a line carrying dual codes. For example, the views at $(g,00)$ and $(ag,01)$ share the faces indexed by $b$, with the same labels at both ends. The two restrictions lie in $C_B$ and $C_B^\perp$. Each other type of shared edge likewise fixes one coordinate. Thus all checks commute. Keep every local basis even when there are global dependencies. There are $3D_0^2/16$ checks per vertex, each of weight at most $D_0^2$, and every face meets only four vertices. The block has
\[
n=D_0^2|G_h|,\qquad k_h\ge n/4,\qquad
d_h\ge\delta n,\qquad \delta=\frac{d_r^2\kappa_0^2}{1024D_0}.
\]

For the rate, subtract the total check count $4|G_h|(3D_0^2/16)=3n/4$ from $n$. For the distance, take $x\in\ker H_Z$ outside $\operatorname{row}(H_X)$. Its local restrictions on $V_{01}$ and $V_{10}$ belong to $C_A\boxplus C_B$. Decompose $x$ into columns and rows separately on each partition. Let $\|x\|$ be the minimum total number of nonzero lines across both partitions. On $V_{01}$ the column and row sums give $x=C_1+R_0$, and on $V_{10}$ they give $x=C_0+R_1$. Thus the minimization is exactly that of Lemma~8 of Ref. \cite{bib-27}, which gives the lower bound below. Within each partition the views are disjoint, so product expansion gives the upper bound in
\[
\frac{d_r^2\kappa_0 n}{512D_0^2}\le\|x\|\le\frac{2|x|}{\kappa_0D_0}.
\]

Hence $|x|\ge d_r^2\kappa_0^2 n/(1024D_0)$. Exchanging classes and codes gives the dual sector. A nontrivial logical Pauli is nontrivial in at least one sector.

\noindent\textbf{The correction on the data.} We describe Algorithms 3--4 of Gu \emph{et al.} \cite{bib-26} for $X$ errors. At each $v\in V_{01}\cup V_{10}$ compute a minimum-weight mask $e_v$ on $Q(v)$ realizing the supplied local syndrome, returning zero if it is unattainable. Fix lexicographic ties throughout. Extend masks by zero and form the binary sums
\[
M=\sum_{v\in V_{01}\cup V_{10}}e_v,\qquad
f=\sum_{v\in V_{01}}e_v.
\]

Each vertex class supplies an estimate on all faces. The two estimates are $f$ and $f+M$, so the support of the mismatch $M$ consists exactly of the faces on which they disagree. Within this proof $M$ denotes this vector. In each sweep visit $00,01,10,11$ in order. Within a class process all vertices simultaneously. At $v$ take a maximum-weight $x_v\in C_A\boxplus C_B$ supported on $Q(v)$ satisfying
\[
|M|-|M+x_v|\ge |x_v|/2.
\]

Zero permits an idle update. Decompose $x_v=c_v+r_v$ minimizing the total number of nonzero lines. Add $x_v$ to $M$. At a vertex of type $ij$, add $\mathbf{1}_{j=1}c_v+\mathbf{1}_{i=0}r_v$ to $f$, namely $r_v,x_v,0,c_v$ in the four respective classes. This implements the sum $\widehat C_1+\widehat R_0$ in Algorithm 3 incrementally. A column carries a $C_A$ word along a $B$-edge with fixed $j$, and a row carries a $C_B$ word along an $A$-edge with fixed $i$. Hence the two endpoints of each line agree on whether to include it in $f$. The decoder returns $f$ even when $M$ is nonzero.

For $Z$ errors relabel $(p,ij)$ as $(p,(1-i)j)$ and $(g,a,b)$ as $(gb,a,b^{-1})$. The new corners in order are the original $10,11,00,01$ corners. Use the dual component codes, transporting the $B$ coordinates by inversion. With the same transport of the ordered check bases, the new syndrome checks are precisely $H_X$ up to reordering. This exchange preserves line counts, distances and the two expansion conditions.

\noindent\textbf{Contraction with exact syndromes.} We use a sequential completion twice, following Lemma~4.18 of Gu \emph{et al.} \cite{bib-26}. Before a parallel sweep, it bounds how many disagreements the sweep can leave untouched. After the last sweep, its remaining corrections bound the residual data error. The circuit runs only the parallel sweeps. Set
\[
\eta=\frac1{36},\qquad A_{\mathrm{dec}}=\frac{48}{\kappa_0 D_0},\qquad
 C_{\mathrm{dec}}=\frac{d_r^2\eta^3\kappa_0}{2^{12}D_0^2},\qquad
 \alpha=\frac{\min\{C_{\mathrm{dec}},\delta/D_0\}}{A_{\mathrm{dec}}} .
\]

For an error $x$ take a representative $e\in x+S_H$ of minimum weight $v=|x|_{\mathrm{red}}\le\alpha n$. This leaves the syndrome and the residual coset unchanged. Write $M_a,f_a$ for the vectors after $a$ sweeps, with $a=0$ denoting initialization.

\emph{Existence of a sequential completion.} The initial mismatch is a sum of local words, as shown below, and every update adds another local word. Group the column contributions by $j$ and the row contributions by $i$ to write
\[
M=\mathcal C_0+\mathcal C_1+\mathcal R_0+\mathcal R_1 .
\]

Contributions on the same edge combine by binary addition, which can only reduce the number of nonzero lines. Minimize this total count over all such decompositions. For a minimizing decomposition a vertex $u\in V_{ij}$ is active if $(\mathcal C_j+\mathcal R_i)|_{Q(u)}\ne0$ (Definitions 4.4 and 4.9 of Ref. \cite{bib-26}). Within any given class the number of active vertices is bounded by the minimum count, since each contributing line has just one endpoint in that class.

The guesses in each of $V_{01},V_{10}$ have total weight at most $v$, since the restrictions of $e$ are feasible and the views partition the faces. Hence $|M_0|\le2v$. Adding each guess to its local restriction of $e$ gives a word of $C_A\boxplus C_B$. These words sum to $M_0$ because each face of $e$ occurs twice. Their weights sum to at most $4v$, so product expansion gives a decomposition using at most $4v/(\kappa_0 D_0)$ lines.

The views within a class partition the faces, so its simultaneous updates can be ordered arbitrarily without changing their gains. After any prefix of actual updates, consider a sequential continuation by nonzero local words $y$ satisfying
\[
|M|-|M+y|\ge (1-\eta)|y|
\]
at the current mismatch, with the same choice of minimum line decomposition and update to $f$. Each update in the combined sequence decreases weight by at least half its own weight. Hence the total weight of all updates so far is at most $2|M_0|\le4v$. Adding their decompositions to the initial one bounds the number of active vertices in each class at every step by
\[
\frac{8v}{\kappa_0 D_0}
 \le \frac{C_{\mathrm{dec}}n}{6},\qquad
 C_{\mathrm{dec}}n=2^{-12}d_r^2\eta^3\kappa_0 |V_{00}| .
\]

Thus whenever $M\ne0$, Theorem~4.10 of Ref. \cite{bib-26} (Theorem 12 of Ref. \cite{bib-27}) supplies another such $y$. The strict decrease in integer weight gives a finite completion to zero.

\emph{Drop in one sweep.} At its start let the mismatch be $M\ne0$. Take a sequential completion $y_1,\ldots,y_r$ from this $M$. Its supports cover $\operatorname{supp}M$ and $\sum_j|y_j|\le |M|/(1-\eta)$. Let $U$ be the union of the actual update supports during the sweep, counting each position once. Every bit in $L=\operatorname{supp}M\setminus U$ stays one.

For each $y_j$ consider the actual update $z$, possibly zero, at its vertex. Both belong to the same linear space of local words, even though the two procedures may reach this vertex with different mismatches. If at least $3|y_j|/4$ positions of $y_j$ lay in $L$, applying $y_j$ just after $z$ would decrease weight by at least $|y_j|/2$. Thus the local word $z+y_j$ would give a drop of at least $(|z|+|y_j|)/2\ge |z+y_j|/2$ from the pre-update mismatch. Moreover $z$ misses $L$, so it overlaps $y_j$ in at most $|y_j|/4$ positions. This gives $|z+y_j|\ge |z|+|y_j|/2>|z|$, contradicting the maximum-weight choice. It follows that
\[
|L|\le \tfrac34\sum_j |y_j|\le \tfrac{27}{35}|M|,\qquad
 |U|\ge |M|-|L|\ge \tfrac8{35}|M| .
\]

The actual weight drop is at least half the sum of actual update weights, hence at least $|U|/2\ge 4|M|/35$. A zero mismatch stays zero. Therefore
\[
|M_K|\le (31/35)^K |M_0|\le 2(31/35)^K v .
\]

\emph{From mismatch to data.} The residual $e+f$ has zero syndrome on $V_{01}$, and $e+f+M$ has zero syndrome on $V_{10}$. At initialization this holds by the two sets of local guesses. Every increment of $f$ consists of columns with $j=1$ and rows with $i=0$, each giving zero syndrome at its $V_{01}$ endpoint. Likewise the increments of $f+M$ consist of columns with $j=0$ and rows with $i=1$, giving zero syndrome at $V_{10}$. This proves the two identities throughout both sequences, as in Lemmas 4.7--4.8 of Ref. \cite{bib-26}.

Complete the mismatch after $K$ sweeps sequentially. At the end $M=0$, so the completed residual has zero syndrome. For an update word $y$ the change in $f$ has weight at most $D_0$ times the minimum line count of $y$, hence at most $|y|/\kappa_0$. The initial residual weighs at most $2v$. Since $v\le\alpha n\le\kappa_0\delta n/48$, the completed residual has weight at most
\[
2v+4v/\kappa_0\le(2\kappa_0+4)\delta n/48<d_h .
\]

It is therefore a stabilizer. The sequential continuation changes $f_K$ by at most $\sum_j |y_j|/\kappa_0$, where now the $y_j$ are the completion steps starting from $M_K$. Their total weight is at most $|M_K|/(1-\eta)$. Removing the continuation bounds the residual of the actual circuit by
\begin{equation}
 |e+f_K|_{\mathrm{red}}
 \le\frac{|M_K|}{(1-\eta)\kappa_0}
 \le\frac{72}{35\kappa_0}\left(\frac{31}{35}\right)^K v .
\label{eq-b-2}
\end{equation}

The transported coordinates give the same proof in the other sector.

\noindent\textbf{A fixed number of sweeps.} For any fixed $0<\gamma<1$, choose $K$ so the coefficient in Eq. \eqref{eq-b-2} is at most $\gamma$. The Boolean output $d_H(Hx)=f_K$ then satisfies
\[
|x+d_H(Hx)|_{\mathrm{red}}\le\gamma|x|_{\mathrm{red}}
 \quad (|x|_{\mathrm{red}}\le\alpha n).
\]

For storage we use $\gamma=1/8$ and
\[
K=\left\lceil\frac{\log(576/(35\kappa_0))}{\log(35/31)}\right\rceil .
\]

The initialization uses two guesses per face. Each weight comparison uses only the current view because all other bits cancel. A face occurs once per class, so each sweep consists of four rounds of bounded local tables and additions. With fixed $K$ these implement total Boolean maps with all the bounds in Sec.~B.1.

\subsection{A reversible period on exposed wires}
\hypertarget{sec-b-4}{}%
Start each period with one simultaneous reset of all quantum scratch. The data idle on this layer. The reset, like every other layer, has its own fault slot. All remaining layers up to the next reset are unitary.

Extract a check by applying a Hadamard to a zero meter, the check controlled by that meter, and a second Hadamard. On a check eigenvector this writes the eigenvalue bit without changing the vector. A controlled $Z$ uses a CNOT between two Hadamards on the target. Each elementary layer has a fault slot. Complete the $Z$ family before the $X$ family. Within a family all controlled factors commute, and greedy edge coloring of the bounded-degree incidence graph gives a constant number of disjoint coupling layers.

For the Boolean operations we use Toffoli gates, which have constant-size decompositions into elementary gates \cite{bib-53}. To implement them exactly over the gate set of \hyperlink{sec-4}{Section~4}, use the phase identity in Ref. \cite[Eqs. (5)--(6)]{bib-54}. For bits $x,y,z$,
\[
4xyz=x+y+z-(x\oplus y)-(x\oplus z)-(y\oplus z)+(x\oplus y\oplus z).
\]

Compute each indicated parity by CNOTs into one of its operands, apply the signed $\pi/4$ phase, and undo the CNOTs. The resulting phase is $(-1)^{xyz}$. Conjugating the target by Hadamards implements Toffoli. All intermediate layers count toward the depth.

Evaluate both Boolean maps reversibly, retaining intermediate bits until they can be uncomputed or reset \cite{bib-55}. Express a gate of bounded fan-in as an XOR of monomials, compute each product into fresh bits, toggle its output bit and reverse the product computation. Serialize uses of an input within a local table and retain the original when copying a computed bit by CNOT. Apply controlled $X$ and $Z$ corrections from the two output masks, and retain the syndrome, snapshots and garbage until the next reset. This gives $O(n)$ wires and constant unitary depth $g$ before routing, counting every elementary layer. Let $V$ be the data encoding isometry. For any Pauli term $X(x)Z(z)V|\psi\rangle$ on the encoded data, the ideal unitary on zero scratch therefore produces
\[
e^{i\theta(x,z)}
 X\bigl(x+d_{H_Z}(H_Zx)\bigr)
 Z\bigl(z+d_{H_X}(H_Xz)\bigr)V|\psi\rangle
 \otimes|\chi(H_Zx,H_Xz)\rangle.
\]

The phase and scratch string are independent of $|\psi\rangle$. This calculation uses only the check matrices and a bounded circuit for each Boolean map.

\noindent\textbf{Where the Tanner circuit acts.} Assign a face $(g_0,a,b)$, its data and its working registers to $g_0\in G_h$. Assign the four vertex registers at $(p,ij)$ to $p$. A local syndrome lookup takes place at its vertex. For each face, send the two relevant mask entries to the face register to form the initial $M$ and $f$. At a step for one vertex class copy the current mismatch entries by CNOTs to a fresh snapshot at each vertex of that class. Compute the minimizing decomposition there and add the prescribed entries into the two face registers. A face meets just one vertex in this step. The second sector uses the transported labels and fresh registers at the original faces and vertices. No gate requires communication except within one group element or along a face--vertex incidence. Each such incidence joins $g_0$ to one of
\[
g_0,\qquad ag_0,\qquad g_0 b,\qquad ag_0 b.
\]

\noindent\textbf{Workspace and order of operations.} Write $a_0=D_0^2$ for the number of faces based at each group element. Use two work bits per face in each sector, and separate workspaces at each of the four vertices for each sector. The following capacity leaves room for a spare port in the quotient layout.
\[
C_{\mathrm{slot}}=(8K+30)a_0,\qquad D_1=(D_0+1)^2-1<C_{\mathrm{slot}}.
\]

In units of $a_0$ wires, data and face registers cost five, meters cost $3/4$, and a fresh snapshot per vertex and sector in every sweep costs $8K$. In each of eight vertex workspaces reserve two arrays for outgoing contributions and one product chain of length at most $a_0$. These cost 24 more units. Each output bit is a fixed Boolean function of at most $a_0$ inputs, including all tie decisions. Evaluate its monomials serially, cleaning the product chain after each one. Constants and linear terms use $X$ and CNOT directly. After adding the outputs to the faces, reverse the evaluation from the unchanged snapshot or syndrome to reuse the three arrays.

For each check family use one stage of meter-to-data CNOTs, with the basis changes outside the stage. In particular, Hadamards on the data bracket the entire $Z$ coupling stage. Within a family a meter participates in at most $a_0$ couplings and a face in at most $2(3a_0/16)$, so the maximum incidence degree is at most $a_0$. Initialize both sectors' local masks, add to the faces in one common CNOT stage and uncompute the local outputs. In each of the $4K$ class steps the two sectors run in parallel on separate registers, including when they visit different original classes. A step comprises the snapshot copy, local evaluation, addition to the faces and local uncomputation. End with both controlled corrections at each face.

For an explicit depth bound let
\[
A_{\mathrm{tab}}=2a_0\,2^{a_0}(38a_0+1),\qquad
 g\le 4a_0+8+(4K+1)(2A_{\mathrm{tab}}+3).
\]

Indeed the parity implementation above costs at most $3+3\cdot3+5+2=19$ elementary layers per Toffoli. A monomial needs at most $a_0$ Toffolis in each direction and one toggle. There are at most $2^{a_0}$ monomials for each of at most $2a_0$ outputs. All vertices in a class operate in parallel. At initialization each mismatch bit receives two contributions and the estimate receives one. Each class step uses one layer for the snapshot and at most two more for the additions. Thus three coupling layers suffice in either case. Extraction uses at most $2a_0-1$ coupling colors per family by the degree bound and at most six basis-change layers in total. Final corrections cost four layers. We take $g$ to be a uniform depth, padding with identities if needed. These bounds permit exponential table time in $a_0$, which is fixed before choosing the block length.

\subsection{One matching from a smaller quotient}
\hypertarget{sec-b-5}{}%
\noindent\textbf{Square grid.} Choose the largest $h$ with $C_{\mathrm{slot}}|G_h|\le N$. Since consecutive orders have ratio $q^3$, for all sufficiently large $N$ the data length satisfies
\[
n=D_0^2 |G_h|>\lambda N,\qquad
 \lambda=\frac{D_0^2}{q^3 C_{\mathrm{slot}}}.
\]

For $s\le m$, route each disjoint layer by the grid schedule of \hyperlink{sec-c-1}{Sec.~C.1} in $O(m)=O(d_{\rm route})$ ticks, without extra pairs.

For $s>m$ take $i\le h$ maximal with $D_1|G_i|\le 2s$. The first level fits for all sufficiently large $N$, uniformly in this range of $s$. Group the slots according to $\pi_{hi}$. A possible gate between different groups joins $p$ to $a'pb'$ with $a',b'\in S_i\cup\{1\}$. This follows from the common labels at all levels. Removing loops and repeated edges gives a simple undirected graph of maximum degree at most $D_1$. There are $B=|G_i|$ groups, each with capacity $H=C_{\mathrm{slot}}q^{3(h-i)}$. Hence
\[
B\max\{H,D_1\}=C_{\mathrm{slot}}|G_h|\le N,\qquad |E|\le D_1 B/2\le s.
\]

These are precisely the bounds \eqref{eq-c-1} of \hyperlink{lemma-c-1}{Lemma~C.1}. Its paths and distinct ports give one public matching for the whole period. If $i=h$ then $H=C_{\mathrm{slot}}$. Otherwise $D_1q^3|G_i|>2s$, so $H\le N/|G_i|<D_1 q^3 N/(2s)$. In both cases each allowed layer costs $O(H)=O(d_{\rm route})$ ticks. The wire positions are restored after each layer. The construction and routes are deterministic and polynomial in $N$, independently of the stored width and duration. Each site has at most four grid neighbors and one matching partner, giving the asserted degree bound of five.

\noindent\textbf{Propagation during routing.} A SWAP permutes supports. In one routed layer each wire label meets at most one nonrouting gate, even when the implementation is cut during a path permutation. Label all wires, including idle and padding wires, by the tokens moved by routing SWAPs. For an operator $O$ on $w$ wires and either traversal $U$ of any unitary subinterval of the period, we have
\[
\begin{aligned}
 |\operatorname{supp}(UOU^\dagger)|&\le Fw,
 & F&=2^g,\\
 |\operatorname{supp}_{\mathrm{data}}(UOU^\dagger)|&\le F_{\mathrm{data}}w,
 & F_{\mathrm{data}}&=\min\{F,3(D_0^2+1)^{4K+3}\}.
\end{aligned}
\]

The first estimate follows by composing the twofold support bound of \hyperlink{sec-c}{Appendix~C} over at most $g$ layers. The second counts only data labels at the output cut. All labels return home at a completed boundary or after reversing a prefix. All wires count toward $N$ and faults may concentrate on the active region.

For the second estimate, partition the labels into singleton data and padding blocks, one block for the two work bits of each face in each sector, and one block per vertex and sector for the meters and local workspace. During either extraction stage or the common initialization stage, every nonrouting coupling is a CNOT and no control is a target. In moving labels all these couplings commute within a stage. Cutting a routing permutation changes the endpoint labeling and leaves a subset of the couplings. For conjugation in either direction, commute all couplings disjoint from the initial support next to the operator and cancel them against their inverses. Each initially touched block reaches at most itself and its incidence neighbors. A vertex sees $D_0^2$ faces and a face sees at most two vertices per sector in a coupling stage, so this costs at most $D_0^2+1$ blocks. Basis changes and local table evaluations between these stages stay within blocks.

In a class step each vertex block and its $D_0^2$ face blocks form a star disjoint from the others in that sector. The sectors have separate work registers. A partial traversal of a step cannot leave its star, including when cut inside a table or a routing permutation. The two final controls and the data wire at each face form a disjoint triple. Starting from at most $w$ blocks and multiplying the bounds for the three coupling stages, $4K$ class steps and final triples proves the claim, since each data block holds one wire.

\noindent\textbf{Time on the square.} A sufficient choice for $\ell\le C_0d_{\rm route}$ is
\[
H_*=\max\{C_{\mathrm{slot}},D_1q^3/2\},\qquad C_0=1+120gD_1 H_* .
\]

For $s\le m$ each unitary layer costs at most $12m+1$ ticks by \hyperlink{sec-c-1}{Sec.~C.1}. For $s>m$ we have $H\le H_*d_{\rm route}$ and \hyperlink{lemma-c-1}{Lemma~C.1} costs at most $120D_1H$ ticks per layer. The leading one covers the reset.

\subsection{Faults, interruption and exact recovery}
\hypertarget{sec-b-6}{}%
Take $\tau=\lambda\min\{\alpha/2,\delta/4\}$ and set $t=\lfloor\tau N\rfloor$. The strict inequality $n>\lambda N$ gives $2t\le\alpha n$ and $4t<\delta n$. Take $\rho=\lambda/4$. For $1\le k\le\lfloor\rho N\rfloor$ fix $V$ by encoding the $k$ logical qubits and $k_h-k$ zeros in the full code.

\noindent\textbf{Logical coordinates.} For each syndrome $\sigma$ attainable at weight at most $2t$ choose a minimum-weight Pauli $Q_\sigma$. Any two Paulis of weight at most $2t$ with the same syndrome have a quotient of weight at most $4t$ commuting with all checks. This quotient acts as a scalar on the full code by distance. Different syndromes give orthogonal spaces. This is the exact error-correction condition \cite{bib-56} in syndrome coordinates. Thus
\[
J_u(|\psi\rangle\otimes|\sigma\rangle)=Q_\sigma V|\psi\rangle
\]
is an isometry onto the radius-$u$ span when restricted to syndromes attained through weight $u$, for $u=t,2t$. The two isometries agree on the smaller domain. Fix a single data channel $\mathcal D$ which applies $J_{2t}^\dagger$ on its image and discards the syndrome. For example, one may project onto the image and output a fixed state on the orthogonal outcome. The logical marginal at radius $t$ is the restriction of this same channel.

\noindent\textbf{One terminal recovery.} Index the reset by $0$ and the subsequent unitary layers by $1,\ldots,\ell-1$, with a fault slot after each layer. Write $U_{j:a}=U_j\cdots U_{a+1}$ and $U_{j:j}=I$. For clock phase $p=T\bmod\ell$, put $R_0=I$ and $R_p=U_{p-1:0}^\dagger$ for $1\le p<\ell$. On a processor state $\omega$ the recovery returns
\[
\mathcal D\!\left(\operatorname{Tr}_{\mathrm{scratch}}
             [R_p\,\omega\,R_p^\dagger]\right).
\]

After inversion, scratch comprises all nondata sites. A boundary stop retains the completed correction. An interior stop undoes every gate since the last reset, including partial routing permutations. A stop just after the reset slot uses $R_1=I$. Thus the only classical input to recovery is the clock phase.

\noindent\textbf{A total budget for one period.} In each slot allow a bound $b_j$ in Eq. \eqref{eq-1} chosen from the observed history before that slot. Expand the joint Kraus operator for a fixed record using \eqref{eq-1}. In one term write $P_j$ for the Pauli at slot $j$, keeping the adversary's operator coefficients in chronological order. The processor product from the ideal reset output through slot $j$ is
\[
W_j=P_jU_j\cdots P_1U_1P_0
 =\left[\prod_{a=j}^{0} U_{j:a}P_a U_{j:a}^\dagger\right]U_{j:0},
\]
where factors have decreasing index from the left and $W_0=P_0$. For this choice of $P_0,\ldots,P_j$, the support of the bracket lies in the union of the propagated supports. By \hyperlink{sec-b-5}{Sec.~B.5} this union contains at most $F\sum_{a=0}^j b_a$ wires, including at most $F_{\mathrm{data}}\sum_{a=0}^j b_a$ data labels. Expand the bracket in Paulis on these data labels with operator coefficients on the other wires. The support bound applies separately to each Pauli term. All terms, including those acting on scratch and routing wires, are then summed coherently within the given Kraus operator.

For a complete period the rightmost unitary acts on an incoming Pauli of representative weight $v\le t$ with zero scratch. Its syndrome is exact. By \eqref{eq-b-1} the two corrected components have representatives with combined support at most $(|x|_{\mathrm{red}}+|z|_{\mathrm{red}})/8\le v/4$. Multiplying by the propagated new faults gives
\begin{equation}
v_{\mathrm{next}}\le \tfrac14 v+F_{\mathrm{data}}\sum_{a=0}^{\ell-1}b_a
 \le \tfrac14 v+F_{\mathrm{data}}\ell b \quad (b_a\le b).
\label{eq-b-3}
\end{equation}

Only the first term uses the contraction promise. A fault during syndrome extraction is already included in the second term, regardless of how it changes the subsequent reversible computation.

At an interior stop after slot $j$ the prescribed inverse gives
\[
U_{j:0}^\dagger W_j=\prod_{a=j}^{0} U_{a:0}^\dagger P_a U_{a:0}.
\]

The incoming error is unchanged and the combined data weight is at most $v+F_{\mathrm{data}}\sum_{a=0}^j b_a$. The reset itself precedes the unitary prefix.

Count the reset slot and all executed slots through the last in each aligned period, including a final partial period. Take
\[
\zeta=\frac{3\tau}{4F_{\mathrm{data}}},\qquad c=\frac{\zeta}{2C_0}.
\]

If the allowances sum to at most $\zeta N$, a completed period gives $v_{\mathrm{next}}\le t/4+3\tau N/4\le\tau N$, hence $v_{\mathrm{next}}\le t$ by integrality. In an inverted prefix the added data weight is an integer at most $3\tau N/4$, hence at most $t$. The interrupted state is therefore within radius $2t$ after inversion. An alternative sufficient integer cap on the sum is $\lfloor(t-\lfloor t/4\rfloor)/F_{\mathrm{data}}\rfloor$, since the fault-free residual has integral weight. The uniform bound $b\le cP$ suffices by $\ell P\le C_0d_{\rm route}P\le2C_0N$. At time zero use $\mathcal D$ directly.

Substitution of $K\ge24$, $q\ge19$ and $D_0\ge20$ into the choices of $\tau$, $\zeta$ and $c$ gives $c<7\cdot10^{-19}$ for this construction.

\noindent\textbf{Coherence and induction.} Fix the incoming classical history and include all nondata wires and the adversary's memory in an auxiliary system. The reference is implicit. Each reset Kraus operator $|0\cdots0\rangle\langle z|$ acts only on the auxiliary system, including for entangled scratch inputs. Let $K_a$ be a refined Kraus operator of the period or prefix, including the reset label, the instrument labels and any prescribed prefix inversion. In logical coordinates the auxiliary factors also include the syndrome register. With identities on spectator factors understood, we claim
\[
K_a J_t=J_u(I_{\mathrm{log}}\otimes L_a),\qquad
 \sum_a L_a^\dagger L_a=I.
\]

Apply $K_a$ to $Q_\sigma V|\psi\rangle$ and an arbitrary auxiliary vector. Each term has an output Pauli representative of weight at most $u$, where $u=t$ at a boundary and $u=2t$ after inversion. On the code this representative equals $Q_{\sigma'}$ up to phase for its output syndrome $\sigma'$. The phase, syndrome and auxiliary operator depend only on the term and the incoming syndrome. Summing these auxiliary operators with their phases gives the $|\sigma'\rangle\langle\sigma|$ block of $L_a$. This proves the first identity by linearity, retaining interference between terms with the same output syndrome.

For a fixed duration, compress $\sum_a K_a^\dagger K_a=I$ by $J_t$ and use the isometry of $J_u$ to obtain the second identity. For continuous records the sums are integrals against the kernels of \hyperlink{sec-a}{Appendix~A}, and the factorization holds almost everywhere.

Decoding and tracing the auxiliary outputs preserves the joint marginal of the logical system and reference, even for inputs correlated with the syndrome. Each completed period restores the radius-$t$ promise by \eqref{eq-b-3}. Induction followed by at most one partial period proves the fixed-time assertion of \hyperlink{theorem-3}{Theorem~3}.

\noindent\textbf{Bounded causal stopping.} Allow a decision at time zero or after any fault slot up to a fixed horizon. It may use observed records and instruments on the adversary's memory, with the same allowances on every executed prefix. Include the decision outcomes in the history and supply recovery with the clock phase. Each terminal history $a$ composes the factorizations above with operations on auxiliary systems. Its final radius is $u_a\in\{t,2t\}$.

Backward induction from the horizon gives completeness of the terminal effects, since each decision and slot is complete and any final inversion is unitary. Compression by $J_t$ again gives $\sum_a L_a^\dagger L_a=I$, using $J_{u_a}^\dagger J_{u_a}=I$ separately at each leaf. For an input $\omega$ in decoded coordinates this gives
\[
\sum_a\operatorname{Tr}_{\mathrm{aux,out}}
     [(I\otimes L_a)\omega(I\otimes L_a^\dagger)]
       =\operatorname{Tr}_{\mathrm{aux,in}}\omega .
\]

Here $I$ acts on the logical system and reference. If these jointly factor from the auxiliaries at input, almost every terminal history separately contributes a scalar multiple of the target. With initial correlations, conditioning can change the marginal. The averaged conclusion uses the common storage target at all stopping times.

\noindent\textbf{Recovery and continuation.} On the promised span, the ideal decoder need not search for minimum-weight representatives. Starting within $2t$, extract the exact syndrome and iterate the two correction rules of \eqref{eq-b-1}, updating the syndrome by the check matrices. Each sector stays within the promise and has integral reduced weight below one after $1+\lceil\log_8 n\rceil$ iterations. The accumulated correction times the initial representative is then a stabilizer up to phase. Thus for each syndrome this procedure agrees on the code with the inverse representative up to phase. Forgetting the syndrome, undoing a stabilizer encoding obtained by binary elimination and discarding unused logical positions therefore realizes the same marginal in polynomial time. Measuring the syndrome is permissible here because the target channel discards it. Take the resulting channel as the extension of $\mathcal D$ off the promised span. Only the external recovery uses this longer procedure.

To resume storage before terminal recovery, keep the clock phase, scratch and current routing state. Complete the period within its remaining allowance to restore the radius-$t$ promise. The larger radius $2t$ is used only by terminal recovery.

\noindent\textbf{Short horizons.} The same block and layout can remain idle. A total budget through tick $T$ of at most $\tau N/2$ keeps every prefix within $t+\lfloor\tau N/2\rfloor\le2t$. Products of the original Pauli terms have weight at most the sum of their weights, so the same factorization proves recovery without a prefix inverse. This includes $b\le\tau N/(2T)$, with no indefinite continuation promised at that budget.\nobreak\hspace{.45em}$\square$

\noindent\textbf{Two independent size choices.} For later use fix any $h\ge i\ge1$. Put $B=|G_i|$, $Z=C_{\mathrm{slot}}|G_h|/B$ and $M=BZ$. Without any square-grid rounding, the group graph of \hyperlink{sec-b-5}{Sec.~B.5} has degree at most $D_1<C_{\mathrm{slot}}\le Z$. The data have length $n=(D_0^2/C_{\mathrm{slot}})M>\lambda M$ and the same rate and distance estimates. In particular one may encode any $k\le n/4$. On $B$ paths of length $Z$, \hyperlink{lemma-c-1}{Lemma~C.1} gives a period of at most $1+120gD_1 Z$ ticks using at most $D_1B/2$ pairs, leaving at least one spare port per group. The estimates above for the initial radius and the total weight per period hold with $M$ in place of $N$.

For other routes, the full support bound $F=2^g$ follows from native routing SWAPs and disjoint nonrouting gates on moving labels within each of the $g$ virtual layers. The smaller $F_{\mathrm{data}}$ uses the specific ordering of \hyperlink{sec-b-4}{Sec.~B.4}. In particular the charges in Appendices E and F use full support. If a separate argument bounds the support of the product of propagated faults by $r$ at a completed boundary or after prefix inversion, use $r$ in place of $F_{\mathrm{data}}\sum_a b_a$ in the respective estimates. One expands this product only after bounding its support. This permits the active and waiting charges in Appendix F.

\section{Routing the correction circuit}
\hypertarget{sec-c}{}%
\subsection{Paths and the ordinary square}
\hypertarget{sec-c-1}{}%
Label the quantum states by their starting slots and compute all permutations of these labels offline. A routing layer consists of SWAPs on disjoint edges \cite{bib-57}. As in permutation-based circuit compilation \cite{bib-58,bib-59}, the schedule depends only on the wire labels. Here we also need a support bound for every interrupted route.

\noindent\textbf{Path permutations.} On a path of $M$ sites alternate comparisons on odd and even edges, ordering tokens by destination. Thresholding the destinations at any value commutes with comparison, so it suffices to sort every binary instance. Number the ones and zeros separately from the left in their initial order. For an inverted pair consisting of one $i$ and zero $j$, the two symbols become adjacent once all intervening ones have crossed zero $j$ and all intervening zeros have crossed one $i$. Equal symbols retain their order. Each prerequisite crossing therefore has either larger one index or smaller zero index, with the other index fixed. If there are $p$ ones, induction on $p-i+j$ bounds the crossing time by $2(p-i+j)\le2M$, allowing two ticks for the next edge parity. This sorts every thresholded instance and hence the distinct destinations. The comparisons are computed offline on wire labels. The physical schedule consists of fixed SWAPs.

\noindent\textbf{Square permutations.} We use the Cartesian product argument of Alon, Chung and Graham \cite[Theorem 4]{bib-57}. Regard a permutation of the $m\times m$ grid as a bipartite multigraph on two copies of the set of rows. Each token joins its source row to its destination row. The graph is $m$-regular. By Hall's theorem \cite{bib-60}, successive removal of perfect matchings gives a decomposition into $m$ matchings. Assign each matching a distinct intermediate column. Permute each row to bring the tokens to their intermediate columns. Within each column their destination rows are distinct, so a column permutation takes each token to the correct row. A final row permutation completes the schedule. Each of the three stages takes at most $2m$ ticks, so a square permutation costs at most $6m$ ticks. Augmenting paths with fixed tie breaking give a deterministic polynomial-time algorithm.

\noindent\textbf{Disjoint gates.} Assign the two operands of each two-wire gate to consecutive sites of a snake path and the remaining labels to the free sites. Route to this assignment, execute all gates in one tick and reverse the routing, at cost at most $12m+1$ ticks. In the labeling transported by the routing SWAPs the prescribed gates are disjoint. Thus even a partial traversal in either direction can spread a one-wire operator to at most two wires.

\subsection{Interactions between groups}
\hypertarget{sec-c-2}{}%
The decoder needs only a prescribed graph of possible interactions between groups. Here $d'$ denotes its maximum degree.

\smallskip
\noindent\hypertarget{lemma-c-1}{}\textbf{Lemma C.1 (routing between groups).} Assign the virtual slots to $B$ groups each of size at most $H\ge1$. Suppose every possible two-wire gate is within a group or joins neighbors in one given simple graph on the groups of maximum degree $d'$. If
\begin{equation}
B\max\{H,d'\}\le N,\qquad |E|\le s,
\label{eq-c-1}
\end{equation}
where $E$ is the edge set of this graph, a fixed matching of at most $|E|\le d'B/2$ extra edges suffices. Put $h=\max\{H,d'\}$ and $d_*=\max\{1,d'\}$. Any disjoint layer of allowed pairs can be executed in at most $120d_*h=O_{d'}(H)$ ticks, returning every wire label to its assigned slot. For a unitary layer implemented with native SWAPs, conjugation through any subinterval in either direction maps an operator on $w$ wires to one supported on at most $2w$ wires. The layout and the schedule for each supplied layer take deterministic polynomial work.

\emph{Proof.} Split a snake path of the square into $B$ disjoint paths on $h$ vertices each, ignoring any remainder. The same proof works if these paths are already supplied, with the ports still free to assign. Give every neighbor a distinct port on its group's path and join corresponding ports. Ports double as work slots. Different links have disjoint endpoints, and any port pair already adjacent on the grid needs no extra edge. Color the group edges greedily using at most $2d'-1$ colors for $d'\ge1$. Handle each color separately and use a separate stage for pairs within groups.

Two paths joined at designated vertices can realize any permutation of their $2h$ slots in $O(h)$ steps. The numbers of tokens to cross each way are equal. On each path take the longer arm from the port to an end, including the port. It contains at least $\lceil h/2\rceil$ vertices. Split the exchanges into at most two batches of size at most $\lceil h/2\rceil$ each. Within each path permute the next batch to the initial segment of that arm starting at the port. The two equal segments and the port edge form one path. Reverse it to move every selected token to the opposite side. For a second batch repeat with only those tokens still on the wrong side. Finally permute separately to the prescribed positions. By \hyperlink{sec-c-1}{Sec.~C.1} each batch needs at most $2h$ ticks for the parallel preparations and $4h$ for reversal on at most $2h$ sites. The final permutations cost at most $2h$ ticks in parallel. A permutation of the two paths thus costs at most $2(2h+4h)+2h=14h$ ticks.

For a given color, process its disjoint pairs of paths in parallel. Two paths admit $2\lfloor h/2\rfloor$ disjoint adjacent pairs within the paths. At most $h$ gates join these paths in the requested layer. Route as many operand pairs as possible to the adjacent positions, execute their gates and undo the permutation. Only for odd $h$ can one gate remain. In that case route its operands to the two ports, execute the gate and return the labels. Within-group gates require just the individual path permutations. Single-wire gates, measurements and resets can use the assigned slots directly.

Each color takes at most $2(28h+1)\le58h$ ticks for both rounds, including gates and inverse permutations. Within-group gates and a separate stage for single-wire gates together cost at most $4h+2$ ticks. With at most $2d_*-1$ colors this is at most $120d_*h$ ticks. This includes the edgeless case, in which there is only local work.

Follow the labels on all wires, including unused slots, through the routing SWAPs. In these coordinates the nonrouting gates have disjoint supports even across different colors. Any subinterval retains a subset of these gates with permutations at its ends. In either direction each of the $w$ initial labels can acquire at most one partner, giving the $2w$ support bound for arbitrary states of the remaining slots. The greedy coloring and all permutations take polynomial work.\nobreak\hspace{.45em}$\square$

\section{Delayed reports of used pairs}
\hypertarget{sec-d}{}%
\subsection{Proof of Theorem~2}
\hypertarget{sec-d-1}{}%
In \hyperlink{reports}{Section~6} the adversary learns the uses in layer $t-d$ just before fault slot $t$. The converse counts, on each history, the uses that can still evade guards at this time. The construction fixes the uses once the layout is drawn. This makes the probability of an attack prefix depend on the layout only through reports already received.

\subsection{A causal sweep and a reliability bound}
\hypertarget{causal-cut}{}\hypertarget{sec-d-2}{}%
First allow $b/N$ to vary. Fix $0<\varepsilon\le\varepsilon_0<1/2$ and suppose that $64m\le b\le N$. Write $L=N/b$, $W=\lceil4L\rceil$, $T\ge W$, $J_0=\lfloor T/W\rfloor$ and $a=\min\{T,d+1\}$. For sufficiently large $N$ and $s\le b/128$, the fidelity guarantee implies
\begin{equation}
kJ_0\le 2as,\qquad
 \log(J_0/\varepsilon)
 \lesssim_{\varepsilon_0} \frac{as}{J_0}\log(eL).
\label{eq-d-1}
\end{equation}

\noindent\textbf{Guarding reported pairs.} Sweep $J_0$ disjoint consecutive windows of length $W$ as in \hyperlink{sec-3-2}{Sec.~3.2}. In every slot also depolarize both endpoints of every pair reported so far, including that slot's report. The adversary keeps this list across windows. These operations cost at most $\lceil N/W\rceil+m+2s$ sites per slot.

On a fixed history call a use at $t$ of a pair first used at $r$ \emph{early} if $t\le r+d$. For $t>r+d$ both endpoints are guarded in slots $t-1,t$. At $t=r+d$ the earlier of these guards can still be missing. Each pair occurs at most once per layer, so the counts $u_j$ of early uses in the windows satisfy $\sum_j u_j\le as$. A window with $u_j\le as/J_0$ exists on every history. Its first layer has no crossing. By \hyperlink{lemma-1}{Lemma~1} the cut leaves at most $2u_j$ indices. If $kJ_0>2as$ every branch has squared Bell overlap at most $1/2$. This proves the width bound even for $s\le b/8$.

The attack runs in every window using only reports available by the current slot. The choice of a certifying window enters when we bound the rank on each history, as in \hyperlink{sec-a-2}{Sec.~A.2}.

\noindent\textbf{Covering early crossings.} For $s\le b/128$ add independent uniform sets $H_t$ of $r_0=\lfloor b/2\rfloor$ sites to the depolarizations. Overlaps are allowed, and $\lceil N/W\rceil+m+2s+r_0\le b$. For each early crossing at layer $t$ require its inside endpoint in both $H_{t-1}$ and $H_t$. The requirements lie within the same window because the first layer has no crossing. There are at most $2s$ per slot and $2u_j$ in window $j$. A window meeting all its requirements is \emph{covered}. It leaves zero indices.

Use the Pauli representation of the added depolarizations from \hyperlink{unused-pauli-sites}{Section~A.3}, and let $S_t$ denote the support of the sampled word in slot $t$. Given all words and processor records, the spare sets $H_t\setminus S_t$ are independent uniform $(r_0-|S_t|)$-subsets of $[N]\setminus S_t$. Indeed these records determine all reports and other guards, so the only dependence on $H_t$ in the likelihood comes from $4^{-r_0}\mathbf{1}_{S_t\subseteq H_t}$.

Call a window good if it has at least $r_0/8$ spare sites in every slot. Before conditioning, each spare count has law $\mathrm{Bin}(r_0,1/4)$. A Chernoff bound gives failure probability at most $We^{-r_0/32}$ per window. By Markov's inequality, the probability that more than $J_0/4$ windows fail is at most $4We^{-r_0/32}$. This tends to zero uniformly in $T$ since $b\ge64m$. Also $\sum_j u_j\le as$ implies that at most $J_0/4$ windows have $u_j>4as/J_0$. Thus for all sufficiently large $N$, with probability at least $p=(1+2\varepsilon_0)/2>2\varepsilon_0$, at least $J_0/2$ windows are good and have $u_j\le4as/J_0$.

Condition on the words and processor record, which identify all these windows and their required sites. In a good window test the required sites outside $S_t$ successively. At most $2s\le r_0/16$ tests occur at a slot, so the conditional chance of each next hit after earlier successes is at least $r_0/(16N)$. In a window with $u_j\le4as/J_0$ there are at most $8as/J_0$ tests, giving coverage probability at least
\[
z=\left(\frac{r_0}{16N}\right)^{8as/J_0}.
\]

The windows use disjoint groups of the conditionally independent sets. On the event of probability at least $p$ just identified, the conditional probability of missing every window is at most $(1-z)^{J_0/2}\le e^{-J_0z/2}$. Hence the unconditional probability of covering at least one window is at least $p(1-e^{-J_0z/2})$.

Coverage itself depends only on the sets and processor record. Summing out the Pauli labels preserves its probability when we return to the rank-one representation (\hyperlink{unused-pauli-sites}{Section~A.3}). Each covered history then has Bell overlap at most $2^{-k}\le1/2$, so
\[
p(1-e^{-J_0z/2})\le 2\varepsilon,\qquad
J_0z\le \frac{4\varepsilon}{p-2\varepsilon_0},
\]
where the second inequality uses $-\log(1-x)\le x/(1-x)$ for $x=2\varepsilon/p$. Substitution gives
\[
\log(J_0/\varepsilon)\le
 \frac{8as}{J_0}\log(16N/r_0)+\log\!\frac{4}{p-2\varepsilon_0}.
\]

Since $r_0\ge b/3$ and $as/J_0\ge k/2\ge1/2$, this proves \eqref{eq-d-1}.

For fixed $\beta$ we have $J_0\asymp_\beta T$ and $\log(eL)=O_\beta(1)$. The width bound absorbs the bounded term $\log(T/J_0)$. Thus \eqref{eq-d-1} gives
\[
s\gtrsim_{\beta,\varepsilon_0}(T/a)\big(k+\log(T/\varepsilon)\big).
\]

For $d\ge1$ we have $T/a\asymp\lceil T/d\rceil$. If $s>b/128$ then $s=\Omega_\beta(N)$. This gives the capped lower bound in \eqref{eq-2} for positive delays. At zero error the adversary can ignore every report and use \hyperlink{sec-3-1}{Sec.~3.1}.

\subsection{Immediate reports}
\hypertarget{sec-d-3}{}%
For $d=0$ we prove $s_0\gtrsim b/L^2$ in the range of \hyperlink{sec-d-2}{Sec.~D.2}. Partition the grid into rectangles of side at most $D=\lceil16L\rceil$, shortening the last intervals. At every slot guard both sides of each internal seam by depolarization, at cost at most $4N/D\le b/4$. If $b/D^2<20$, then $b/L^2<20\cdot17^2$ and $s\ge1$ by \eqref{eq-5} suffices. Otherwise suppose $s\le b/(8D^2)$.

In the first $W$ slots depolarize every rectangle in full at least once on a predetermined schedule of at most $\lfloor b/(2D^2)\rfloor$ rectangles per slot. Indeed, the number $n$ of rectangles satisfies
\[
nD^2\le(m+D)^2\le(1+17/64)^2N
 <1.8N\le W\lfloor b/(2D^2)\rfloor D^2.
\]

The last inequality uses $\lfloor b/(2D^2)\rfloor D^2\ge0.45b$. After receiving each current list also depolarize every rectangle touched by a pair on that list. This costs at most $2sD^2\le b/4$ further sites, so all three charges fit.

On a refined history let $\lambda_R$ be the last full depolarization slot of rectangle $R$ in the window. Place every extra gate and every grid gate across a seam on the input side of the cut. Place the remaining gates in $R$ on the input side through layer $\lambda_R$ and on the output side afterwards. Each extra gate touching $R$ occurs by $\lambda_R$, including a possible use in that very layer. Thus away from seam gates the only transition on a wire of $R$ is cut by the full depolarization at $\lambda_R$. At a seam gate, permanent guards cut the preceding and following segments whenever needed. All initial wires feed input-side gates. No index survives, so the overlap is at most $2^{-k}$. This proves the first line of \eqref{eq-2} at fixed $\beta$.

A finite test illustrates the timing of the rectangle sweep. On a $6\times6$ grid the clearing rule cuts every input--output tensor path in 24,576 four-layer circuits with immediate reports (\href{https://github.com/wildfew/quantum-memory-links/blob/e024a40e5c42a5453bab300ad4fe8de230b531ce/checks/check_report_cut.py}{check\_report\_cut.py}). A one-layer delay leaves a path in 768 cases. In each, the extra pair first acts in the final layer and touches the last rectangle of the sweep. The test measures connectivity alone and uses a peak budget of 32 out of 36 sites.

\subsection{Sampling cells before their first report}
\hypertarget{fresh-cells}{}\hypertarget{sec-d-4}{}%
Let $d\ge1$. Apply \hyperlink{theorem-3}{Theorem~3} to a sufficiently large square of $M$ virtual wires with allowance $M$, $k\le\rho M$, initial radius $\lfloor\tau M\rfloor$ and per-layer budget $\lfloor cM\rfloor$. Its gate locations are independent of outcomes. Reserve the first $M$ sites of a grid snake path as public sources holding the encoded block, including scratch. Split the rest into $B=\lfloor(N-M)/7\rfloor$ disjoint seven-site paths called cells. We require $M\le N/64$ and at most $B/2$ cells in all. Then $B\ge N/8$ for large $N$.

Partition the run into deterministic epochs of at most $d$ ticks. Each uses at most $M$ fresh cells. Sample all required cells as one ordered uniform injection before encoding and install the entire matching at once. Use grid edges wherever possible, with no report for a grid operation. The gate locations and hence the reports are fixed by this injection. Every cell, selected or otherwise, starts with a Bell pair on its first two sites. All remaining nonsource wires start in zero. This public encoding is the same for every injection. Later Bell preparations occupy physical layers.

\noindent\textbf{The attack path through an epoch.} Mask every wire at every slot as in \hyperlink{lemma-3}{Lemma~3}. At fixed injection the reports are deterministic. We can therefore include them in the histories indexing the attack coefficients of \eqref{eq-1}. Averaging the masks and summing all processor outcomes, including Bell results, gives the density of a refined adversary path through slot $u$ as
\[
w(\gamma_{\le u})=\operatorname{Tr}(B_u\cdots B_1\sigma B_1^\dagger\cdots B_u^\dagger)
\]
in the notation of Lemma~3. By completeness, integrating out later labels gives this same density, independent of the input. Both the density and its reference kernels depend on the injection only through reports received by slot $u$.

An epoch $[r,u]$ lasts at most $d$ ticks. All reports through slot $u$ therefore refer to layers numbered at most $u-d\le r-1$. Before $r$ only local grid operations prepare the new cells. In both schedules below, the extra pairs used before $r$ depend only on the assignments $A_{<r}$ to earlier epochs. Every completion of $A_{<r}$ thus gives the same likelihood for $\gamma_{\le u}$. If $A_r$ denotes the ordered list of fresh cells in this epoch, then for every eligible list $a$,
\[
\Pr(A_r=a\mid A_{<r},\gamma_{\le u})=\Pr(A_r=a\mid A_{<r}).
\]

The right side is uniform over injections into the unused cells. This equality covers faults during preparation. It stops at the epoch boundary because a later report can let the adversary encode the destination in its next Pauli choice.

\noindent\textbf{Sampling bound.} Each transfer or simulated layer below has a deterministic group of at most 13 fault slots, ending within its epoch. The group may include preparation slots from earlier epochs. Write $U$ for the union of the Pauli supports in the group and $X$ for the number of its epoch's cells meeting $U$. Conditional on the preceding assignments and the path through the epoch, denoted together by $\mathcal F$, the set $U$ is fixed. At least $B/2$ cells were available for the epoch and at most $|U|\le13b$ of these meet $U$. For $1\le h\le M$,
\begin{equation}
\Pr(X\ge h\mid\mathcal F)
 \le\binom Mh\left(\frac{2|U|}{B}\right)^h
 \le\left(\frac{208 e bM}{Nh}\right)^h.
\label{eq-d-2}
\end{equation}

For a specified set of $h$ draws, each required hit can only decrease the fraction of marked cells remaining. A union bound over the draws gives the first inequality. The second uses $B\ge N/8$.

Set $\theta=\min\{\tau/4,c/4,1/4\}$ and $h=\lfloor\theta M\rfloor+1$. Choose $\beta_0$ small enough that $208e\lceil\beta N\rceil/(\theta N)\le1/2$ for large $N$. Remove the conditioning in \eqref{eq-d-2} separately for each group and sum over at most $T$ groups. The probability of any $X\ge h$ is at most $T2^{-\theta M}$. The union bound allows preparation slots to belong to several groups.

\subsection{Transferring a layer in one tick}
\hypertarget{gate-transfer}{}\hypertarget{sec-d-5}{}%
For $1\le d<14$ use one epoch per tick. Transmit each wire unchanged in ticks one and two. From tick three on execute one virtual layer per tick. Use one fresh cell per gate, counting an idle wire as a one-wire identity. Its first four sites in path order are $A_1,B_1,B_2,A_2$. A one-wire gate uses only $A_1,B_1$. Join each previous output, initially a public source, to the corresponding $A_i$. The new outputs are the $B_i$. A reset needs no incoming link. Every output has at most one outgoing link and every incoming port at most one incoming link. These are distinct sites, so all links over the entire run form one matching.

For a unitary $U$ on $q\in\{1,2\}$ wires at tick $t\ge3$, prepare Bell pairs on $A_i,B_i$ by disjoint two-wire replacement channels at $t-2$. At $t-1$ apply $U$ to the adjacent outputs $B_1,B_2$ or to the single output $B_1$. At $t$ measure each previous output with $A_i$ in the Bell basis. For tick one use the public Bell pairs. For tick two prepare the pairs in tick one and omit the identity gate. For a reset discard the previous wire and reset the new output locally at $t$, omitting the preparations. Preparations for later ticks use disjoint cells. Only Bell measurements use connections between cells. No preparation is required for a tick beyond $T$.

\noindent\textbf{Transfer and correction.} Write $|\Phi\rangle$ for the normalized Bell vector. For outcome $P_i\in\{I,X,Z,XZ\}$ use the bra $\langle\Phi|(P_i\otimes I)$ and set $P=\bigotimes_i P_i$. Contraction with $(I\otimes U)|\Phi\rangle^{\otimes q}$ gives the gate teleportation map $2^{-q}UP$ \cite{bib-35}. The correction $C_P=UP^\dagger U^\dagger$ factors into single-wire unitaries. This is automatic for one wire, and the only two-wire unitaries of Theorem~3 are CNOT and SWAP, both Clifford. The single-wire correction can be non-Pauli.

After removing the current mask in the next layer, fold each pending correction into the input leg of the corresponding Bell measurement. Drop it on a discarded input or apply it in terminal recovery if storage stops. The order on an incoming wire is thus unmask, correct, then measure. These steps form one instrument determined before the layer starts. The Bell results at $t$ first enter a storage operation at $t+1$.

\noindent\textbf{Faults in a transfer.} Work in the unmasked frame on a fixed Pauli path, with previous corrections included in the input. Let $E_A$ be the accumulated Pauli on the incoming halves after preparation and before measurement. Let $E_-,E_+$ be the errors on the output halves before and after $U$ up to slot $t-1$. Missing errors are identities. Transposing $E_A$ through the Bell vectors gives the conditional map
\[
2^{-q}E_+ U E_- E_A^{\mathsf T}P .
\]

Every factor after the scalar $2^{-q}$ is unitary. The Bell outcome therefore has probability $4^{-q}$ for every input, including inputs entangled with a reference. After the slot-$t$ output fault $F$ and the pending correction, the normalized map is
\[
\big(C_P F E_+ U E_- E_A^{\mathsf T}P U^\dagger\big)U.
\]

The parenthesis is a unitary supported on the outputs of this gate. In an untouched cell it reduces to $C_P U P U^\dagger=I$. The order accounts for the slot fault $F$ occurring before the correction $C_P$.

Charge slots $\max\{1,t-2\},\ldots,t$ to the new cells. Pair replacement removes earlier faults, measured inputs are discarded, and errors on the old outputs through slot $t-1$ are already part of the input. A hit cell affects only the one or two wires assigned to it, so at most $2X$ virtual wires acquire a new error, including any faulty local resets. For each sequence of Bell outcomes the normalized virtual evolution consists of the prescribed gates and resets followed in each layer by these errors. Since every conditional Bell probability is input independent, summing these channels with their Bell probabilities gives the full virtual evolution.

If $X<h$ in every group, the two identity transfers accumulate deviations on at most $4\lfloor\theta M\rfloor\le\lfloor\tau M\rfloor$ wires. Each later layer incurs at most $2\lfloor\theta M\rfloor\le\lfloor cM\rfloor$ new errors. Expanding the output unitaries on these wires gives the error class of Theorem~3. Its recovery requires no knowledge of the path. The construction uses at most $TM$ cells and $TM$ extra links.

\subsection{Reusing a cell while its use is hidden}
\hypertarget{sec-d-6}{}%
For $d\ge14$ take consecutive epochs of length
\[
D_*=1+13\lfloor(d-1)/13\rfloor,\qquad d/2\le D_*\le d,
\]
shortening only the final epoch. Indeed $D_*\ge14$ and $d\le D_*+12<2D_*$. Thus the epoch count lies between $\lceil T/d\rceil$ and $2\lceil T/d\rceil$.

Assign one fresh cell to each of the $M$ virtual wires in each epoch. In path order the sites are $B_1,A_1$ followed by five ports for virtual neighbors. Install the neighbor links at corresponding ports as in \hyperlink{sec-5-3}{Sec.~5.3}. Join the previous output $B_1$, initially a public source, to the new $A_1$. All ports and transfer endpoints are distinct, so their union over epochs is a matching.

On the first tick $r$ of an epoch perform the one-wire identity transfers of \hyperlink{sec-d-5}{Sec.~D.5}. Use the public Bell pairs in the first epoch. For each subsequent epoch prepare its pairs locally during the preceding epoch's final tick, in parallel with operations on the old cells. Charge the preparation slot, if any, and the transfer slot to the new cells. The transfer adds errors on at most $X$ virtual outputs. Apply the pending corrections in the next physical layer or terminal recovery after unmasking. The first report that can reveal a new cell arrives after layer $r+d$. If storage continues, the next transfer occurs by that layer, before the adversary chooses its fault.

After the initial transfer, use groups of 13 ticks per virtual layer. Move each paired wire to its designated port by at most six local SWAPs, perform the gate, then undo the permutations in at most six ticks. Apply single-wire gates on unmoved wires. A reset layer performs all prescribed resets at the start of its group, with data idle. Pad with identities. In terminal recovery complete any partial group ideally. In the moving wire labels each virtual wire meets at most one partner and the permutations restore all spectator labels. Conjugating new faults through the remaining gates therefore affects at most $2X$ virtual wires, possibly together with auxiliary systems, as in \hyperlink{sec-5-3}{Sec.~5.3}. The same bound covers faults after a reset.

Charge the first transfer as an initial deviation. Each later transfer implements the identity followed by its output error. No virtual gate intervenes between the preceding layer and this transfer, so we multiply the two errors in time order and charge their combined support to that layer. This includes a transfer occupying the entire final epoch. Every nonfinal epoch contains at least one complete virtual layer, so no layer receives two such charges. For $X<h$ in every group the initial charge is at most $\lfloor\theta M\rfloor$ and the combined charge per virtual layer is at most $3\lfloor\theta M\rfloor\le\lfloor cM\rfloor$. Theorem~3 applies again. Each epoch uses $M$ cells and at most $M+5M/2$ extra pairs.

\noindent\textbf{Choice of block size.} Take the smallest admissible square $M$ above the virtual cutoff satisfying $M\ge k/\rho$ and $M\ge\theta^{-1}\log_2(T/\varepsilon)$. Then $M\asymp k+\log(T/\varepsilon)$. Both constructions use $O(M\lceil T/d\rceil)$ cells and links, since $T\le13\lceil T/d\rceil$ for $1\le d<14$. If either area condition in \hyperlink{sec-d-4}{Sec.~D.4} fails, then $M\lceil T/d\rceil=\Omega(N)$ and the exact public memory suffices.

For a common choice in Theorems 1 and 2, take $\rho_0\le\rho$ and $\beta_0\le\min\{c/4,\theta/(832e)\}$ with $\theta$ from Sec.~D.4. For fixed $\beta$ and large $N$, $b/N\le2\beta$. Thus the public memory meets its budget and the bases in \eqref{eq-d-2} and \eqref{eq-12} are at most $1/2$, since the sampling threshold in Sec.~5.3 is at least $\theta$.

When the cells fit, fix any stop $1\le v\le T$ and truncate the last epoch at $v$. Use only executed slots for its last group. Discard cells prepared for transfers beyond $v$, which have so far used only grid operations. If no virtual layer has begun, use the data decoder at virtual time zero. The same prefix argument bounds the probability of any violation up to $v$ by $v2^{-\theta M}\le\varepsilon$. For each injection and Pauli path outside this event the recovered logical channel is the identity after summing the processor outcomes. The joint weights of injections and paths are input independent. Convexity therefore gives half diamond error at most $\varepsilon$. The exact public memory supplies the cap for all delays, including $d=0$, and for zero error. This proves \eqref{eq-2}.\nobreak\hspace{.45em}$\square$

\subsection{Adversarial stopping}
\hypertarget{sec-d-7}{}%
\noindent\hypertarget{causal-stop}{}\textbf{Proposition D.1 (a stop chosen by the adversary).} The constructions proving the upper bounds of Theorems 1 and 2 allow the adversary to end storage early at the same asymptotic cost. Fix a maximum horizon $T$. After any fault slot it may apply an instrument to its own memory and announce a public classical halt bit using its record, including reports received so far. It must halt by $T$. The recovery uses the current tick and the controller's record. For every such strategy the logical channel averaged over stopping times and attack records has half diamond error at most $\varepsilon$.

\emph{Proof.} For the exact public construction use \hyperlink{sec-b-6}{Section~B.6}, since its reports are predetermined. In the private constructions absorb each decision instrument into the preceding fault. This left-multiplies the coefficients in \eqref{eq-1} by memory operators, preserving their Pauli weight bound. Include the halt bit in the outcome. At a halt the controller removes the current mask and recovers. For the probability estimate extend each stopped path through $T$ with identity faults and no further reports or decisions.

At a fixed placement, reports up to a halt are deterministic functions of the schedule. On a refined adversary path the stopped processor is trace preserving after summing its own records. The argument of \hyperlink{lemma-3}{Lemma~3} with the report prefixes of \hyperlink{fresh-cells}{Sec.~D.4} therefore gives input-independent leaf weights that depend on the placement only through reports received by the halt. At a live node, completeness preserves the prefix weight when we sum over continuations. At a halted node, identity padding does so.

For each group in the full schedule take the union of Pauli supports in its slots, counting preparation slots and using empty supports after a halt. Without reports the padded path is independent of the placement, so \eqref{eq-11} applies. With delay $d\ge1$, fix the earlier assignments and the padded path through the end $u$ of an epoch $[r,u]$. Every report used by this prefix refers to a layer at most $u-d<r$. Thus its likelihood is the same for every completion of the earlier assignments, and \eqref{eq-d-2} applies to the fresh cells. Remove this conditioning separately for each group.

The union bounds in \hyperlink{installation}{Section~5.3} and \hyperlink{fresh-cells}{Section~D.4} each count at most $T$ groups. With probability at least $1-\varepsilon$ every executed group, including a final partial group, obeys its hit bound. The recovery for that prefix then gives the identity channel by the same support estimates. The other leaves have total input-independent mass at most $\varepsilon$. Convexity proves the claim.\nobreak\hspace{.45em}$\square$

\subsection{From installation cost to lifetime}
\hypertarget{sec-d-8}{}%
\emph{Proof of Corollary~1.} Set $W=\lceil4N/b\rceil=O_\beta(1)$. Idling an encoded block for one tick suffices by \eqref{eq-10}. Theorems 1 and 2 rule out $T\ge W$ for public links or immediate reports.

For $d\ge1$ let $X=ds$ and $h(T)=k+\log(T/\varepsilon)$. At any feasible $T\ge W$, the cap in \eqref{eq-2} is inactive since $s=o(N)$. Thus $h(T)\le Bs$ and $Th(T)\le BX$ for a constant $B$. The first inequality gives $T\le e^{Bs}$. For the second bound, use $\log(e+X)\le\log T+\log(e+X/T)\le\log T+1+X/(eT)$ to obtain
\[
 T(k+\log(e+X))\le Th(T)+T+X/e\le(2B+1/e)X.
\]

If $T<W$, use $Tk\le W\gamma X$ and $T\log(e+X)=O_\beta(X)$.

For the reverse inequality, let $Y$ be the left side of \eqref{eq-3} with $a$ in place of $c$, where $0<a\le1$. If $T=\lfloor Y\rfloor\ge W$, then
\[
\lceil T/d\rceil h(T)\le h(T)+(T/d)h(T)
 \le (\gamma+a)s+\log(1/\varepsilon)
   +as\frac{k+\log(X/\varepsilon)}{k+\log(e+X)} .
\]

The fraction is uniformly bounded. Choose $\gamma,a$ small enough in that order for Theorem~2 to use at most $s$ pairs for large $s$. Then $T_d\ge Y/2$. If $Y<W$, one tick gives $T_d\ge Y/W$. Since $4\le W\le W_\beta:=\lceil4/\beta\rceil$, both cases give $T_d\ge Y/W_\beta$. Take $c\le a/W_\beta$ in \eqref{eq-3}, using $e^{cs}\le e^{as}/W_\beta$ for large $s$.

Without reports, \hyperref[table-3]{Table~\ref*{table-3}} bounds $h(T)$ by $O(s)$ for all three private architectures at $T\ge W$. Conversely, at $T=\lfloor e^{as}\rfloor$ a single matching suffices since $h(T)\le(\gamma+a)s+\log(1/\varepsilon)$, shrinking both constants if needed. The converse tests only the final tick. The constructions in \hyperlink{installation}{Sec.~5.3} and \hyperlink{reports}{Sec.~6} protect each fixed prefix. The adversary may even decide when to halt, with the guarantee averaged over its stopping record (\hyperlink{causal-stop}{Proposition~D.1}).\nobreak\hspace{.45em}$\square$

\section{Cuts, installation and transfer}
\hypertarget{sec-e}{}%
Unless otherwise stated, let $N=m^2$, $128m\le b\le\beta_0N$, $L=N/b$, $T\ge128L$, $1\le k\le\rho_0N$ and $0<\varepsilon\le\varepsilon_0<1/2$. We may decrease the positive absolute constants $\rho_0,\beta_0$. Logarithms without a subscript are natural. Put $k_0=\min\{k,b\}$, $R=\log(T/(L\varepsilon))$, $A_{\rm batch}=\max\{1,(k+R)/L\}$ and
\[
H=\max\left\{1,\frac{k}{L},
 \frac{R}{\log(e+L\min\{1,R/k_0\})}\right\}.
\]

Secs. E.1--E.5 prove the following bounds for private switching and a secretly installed matching.
\begin{equation}
\begin{aligned}
 s_{\mathrm{pr}}&\gtrsim
 \max\left\{\min\{b/L^2,A_{\rm batch}\},
 \min\{b,\max\{1,k/L,R/(L\log(eL))\}\}\right\},\\
 s_{\mathrm{sec}}&\asymp\min\{b,H\}.
\end{aligned}
\label{eq-e-1}
\end{equation}

The comparison constants can depend on $\varepsilon_0$. \hyperlink{bounded-disclosure}{Sec.~E.6} treats a disclosure. \hyperlink{source-cut}{Secs.~E.7--E.8} give the additional bounds for a restricted public encoder. \hyperlink{feedback}{Sec.~E.9} bounds the gain from feedback, and \hyperlink{private-bits}{Sec.~E.10} counts private random bits. \hyperlink{sec-f}{Appendix~F} supplies the routes for large groups.

\subsection{Converting cuts to reliability bounds}
\hypertarget{sec-e-1}{}%
By \hyperlink{lemma-1}{Lemma~1}, a cut with $u$ surviving binary indices bounds the Bell overlap on a refined branch by $\min\{1,2^{u-k}\}$ times its trace. We first extract the width bound and then count opportunities for a cut with $u<k$.

In particular a sweep of $\lceil4L\rceil$ slots, advancing the grid prefix by $\lceil N/\lceil4L\rceil\rceil$ or fewer wires per slot and guarding its old inner boundary, fits within $b$. Its first layer has no crossing. Each private extra gate in a subsequent layer leaves at most two binary indices. Thus the fidelity requirement forces
\begin{equation}
k\le 2s(\lceil4L\rceil-1)\le8sL.
\label{eq-e-2}
\end{equation}

In particular $s\ge1$. This argument applies to all three private architectures. With public lists, or with a public fixed matching, both segments of every crossing can be guarded whenever $2s$ additional faults fit. This gives a lower bound of order $b$ in the present range.

In each disjoint window of $W\le64L$ ticks, draw a fresh attack schedule independently of the controller. A success event must certify a cut with $u<k$ and be determined by the sampled sets and the controller's record through that window. Examples include the cell inclusions of Lemma~E.1 and endpoint containment in \hyperlink{sec-e-3}{Sec.~E.3}. If the conditional probability of success given the past is at least $d$, iterated expectation bounds the probability of missing all $J_W=\lfloor T/W\rfloor$ windows by $(1-d)^{J_W}$. We may fix a single installation throughout when the bound is uniform in that installation.

At fixed sets the Pauli and rank-one representations of the depolarizations give the same distribution of controller records, hence the same success probability. The rank bound on successful histories gives $\overline F_{\mathrm{e}}\le(1+e^{-J_W d})/2$. The Pauli representation expresses this average as a mixture of predetermined admissible attacks. Since $J_W\gtrsim T/L$, we obtain
\begin{equation}
J_W d\le-\log(1-2\varepsilon)\le\frac{2\varepsilon}{1-2\varepsilon_0},
 \qquad R\le \log(1/d)+O_{\varepsilon_0}(1).
\label{eq-e-3}
\end{equation}

\subsection{Adaptive private gates at low density}
\hypertarget{sparse}{}\hypertarget{sec-e-2}{}%
\noindent\hypertarget{lemma-e-1}{}\textbf{Lemma E.1.} If $1\le s\le 2^{-20} b/L^2$, a window of at most $64L$ ticks admits a predetermined random attack within budget with conditional probability at least $\exp(-C sL)$ of a cut with no surviving quantum index. This holds for any adaptive private choice of the gates and any incoming state.

\noindent\textbf{Proof.} Partition both coordinate axes into consecutive intervals of length $D=\lceil32L\rceil$, shortening the last interval if necessary. There are $n=\lceil m/D\rceil^2$ rectangular cells. Since $m\ge64L$, we have $D\le m$ and $n\le4N/D^2$. Permanently depolarize both sides of every internal grid seam at each slot of the window. Their union has size at most $4N/D\le b/8$. Each slot can additionally depolarize all the wires in
\[
a=\left\lfloor\frac{b}{2D^2}\right\rfloor
\]
cells. Our assumption implies $a\ge b/(4D^2)\ge 12s$ and $n/a\le16L$.

Use stages $i=0,\ldots,r$ of lengths $h_i=\lceil16L/2^i\rceil$, with $r=\lceil\log_2(16L)\rceil$. Their sum is at most $64L$ and $h_r=1$. In each stage independently choose a uniformly random subset of $v_i=\min(n,a h_i)$ cells. Depolarize each chosen cell in one slot of that stage, assigning at most $a$ cells per slot in a fixed order. Stage zero covers all cells.

Call a cell touched in a stage if it contains either endpoint of an extra gate used in that stage. For every $i>0$ require that the stage-$i$ subset include every cell touched in stage $i-1$. For $i=r$ also require inclusion of every cell touched in stage $r$ itself.

Expose each subset only when it is first needed in the probability calculation. For $0<i<r$ the required cells are determined by the preceding history, before the stage-$i$ subset has any physical effect. In stage $r$ first expose the gates and all pre-fault outcomes of its single layer. Its subset is still independent of everything exposed since the schedule is hidden and the fault slot has yet to occur. Thus even the cells touched in the last layer may be included in the requirement. In either case the total number of required cells is $u_i\le 2s(h_{i-1}+h_i)\le6s h_i$. If $v_i<n$, then $u_i\le v_i/2$ and the conditional inclusion probability is at least
\[
\prod_{j=0}^{u_i-1}\frac{v_i-j}{n-j}
 \ge \left(\frac{v_i}{2n}\right)^{u_i}
 \ge 2^{-(i+1)6s h_i}.
\]

The same lower bound holds when the subset is the entire partition. Since $h_i\le32L/2^i$ for $i\le r$, multiplication gives $\exp(-O(sL))$.

On a successful history each cell has been depolarized in full at or after the last extra gate touching it. Choose one such slot $t_C$ per cell $C$, using any complete depolarization if it was never touched. Assign every gate internal to $C$ through layer $t_C$ to the input side, and all its subsequent internal gates to the output side. Assign every extra gate and every ordinary gate between different cells to the input side. All extra gates agree with the time assignments of both operands. A cross-cell ordinary gate has both operands on a seam, so any mismatched incoming or outgoing segment is depolarized. At the first slot the incoming state is already on the input side. Internal time transitions are severed by the complete depolarization at $t_C$. With the terminal identities on the output side, no quantum index remains.\nobreak\hspace{.45em}$\square$

Under the lemma's assumption, \eqref{eq-e-3} gives $R\lesssim sL$ and \eqref{eq-e-2} gives $k\le8sL$, hence $s\gtrsim A_{\rm batch}$. Outside that range $s>2^{-20}b/L^2$. This gives the first minimum in \eqref{eq-e-1}. The second lower bound in \eqref{eq-e-1} is Eq. \eqref{eq-7}.

\subsection{Sweeping a private matching}
\hypertarget{installed-cut}{}\hypertarget{sec-e-3}{}%
Condition on the private installation. The attack below is uniform over all fixed graphs with at most $2s$ endpoints and at most $s$ gates per layer, provided the graph is independent of the attack schedule.

A uniform guard set of $\lfloor b/2\rfloor$ sites held throughout the sweep in \eqref{eq-e-2} would catch all endpoints with probability at least $(4L)^{-2s}$ for $s\le b/16$. This gives $R\lesssim s\log(eL)$ by \eqref{eq-e-3}. For a wide input we can increase the probability by sweeping the endpoint region last and allowing up to $k_0-1$ indices to survive.

\smallskip
\noindent\hypertarget{lemma-e-2}{}\textbf{Lemma E.2.} Suppose $1\le s\le b/4096$ and \eqref{eq-e-2} holds at the full logical width $k$. Define
\[
q=\min\left\{\lfloor L\rfloor,\ 1+\left\lfloor\frac{k_0-1}{1024s}\right\rfloor\right\}.
\]

In a window of at most $64L$ slots a random attack gives a cut with fewer than $k_0$ surviving indices with probability at least $(q/(1024L))^{2s}$, uniformly in the installed matching.

\noindent\textbf{Proof.} We have $2s(q-1)<k_0$ and $sq\le s+k_0/1024\le5b/4096$. Since $k_0\le k\le8sL$, both entries of the minimum are $\gtrsim 1+k_0/s$ and $q\asymp 1+k_0/s$. Tile the grid by cells of side $q$, shortening the final intervals as in Lemma~E.1. Choose a uniform subset of $u=\lfloor b/(64q)\rfloor$ among $n=\lceil m/q\rceil^2$ cells and denote its union by $U$. We have $u\ge b/(128q)$, $4s\le u\le n$ and $n\le4N/q^2$. The endpoints occupy at most $2s$ cells. Their joint containment probability is at least $(u/(2n))^{2s}\ge(q/(1024L))^{2s}$.

Order the sites of the complement of $U$ first in grid column order, then those of $U$ in grid column order. At either part of the order, edges within the part contribute at most $m$ sites to the inner boundary of a prefix, by restriction of the full grid order. Edges between the parts contribute at most $4qu\le b/16$ sites. Advance through the first part in $\lceil4L\rceil$ slots by balanced increments and through the second part in $q$ slots, also by balanced increments. Since $|U|\le uq^2\le bq/64$, the maximum increment in either part is at most $\lceil b/4\rceil$. Depolarize the new sites and the old ordinary inner boundary. This fits within $b$.

On containment no installed edge crosses the old prefix before the second part or in its first layer. Only the remaining $q-1$ layers can have crossings. Their total contribution is at most $2s(q-1)<k_0\le k$ binary indices as in \eqref{eq-e-2}.\nobreak\hspace{.45em}$\square$

In particular, under the lemma's hypotheses,
\begin{equation}
R\lesssim s\log\left(e+\frac{L}{1+k_0/s}\right).
\label{eq-e-4}
\end{equation}

\subsection{A secret matching with one independently selected path per group}
\hypertarget{installed-construction}{}\hypertarget{sec-e-4}{}%
\noindent\hypertarget{lemma-e-3}{}\textbf{Lemma E.3.} Take a sufficiently large square $N$, integers $1\le b\le N$, $k,T\ge1$ and $L=N/b$. There are absolute constants $x_0,C_1\ge1$ and $\eta,c_1>0$ with the following property. For $x\ge x_0$ set $w=1+k/x$. If $xw\le\eta N$ and $w\le\eta L$, a common public encoder and a single secret matching of at most $C_1x$ pairs achieve half diamond error at most
\begin{equation}
C_1(1+T/w)\exp[-c_1 x\log(L/w)].
\label{eq-e-5}
\end{equation}

\noindent\textbf{Grouping the correction circuit.} From \hyperlink{theorem-3}{Theorem~3} we use the \hyperlink{sec-b-5}{quotient construction} and the \hyperlink{sec-b-6}{deviation argument}. The last part of Appendix~B.6 lets us choose the number of paths and the code length separately. In particular, the virtual block need not be square. Write $G_i$ for the congruence groups there. Their orders grow by a fixed factor, and the fibers of $G_h\to G_i$ for $h\ge i$ have equal size. Choose $i$ least with $B=|G_i|\ge x$ and $h\ge i$ least with $D_0^2|G_h|\ge 4k$, where $D_0^2$ is the fixed number of data positions per group element. Put
\[
Z=C_{\mathrm{slot}}|G_h|/B,\qquad M=B Z.
\]

Then $B\asymp x$, $Z\asymp w$ and $M\asymp x+k$. All hidden constants are absolute even when $i=h$. Increasing $x_0$ ensures the inner block and deviation radius are above their finite cutoffs. The block stores $k$ qubits since its rate on the data positions is at least $1/4$. The group graph has fixed maximum degree $\Delta$, and we take $C_{\mathrm{slot}}\ge\Delta+1$ to allow the later addition of one transfer port. All virtual gates are within a group or along this graph. The $Z$ slots of a group fit on one path of $Z$ physical sites. Assign a distinct port on it to each incident edge. The paired ports give a matching of at most $\Delta B/2$ edges. The path routing in Appendix C implements each of a constant number $g$ of virtual unitary layers in $O(Z)$ ticks, restoring every position after a virtual layer. Pad by idles if necessary to give a period of length $\ell\asymp Z$, including the scratch reset. Use the same abstract sequence of ports, permutations and ticks for every installation, even when a specified port pair happens to be adjacent on the grid. Thus all interval boundaries are fixed independently of the selected paths.

\noindent\textbf{Placement and input.} Cut a grid snake path into $B$ pools of $a=\lfloor N/M\rfloor$ disjoint candidate paths each of length $Z$, leaving any unused sites idle. Decrease $\eta$ so that $M\le N/2$, whence $aM\ge N/2$. Independently for each group choose one uniform candidate. Install its port edges to the chosen paths of its neighbors before the run. The number of possible installations is unrestricted. Only the indicated edges are present in one device.

Use the public repetition isometry of \hyperlink{cat}{Sec.~8.1} for each data position of the inner block, with one copy on each of its $a$ candidate paths. Initialize scratch and padding to zero. Measure the unselected copies in the first tick and defer the parity correction to the next layer or terminal recovery. By \hyperlink{cat}{private loading} and the \hyperlink{paths}{fresh Pauli frames}, we may fix a Pauli path and analyze every period under the same original installation law.

\noindent\textbf{A bound on errors contributed by one path.} For an aligned period, also allowing a final prefix, let $f_j$ count all fault occurrences on the selected path of group $j$ in that interval, with multiplicity in time. In the loading tick count its faults separately in the same way. A constant $K$ suffices so that, for each interval, the combined new error propagated to the end of the period, or pulled back under the inverse prefix at interruption, has support at most
\begin{equation}
K\sum_{j=1}^B \min(f_j,Z).
\label{eq-e-6}
\end{equation}

To see the first bound for a single group, one occurrence reaches at most $2^g$ wires under any forward suffix or backward prefix of the unitary circuit, by the routing property. Union over its $f_j$ occurrences gives at most $2^g f_j$ wires. To see the second bound, divide each virtual layer into its bounded number of edge-color stages and local stages. During an edge-color stage all routing and gates stay within disjoint pairs of neighboring paths. A token can travel arbitrarily far \emph{along} a path, but its group can change only to the paired neighbor in that stage. Thus every support propagated from group $j$, at any time and in either direction, stays within a ball of constant radius in the bounded-degree group graph. This ball contains at most a constant times $Z$ sites. Taking the better bound for each group and then the union proves \eqref{eq-e-6}, including the post-reset slot. For the initial loading tick the bound follows directly from the number of selected wires. Unselected paths never participate in the memory after loading.

Apply \hyperlink{sec-b-6}{Sec.~B.6} to the product of propagated errors, expanding in Paulis on its support. The data length $n=D_0^2|G_h|$ is proportional to $M$. Choose the radius $t=\lfloor\tau' M\rfloor$ there and take $K\delta\le\tau'/8$. If $\sum_j\min(f_j,Z)\le\delta M$ in every interval, loading starts within radius $t$. A full period returns to radius at most $t/4+K\delta M\le t$, and inversion of an interrupted prefix gives radius at most $t+K\delta M\le2t$. The same decoder therefore recovers exactly in both cases.

\noindent\textbf{Concentration over the installation.} For each fixed interval define $X_j=\min(f_j,Z)/Z$. Conditional on the fixed Pauli path these variables are independent in $j$, lie in $[0,1]$, and satisfy
\[
\mu=\sum_j \mathbb E X_j
 \le \frac{b\ell}{aZ}
 \le C B\frac{w}{L}.
\]

Indeed the sum of the untruncated counts over \emph{all} candidates is at most $b\ell$, and each candidate in its pool has probability $1/a$. This estimate includes the one-tick loading interval. For $u>0$, convexity on $[0,1]$ gives $\mathbb E e^{u\sum X_j}\le\exp((e^u-1)\mu)$. When $0<\mu<\delta B$, choosing $e^u=\delta B/\mu$ yields
\[
\Pr\left[\sum_j X_j>\delta B\right]
 \le\left(\frac{e\mu}{\delta B}\right)^{\delta B}
 \le\exp[-c_1 x\log(L/w)].
\]

The last step uses $w\le\eta L$ for a sufficiently small fixed $\eta$. For $\mu=0$ the failure probability is zero. There are at most $1+\lceil T/\ell\rceil$ intervals including loading. A union bound and convexity of half diamond distance give \eqref{eq-e-5} for arbitrary coherent attacks in the model.\nobreak\hspace{.45em}$\square$

\subsection{Elimination of the design parameters}
\hypertarget{inverse}{}\hypertarget{sec-e-5}{}%
Let $a(x)=1+k_0/x$ and $w(x)=1+k/x$. \hyperlink{lemma-f-1}{Lemma~F.1} strengthens \eqref{eq-e-5} to
\[
C_1(1+T/w(x))\exp[-c_1x\log(L/a(x))].
\]

The assumptions remain $x\ge x_0$, $x+k\le\eta N$ and $w(x)\le\eta L$, with possibly different absolute constants. When $k\le b$ the entire estimate follows already from Lemma~E.3.

\noindent\textbf{Inverting the exponent.} The following calculation will also be used for a source region. For $D\ge1$ and $r>0$ define
\[
y=D\min\{1,r/k_0\},\qquad d_*=\log(e+y),\qquad
 h(D,r)=\max\{1,k/D,r/d_*\}.
\]

If $r\lesssim s\log(e+D/a(s))$, then $s\gtrsim r/d_*$. Indeed this is immediate when $s\ge r$. Otherwise $D/a(s)\le y$. Conversely if $x\ge K h(D,r)$, $K\ge1$ and $D/w(x)\ge e$, then
\[
\frac{D}{a(x)}\ge \frac12\min\{D,Dx/k_0\}\ge\frac{y}{2d_*},
 \qquad x\log(D/a(x))\gtrsim K r.
\]

For large $y$, $\log(y/(2\log(e+y)))\sim\log y$. For bounded $y$ use $\log(D/a(x))\ge1$. The constants are uniform in $K$.

\noindent\textbf{Applying the calculation.} For $s\le b/4096$, use \eqref{eq-e-4} with $D=L$, $r=R$, and combine it with \eqref{eq-e-2} at the full logical width. This gives $s\gtrsim H$. For $s>b/4096$ the bound $s\gtrsim\min\{b,H\}$ holds directly. Together with \eqref{eq-7} and Lemma~E.1, this proves both lower bounds in (E.1).

For achievability choose $x=K H$ with $K$ a sufficiently large absolute constant. If $x\ge b$ the \hyperlink{theorem-3}{exact public construction} costs $O(b)=O(\min\{b,H\})$. Otherwise $x+k\le(\beta_0+\rho_0)N$ and $w(x)\le1+L/K$. Choose $K$ large and $\rho_0,\beta_0$ small so that Lemma~F.1 applies with $L/w(x)\ge e$. The prefactor costs only
\[
\log\frac{C_1(1+T/w(x))}{\varepsilon}
 \le R+\log(L/w(x))+\log(2C_1).
\]

Indeed $T/w(x)\ge1$. The exponent pays for $R$ by the preceding calculation. It also pays for $\log(L/w(x))$ since $x\ge K$ and $a(x)\le w(x)$. Assigning half the exponent to each bound and increasing $K$ absorbs the fixed prefactor. This proves \eqref{eq-e-1}. The actual period and space constraint depend on the full width $k$. Only the exponent uses the truncated width $k_0$.

\subsection{A bounded disclosure about the installation}
\hypertarget{bounded-disclosure}{}\hypertarget{sec-e-6}{}%
Once the installation law is public, the adversary chooses any function of the matching with at most $2^\ell$ values, for an integer $\ell\ge0$. It learns the value before storage. For each function and attack we average over the original draw. The case $\ell=0$ recovers full secrecy.

\noindent\hypertarget{leakage}{}\textbf{Corollary E.4 (one disclosure before storage).} Under Theorem~1 with $\varepsilon>0$, the minimum number of secretly installed links becomes
\[
\Theta_{\beta,\varepsilon_0}\!\left(
 \min\{N,k+\log(T/\varepsilon)+\ell\}\right).
\]

Under Theorem~6 replace $R$ by $R+\ell\log 2$ in $H$ and keep the cap $b$. The comparison constants are independent of $\ell$.

For one qubit at fixed fault fraction and polynomial duration and inverse tolerance, a disclosure of $O(\log N)$ bits preserves the logarithmic upper bound. \hyperlink{theorem-5}{Theorem~5} quantifies the additional randomness needed in the draw. Reports of successive uses have a different cost (\hyperlink{reports}{Section~6}).

\noindent\textbf{Upper bounds in both regimes.} Design the memory for error $\varepsilon 2^{-\ell}$. For a possible message $z$, run its entire causal attack strategy on the original distribution of installations. The probability of a bad interval is at most $\varepsilon 2^{-\ell}$ by \eqref{eq-12} or the construction of \hyperlink{sec-e-5}{Sec.~E.5} using \hyperlink{lemma-f-1}{Lemma~F.1}. The public exact construction gives zero. Restricting to draws that produce $z$ keeps the masks independent and can only decrease this probability mass. Sum over $z$. The total bad mass is at most $\varepsilon$ and all remaining paths give the identity channel.

\noindent\textbf{A common attack.} Prepare a table of $2^\ell$ independent schedules, each consisting of $J_W=\lfloor T/W\rfloor$ independent sweeps. Suppose each sweep covers a fixed installation with probability at least $d$ and coverage certifies a cut with fewer than $k$ indices on every history. Given the matching, disclose the first row with a covering window, defaulting to row one. Coverage depends only on the table and matching, so each fixed table defines a legal message and attack. Averaging over tables gives miss probability at most $\exp(-2^\ell J_W d)$. The argument of \eqref{eq-e-3} gives $2^\ell J_W d\le2\varepsilon/(1-2\varepsilon_0)$.

\noindent\textbf{Fixed fault fraction.} For $s\le b/128$ take $W=\lceil4N/b\rceil$. In addition to the grid sweep, guard a uniform set of $\lfloor b/2\rfloor$ sites throughout each window. All installed endpoints lie in this set with probability at least $d=(b/(4N))^{2s}$. Thus $\log(T/\varepsilon)+\ell=O_{\beta,\varepsilon_0}(1+s)$. The width bound still holds for a constant message, and $s>b/128$ already gives the linear cap.

\noindent\textbf{Variable fault budget.} Let $s_{\mathrm{sec}}^{(\ell)}$ be the minimum size of the matching. Put
\[
R_\ell=R+\ell\log 2,\qquad
 H_\ell=\max\left\{1,\frac{k}{L},
 \frac{R_\ell}{\log(e+L\min\{1,R_\ell/k_0\})}\right\}.
\]

Then
\begin{equation}
s_{\mathrm{sec}}^{(\ell)}\asymp\min\{b,H_\ell\}.
\label{eq-e-7}
\end{equation}

The exact-storage cost remains of order $b$ for all disclosures.

For the converse a constant message gives \eqref{eq-e-2}. For $s\le b/4096$, use the table above with the attack of Lemma~E.2, $W=\lceil4L\rceil+q$ and $d=(q/(1024L))^{2s}$. The bound on $2^\ell J_W d$ and $q\asymp 1+k_0/s$ imply
\[
R_\ell\lesssim s\log\left(e+\frac{L}{1+k_0/s}\right).
\]

The inversion in \hyperlink{sec-e-5}{Sec.~E.5} with $k_0$ inside the logarithm, together with \eqref{eq-e-2} at the original $k$, gives \eqref{eq-e-7}.\nobreak\hspace{.45em}$\square$

\subsection{Transfer from a prescribed input region}
\hypertarget{source-cut}{}\hypertarget{sec-e-7}{}%
\noindent\hypertarget{first-slot}{}\textbf{Proof of \hyperlink{escape}{Proposition~2}.} Depolarize $U^+$ after the first layer. On a refined history, gates meeting $U$ have at most $r$ outputs outside $U^+$. Each such output requires an extra pair and a different site in $U$. The untouched exterior inputs supply product vectors, so no other output can carry a quantum index from the input. Lemma~1 proves the first claim. In a known matching all possible distant mates together occupy at most $F$ sites and can be erased as well.

For \eqref{eq-18}, also depolarize a fresh uniform set of $b-|U^+|$ sites outside $U^+$. Fix the pre-fault record. If $h\le r$ outputs can escape, erasing any designated $\max\{0,h-k+1\}$ of them leaves fewer than $k$ indices. Each conditional inclusion probability is at least $(b-5F-F)/N\ge1/(4L)$. The sample is independent of the record. The corresponding branches have fidelity at most $1/2$. Average and use the Pauli mixture as in Lemma~1.\nobreak\hspace{.45em}$\square$

\noindent\textbf{Small sources.} Let $D_*=k+\log(1/\varepsilon)/\log(eL)$. In the positive-error regime of Theorem~6, suppose $\log T\le C'\log(L/\varepsilon)$ for fixed $C'$. For $C_*D_*\le F\le b/8$, all three private costs are $\Theta(D_*)$ for every such set $U$. Here $C_*$ must be sufficiently large depending on $C'$. The following argument uses $M=O_{C'}(D_*)$ source sites.

\noindent\hypertarget{small-source}{}By \hyperlink{escape}{Proposition~2}, $s\ge k$ and $s\ge k-1+\log(1/(2\varepsilon))/\log(4L)$. Together these imply $s=\Omega(D_*)$.

For direct relocation, decrease $\beta_0$ so that the base in \eqref{eq-12} is at most $(eL)^{-1/2}$. Take the next admissible square $M$ above $\max\{k/\rho,2\log(T/\varepsilon)/(\theta\log(eL))\}$. The duration assumption gives $M=O_{C'}(D_*)$. Choose $C_*$ so that $M\le F/4\le N/32$. Take any $M$ sites in $U$ as sources. Deleting these sites from a grid snake leaves at most $M+1$ paths. Cutting the paths into six-site cells loses at most $5(M+1)$ sites. Equalizing the $M$ pools then discards fewer than $M$ cells, so the number of retained cells is $MD\ge (N-12M-5)/6\ge N/16$ for large $N$. This verifies the sampling hypothesis of \eqref{eq-12} for arbitrary source geometry. The same construction gives $\Theta(k)$ for $C_* k\le F\le b/8$ whenever $R\le k\log(eL)$, since $\log(T/\varepsilon)=R+\log L$.

\noindent\hypertarget{switch-source}{}\textbf{Switching in Theorem~7.} Assume $R\le k$, $P_U\le b/16$ and $C_*k\le F\le N$ as in \hyperlink{theorem-7}{Theorem~7}. The constant $C_*$ here is absolute.

In \eqref{eq-19} take $t_0=\lceil F/(b-m-P_U)\rceil\le T$. Then $t_0=O(\lambda)$, so $k\ge1$ forces $s\gtrsim\max\{1,k/\lambda\}$. For the construction take an admissible square $M\asymp k$ large enough for the rate and the error estimates below. This is possible since $E\le R\le k$. Increase $C_*$ so that $M\le F/32$. If $F<Kb$ for a sufficiently large fixed $K$, \hyperlink{small-source}{direct relocation} from any $M$ source sites costs $O(k)$, of the required order because $\lambda\le K$. Otherwise reserve $\min(F,\lfloor N/3\rfloor)$ sites of $U$ for source pools and the rest of the grid for target pools. Within each family form $M$ equal pools, discarding fewer than $M$ sites. The families use at least $F/8$ and $N/4$ sites respectively.

Choose a site uniformly and independently in each pool of both families. Load only the sources by the public repetition isometry and first-layer measurements of \hyperlink{sec-8-1}{Sec.~8.1}. Swap the $M$ survivors to the selected targets in $Q=\lfloor\eta F/b\rfloor$ further ticks using at most $\lceil M/Q\rceil$ pairs per tick in a predetermined batch order. Choose $\eta$ small, then $K$ large enough that $Q\ge2$ and $Q+1\le T$. On a fixed Pauli path the union of the faults in these ticks, including loading, has size at most $(Q+1)b\le2\eta F$. Count distinct selected sites hit in each family, including targets hit before transfer. Each site belongs to just one source--target pair, so repeated hits there affect at most one virtual wire. If fewer than $h=\lfloor\theta M/2\rfloor+1$ sites of each family are hit, the block arrives with at most $2(h-1)\le\theta M$ deviations. Both families occupy at least $F/8$ sites. Applying \eqref{eq-11} separately to them bounds the failure probability by $2(32e\eta/\theta)^h$.

Use the schedule of \hyperlink{batch-proof}{Appendix~G} on the targets, with a smaller constant in the length of a simulated layer because the pools occupy at least $N/4$. Its peak is $O(1+M/L)$ and its error bound is $O((T/L)\exp(-\Omega(M)))$ by \eqref{eq-17}. Both estimates are on the same placement-independent Pauli path. Sum them without conditioning on a successful transfer. Taking $\eta$ small and the constant in $M\asymp k$ large gives half diamond error at most $\varepsilon$. Including the one-tick option for bounded $F/b$, the peak is $O(1+M/\lambda)$. All extra pairs can be chosen before the run, so this construction also gives the upper bound for $s_{\mathrm{pre}}(U)$.\nobreak\hspace{.45em}$\square$

\noindent\textbf{The source bound for a fixed installation.} Write $H_U=h(\lambda,E)$ as in \hyperlink{sec-e-5}{Sec.~E.5}. Taking $t_0=\lceil F/(b-m-P_U)\rceil$ in Eq. \eqref{eq-19} gives $s\ge1$ and $k\le6\lambda s$. To obtain the precision term we reverse the sweep of Lemma~E.2 and visit the source endpoints first. Under the hypotheses of \hyperlink{theorem-7}{Theorem~7} we claim
\begin{equation}
s\gtrsim \min\{b,H_U\}.
\label{eq-e-8}
\end{equation}

If $s\ge k_0/16384$ this follows from $\min\{b,H_U\}\le k_0$. Otherwise set
\[
q=\left\lfloor\frac{k_0}{4096s}\right\rfloor.
\]

Thus $q\ge4$, $q\asymp 1+k_0/s$, $sq\le b/4096$, $2sq<k$, and $q\le6\lambda/4096$. In particular $\lambda=F/b>1$.

\noindent\textbf{A partition with two bounds.} We need pieces of area $O(q^2)$ whose edges to the rest of $U$ number only $O(q)$ each. Intersect a partition of the infinite grid into $q\times q$ squares with $U$, discarding empty intersections. Average over the $q^2$ integer offsets. Each internal edge of $U$ crosses squares with probability $1/q$, so some offset cuts at most $2F/q$ such edges. Fix this offset. For each intersection $V$ assign weight
\[
|V|/q^2+e(V,U\setminus V)/q,
\]
where $e$ counts undirected grid edges. Each weight is at most $5$, since all the edges charged to an intersection leave its square. The total is at most $5F/q^2$. In any fixed order collect intersections until their weight first reaches one, then begin a new piece. Retain any final remainder. There are $n\le 1+5F/q^2\le6F/q^2$ pieces since $q\le F/b$ and $q\le b$. Each has area at most $6q^2$ and at most $6q$ edges to other pieces. The entire source boundary $P_U$ will be paid for separately. Connectivity of a piece is immaterial.

\noindent\textbf{Covering the endpoints.} Sample $u=\min\{n,\lfloor b/(128q)\rfloor\}$ pieces uniformly without replacement and let $V$ be their union. When $u<n$ we have $u\ge b/(256q)\ge16s$. Any fixed matching has at most $2s$ endpoints in $U$. Thus the probability that $V$ contains them all is at least
\begin{equation}
\left(\frac{q}{3072\lambda}\right)^{2s}.
\label{eq-e-9}
\end{equation}

For $u<n$ this follows by bounding each inclusion factor below by $u/(2n)$, and for $u=n$ containment is certain. The schedule uses no knowledge of the matching.

Start at $I_0=U^c$. Sweep $V$ in $q$ balanced increments and then $U\setminus V$ in $\lceil4\lambda\rceil$ balanced increments, each part in column order. The old inner boundary has at most $m+P_U+6qu$ sites. Within the part being swept the restriction of the ordinary order contributes at most $m$. All remaining boundary edges go across $U$ or between selected and unselected pieces. Since $6qu\le3b/64$ and $|V|\le 3bq/64$, the boundary and an increment of at most $\lceil b/4\rceil$ fit within $b$. The sweep finishes by tick $T$.

On containment, all endpoints belong to $I_q$. No later installed edge crosses the cut. The product exterior permits the first-layer assignment of \hyperlink{sec-9-1}{Sec.~9.1}. Even counting two indices per extra crossing throughout the first $q$ layers leaves at most $2sq<k$ indices. Thus \eqref{eq-e-9} times $1/2$ is a lower bound on the infidelity of the random attack. This use of a single initial window gives
\[
E\le\log 2+2s\log(3072\lambda/q)
 \lesssim s\log(e+\lambda/a(s)).
\]

\hyperlink{sec-e-5}{Sec.~E.5} and the source width bound now prove \eqref{eq-e-8}. The unrestricted converse gives the other requirement, $\min\{b,H\}$. Taking the larger of the two requirements yields the lower bound in \eqref{eq-20}.\nobreak\hspace{.45em}$\square$

\subsection{Transferring the input over a fixed matching}
\hypertarget{source-construction}{}\hypertarget{sec-e-8}{}%
For the matching upper bound put $H_*=\max\{H,H_U\}$. We show that $O(\min\{b,H_*\})$ installed pairs suffice. A transfer from a source group to its target uses a single edge between spare ports. All subsequent correction uses only the edges between target groups.

\noindent\textbf{Bounded $F/b$.} Choose a sufficiently large absolute constant $\Lambda$. When $F/b\le\Lambda$, we have $k/\Lambda\le H_*\le k$ and $k\le b$ by choosing $C_*\ge\Lambda$. Use the \hyperlink{small-source}{direct relocation above}, which takes $M=O(k)$ input positions since $R\le k$. It works for arbitrary choices of those positions. This costs $O(\min\{b,H_*\})$.

\noindent\textbf{The cap for larger sources.} For $F/b>\Lambda$ we first construct an exact memory using only $U$ and $O(b)$ public pairs. This is needed because a code occupying the full grid at time zero need not fit the source. In the notation of \hyperlink{sec-b}{Appendix~B}, choose $h$ maximal with $C_{\mathrm{slot}}|G_h|\le F/4$, and $i$ least with $B=|G_i|\ge K_0 b$ for a sufficiently large fixed $K_0$. Successive orders have constant ratio $q_{\mathrm{fld}}^3$, with $q_{\mathrm{fld}}$ the field size. Taking $\Lambda$ large gives $i\le h$. Then $B\asymp K_0 b$, $Z=C_{\mathrm{slot}}|G_h|/B$, and $M=BZ\asymp F$. The block has rate bounded below relative to $F$, so $k$ fits by the choice of $C_*$.

Restrict a snake path to $U$ and cut each of the at most $1+P_U$ surviving runs into paths of $Z$ sites. Fewer than $(1+P_U)Z$ sites are lost, leaving at least $M$ sites in complete paths. The routing of \hyperlink{sec-e-4}{Sec.~E.4} uses $O(B)$ fixed links and takes at most $C Z$ ticks per period. The sum of the fault allowances per period is at most $CbZ\le CM/K_0$. Choose $K_0$ large enough for the aligned period bound of \hyperlink{sec-b-6}{Sec.~B.6} at block size $M$. The propagation and contraction estimates use $n/M=D_0^2/C_{\mathrm{slot}}$, a fixed positive ratio. Unused exterior wires never interact with the block, so faults there can be included in the auxiliary system. This proves the cap with the source restriction intact.

\noindent\textbf{Design below the cap.} Choose $x=K H_*$ for a sufficiently large constant $K$. If $x\ge b$ the exact construction just given costs $O(\min\{b,H_*\})$. Otherwise use $B\asymp x$, $Z\asymp w(x)$ and $M=BZ$ from \hyperlink{sec-e-4}{Sec.~E.4} with one additional port per target group. We can ensure
\[
x+k\le (1/\Lambda+1/C_*)F,\qquad
 w(x)\le 1+\lambda/K,\qquad
 M\le\eta' F,\qquad Z\le\eta'\lambda
\]
for any fixed sufficiently small $\eta'>0$ by taking the constants large enough. Here we use $H_U\ge k/\lambda$. The constants implicit in the group sizes were fixed before this choice. We next verify the geometric hypotheses of \hyperlink{lemma-f-2}{Lemma~F.2}.

\noindent\textbf{Placing both sets of groups.} Split the array into two rectangles along the middle column boundary. Take as source rectangle the half containing at least $F/2$ sites of $U$. Its dimensions are at least $m/3$. Within this rectangle a snake path restricted to $U$ has at most $1+P_U$ runs. In the other half reserve a target square of side $\lfloor m/3\rfloor$. Thus the available target area is a constant fraction of $N$, regardless of $F$.

Let $p$ be the fixed tile parameter of Appendix F. Choose even integers $D,D'$ with $D^2\asymp F/B$, $(D')^2\asymp N/B$ and $D\le D'$. For example use the largest even integers at most $\alpha\sqrt{F/B}$ and $\alpha\sqrt{N/B}$ respectively, with a fixed small $\alpha>0$. They are sufficiently large since $B\le M\le\eta' F$. Choose $\alpha$ so that $B$ squares of side $pD'$ fit in the target square. Whenever $Z\le D$ on the source side, take candidate paths of length $Z$ from the runs in $U$ instead. Their total length before equalizing the pools is at least $F/2-(1+P_U)Z\ge F/3$. They give $B$ pools of $\Omega(F/(BZ))$ paths. For $Z\le D'$ the target square similarly supplies $B$ pools of $\Omega(N/(BZ))$ paths. Only one layout is used on each side.

When $Z>D$ we need $B$ disjoint squares of side $h=pD$ in the source rectangle, each with at least three quarters of its sites in $U$. These squares may contain holes in $U$. Cover each axis of the rectangle by consecutive length-$h$ intervals and, if needed, a final interval ending at the last site and overlapping its predecessor. The resulting squares have multiplicity at most four and split into four classes of disjoint squares. Call a square sparse if it contains fewer than $3h^2/4$ sites of $U$. In such a square with $v$ occupied sites, route each ordered occupied-to-unoccupied pair first along a row and then along a column. There are at least $vh^2/4$ paths, and an edge lies on at most $h^3$ of them. Every path crosses a boundary edge of $U$ inside that square. Thus $v\le4h$ times the number of these edges. Summed over sparse squares the loss is at most $16hP_U\le F/4$, since $h<pZ\le p\eta' F/b$. The other squares cover at least $F/4$ occupied sites. One disjoint class contains at least $F/(16h^2)\ge B$ such squares for the chosen small $\alpha$. Only their sites in $U$ may participate in the initial encoding.

\noindent\textbf{Accuracy on the full run.} The loading and transfer in Lemma~F.2 take $O(w(x))$ ticks. Choose the constants so the transfer finishes before $T$ since $w(x)\le\eta L$ for sufficiently small $\eta$. It uses at most $B$ additional installed edges. The target matching has $O(B)$ edges and the spare ports keep the union a matching. On any fixed Pauli path, the probability of excessive incoming deviation or a bad correction interval is at most
\begin{equation}
C_2\exp[-c_2x\log(\lambda/a(x))]
 + C_2(1+T/w(x))\exp[-c_2x\log(L/a(x))].
\label{eq-e-10}
\end{equation}

The second term follows from the interval estimates of Lemma~F.1 on the target square, with constant losses in the available area. Replacing $L$ by a fixed fraction of $L$ only changes the exponent by a constant factor because $w(x)/L$ is sufficiently small. In the mixed case $D<Z\le D'$ the target uses the path construction. Its exponent suffices by the short-group calculation in \hyperlink{sec-f-1}{Sec.~F.1}. Both estimates use the same target layout under its original law, so a union bound applies directly.

Apply \hyperlink{sec-e-5}{Sec.~E.5} with $(D,r)=(\lambda,E)$ and $(L,R)$, respectively. The first term is at most $\varepsilon/2$ by the choice of $K$ and $E\ge\log 2$. The second is at most $\varepsilon/2$ by the same prefactor calculation as for \eqref{eq-e-1}. On the complement the incoming deviation fits the initial radius of the target code and the common terminal decoder succeeds, including for a final partial correction period. The distribution of the Pauli path is independent of the entire placement by \hyperlink{lemma-3}{Lemma~3}. Thus \eqref{eq-e-10} bounds half diamond distance for each admissible attack. This proves \eqref{eq-20}.\nobreak\hspace{.45em}$\square$

\noindent\hypertarget{source-precision}{}\textbf{Installation at higher precision.} For a secret matching the source law extends beyond $R\le k$. Under Theorem~6 let $P_U\le b/16$ and $F\ge C_*(k+\min\{b,H\})$ for a sufficiently large absolute constant. Then for every positive error in that theorem,
\begin{equation}
s_{\mathrm{sec}}(U)\asymp
 \min\{b,\max\{H,\min\{k,H_U\}\}\}.
\label{eq-e-11}
\end{equation}

A single transfer can export the entire block before the first fault provided the source has room for the extra redundancy.

For example, take integer $t\to\infty$, $N=t^{10}$, $b=t^8$, $k=1$, $T=N$, $\varepsilon=\exp(-t^2)$ and a source square of side $t^4$. Then $F=b$, $P_U\le4t^4$, $L=t^2$ and $R=t^2+8\log t$. Here $H_U=\Theta(t^2)$, but $H=\Theta(t^2/\log t)$. Here $R>k$ and the truncation in \eqref{eq-e-11} reduces the source term to one, extending \eqref{eq-20}. The unrestricted converse requires order $t^2/\log t$ links, and direct relocation of a block of that order suffices by \eqref{eq-12}, whose base is $O(t^{-2})$.

\emph{Proof of \eqref{eq-e-11}.} Assume $P_U\le b/16$ and $F\ge C_*(k+\min\{b,H\})$. Write
\[
D_{\mathrm{src}}=\min\{b,\max\{H,\min\{k,H_U\}\}\}.
\]

The unrestricted converse supplies $\min\{b,H\}$. For the other term repeat \hyperlink{sec-e-7}{Sec.~E.7}. If $s\ge k_0/16384$ this already pays for $\min\{b,k,H_U\}$ up to a constant. For smaller $s$ the argument from the choice of $q$ through \eqref{eq-e-9} and the inversion uses no comparison between $E$ and $k$. Thus $s\gtrsim D_{\mathrm{src}}$.

If $D_{\mathrm{src}}=b$, then $H\ge b$ or $k\ge b$. Hence $F/b\ge C_*>\Lambda$, so the exact construction inside $U$ applies. Otherwise $H<b$. We distinguish two cases.

\begin{itemize}
\item If $F/b\le\Lambda$ or $H_U\ge k$, then $k+H=O_\Lambda(D_{\mathrm{src}})$. Indeed in the first case $k\le\Lambda b/C_*<b$ and $\min\{k,H_U\}\ge k/\Lambda$. In the second case $D_{\mathrm{src}}\ge k$. Use \eqref{eq-12} with the next admissible square $M$ above $\max\{k/\rho,2(R+\log L)/(\theta\log(eL))\}$. Its size is $O(k+H)$ since $H\ge R/\log(e+L)$. By increasing $C_*$ we have $M\le F/32$, so the \hyperlink{small-source}{small-source construction} permits any $M$ source positions in $U$. This gives the required order.
\item If $F/b>\Lambda$ and $H_U<k$, take $x=K\max\{H,H_U\}=K D_{\mathrm{src}}$. For $x\ge b$ use the exact construction at cost $O(D_{\mathrm{src}})$. Otherwise $x+k\le(K+1)F/C_*$, so all the placement estimates in \hyperlink{sec-e-8}{Sec.~E.8} hold for large enough $C_*$. The two exponent estimates in \eqref{eq-e-10} apply separately to $E$ and $R$ without a width restriction on either. This completes the proof.\nobreak\hspace{.45em}$\square$
\end{itemize}

\subsection{How many gates can a controller locate in advance?}
\hypertarget{feedback}{}\hypertarget{sec-e-9}{}%
We bound the precision attainable when a controller can predict where most gates will occur. It suffices to predict tiles, leaving the sites, times and partners open. Perfect prediction yields the converse to \hyperlink{lemma-g-1}{Lemma~G.1}.

Take the stages $h_i$ of \hyperlink{sec-e-2}{Sec.~E.2} and put $W=\sum_i h_i\le64L$. Consider the first $\lfloor T/W\rfloor$ disjoint windows of that length. Given a protocol of peak $s\ge1$, tile the array by squares of side
\[
q=\max\left\{1,\left\lfloor\frac{b}{2^{24}sL}\right\rfloor\right\},
\]
shortening the final intervals. A predictor at a window start may use the processor's past record and its independent private tape, including coins to be used later. It names at most $2sW$ tiles. Count a miss for an extra gate if either endpoint is outside these tiles. Suppose a rule guarantees at most $aW$ misses \textbf{in each window on every continuation}, with $0\le a\le s$. An almost-sure bound under every allowed attack suffices. The empty prediction gives $a=s$. For a schedule chosen in advance, listing every tile containing a reserved endpoint gives $a=0$. This last condition also permits changes of partner and time within the predicted tiles. The attacker receives no prediction.

\noindent\hypertarget{proposition-e-5}{}\textbf{Proposition E.5 (feedback).} For $1\le s\le b/128$, every protocol with such a predictor that achieves $F_{\mathrm{e}}\ge1-\varepsilon$ against every admissible attack satisfies
\begin{equation}
R\ \lesssim\ sL\log(e+L\sqrt{s/b})+aL\log(eL).
\label{eq-e-12}
\end{equation}

\emph{Proof.} For $s\le 2^{-20} b/L^2$, \hyperlink{sec-e-2}{Sec.~E.2} gives $R\lesssim sL$. For $s\ge 2^{-24} b/L$, the inequality $L\sqrt{s/b}\ge2^{-12}\sqrt L$ makes the first logarithm at least a constant times $\log(eL)$. For $s\le b/128$, \eqref{eq-6} and the fidelity estimate in \hyperlink{sec-a-3}{Sec.~A.3} give $R\lesssim sL\log(eL)$ before the cap in \eqref{eq-7} is taken, as required. In the remaining range $q\asymp b/(sL)$ and $1\le q\le L/16$. In particular $sq^2\le 2^{-48}b^2/(sL^2)\le 2^{-28}b$. The attacker uses three independent sources of randomness in the window. All can be sampled in advance. For analysis condition on the past and the prediction, which are independent of these fresh choices.

\noindent\textbf{Isolating a random set of tiles.} Of $n_0=\lceil m/q\rceil^2\le4N/q^2$ tiles choose $n=\min\{4sW,n_0\}$ uniformly without replacement. The probability that they include the entire prediction is at least
\[
\exp[-C sL\log(e+L\sqrt{s/b})].
\]

Indeed for $n<n_0$ the prediction names at most $n/2$ tiles. Each required inclusion has conditional probability at least $n/(2n_0)\gtrsim sLq^2/N\gtrsim b/(sL^2)$ since $W\ge16L$. There are at most $2sW$ factors, and $\log(e+sL^2/b)\le2\log(e+L\sqrt{s/b})$.

At every slot depolarize both sides of the grid seams around the selected tiles, including their mutual seams. These use at most $8qn\le 32qsW\le b/64$ sites. Sweep the complement in $W$ balanced increments in restricted column order. Its increment costs at most $\lceil N/W\rceil$, and its own old boundary at most $m$ further sites. We have room for both of the following attacks in parallel.

\noindent\textbf{Cutting selected tiles.} Devote at most $b/4$ sites per slot to the stages of Lemma~E.1 within the selected tiles. The capacity is $v=\lfloor b/(4q^2)\rfloor\ge b/(8q^2)\ge12s$. Also $n/v\le32sW q^2/b\le16L$. Use independent samples of size $\min\{n,vh_i\}$ in the respective stages. For this step count only extra gates with both endpoints in selected tiles. Require the coverage conditions of \hyperlink{sec-e-2}{Sec.~E.2} for those gates. They guarantee a full depolarization of each selected tile at or after its last such contact. Sequential exposure as in Lemma~E.1 gives probability at least $\exp(-C sL)$, even if the controller observes the effects of earlier faults. In particular the last layer's gates are exposed before its one-slot sample.

\noindent\textbf{Guarding deviations.} At each slot also depolarize an independent uniform set of $v_0=\lfloor b/4\rfloor$ sites in the whole array. Call a gate external if it is an extra gate with at least one endpoint outside the selected tiles. On inclusion of the prediction there are at most $aW$ such gates, regardless of the subsequent response to the attack. Require both endpoints of each external gate in the random guard sets at its own slot and the preceding slot, omitting the incoming requirement in the first layer of the window. There are at most $4s$ required sites per slot and at most $4aW$ in total.

The order of exposure matters. After drawing the tiles, expose the Pauli words of the extra guards, leaving the identity sites hidden as in \hyperlink{unused-pauli-sites}{Section~A.3}. With probability at least $1/2$ all $W$ slots have at least $v_0/8$ spare sites, since the failure probability is at most $W e^{-v_0/32}$. For any such words the stage samples remain fresh. We may therefore apply the stage estimate with the words fixed.

Next fix the stage samples and the processor record through the window. This determines the required guard sites. The words alone determined the physical effect of the guards, so by \hyperlink{unused-pauli-sites}{Section~A.3} the remaining sites are still independent uniform samples outside the respective nonidentity supports. There are at most $4s\le v_0/16$ requests per slot in the intermediate range, including requests from the next layer. After ignoring sites already covered by a nonidentity, each inclusion has conditional probability at least $v_0/(16N)$. Thus the conditional probability of all required inclusions is at least
\[
\left(\frac{v_0}{16N}\right)^{4aW}.
\]

When $a=0$ and the prediction is included there are no external gates. One may omit the extra guards and the spare-site test. In general, having lower-bounded the probability, discard the Pauli labels and require only prediction inclusion, stage coverage and guard coverage. These events depend on sampled sets and processor history alone, so their joint probability transfers to the rank-one representation.

On success assign all extra gates to the input side. At an external gate both adjacent segments of each operand are cut, with the incoming segment unnecessary at the window start. The other extra gates precede or coincide with both tiles' cuts. Apply the time assignments of \hyperlink{sec-e-2}{Sec.~E.2} within selected tiles and the ordinary sweep on their complement. Assign all grid gates between these regions or between selected tiles to the input side, using the permanent seam guards. No quantum index survives.

The product of the three probability bounds, including the factor $1/2$, holds conditionally at the start of each window. Apply \eqref{eq-e-3} with this product. The resulting inequality is \eqref{eq-e-12}.\nobreak\hspace{.45em}$\square$

\noindent\hypertarget{corollary-e-6}{}\textbf{Corollary E.6.} Among protocols whose pair locations are drawn before storage, the optimal private peak has order
\begin{equation}
\min\left\{b,\max\left\{1,\frac{k}{L},
 \frac{R}{L\log(e+L\sqrt{R/N})}\right\}\right\}.
\label{eq-e-13}
\end{equation}

Indeed \hyperlink{lemma-g-1}{Lemma~G.1} samples the location schedule in advance. For the converse take $a=0$. If $s\ge R/L$ the precision term is immediate. Otherwise $L\sqrt{s/b}\le L\sqrt{R/N}$ and \eqref{eq-e-12} suffices, together with \eqref{eq-e-2} and the cap for large $s$. The same converse allows all pair choices to adapt within the predicted tiles.

\subsection{A finite supply of private bits}
\hypertarget{private-bits}{}\hypertarget{sec-e-10}{}%
\noindent\textbf{Installation randomness.} Under the hypotheses of \hyperlink{leakage}{Corollary~E.4}, suppose $1\le s\le b/128$. Let $p_1,p_2,\ldots$ be the probabilities of distinct matchings in decreasing order, followed by zeros. Set
\[
G=2^\ell\left\lfloor\frac{T}{\lceil4L\rceil}\right\rfloor
          \left\lfloor\frac{b}{4s}\right\rfloor.
\]

Then $\sum_{i=1}^G p_i\le2\varepsilon$. Assign these matchings to message rows and sweep windows, with at most $\lfloor b/(4s)\rfloor$ in each window. Depolarize the union of their endpoints in every slot of that window, in addition to the ordinary sweep. This costs at most $b/2$ extra sites. The disclosure supplies the row for each assigned matching and an arbitrary row otherwise. Every assigned installation loses all quantum indices on its window, with fidelity at most $1/2$. The guarantee against this attack proves the inequality, including at $\ell=0$.

Consequently the support size is at least $G/(2\varepsilon)$ because the mean of the first $G$ probabilities dominates the overall mean. The Shannon entropy in bits is at least $(1-2\varepsilon)\log_2(G/(2\varepsilon))$, since each remaining probability is at most $2\varepsilon/G$. This argument concerns the hardware draw alone. It allows nonuniform sampling.

\noindent\textbf{Upper bound on all private coins.} For the private constructions of \hyperlink{paths}{Section~5}, \hyperlink{variable}{Section~8} and \hyperlink{ports}{Section~9}, including the \hyperlink{adaptive}{adaptive controller}, a worst-case supply of $O(T b\log(eL))$ independent fair bits suffices. This count includes masks, placements, tests, schedules and any choices needed to finish an interrupted layer in ideal recovery. It concerns the constructions in the experiment without a stream of address reports.

The exact masks of \hyperlink{mask-cost}{Sec.~5.1} already fit the stated supply. For the other private choices first consider the ideal law. Independent choices of cells, paths, positions or rows have total log-cardinality $O(N)$ since the pools are disjoint within a family and $\log_2 d\le d$ for each pool size $d$. Translations cost at most $O(N)$ bits of log-cardinality for each virtual layer, by summing the areas of the allocated squares. They can be reused wherever the analysis already uses one fixed installation. Lemma~G.1 uses $O(1+T/L)$ virtual layers. Its $qv$ numbered places per layer can be filled with the jobs and distinct dummy jobs. After forgetting the order within each start tick, the resulting full schedules are uniform because each has $(v!)^q$ preimages. There are at most $q^{qv}$ schedules, with $q=O(L)$ and $qv\le M+q=O(N)$. Therefore the log-cardinality of the joint uniform law before discarding any dummy information is $O((1+T/L)N\log(eL))=O(Tb\log(eL))$.

\noindent\textbf{Test coins in the adaptive construction.} On a fixed Pauli path each prospective preparation round of \hyperlink{adaptive}{Appendix~H} has at most $t=Cb$ elementary edges with a defective copy, counting the attempts for already served jobs as well. The fixed preparation schedule determines this set independently of the coins. Each defective edge requires a Pauli occurrence in one of a constant number of ticks. Perfect edges pass deterministically.

It therefore suffices to generate $t$-wise independent test choices over the $d=O(N)$ edge and network indices in one round. Use separate matrices over $\mathbb F_2$ for the copy and $\mathbb F_3$ for the basis. For $p=2,3$ take a matrix with $d$ columns and
\[
r_p=\left\lceil\log_p\left(\sum_{j=0}^{\min\{d,t\}}(p-1)^j\binom dj\right)\right\rceil
\]
rows. The random matrix argument of \hyperlink{sec-a-4}{Sec.~A.4} gives a fixed choice with every set of at most $t$ columns independent. Indeed each nonzero vector supported on at most $t$ positions lies in the kernel with probability $p^{-r_p}$. Multiply a fresh uniform row vector by that matrix. Both seeds together have log-cardinality $O(b\log(eL))$. For each path the full vector of prospective test flags has exactly its previous joint law. Test choices on perfect edges may change the physical endpoints within a tile. The bounds in Secs.~H.4--H.6 charge entire defective lines and enlarged tiles, independently of those choices. In particular the bad events used in that proof depend on the test coins only through the flags. All internal Bell outcomes are corrected as before.

The \hyperlink{deferred-feedback}{parallel protocol} draws prospective columns and interval starts independently of the test seeds. The next tick uses only the proposals and flags to qualify pending jobs. Thus in the ideal seed law the flags retain the independence used to bound defective lines, and the proposals retain their product law conditional on all flags.

The remaining adaptive choices fit as well. In \eqref{eq-h-1} there are $M=O(xL)=O(b)$ squares and $D=O(L)$. Each round costs at most $M$ bits of log-cardinality to choose a subset of qualifying pending jobs and $O(M\log(eL))$ for the prospective destinations. Home choices cost $O(N)$ once. Hence on every branch the sum of the base-two logarithms of the numbers of available choices is $O(Tb\log(eL))$, since $T\ge L$.

\noindent\textbf{From uniform choices to a bounded number of fair bits.} Keep the exact masks independent. For all other choices take an integer upper bound $B=O(Tb\log(eL))$ on the sum of the base-two logarithms above. Starting with $[0,1)$, divide the current interval into equal half-open subintervals for each successive uniform choice and follow the one containing a single initial point. Use a uniform point on the $2^B$-point dyadic grid in $[0,1)$.

Fix a Pauli path. The flags are deterministic given the test seeds, and no other measurement outcomes enter the choices governing the bad events. Hence each leaf of this decision tree has interval length $p\ge2^{-B}$, its probability under exact uniform sampling. Its dyadic probability is at most $p+2^{-B}\le2p$. Summing over the bad leaves costs the same factor two. The initial point is private and independent of the masks, so Lemma~3 applies to this causal rule. In the disclosure argument the comparison applies separately to each nonnegative summand.

Designing for half the target error absorbs the factor two. In the source constructions one may increase the fixed constants in \eqref{eq-12}, the transfer and storage estimates in \hyperlink{switch-source}{Sec.~E.7}, or \eqref{eq-e-10}, using $E+\log 2\le2E$ and $R+\log 2\le2R$. The hypotheses of Theorem~7 are checked at the original value of $R$.

\section{Routing a secret matching for wide inputs}
\hypertarget{sec-f}{}%
In the \hyperlink{installed-construction}{path construction} one address determines all $Z$ positions in a group. For $k>b$ the reliability exponent improves if we divide the group among independently chosen rows and serve one row at a time through a fixed port. A fault during service may affect either group at the port. A fault during a wait affects only the labels in the waiting row. These different support bounds lead to two concentration estimates.

\subsection{The bound and the two length scales}
\hypertarget{routing-lemma}{}\hypertarget{sec-f-1}{}%
\noindent\hypertarget{lemma-f-1}{}\textbf{Lemma F.1 (one fixed matching).} Under the storage model of \hyperlink{model}{Section~2}, take a sufficiently large square $N$, integers $1\le b\le N$, $k,T\ge1$, and put $L=N/b$. There are absolute constants $x_0\ge1$, $\eta,c_1>0$ and $C_1\ge1$ with the following property. Let $x\ge x_0$, $w=1+k/x$, $xw\le\eta N$ and $w\le\eta L$. A public encoding independent of the draw and one secret matching of at most $C_1x$ pairs give half diamond error at most
\begin{equation}
C_1(1+T/w)\exp\left[-c_1 x\log\frac{L}{1+\min\{k,b\}/x}\right].
\label{eq-f-1}
\end{equation}

The bound also holds for the probability of a bad interval on each fixed Pauli path of \hyperlink{lemma-3}{Lemma~3}. The design parameters and the boundaries of the intervals are public. Each interval after the loading tick has length $\asymp w$, except possibly the last.

\emph{Proof.} Use exactly the quotient groups of \hyperlink{installed-construction}{Sec.~E.4}. There are $B\asymp x$ groups of $Z\asymp w$ slots each and $M=BZ$ total slots. We take $C_{\mathrm{slot}}$ there at least $\Delta+1$, where $\Delta$ bounds the degree of the simple group graph. This leaves room for one additional port per group in \hyperlink{source-transfer}{Sec.~F.5}. A constant number of virtual layers suffices per correction period. In each layer a group operates locally and interacts with at most one neighbor per edge color. There are a bounded number of colors. The code length is proportional to $M$.

Fix an even integer $p$ large enough for the constant amount of local routing space in \hyperlink{sec-f-2}{Sec.~F.2}. Choose an even $D$ with
\[
D^2\asymp N/B
\]
so that $B$ disjoint squares of side $pD$ fit on the grid. For instance take the largest even integer at most $m/(p\lceil\sqrt B\rceil)$. Decreasing $\eta$ makes $D$ sufficiently large and $Z/D^2$ sufficiently small because $BZ=O(xw)$. The physical period must accommodate all $k$ inputs. In the reliability exponent we seek the shorter scale
\[
a_*=1+\min\{k,b\}/x=\min\{w,1+b/x\}.
\]

If $Z\le D$, use \hyperlink{lemma-e-3}{Lemma~E.3}. Indeed $w\lesssim D$ and $D^2\asymp Lb/x$, so
\[
\frac{L}{1+b/x}\lesssim (L/D)^2\lesssim (L/w)^2.
\]

Since $L/a_*=\max\{L/w,L/(1+b/x)\}$ and $L/w\ge1/\eta$, we obtain $\log(L/w)\gtrsim\log(L/a_*)$. This proves \eqref{eq-f-1} for short groups.

Suppose henceforth that $Z>D$. Then $D/L<Z/L\le C\eta$ and
\begin{equation}
\log(L/a_*)\lesssim \log(L/D).
\label{eq-f-2}
\end{equation}

Indeed $L/w\lesssim L/D$ and $L/(1+b/x)\lesssim(L/D)^2$. The target exponent is therefore $B\log(L/D)$. An arbitrary rearrangement takes $O(D)$ ticks, while a queue of $O(Z/D)$ batches needs $O(Z)$ ticks at the same port.

\subsection{Physical layout and a public input}
\hypertarget{folded-grid}{}\hypertarget{sec-f-2}{}%
Each group has a square of side $pD$. We describe its routes in coordinates $(u,v)\in(\mathbb Z/D\mathbb Z)^2$ with neighboring coordinates joined cyclically. Each coordinate has a constant number of separate slots, including a storage slot, a buffer for shifts and a port slot for each incident edge, with a spare for transfer. A slot type used at every coordinate will be called a lane. All slots are ordinary qubits of the square.

\noindent\textbf{Realizing the cyclic coordinates.} Write $D=2d$. Fold a cyclic coordinate in the order $0,1,\ldots,d-1,d-1,\ldots,1,0$, retaining the choice of half as a binary label. Consecutive cyclic values then have equal or adjacent folded coordinates. Folding both axes leaves four labels per location of a $d\times d$ square. Give each location a $2p\times2p$ tile with distinct sites for all four labels and all lanes. Choose the constant $p$ large enough for all required lanes. Assign the remaining sites to spare lanes so that the $p^2$ lanes partition the square. Only the designated lanes are active.

A disjoint layer within or between neighboring cyclic coordinates costs a constant number of physical ticks. In a tile or the union of two neighboring tiles, move an operand by nearest-neighbor SWAPs, perform the prescribed operation and reverse the approach. Each tile is used by only a bounded number of such operations, so a greedy coloring of overlapping tile sets serializes them in a constant number of rounds. Installed pairs act directly between designated sites in different groups. Give each cyclic layer the same constant number of physical ticks independently of the draw, reserving separate substeps for installed pairs. Include a fault slot for every tick. Within each square the short rearrangements depend only on its own layout and the public timetable. During service through a port the detailed permutation may depend on both layouts. We therefore charge the entire active row and port column throughout a public batch interval (\hyperlink{sec-f-3}{Sec.~F.3}).

For counting, replace a physical Pauli occurrence by the list of cyclic coordinates in tiles within two tile steps of its tile in the same group. The affected label starts the cyclic layer in this list. Indeed, its assigned gate can move it by one tile and a later approach can displace it temporarily by one more. Every approach is reversed before its tiles are reused. Installed pairs have separate ticks, and their output sites are counted in their respective groups. This enlargement is independent of the routing choices and creates at most $Cbh$ entries in $h$ ticks, counting multiplicity.

\noindent\textbf{Home positions.} Set $h_0=D/2$ and $r=\lceil Z/h_0\rceil$. Split the $Z$ virtual slots into $r$ batches, filling the first $r-1$ to size $h_0$ and putting the remainder in the last batch, so $r\asymp Z/D$. There is room for $r\le D/4$. Divide the rows into $r$ disjoint pools of size at least $\lfloor D/r\rfloor$. Independently choose a uniform row in each pool, independently across groups as well. Put a batch at fixed distinct storage positions in its row. Their columns may depend on the row, according to a public table. Unused positions hold no virtual slot.

Encode every data position by the public repetition isometry on its candidate positions, one per row of its pool. These candidate sets are pairwise disjoint. The loading tick of \hyperlink{cat}{Sec.~8.1} measures unchosen copies in the $X$ basis, masks the device before the first fault and defers the parity correction to the next layer. Scratch starts at zero. The input requires no knowledge of which rows will be used. Only the $Z$ virtual slots per group have to be followed through the routing. Call their labels marked. Unmarked labels interact with marked ones only through routing SWAPs, which preserve their separate identities. Throughout the proof we work in the unmasked coordinates of Lemma~3.

\noindent\textbf{Fixed ports and shifts.} Independently for each group draw a uniform cyclic translation $\xi=(\xi_1,\xi_2)$, independent of all row choices. Place all its ports at coordinate $\xi$, in distinct lanes. Join paired ports according to the group graph. This is a matching with at most $\Delta B/2$ edges. Its positions never change.

The translated storage positions are obtained from the home positions by moving the entire storage lane by $\xi$. To shift one step, swap each storage slot with the buffer at its successor, then swap the two lanes at each coordinate. The marked labels advance one step. Perform the two coordinates successively in $O(D)$ ticks, padding with idles. At any intermediate step, conditional on $\xi$, a specified coordinate contains a marked label with probability at most $Cr/D$. Indeed the mark must have come from one particular row, up to a bounded number of possibilities, and each row has selection probability at most $Cr/D$. The inverse shift has the same property when it starts from the translated home positions. We keep all shifts and their inverses within the charged periods.

\subsection{A charged correction period}
\hypertarget{port-schedule}{}\hypertarget{sec-f-3}{}%
Reset the virtual scratch at home, and shift to the translated positions. Use the following schedules for each virtual layer. In the shifted part of the period all routes are first specified in the original cyclic coordinates with the port at $(0,0)$, then translated by $\xi$. The path choices internal to a group in these coordinates are independent of $\xi$.

\begin{enumerate}
\item \textbf{Short rearrangements.} For local gates permute the storage lane to place operands of disjoint gates at neighboring pairs, apply the gates and undo the permutation. For a given edge color, order the cross-group gates by their public virtual labels on each participating edge and split them into successive batches of at most $h_0$ gates. Their number is at most $r$ per edge. Within each participating group permute the operands of these gates to corresponding rows and columns in batch order, filling the remaining home positions with the other marked labels. The marked positions in the last row suffice since there are at most $Z$ gates on that edge. Each group completes the assignment to a full permutation with a fixed local tie rule depending on neither the other groups nor the translations. The row, column, row schedule of \hyperlink{sec-c-1}{Sec.~C.1} takes $O(D)$ ticks. The same bound applies to undoing it after all batches of that color. For every internal layer of a short permutation, conditional on the row choices, all $Z$ marked positions have undergone the same uniform translation. Thus a prescribed coordinate has probability at most $CZ/D^2$ of containing a mark. This argument counts labels during a permutation even when they leave every selected row.
\item \textbf{Service through the port.} The active row of batch interval $i$ is the $i$th selected row of its group. Reserve this row and the port column for that entire interval, even when service finishes early. Serve the batches in order, in parallel on the disjoint edges of a color. For each batch use a chain from the port along column zero in its port lane to the selected row. Step to the storage lane at that row and continue along the entire row. The chain has between $D+1$ and $2D$ slots. All other selected rows can wait at their storage positions, since only the port lane is used to traverse them. The two chains on an edge form one path of length at most $4D$ sites. Permute along that path to place the designated operands in adjacent pairs, execute the prescribed gates and reverse the permutation. \hyperlink{sec-c-1}{Sec.~C.1} gives a time bound of $O(D)$ for the batch, including all exchanges across the port. Other marked labels on that row are restored as well. Use $r$ equally long batch intervals, padding unused times by idles.
\end{enumerate}

After all layers, shift back to the original home positions. A bounded number of short rearrangements and color stages gives period length $O(D+rD)=O(Z)$. Pad to a fixed length $\asymp Z$ with the marks at home. Every routing tick contributes to the fault count.

Charge the whole active row and port column throughout the public batch interval. Conditional on the row choices, a given coordinate lies in this union with probability at most $2/D$ by uniform translation. This charge depends only on the local layout even though the instant when a particular label passes the port can depend on both layouts.

\subsection{Error support and probability}
\hypertarget{routing-tail}{}\hypertarget{sec-f-4}{}%
Fix the Pauli path of \hyperlink{lemma-3}{Lemma~3}. All enlarged fault lists in \hyperlink{sec-f-2}{Sec.~F.2} are now fixed. Follow each marked tensor factor through the physical SWAPs, including those inside tiles. Product Paulis on unmarked labels disappear when those labels are traced out.

For a period or final prefix let $A_j$ count the following charges in group $j$.

\begin{itemize}
\item In the short parts count enlarged occurrences intersecting marked positions at the start of the corresponding cyclic layer. These parts include the two shifts, all short rearrangements and their inverses, and the local gate layers.
\item During port service count enlarged occurrences on the translated active row or port column. Count the whole indicated set, independently of the detailed route on the neighboring chain.
\end{itemize}

For the waiting count $W_{ji}$ charge all enlarged occurrences on the selected row of batch $i$ in group $j$ throughout every long stage, even during that row's own service. Use the translated row while shifted and the original row for home idles and reset. Treat loading as a separate interval with only home row counts. This deliberate overlap with $A_j$ makes the times in $W_{ji}$ independent of the row choices.

\noindent\textbf{Deterministic support bound.} The new error after a complete period, or after undoing the unitary prefix at interruption, has support on at most
\begin{equation}
K\left(\sum_{j=1}^{B}\min\{A_j,Z\}
       +\sum_{j=1}^{B}\sum_{i=1}^{r}\min\{W_{ji},D\}\right)
\label{eq-f-3}
\end{equation}
marked factors, for an absolute constant $K$. To check this, propagate each single occurrence under the remaining ideal gates, or backwards through the preceding ones. It reaches at most $2^g$ virtual factors when there are $g$ virtual layers. Each marked label participates in at most one nonrouting gate in each such layer. The assertion holds through a partial permutation and through a partial tile implementation. All errors charged to one group can affect only labels of groups at bounded graph distance, since each color stage is confined to disjoint neighboring pairs. At a completed boundary or after inversion there are at most $O(Z)$ marked factors in that neighborhood. This proves the first truncation.

For the second truncation, in any one color stage the waiting marks of a row belong to a fixed set of at most $D$ labels. They are stationary except during that row's own service, which is already charged in $A_j$. One can split their wait into the pieces before and after service. During each piece the labels undergo no virtual gate, and the set of all their forward images, or all their inverse images, has size at most $2^g D$. Physical SWAPs used to compile nearby operations only transport those labels. There are a bounded number of color stages and home intervals. This proves the second truncation even if faults repeatedly hit the same row. Taking the union of supports proves \eqref{eq-f-3}. The loading interval satisfies the same bound directly.

Apply the deviation argument of \hyperlink{installed-construction}{Sec.~E.4} with $t=\lfloor\tau' M\rfloor$ and $K\delta M\le t/4$. When the sum in parentheses in \eqref{eq-f-3} is at most $\delta M$ in every interval, loading starts within radius $t$ and a period maps $v\le t$ to at most $v/4+K\delta M$. At interruption invert the prefix on \textbf{all} physical sites, restoring temporarily displaced labels before discarding unused sites. The resulting radius is at most $v+K\delta M\le2t$. The decoder of \hyperlink{sec-b-6}{Sec.~B.6} is exact throughout.

\noindent\textbf{Active charges.} Each $\min\{A_j,Z\}/Z$ is a function of group $j$'s layout alone, so these variables are independent. The short parts have $O(bD)$ enlarged list entries, each charged with probability at most $Cr/D$. Port service has $O(bZ)$ entries, each charged with probability at most $2/D$. Summing over individual entries gives
\begin{equation}
\sum_j \mathbb E\frac{\min\{A_j,Z\}}{Z}
 \le C\left(\frac{bDr}{DZ}+\frac{bZ}{DZ}\right)
 \le C'\frac bD\le C''B\,\frac DL.
\label{eq-f-4}
\end{equation}

For independent variables in $[0,1]$ with total mean at most $\mu$, their sum exceeds $u>\mu$ with probability at most $(e\mu/u)^u$, by convexity of the exponential and Markov's inequality. With $u=\delta B/2$ and $\eta$ sufficiently small, \eqref{eq-f-4} bounds the active tail by $\exp[-cB\log(L/D)]$.

\noindent\textbf{Waiting charges.} Fix all translations. The enlargement, the public time intervals and the shift status within each interval are now fixed, so $W_{ji}$ depends only on its own independent row choice. At any charged time an occurrence specifies at most one candidate row in exactly one of the disjoint pools. Its chance of hitting a selected row is at most $Cr/D$. Thus uniformly in the translations,
\begin{equation}
\sum_{j,i}\mathbb E\left[\left.\frac{\min\{W_{ji},D\}}D\right|\text{translations}\right]
 \le C\frac{bZr}{D^2}\le C'Br\,\frac ZL.
\label{eq-f-5}
\end{equation}

The threshold $\delta M/(2D)$ is at least $c_\delta Br$. The same tail bound now gives $\exp[-cBr\log(L/Z)]$. Since $Z/D>1$, $r\ge Z/D$ and $\log(L/Z)\ge1$,
\[
r\log(L/Z)\ge\log(L/Z)+\log(Z/D)=\log(L/D).
\]

Thus the waiting tail has at least the same exponent as the active tail.

Sum the two probabilities over $O(1+T/w)$ intervals on the fixed Pauli path. Equation \eqref{eq-f-2} gives \eqref{eq-f-1} for this union. The common decoder recovers exactly on its complement, so Lemma~3 and convexity give the channel bound.\nobreak\hspace{.45em}$\square$

\subsection{Moving a public input to the storage groups}
\hypertarget{source-transfer}{}\hypertarget{sec-f-5}{}%
\noindent\hypertarget{lemma-f-2}{}\textbf{Lemma F.2 (one extra bridge per group).} Let $U$ be the permitted public source, $F=|U|$, $\lambda=F/b$. Use $x,w,B,Z$ as in Lemma~F.1. Suppose $xw\le\eta F$ and $w\le\eta\lambda$. Set $(P,d)=(F,D)$ on the source side and $(P,d)=(N,D')$ on the target side, with even $d$ satisfying $d^2\asymp P/B$. Use disjoint source and target regions. On each side use the applicable layout below.

\begin{itemize}
\item For $Z\le d$, give each of the $B$ groups at least $cP/(BZ)$ candidate paths of $Z$ sites each. All paths are disjoint. Source paths lie in $U$.
\item For $Z>d$, use $B$ disjoint squares of side $pd$ as in \hyperlink{sec-f-2}{Sec.~F.2}. At least three quarters of the physical sites of each source square belong to $U$.
\end{itemize}

Here $c>0$ and the geometric comparison constants are fixed. The remaining constants can be chosen in terms of them. An encoding on $U$ with product exterior, one fixed secret matching of $O(x)$ pairs, and $O(Z)$ charged ticks including loading suffice for transfer to the target. On every fixed Pauli path the probability that the transfer exceeds the inner error allowance is at most
\begin{equation}
C_1\exp\left[-c_1x\log\frac{\lambda}{1+\min\{k,b\}/x}\right].
\label{eq-f-6}
\end{equation}

Use a public padded duration $Q=O(Z)$ for the full transfer. For $T<Q$, recovery removes the final mask and reverses the executed post-loading permutation on all wires. At $T=1$ this permutation is empty and recovery applies the pending loading parity correction. At later stops the correction has already been folded into the first transfer layer. The source decoder then suffices, with failure probability bounded by \eqref{eq-f-6}. For $T\ge Q$ use the target layout for the remaining $T-Q$ ticks, with direct decoding if $T=Q$. For $T>Q$ add the \eqref{eq-f-1} bound for subsequent storage to the transfer bound.

\emph{Proof.} Choose the two layouts independently. On a path side select one uniform path independently per group. Its first site serves as a bridge port, leaving at least $\Delta$ other sites for storage ports. On a square side use the spare port of \hyperlink{sec-f-2}{Sec.~F.2}. Install the $B$ bridges between corresponding groups before storage together with the target storage edges. All installed pairs are disjoint. The source needs no correction edges.

In a source square, $p^2$ lanes partition the physical sites, one site per cyclic coordinate in each lane. Some lane contains at least $3d^2/4$ sites in $U$. Designate it for storage and assign the other roles to distinct remaining lanes. At least $d/2$ rows offer at least $d/2$ usable positions each. Otherwise the total would be less than $(d/2)d+(d/2)(d/2)$. Partition the usable rows into $r=\lceil Z/(d/2)\rceil$ balanced pools and take any $d/2$ usable columns per row. Since $r\le d/4$, every pool has size at least $d/(4r)$. The lanes, pools and usable columns are public. Apply the repetition isometry of \hyperlink{sec-f-2}{Sec.~F.2} or its path version in \hyperlink{installed-construction}{Sec.~E.4} on the source. Every candidate data site belongs to $U$ and all remaining sites start in product states.

After the loading tick shift the marked source slots if the source uses squares. A target square receives labels at its translated home positions and undoes its shift after receipt. All transfer operations after loading are SWAPs.

\noindent\textbf{Two chains of unequal length.} On a path side use the whole path as a chain. On a square side use the chain of \hyperlink{sec-f-3}{Sec.~F.3} for the current batch. Number each chain from its port, starting at $1$. One step exchanges the ports over the installed bridge, then swaps pairs $(1,2),(3,4),\ldots$ on each chain, then pairs $(2,3),(4,5),\ldots$. The two local layers induce a cycle $\pi$ on any chain of length $J$. Starting at $1$, a label visits odd positions in increasing order, then even positions in decreasing order, then returns to $1$. The $j$th exchange therefore sees the original label from $\pi^{-(j-1)}(1)$ for $1\le j\le J$. A label received at the first exchange cannot be sent back before exchange $J+1$. Thus any block of $h\le J$ steps sends $h$ distinct original labels in known order and retains all $h$ receipts.

Each group sends the $Z$ marked labels in a prescribed order. At the source permute the chain to present the next $h$ marks in order. At the target start with an unmarked chain and after $h$ receipts permute the incoming marks to their assigned slots. Both permutations cost $O(J)$ ticks on the corresponding chain. A square uses $h\le d/2$ and $d+1\le J\le2d$. The next target chain contains no earlier receipts because all received marks have moved off the port lane into distinct storage rows. A path uses one batch with $h=J=Z$. Every label returned to the source is unmarked.

Synchronize the two sides by numbering the $Z$ exchanges in the prescribed label order. Each side divides this list into its own consecutive batches. At a batch boundary pause the other chain, keeping its cycle position. Pad preparation and completion to a public length of order $d$ per square batch or $Z$ for the single path batch. Each side spends $O(Z)$ ticks in total since $rd=O(Z)$ on a square side. Even the sum of the two times is $O(Z)$. The resulting timetable is independent of both layouts. Each paused chain stays inside its charged row and column or on its selected path.

\noindent\textbf{Error accounting.} Count sites separately on each side, including the output of each exchange on the side where it lands. On a path side charge every occurrence on the selected path over the entire transfer, including times before receipt and after dispatch. If $f_j$ is this count in group $j$, at most $\min\{f_j,Z\}$ marked labels can be affected by it. All $Z$ labels move only within that pair of groups. The normalized truncated counts are independent across groups with total mean at most
\[
\frac{CbZ}{Z}\frac{BZ}{P}=CB\,\frac{Z}{P/b}.
\]

The chance of the contribution exceeding any fixed small fraction of $M$ is at most
\[
\exp[-cB\log((P/b)/Z)].
\]

On a square side each initial or final shift takes $O(d)$ ticks. Charge the active row and port column for the full batch, including preparation, completion and pauses. All waiting labels stay on fixed rows before departure or after receipt. Each such row holds at most $d$ marks over its entire wait. The pause times depend only on the public batch sizes. Hence the active charges remain local to one group, and the waiting charges remain independent across rows conditional on translations. Equations \eqref{eq-f-3}--\eqref{eq-f-5} apply with $d$ in place of $D$ and $P/b$ in place of $L$, since $Bd^2\asymp P$. Each pair of groups carries only $Z$ marks, giving the same group truncation through the exchange. The resulting probability bound for that side is $\exp[-cB\log((P/b)/d)]$.

In both cases the logarithm in the exponent is at least a constant times $\log((P/b)/a_*)$, by \hyperlink{sec-f-1}{Sec.~F.1} with $N$ replaced by $P$. Here $(P/b)/a_*\ge\lambda/a_*$. A union bound over sides gives \eqref{eq-f-6}. Choose the support thresholds so their sum is at most $t/4$ for the radius of \hyperlink{sec-f-4}{Sec.~F.4}. The completed transfer lies within radius $t$. After undoing a partial transfer on all physical wires at terminal recovery, the same allowance suffices. All counts used for a prefix are bounded by those for the complete transfer on a Pauli path padded with identity faults. An unmarked target state damaged before use is simply exchanged out under a SWAP.

The target now has its original marginal distribution under the joint draw. For a path layout, the lower bound on the number of candidates gives the mean estimate of \hyperlink{sec-e-4}{Sec.~E.4} up to a constant. Apply \eqref{eq-f-1} under this marginal and add \eqref{eq-f-6} on the same Pauli path. Averaging as in \hyperlink{sec-f-4}{Sec.~F.4} proves the claim.\nobreak\hspace{.45em}$\square$

\section{Scheduling short services in advance}
\hypertarget{sec-g}{}%
A wire can wait for its next gate in an encoded state. Only during a short interval of correction, decoding and re-encoding does a single fault threaten the whole wire. We randomize both the time and the location of that interval. Assigning jobs to a fixed number of places per start time enforces the peak on every run.

\noindent\hypertarget{batch-proof}{}\textbf{Basic schedule for Eq. \eqref{eq-17}.} Use the single surviving site per outer wire of \hyperlink{cat}{Section~8.1}. Set $0<\eta\le\theta/(4e)$, $Q=\lfloor\eta L\rfloor$, decreasing $\beta_0$ so $\eta L\ge2$. Order the pairs in each virtual layer independently of the hidden sites. Assign them to $Q$ batches of at most $\lceil M/(2Q)\rceil$ pairs. Execute single-wire gates, including the simultaneous scratch reset when prescribed, at the start of the group. Fill unused ticks with masked identities. In recovery complete the last group ideally if interrupted.

A fixed Pauli path gives a union $U$ of at most $Qb$ faulty sites per group. Each selected wire meets at most one partner, so moving the faults to the end gives weight at most $2X_U$, even for repeated hits. In the reset group all hits occur after the reset. Loading contributes only initial deviations. With $MD\ge N/2$ and $h=\lfloor\theta M\rfloor+1$, \eqref{eq-11} bounds the probability of $X_U\ge h$ by $(2eQb/(\theta N))^h$ for each group, including loading. Otherwise the same argument as for \eqref{eq-12} applies. Summing over the groups proves \eqref{eq-17} since $Q\ge\eta L/2$ and $J\ge1$.

\subsection{Statement and scales}
\hypertarget{switching}{}\hypertarget{sec-g-1}{}%
\noindent\hypertarget{lemma-g-1}{}\textbf{Lemma G.1.} Under the positive-error hypotheses of \hyperlink{theorem-6}{Theorem~6},
\begin{equation}
s_{\mathrm{pre}}\ \lesssim\
 \min\left\{b,\ \max\left\{1,\frac{k}{L},
        \frac{R}{L\log(e+L\sqrt{R/N})}\right\}\right\}.
\label{eq-g-1}
\end{equation}

In particular, if $L\sqrt{R/N}\ge L^\alpha$ for any fixed $\alpha>0$, the bound matches the \hyperref[eq-7]{hidden-guard lower bound} up to constants depending on $\alpha$. For $R=O(N/L^2)$ it matches the combination of the width bound and \hyperlink{lemma-e-1}{Lemma~E.1}.

We prove a parameterized estimate. For $1\le x\le c_0 b$, $k\le xL$ and a sufficiently small fixed $c_0$, a private schedule with pair locations chosen before storage and peak $O(x)$ achieves half diamond error at most
\begin{equation}
C(1+T/L)\exp[-c xL\log(e+L\sqrt{x/b})].
\label{eq-g-2}
\end{equation}

The construction uses three scales, with absolute constants in \eqref{eq-g-2}.

\begin{itemize}
\item The outer memory has $M\asymp xL$ virtual wires. A virtual layer lasts $Q\asymp L$ physical ticks.
\item One virtual wire occupies a square with side of order $D\asymp\sqrt{N/M}\asymp\sqrt{b/x}$. Its quantum state is encoded on $n$ selected sites inside that square.
\item During a short part of the layer, called its service interval, the controller corrects the local code, decodes the virtual wire, performs its gate and encodes it again. Only the virtual gate connects different squares, and its endpoints are chosen before encoding as required by \hyperlink{model}{Section~2}.
\end{itemize}

\subsection{Public encoding and local operations}
\hypertarget{sec-g-2}{}%
Take the outer memory of \hyperlink{theorem-3}{Theorem~3} with a full allowance of $M$ links on $M$ virtual wires. Choose the next square above $C_M xL$ for a large enough constant $C_M$, increasing the minimum $L$ if necessary. The rate suffices for $k$ and the outer memory tolerates arbitrary faults of weight at most $c_{\mathrm{out}} M$ after each virtual layer. It uses single-wire resets in the reset layer and unitary gates elsewhere.

Fit $M$ disjoint squares of side $pD$ into the physical grid using the even $D$ and constant $p$ of \hyperlink{folded-grid}{Appendix~F, Sec.~F.2}, with $M$ in place of the number of groups. Thus $D^2\asymp N/M$. By decreasing $c_0$ we can require $D$ to exceed any fixed cutoff. Put $z=L/D$. When $z$ is bounded above by a fixed large constant, \hyperlink{batch-proof}{the basic schedule} on the same outer memory already proves \eqref{eq-g-2}, since $\log(e+L\sqrt{x/b})=O(1)$. Henceforth assume $z$ exceeds that constant.

Choose a stabilizer code encoding one qubit on
\[
n\asymp\min\{D^2,\log z\},\qquad n\le D^2/2,
\]
correcting all Pauli errors of weight at most $\kappa n$ for a fixed $\kappa>0$. Use the family of \hyperlink{sec-b-2}{Secs.~B.2--B.3}. Its data lengths have bounded successive ratios and its relative distance is bounded below. Fixing all but one logical input to zero adds commuting stabilizers and preserves the distance lower bound. Choose the largest available length below $\min\{D^2/2,\log z\}$, increasing both cutoffs as necessary.

For each square divide the $D^2$ storage positions of its folded cyclic coordinates into $n$ disjoint pools of sizes at least $\lfloor D^2/n\rfloor$. Independently select a uniform position in each pool. At the input encode each outer wire by the inner code and each inner code position by the public repetition isometry over its pool. The first tick of \hyperlink{cat}{Sec.~8.1} leaves the encoded states at their selected home positions, with masks on all physical wires. The same home positions are used throughout. These $n$ positions per square are the marked labels. Waiting consists of masked identities.

\noindent\textbf{One local procedure.} During service move the storage lane by an independent uniform cyclic translation as in \hyperlink{sec-f-2}{Sec.~F.2}. Measure the inner stabilizer generators, apply a minimum-weight correction for the measured syndrome and decode to one qubit. Each generator can be measured with one freshly reset meter and $O(n)$ one- and two-wire gates as in \hyperlink{sec-b-4}{Sec.~B.4}. Use instantaneous classical computation to choose a correction. Reserve a fixed single-site step for every factor of the correction, using identities as needed.

An encoding Clifford and its inverse cost $O(n^2)$ gates by stabilizer elimination \cite[Eq. (4.13) and Sec.~4.3]{bib-61}. Take one independent stabilizer, turn its nonidentity factors into $Z$ by single-site Cliffords and reduce the resulting product to a single $Z$ by controlled NOT gates, fixing its sign by $X$ if necessary. Commutation leaves only $I,Z$ there in the other generators, so row operations clear that site. Continue on the remaining sites. The final free qubit defines the inner logical basis. Use the inverse circuit to encode in this basis. The distance ensures that minimum-weight correction succeeds on all errors of weight at most $\kappa n$ for sufficiently small $\kappa$.

Apply the prescribed virtual gate to the decoded qubit or pair of decoded qubits. Then reset the other $n-1$ encoding inputs to zero, encode and undo the translation. A service for an idle wire uses the identity gate. For an outer scratch reset, discard all $n$ marked inputs by direct single-site resets and encode zero, with no dependence on prior states. Pad the pre-gate and post-gate parts to common lengths. The steps on the two sides of a pair have the same gate time.

The meter is reset before use in a separate lane. All routes internal to a square use SWAPs to approach a gate and return. Any two marked labels or a label and the meter are at distance $O(D)$, so the total service length $H$ may be taken to satisfy
\begin{equation}
H\le C Dn^2.
\label{eq-g-3}
\end{equation}

Reset temporary work labels before their first use beyond routing SWAPs. Schedule each internal operation in untranslated coordinates and translate the entire route. As in \hyperlink{sec-f-2}{Sec.~F.2}, pad every cyclic layer to the same constant number of physical ticks for every draw. The single cross-square gate uses a pair determined by the two placements and routes. The syndrome controls only local single-wire corrections, so the reservation time and endpoints are fixed in advance.

\noindent\textbf{Counting a hit during service.} At any fixed offset of a scheduled service, a prescribed physical occurrence is charged to a marked label or a meter in use with probability at most $Cn/D^2$. During either shift, condition on the translation. Each position of a mark has undergone a partial shift of its home position. A prescribed coordinate had selection probability at most $2n/D^2$ there. During the intervening procedure condition instead on the home choices. At the start of any cyclic layer at most $n+1$ relevant labels have undergone a common uniform translation. The fixed tile enlargement of \hyperlink{sec-f-2}{Sec.~F.2} makes these counts valid through the physical SWAP implementations, including temporarily displaced marks. For the cross-square gate use the output sites in their respective squares. The charged positions may be chosen independently of syndrome outcomes, by the fixed routes and padded corrections. A single hit anywhere in this interval will be counted as a possible failure of the entire service.

\subsection{A hard peak bound and two tail estimates}
\hypertarget{sec-g-3}{}%
Choose a small constant $\gamma>0$ and take $Q=\lfloor\gamma L\rfloor$ ticks per outer layer. Since $H/L\le C(\log z)^2/z$, increasing the lower cutoff on $z$ gives $H\le Q/2$. Partition the layer into jobs, one per pair and one per remaining wire, including idles. Each square belongs to exactly one job. For each of the $q=Q-H+1$ possible start times create $v=\lceil M/q\rceil$ numbered places. Inject the jobs uniformly into the $qv$ places without replacement, independently of positions and translations. Draw the entire schedule before storage. Services on disjoint squares may overlap. Every two-wire job uses its pair at the same offset from its start, so only jobs starting together can use links simultaneously. Thus the peak is at most $v=O(x)$ for every realization.

Fix the physical Pauli path of \hyperlink{lemma-3}{Lemma~3}, including loading and extending any unfinished layer by identity faults. The schedule, positions and translations retain their original law. Choose $\delta>0$ with $16\delta<c_{\mathrm{out}}$. In each layer we bound two events, more than $\delta M$ squares with excessive waiting errors and more than $\delta M$ jobs hit during service.

\noindent\textbf{Waiting.} Charge a square for every selected home position hit in the current or preceding layer, including the loading slot for the first layer. This deterministic interval covers the entire wait between successive services whatever their start times. A square with more than $\kappa n$ such positions is bad for waiting. When $D^2\le\log z$, we have $n\asymp D^2$. The total count is deterministically at most $(2Q+1)b\le C\gamma Mn$, which precludes more than $\delta M$ bad squares for small enough $\gamma$.

When $D^2>\log z$, each of the $Mn$ independent chosen positions has a hit indicator. Their total mean is at most
\[
\frac{2n}{D^2}(2Q+1)b\le C\gamma Mn.
\]

By the exponential tail estimate of \hyperlink{routing-tail}{Sec.~F.4}, the probability of exceeding $\delta\kappa Mn$ is at most $\exp(-cMn)\le\exp(-c'M\log z)$ for small $\gamma$. Both estimates also apply to the final wait before terminal decoding.

\noindent\textbf{Service.} For job $i$ let $f_i$ count all occurrences in its one or two squares in the entire layer. Thus $\sum_i f_i\le bQ$. For a given start $u$ let $p_{iu}$ be the probability of a charged hit in its service, over its local layout choices. By the fixed-offset bound in \hyperlink{sec-g-2}{Sec.~G.2} and the fact that each occurrence belongs to at most $H$ possible service windows,
\begin{equation}
\bar p_i=\frac1q\sum_{u=1}^q p_{iu}
 \le \frac{CnH}{D^2 q} f_i,\qquad
 \sum_i\bar p_i\le C'\frac{nH b}{D^2}
 \le C''M\,\frac{n^3}{z}.
\label{eq-g-4}
\end{equation}

Indeed $b/D^2=O(M/L)$. The layout events for distinct jobs are independent conditional on the start times, since their squares are disjoint.

Set $h=\lfloor\delta M\rfloor+1\le M/2$. For any set $I$ of $h$ jobs, the chance that all are hit is at most
\[
\frac{(qv)^h}{(qv)(qv-1)\cdots(qv-h+1)}
 \prod_{i\in I}\bar p_i\le 2^h\prod_{i\in I}\bar p_i.
\]

To see this, sum the products of the conditional hit probabilities over injections of $I$ into numbered places. Dropping the distinctness constraint increases the numerator to at most $\prod_{i\in I}(v\sum_u p_{iu})$. The denominator remains the falling factorial for the original injection, at least $(qv/2)^h$ since $h\le M/2\le qv/2$. Summing over all $I$ and using \eqref{eq-g-4} gives
\begin{equation}
\Pr(\text{at least }h\text{ hit jobs})
 \le \frac{(2\sum_i\bar p_i)^h}{h!}
 \le \left(\frac{C_\delta n^3}{z}\right)^h
 \le \exp(-cM\log z).
\label{eq-g-5}
\end{equation}

For sufficiently large $z$, $n\le\log z$ gives the last step. The bound uses the marginal law of one layer, so layers of the same type may reuse the same injection, translations and home positions.

\subsection{Faulty services as faults of the outer memory}
\hypertarget{sec-g-4}{}%
Fix the unmasked Pauli path and the draws of home positions, translations and start times. These determine both types of failure in Sec.~G.3. All syndrome outcomes can therefore be summed within each job, retaining a trace-preserving channel even for a failed job. A square's $n$ home labels can be identified unitarily with one logical factor and $n-1$ auxiliary factors by the inner decoding Clifford. A clean encoding has all these auxiliary factors in the zero state.

Record the state of each square just after its own service and assign all later waiting Paulis to its next service. This gives a consistent virtual layer boundary. Distinct jobs in the layer use disjoint squares. Their operations commute on this fixed path since the fault words factor across the squares and no job uses another job's outcomes. The only coupling between squares is within a common job. A routing SWAP moves a marked factor without importing the state of an unmarked one, and the meter is reset before use.

Call a job exceptional if any of the following holds.

\begin{enumerate}
\item Its own service interval is hit.
\item Any of its operands is bad for waiting.
\item Any of its operands belonged to a job whose service interval was hit in the preceding layer.
\end{enumerate}

The third condition is unnecessary in the first layer. A service with no hit always outputs a fresh encoding, even when its input is uncorrectable. This follows from the unconditional resets of the other encoding inputs before re-encoding. Thus only a service hit can leave nonzero auxiliary factors and trigger item 3 in the next layer.

A nonexceptional job starts its wait with a clean encoding. The waiting Paulis are correctable. The job implements the ideal virtual operation on arbitrary entangled inputs and restores the auxiliary factors to zero. Extend this action from the clean subspace by the ideal gate and a reset on the auxiliary factors alone.

Let $\mathcal A$ be an exceptional job's entire channel, including the wait and with the syndrome records discarded. For an ideal unitary $G$ the noise following that gate can be taken to be $\mathcal A\circ(\operatorname{Ad}_{G^\dagger}\otimes\mathrm{id}_{\mathrm{aux}})$. This identity is local to the one or two operands and their auxiliary factors. For a reset the routine discards all marked inputs after only SWAPs and Pauli hits. The output is therefore a state preparation independent of the old square, which can be applied following the ideal reset.

Thus the logical dynamics are those of the outer circuit with a fault channel at each layer on the union of exceptional operands, with all auxiliary systems treated as private memory. This representation holds by induction on the reachable states. Any channel supported on that set has Kraus operators of the form \eqref{eq-1} by expansion in Paulis on the virtual operands. If neither tail in \hyperlink{sec-g-3}{Sec.~G.3} occurs in any layer, at most $\delta M+\delta M+2\delta M$ jobs per layer are exceptional. At most $8\delta M$ logical wires are involved. This fits the budget of Theorem~3.

\noindent\textbf{Stopping within a layer.} Remove the masks and complete the unexecuted part of the layer without faults, using the controller's record, including all measurements of ongoing services. This is precisely the identity extension of the path used in the estimates. Perform one last ideal inner correction and decoding in each square to account for the final wait. This is an identity job on each virtual wire with no service hits. Its possible faults and those at the last virtual boundary compose on the union of their supports, of size at most $16\delta M$. Our choice of $\delta$ leaves this union within the outer budget. Apply the common recovery at that boundary.

Finally take a union bound over $O(1+T/L)$ layers, including the terminal wait, on the same Pauli path. On every good draw the logical action is exact. The half diamond bound follows by Lemma~3 and convexity. Since $M\asymp xL$ and $z\asymp L\sqrt{x/b}$, this proves \eqref{eq-g-2}.

\subsection{Choosing the peak}
\hypertarget{sec-g-5}{}%
Set $y=L\sqrt{R/N}$, $D_*=\log(e+y)$ and
\[
x=K\max\{1,k/L,R/(LD_*)\}
\]
for a large absolute constant $K$. If $x>c_0 b$, use the exact public solution with $O(b)$ pairs. Otherwise
\[
L\sqrt{x/b}\ge y/\sqrt{D_*},
 \qquad \log(e+L\sqrt{x/b})\gtrsim D_*.
\]

For bounded $y$ use the lower bound one on the logarithm. For large $y$ use $\log(y/\sqrt{\log(e+y)})\sim\log y$. Thus the exponent in \eqref{eq-g-2} is at least a constant times $KR$, while $\log(C(1+T/L)/\varepsilon)\le R+O(1)$. This proves \eqref{eq-g-1}.

The \hyperlink{feedback}{converse for schedules chosen in advance} matches \eqref{eq-g-1} throughout. \hyperlink{adaptive}{Appendix~H} treats the regime where local tests can lower the peak further and completes the \hyperlink{combine-peaks}{adaptive bound}.\nobreak\hspace{.45em}$\square$

\section{Choosing pairs after testing local routes}
\hypertarget{sec-h}{}%
In \hyperlink{switching}{Appendix~G} the controller moves a qubit across its square in $O(D)$ ticks. As $D$ approaches $L$, there may be too few disjoint time intervals in which to hide this operation. Here the controller prepares and tests candidate Bell routes while the data remain at home. At the next tick it chooses which proposals to use. A test can miss a defect, and unmeasured endpoints face a fault slot before selection. We bound these two risks separately.

\subsection{A bound for parallel layers}
\hypertarget{adaptive}{}\hypertarget{sec-h-1}{}%
\noindent\hypertarget{lemma-h-1}{}\textbf{Lemma H.1.} Under the hypotheses of \hyperlink{theorem-6}{Theorem~6}, take a real $x$ satisfying
\begin{equation}
x\ge C_0\max\{1,k/L,b/L^2\},\qquad
 \sqrt{b/x}\ge L^{1/2}.
\label{eq-h-1}
\end{equation}

For an absolute constant $C_0$ sufficiently large, private switching with parallel layers and peak $O(x)$ achieves half diamond error at most
\begin{equation}
C(1+T/L)\exp[-c xL\log(eL)].
\label{eq-h-2}
\end{equation}

The controller tests Bell pairs on the grid while the data wait at home, up to temporary SWAPs during preparation. Each decision uses test outcomes from an earlier tick, as in \hyperlink{model}{Section~2}. We take $L$ sufficiently large by decreasing $\beta_0$.

\subsection{Squares, home positions and jobs}
\hypertarget{sec-h-2}{}%
\emph{Proof.} Use the outer construction of \hyperlink{sec-g-2}{Sec.~G.2} on $M\asymp xL$ virtual wires, one per square. Give each square a folded cyclic grid of side $D$ as in \hyperlink{folded-grid}{Sec.~F.2}, with a sufficiently large constant tile size. Then
\begin{equation}
D^2\asymp N/M\asymp b/x,\qquad
 D\gtrsim L^{1/2},\qquad D/L\lesssim C_0^{-1/2}.
\label{eq-h-3}
\end{equation}

Here the constants relating $M$ to $xL$ and the tile size are chosen independently of $C_0$. The number of ticks per virtual layer will be at most $\gamma L$ for a small constant $\gamma$.

Use the one-qubit inner stabilizer code family of \hyperlink{sec-g-2}{Sec.~G.2}, here with $n\asymp K_1\log L$ sites, correcting $\kappa n$ errors. We take $n\ge K_1\log L$ by choosing the next available length, with $K_1$ a sufficiently large constant. In particular $n\ll D$. Divide the columns of each square into $n$ balanced disjoint pools. For each code position choose independently one uniform column in its pool and one uniform row among all $D$ rows. Its home site is a designated storage slot at that coordinate. The $n$ columns are distinct. As in \hyperlink{sec-g-2}{Sec.~G.2}, use the public repetition isometry over all candidate home sites of each code position followed by the \hyperlink{cat}{loading tick}. This encodes the state independently of the choices and leaves it at the selected sites before the first fault.

Each virtual layer has one job per gate, reset or idle, on disjoint sets of one or two squares as in \hyperlink{sec-g-3}{Sec.~G.3}. A job that runs will bring the inner labels of each operand into a short column segment inside its own square, correct and decode, perform the virtual operation, re-encode and return the labels. Only a two-wire virtual gate requires a switch. A job that does not run in the layer will be charged to the outer fault allowance.

Fix a Pauli path of \hyperlink{lemma-3}{Lemma~3} and pad an interrupted final layer with identity faults. Give each square fresh independent proposals and test coins in every round, including prospective trials after service. Draw independent coins for the lotteries among qualifying jobs. The fixed path preserves this product law, although the winning jobs depend on the observed tests.

\subsection{What a single round measures}
\hypertarget{sec-h-3}{}%
A round begins with the following constant-time preparation in every square of a pending job. An elementary edge joins two successive coordinates along one cyclic row or column. Provide separate networks for horizontal travel and vertical travel, each in two versions for the trip to the gate and the return trip. In every network prepare \textbf{two} independent copies of $|\Phi^+\rangle=(|00\rangle+|11\rangle)/\sqrt 2$ on every elementary edge. Distinct copies, networks and edges have disjoint endpoint slots. There are a constant number per coordinate. All these operations take a bounded number of physical ticks by the folded-grid compilation. Preparation uses a fixed schedule, irrespective of which edges will be used.

\noindent\textbf{A physical vertex.} For each network at each coordinate reserve one $2\times2$ square of physical sites entirely within the tile. The two endpoint halves arriving from the preceding coordinate are at opposite corners. The two departing toward the next coordinate occupy the other corners. Every incoming choice is adjacent to every outgoing choice. These four-site squares for all networks and coordinates are disjoint. They can be used as the endpoint slots themselves. To create a pair between its prescribed slots use the bounded local SWAP approach and reversal of \hyperlink{sec-f-2}{Sec.~F.2}. All temporary positions are restored at the end of preparation, including the storage slots.

Use a two-wire instrument replacing its input by $|\Phi^+\rangle$ at the meeting of the endpoints, so the reset is included in that operation. Elsewhere the approach and reversal use only SWAPs. On the fixed Pauli path, each pair at the end of preparation is a Bell state and all pairs are in product with one another and with the stored data. A copy is defective when its state is orthogonal to $|\Phi^+\rangle$. A single Pauli occurrence can affect at most one copy. A storage label temporarily moved by SWAPs can suffer a local Pauli, counted as a waiting error below. The locations of the defective copies are independent of the home positions, since the preparation schedule treats every possible storage slot in the same way.

\noindent\textbf{Proposals.} In each pending square, before testing, choose a uniform start among all $D$ possibilities for a cyclic interval of $n$ consecutive rows and independently choose a uniform destination column. Use fresh independent choices in each square and round, independent also of home positions and test coins. The intersections of those rows with the column form the destination segment. Inner position $i$ travels along its home column to the $i$th destination row, then along that row to the destination column. Use increasing cyclic order and omit a segment when its ends coincide. The return uses the same undirected segments in separate networks. Distinct positions have distinct vertical lines and distinct horizontal lines. The two directions use separate slots at a crossing.

\noindent\textbf{The measurement tick.} After the last preparation fault, choose one of the two copies on each elementary edge of each network by an independent fair coin. Test the chosen copy by measuring both halves separately in the same uniformly random Pauli basis. This is the local Bell test of Pallister, Linden and Montanaro \cite[Eq. (8)]{bib-62}. The product of the signs should be $+1$ for $X$ and $Z$, and $-1$ for $Y$. Every other Bell state violates two of these three tests. Thus when either copy is defective the probability of a reported failure is at least $1/3$. A perfect pair never fails. The tests on distinct edges or networks use independent coins. The pass or fail indicators depend only on the coins and preparation faults. The retained copy can still be defective after a pass. Related routing schemes use teleportation to move qubits \cite{bib-63} or exploit multiple paths to distribute entanglement \cite{bib-64}. For planar entanglement generation under local stochastic noise, see Ref. \cite{bib-65}. Here the exposed circuit supplies the flags.

\noindent\hypertarget{deferred-feedback}{} In the same parallel layer perform a Bell measurement at every interior vertex of each proposed straight segment using the two untested halves there. Their sites are fixed by the copy choices before the layer starts. The diagonal arrangement in the $2\times2$ square ensures adjacency for every choice. Distinct segments use separate lines or networks. Leave both ends of each segment unmeasured, including both halves at a turn. No operation touches a data label. If this is layer $t$, all remaining endpoints of both trips and the waiting data face fault slot $t$. Layer $t+1$ is the first that can use the outcomes.

Contracting two perfect Bell pairs against $\langle\Phi^+|$ on their middle halves leaves $|\Phi^+\rangle/2$ at the ends. Each other Bell outcome inserts a known Pauli because $(P\otimes I)|\Phi^+\rangle=(I\otimes P^{\mathsf T})|\Phi^+\rangle$. Projectors on disjoint middle halves commute, so this calculation applies to an entire segment at once. A defective input contributes at most a Pauli on the resulting pair. These are the identities behind entanglement swapping \cite{bib-66} and, with a data input, teleportation \cite{bib-67} with known corrections. The identities extend to a reference. After correction of the observed byproducts, a defect contributes an unknown Pauli on the transmitted label.

\subsection{Qualifying a proposal and serving a job}
\hypertarget{sec-h-4}{}%
Fix small constants $a_0,a_1,a_2>0$ with $a_0\ll a_1\ll a_2\ll\kappa$. All thresholds on integer counts are interpreted as inequalities against the displayed real bounds. Call a square eligible if it reports at most $a_0 D$ failed tests. A horizontal row is flagged if any horizontal network test fails on it. In an eligible square at least half the cyclic intervals of $n$ consecutive rows have at most $a_1 n$ flagged rows. Indeed each flagged row belongs to $n$ intervals, so the fraction excluded is at most $a_0/a_1$. Call an interval allowed if it has at most $a_1 n$ flagged rows. A square qualifies when it is eligible and its proposed interval is allowed. A job qualifies if all its squares do. All decisions use outcomes through the preceding tick. \hyperlink{sec-h-5}{Sec.~H.5} gives the lottery among qualifying jobs.

Only accepted jobs join the straight segments at turns by local Bell measurements. Teleport the marked labels to the destination segment and, after processing, back to their homes. These operations need only constant-size tiles at homes, turns and destinations. If a straight segment is absent, use the remaining segment directly. If both are absent, move within the tile. The return pairs wait while the gate is executed. Apply teleportation corrections locally in a later tick or fold them into the next local gate. For a scratch reset, discard the marked inputs at home, prepare an encoded zero at the destination and use only the return pairs. A rejected job leaves its data at home. Its unused pairs are in product with the data and can be discarded.

On the destination segment perform the inner correction, decoding, virtual operation and re-encoding of \hyperlink{sec-g-2}{Sec.~G.2}. The $O(n^2)$ local elementary gates, including syndrome extraction with one reset meter, each take $O(n)$ ticks by SWAP routing along the segment and within its tiles. All internal routes stay on the segment up to the constant tile enlargement. Include storage for the arriving states, return pairs and meter in the fixed tile size. Use a fixed time
\[
H=C_2 n^3
\]
per round with $C_2$ a sufficiently large integer. This accommodates preparation, the measurement tick and all local processing. Reserve $n^3$ distinct central ticks for virtual gates, padding jobs before and after their gate by idles as needed. Every tick, including this padding, has its fault slot.

\noindent\textbf{Defects on the two trips.} Call a column defective if either vertical network contains a defective copy there. Define defective rows using the horizontal networks. For each of $m_0$ defective lines of one direction, choose a defective edge before the test coins are drawn. The chosen tests are independent, each flagging its line with probability at least $1/3$. The probability that fewer than $m_0/6$ lines are flagged is at most $\exp(-cm_0)$. Thus except with probability at most
\begin{equation}
e^{-c a_2 D}+D e^{-c a_2 n},
\label{eq-h-4}
\end{equation}
an eligible square has at most $a_2D$ defective columns and \textbf{every} allowed interval has at most $a_2 n$ defective rows. Indeed, if there are more than $a_2D$ defective columns, eligibility requires fewer than a sixth of them to be flagged since $a_0<a_2/6$. In any interval with more than $a_2n$ defective rows the analogous implication follows from $a_1<a_2/6$. Take a union bound over all $D$ intervals. The event bounded here is the joint occurrence of a passing test and excessive defects.

For any fixed defective set of at most $a_2D$ columns the number of home columns in it is a sum of independent indicators. The disjoint pools give total mean at most $2a_2n$. This calculation applies to the actual defective set since it depends only on the Pauli path and fixed preparations. Choose $a_2$ small enough that exceeding $\kappa n/16$ has probability at most $\exp(-c_\kappa n)$, with $a_2\le\kappa/16$. Together the defective columns and rows can then damage at most $\kappa n/8$ labels on each trip. Each line serves at most one inner position per direction of travel.

A prospective preparation starts with fresh Bell pairs. Its flags depend only on the test coins and the fixed Pauli path, irrespective of whether the job is actually pending. Take a union bound over at most $L$ rounds per square in one virtual layer. Since $D=O(L)$ and $D\gtrsim L^{1/2}$, choosing $K_1$ sufficiently large makes the probability of any violation of these route bounds at most $L^{-3}$ per square. The violation events depend on disjoint local coins, including the original home choices, across squares. The probability of more than $\delta M$ affected squares is at most $\exp[-c_\delta M\log L]$ for any fixed small $\delta>0$.

\subsection{Capacity, rejected rounds and endpoint faults}
\hypertarget{sec-h-5}{}%
Take $J_0=\lfloor\gamma L/H\rfloor$ complete rounds per layer. Thus $J_0 H\asymp L$. At the next tick after measurement, apply the following rule using the qualification reports. Stop accepting jobs once fewer than $3\delta M$ jobs remain. Otherwise, if at least $2\delta M$ pending jobs qualify, choose
\[
v=\lceil 2M/J_0\rceil
\]
of them uniformly without replacement using fresh coins. With fewer candidates choose none. For large $L$, $v\le\delta M$. Assign the accepted jobs in balanced groups to the $n^3$ central gate ticks, using a fixed order of job labels. Since $J_0\asymp L/n^3$ and $M\asymp xL$, the peak is at most $\lceil v/n^3\rceil=O(x)$ on every realization. If a job remains unserved at the end of a layer, leave its data idle. For an unserved scratch reset, physically reset its marked sites to zero on the final tick of the layer. Reserve this tick in all squares by including it in the padding in $H$. A valid encoding is unnecessary on the skipped square.

\noindent\textbf{Enough successful rounds.} Analyze prospective flags and proposals in every square and round, even for jobs already served. They coincide with the actual ones whenever a job is pending. At most $Cb$ tests can fail per preparation round because each failure requires a defective pair and a Pauli occurrence affects at most one pair. By \eqref{eq-h-3}, choosing $C_0$ sufficiently large bounds the number of ineligible squares by
\[
\frac{Cb}{a_0D}\le\frac{C'}{a_0} M\frac{D}{L}\le\delta M/2.
\]

\noindent\textbf{Conditioning for rejection.} Fix all prospective flags in this layer. The interval starts remain independent across squares and rounds. For each eligible square at most a fraction $a_0/a_1$ of starts fail the interval test by \hyperlink{sec-h-4}{Sec.~H.4}. Count every square, even if it may already have been served. Call a round bad if more than $\delta M/2$ eligible squares fail this test. For $a_0/a_1\le\delta/(4e)$ and $h=\lfloor\delta M/2\rfloor+1$, its conditional probability is at most
\[
\binom Mh(a_0/a_1)^h\le 2^{-h}.
\]

These prospective bad rounds are conditionally independent. Thus the probability of at least $\lceil J_0/2\rceil$ bad rounds is at most
\[
2^{J_0-h\lceil J_0/2\rceil}\le \exp(-c_\delta M J_0)
 \le \exp(-c'_\delta M\log L),
\]
since $J_0\asymp L/(\log L)^3$. In a round outside this bad set, at most $\delta M$ squares are disqualified. Each belongs to just one job, so whenever at least $3\delta M$ jobs remain pending, at least $2\delta M$ qualify and a full batch runs. Outside the tail there are at least $\lceil J_0/2\rceil$ such rounds. Their combined capacity is at least $M$, whence fewer than $3\delta M$ jobs can be left unserved.

\noindent\textbf{Exposure from the measurement slot onward.} Let $B_{iu}$ be the prospective event that job $i$ qualifies in round $u$ and at least one Pauli occurrence hits the constant tile enlargement of its homes, turns or destination segment from the measurement slot through the end of the round. Use this whole interval independently of the central gate time. It covers both trips, local processing and waits, including exposed endpoints before selection. Measured interiors can be discarded immediately. We charge every such hit on a selected job as a failure.

For a fixed occurrence in a job's square, drop the qualification requirement and average over the original home and proposal draws. The probability that its coordinate lies in the charged set is at most $Cn/D^2$.

\begin{itemize}
\item The home columns lie in disjoint pools. Each chosen column has probability at most $2n/D$ at a prescribed member of its pool, and the home row is uniform.
\item At a turn the column has the same law and the corresponding destination row is uniform, independently of the homes.
\item The destination column is uniform and each row belongs to the interval with probability $n/D$.
\end{itemize}

A fixed tile enlargement changes only the constant. Therefore, summing over all jobs and rounds of the layer,
\begin{equation}
\sum_{i,u}\Pr(B_{iu})\le \frac{Cn}{D^2}\, b J_0 H\le C' nM.
\label{eq-h-5}
\end{equation}

To bound selected hits we must still include the probability that each affected job wins a place in its round.

\noindent\hypertarget{lottery}{}\textbf{Conditioning for endpoint hits.} Fix \textbf{all} prospective local draws $\mathcal D$, leaving only the lotteries random. Prescribe a round for each of $h$ distinct jobs. Expose lotteries in time order. A round with no prescribed job contributes a factor of one. Conditional on the previous lotteries, suppose $j>0$ of the prescribed jobs are required in this round. If any is unavailable or no lottery takes place, success is impossible. Otherwise the uniform sample from $m'\ge2\delta M$ qualifying pending jobs includes all $j$ with probability
\[
\frac{\binom{m'-j}{v-j}}{\binom{m'}v}
 =\prod_{r=0}^{j-1}\frac{v-r}{m'-r}
 \le\left(\frac{v}{2\delta M}\right)^j
\]
for $j\le v$, and with probability zero for $j>v$. The bound is uniform in the past. Multiplying in time order gives a bound with exponent $h$. Since the events $B_{iu}$ are fixed by $\mathcal D$, for the acceptance indicators $I_{iu}$ and distinct $i_j$ with arbitrary $u_j$ we obtain
\[
\mathbb E\!\left[\prod_{j=1}^{h} I_{i_j u_j}\mathbf{1}_{B_{i_j u_j}}
 \,\middle|\,\mathcal D\right]
 \le \left(\frac{v}{2\delta M}\right)^h
 \prod_{j=1}^{h}\mathbf{1}_{B_{i_j u_j}}.
\]

Now average over $\mathcal D$. Each $B_{iu}$ uses only the homes, proposals and flags in job $i$'s squares on the fixed path. The events in the product are independent because the jobs are distinct. Events for different rounds of the same job can share the same homes. Write $Y=\sum_{i,u} I_{iu}\mathbf{1}_{B_{iu}}$ for the number of accepted jobs hit from the measurement slot onward. Each job wins at most once, so $Y\ge h$ requires $h$ distinct jobs. Sum over ordered choices of these jobs and their rounds and divide by $h!$. Dropping the distinctness constraint in the resulting sum of nonnegative products only increases it. For $h=\lfloor\delta M\rfloor+1$, \eqref{eq-h-5} gives
\begin{equation}
\begin{aligned}
 \Pr(Y\ge h)
 &\le\frac1{h!}\left(\frac{v}{2\delta M}\sum_{i,u}\Pr(B_{iu})\right)^h\\
 &\le \left(\frac{C_\delta nH}{L}\right)^h
 \le e^{-c_\delta M\log L}.
 \end{aligned}
\label{eq-h-6}
\end{equation}

Here $v/M=O(H/L)$, $h!\ge(h/e)^h$ and $nH=O((\log L)^4)$. The two probability estimates use different information. For rejections the proposals are still random given the flags. For endpoint hits the proposals are fixed as well, and the conditional probability of selecting any prescribed jobs is bounded uniformly in those proposals.

\subsection{Returning to the outer memory}
\hypertarget{sec-h-6}{}%
\noindent\textbf{Waiting errors.} Over two adjacent layers, including loading at the first layer, mark every home coordinate in the fixed tile enlargement of a fault. A waiting label can temporarily move within this enlargement during a preparation, but it is restored after the approach and reversal. The deterministic list has at most $Cb(2J_0H+1)$ coordinates with multiplicity. The independent home choices have hit indicators with total mean at most $C'\gamma Mn$. Thus the probability that more than $\delta M$ squares suffer hits on more than $\kappa n/4$ distinct chosen home positions is at most $\exp(-c_\delta Mn)$ by the argument of \hyperlink{sec-g-3}{Sec.~G.3}, taking $\gamma$ small enough. Use the same estimate for the last wait.

\noindent\textbf{Boundaries.} Declare a job failed for this count if it was skipped, if either operand violated the segment bounds in \hyperlink{sec-h-4}{Sec.~H.4}, or if its accepted round incurred a hit as defined in \hyperlink{sec-h-5}{Sec.~H.5}. Outside the indicated tails there are at most $5\delta M$ such jobs per layer. A job with no such failure produces a fresh encoding up to a return Pauli of weight at most $\kappa n/8$ on each operand, even if its input was uncorrectable. This follows from the unconditional resets and re-encoding in \hyperlink{sec-g-2}{Sec.~G.2}. The return trip is through its own stored Bell pairs. Each damaged segment can affect only its one assigned label on this trip. On an incoming trip at most $\kappa n/8$ additional positions are damaged before inner correction.

In the outer simulation declare exceptional the failed jobs, the jobs touching a square with excessive waiting errors and the jobs touching an operand of a failed job from the preceding layer. At the first layer this last condition is vacuous. Even after a skipped job the wait assigned to the \emph{following} service consists only of faults since the skipped layer boundary. Earlier damage is included in the skipped job's arbitrary output. A nonexceptional operand has at most
\[
\kappa n/8+\kappa n/4+\kappa n/8\le\kappa n
\]
errors at inner correction, from the preceding return, the wait and the new outward trip. On the fixed path a defective Bell pair induces a fixed Pauli after the observed byproduct is corrected (\hyperlink{sec-h-3}{Sec.~H.3}). Assign this return Pauli to the beginning of the next wait. At the resulting boundary every successful service has clean auxiliary factors, and each nonexceptional job acts exactly. The endpoint estimate \eqref{eq-h-6} covers the measurement slot through the end of an accepted round. For rejected rounds the waiting estimate covers hits on the data.

The sign products of the Bell tests are deterministic at fixed path and private tape. The lotteries use these flags, while the individual Bell outcomes govern only local corrections. We can therefore reorder disjoint jobs as in \hyperlink{sec-g-4}{Sec.~G.4}. Represent each exceptional job by the ideal gate followed by noise on its operands and auxiliaries. This includes a skipped unitary, whose ideal action the noise can undo. A reset always discards the old inputs, either at home before preparing a new encoding or by the physical reset on the final tick if skipped. At most $5\delta M+\delta M+10\delta M$ jobs are exceptional, affecting at most $32\delta M$ virtual wires.

\noindent\textbf{Interruption.} After the measurement slot and before selection, the decoder has the proposals, flags and Bell outcomes. It removes the masks, conducts the pending lottery by the ordinary rule and completes the layer ideally. Hits in the measurement slot remain in $B_{iu}$ for winners and in the waiting count for the others. This realizes exactly the extension by identity faults used above.

At any other interruption use the same rule, resuming the unfinished operations from the available record. Complete only the interrupted layer. A final ideal correction and decoding in each square accounts for the last return Pauli and wait. As in \hyperlink{sec-g-4}{Sec.~G.4} combine its exceptions with those at the last virtual boundary. The union involves at most $64\delta M$ wires, so choose $64\delta<c_{\mathrm{out}}$.

To fix constants, choose $\delta$ and then $a_2,a_1,a_0$ sufficiently small for the preceding bounds. Choose $\gamma$ small for the waiting estimate, $C_0$ large for eligibility and $K_1$ large for \eqref{eq-h-4} and the union over rounds. A sufficiently large lower cutoff on $L$ then gives $J_0H\asymp L$, $v\le\delta M$ and the last inequality of \eqref{eq-h-6}. All constants are absolute.

Sum the four tails (route defects, rejected rounds, endpoint hits and waits) over $O(1+T/L)$ virtual layers on the same fixed Pauli path. The outer memory is exact on every good draw. Averaging over the paths of Lemma~3 and using convexity proves \eqref{eq-h-2}.\nobreak\hspace{.45em}$\square$

The test coins need only preserve the joint law of the flags on each fixed Pauli path. The \hyperlink{private-bits}{finite private tape construction in Sec.~E.10} gives the full protocol, including its exact masks, with $O(Tb\log(eL))$ independent fair bits.

\subsection{Completing the proof of the adaptive peak bound}
\hypertarget{combine-peaks}{}%
Write $V=\max\{1,k/L,R/(L\log(eL))\}$. Equations \eqref{eq-7} and \eqref{eq-e-1} bound the peak from below, up to constants, by
\[
\max\{\min\{b/L^2,A_{\rm batch}\},\min\{b,V\}\}
 =\min\{b,A_{\rm batch},\max\{b/L^2,V\}\}.
\]

The equality uses $V\le A_{\rm batch}$ and $b/L^2\le b$. Since $A_{\rm batch}\asymp\max\{1,k/L,R/L\}$, this expression agrees in order with the adaptive entry of Theorem~6.

On the right, the public exact construction gives the first upper bound and \eqref{eq-17} the second. For the third take $x=K\max\{b/L^2,V\}$ with a sufficiently large absolute $K$. If $x>c_0 b$, the public construction costs $O(x)$. Otherwise, if $\sqrt{b/x}<L^{1/2}$ then $L\sqrt{x/b}>L^{1/2}$, so \eqref{eq-g-2} gives a failure exponent $\gtrsim xL\log(eL)$. In the remaining range \eqref{eq-h-1} holds and \eqref{eq-h-2} gives the same exponent. In both cases the exponent dominates $\log(C(1+T/L)/\varepsilon)\le R+O(1)$ for sufficiently large $K$. This proves the adaptive row of \hyperref[table-6]{Table~\ref*{table-6}}.\nobreak\hspace{.45em}$\square$

\section{Moving cuts on an ordered graph}
\hypertarget{sec-i}{}%
A linear order bounds the cost of guarding the moving boundary. Exact recovery allows all prescribed fault patterns to be tested on one fault-free trajectory. At positive error we instead bound the Bell overlap on each refined branch.

\subsection{An ordered graph and a physical time window}
\hypertarget{sec-i-1}{}%
Consider an arbitrary encoding on $N$ qubit wires. These wires include every quantum system accessible to the processor throughout storage. Classical memory, private randomness, and classical communication are unrestricted. On a tick the controller may select disjoint gates sequentially, conditioning later choices on earlier outcomes. Allow instruments on each gate support, including resets and discards, with idle wires carried through by identities. A discard may be represented by tracing out the wire and replacing it by a fixed state. A slot for unflagged faults follows each executed tick, including the last one. Our basic tests are products of single-qubit Paulis chosen in advance, with at most $b$ nonidentity factors per slot, $0\le b\le N$ an integer. The processor receives no separate flag identifying the pattern.

Fix an ordinary interaction graph $G$ on the wires. An ordinary gate must have support forming a clique of $G$. In addition, at most $s$ gates on arbitrary pairs may be used in each tick. For a linear order on the wires define
\begin{equation}
\partial I=\{v\in I:\ \exists w\notin I,\ vw\in E(G)\},
 \qquad p=\max_{I\ {\rm a\ prefix}}|\partial I|.
\label{eq-i-1}
\end{equation}

Every order gives a valid bound. The minimum of $p$ is the vertex separation number, equal to the pathwidth of $G$ \cite{bib-68}.

A window consists of $T\ge 1$ consecutive ticks at specified positions in a protocol of bounded duration. The state at its start can depend on earlier operations. We use the identity pattern outside the window. For exact recovery it suffices that the window occur with positive probability under the conditions below. The fidelity bounds in Secs.~I.4 and I.5 require every execution to traverse the window.

\smallskip
\noindent\hypertarget{theorem-i-1}{}\textbf{Theorem I.1 (four simultaneous sweeps).} Suppose one controller and one recovery implement the identity channel on $k>0$ logical qubits for every allowed Pauli pattern, averaging over all records. The recovery may use the processor's record. Suppose the protocol executes the last tick of the window with positive probability on the fault-free maximally mixed logical input. Then, with $h=5p+s$,
\begin{equation}
b\le \frac{N-k}{4T}+2\left(1-\frac1T\right)h .
\label{eq-i-2}
\end{equation}

More precisely, number the ticks within the window from $1$ to $T$. Let $s_j$ count the additional pairs actually used at tick $j$, put $h_1=h_{T+1}=0$, and set $h_j=5p+s_j$ for $2\le j\le T$. Almost surely on the specified event, whenever $h_t+h_{t+1}\le b$ for all $1\le t\le T$, one has
\begin{equation}
k+4Tb\le N+8\sum_{j=2}^T h_j .
\label{eq-i-3}
\end{equation}

The bounds hold for measurable instruments with standard Borel records. A specified isometry with an exact left inverse is also allowed.

In particular, $T=1$ gives $k+4b\le N$ even with unrestricted connectivity. For comparison, Proposition~V.24, Eq. (147), of Ref. \cite{bib-69} bounds the circuit distance of a nonadaptive stabilizer circuit via the Singleton bound for its output code when it preserves at least one qubit and its fault space includes every Pauli on the final data. Here the factor four persists for a finite time window, with an additive cost for links crossing moving boundaries.

\subsection{Correctable regions on a single trajectory}
\hypertarget{sec-i-2}{}%
\noindent\textbf{Common recovery on a single trajectory.} Append the left inverse if the target is an isometry. Refine the encoding, instruments and discards through the window into Kraus choices as in \hyperlink{sec-a-1}{Sec.~A.1}. Include the coin probabilities in the scalar reference measure $\lambda$, along with counting measure on the Kraus indices. The same measure works for every predetermined Pauli pattern. At fixed history $x$ the processor makes the same decisions, including those within a layer, and the pattern changes only the inserted matrices. Each layer on this trajectory factors over its disjoint gates. Append terminal identities on all wires at the end of the window.

Write $K_E(x)$ for the resulting operator from the logical input to the terminal wires with pattern $E$ in the window and identity faults elsewhere. The classical record fixes one common channel from the terminal wires to the recovered output, including all remaining operations. Complete unused records arbitrarily within the time bound so that this channel is trace preserving. Its Choi square root gives a finite measurable list of Kraus operators $D_\alpha(x)$.

For each $E$, the corrected channel is the identity. Its Choi matrix \cite{bib-70} has rank one. The positive contributions of all histories reaching the window are bounded in sum by this matrix, with any earlier terminations accounting for the remainder. Let $\Pi$ project onto the orthogonal complement of the vectorized identity. Taking the trace against $\Pi$ gives
\[
 \int \sum_\alpha
  \big\|\Pi\operatorname{vec}\!\big(D_\alpha(x)K_E(x)\big)\big\|^2\,
  d\lambda(x)=0 .
\]

There are finitely many patterns and suffix indices. Outside a single $\lambda$-null set, every $D_\alpha(x)K_E(x)$ is therefore proportional to the identity. Suppress $x$ and use completeness of the common suffix to obtain, simultaneously for every $E,F$,
\begin{equation}
K_F^\dagger K_E
  =\sum_\alpha (D_\alpha K_F)^\dagger D_\alpha K_E
  \ \in\ \mathbb C I .
\label{eq-i-4}
\end{equation}

The fault-free law on a maximally mixed input, restricted to histories reaching the window, has density $2^{-k}\operatorname{Tr}(K_I^\dagger K_I)$ with respect to $\lambda$. This law has positive mass by hypothesis. Almost surely on that event, $K_I$ is a nonzero rescaled isometry, so $N\ge k$. The same conclusion holds simultaneously for all windows reached on a full fault-free history, since the horizon is finite. Equation \eqref{eq-i-4} is a trajectory version of the Knill--Laflamme condition \cite{bib-56}, related to Corollary~1 of Ref. \cite{bib-71} for strategic codes.

\noindent\textbf{Spans and budgets.} Equation \eqref{eq-i-4} extends by sesquilinearity to independent linear combinations on the two sides. On this common set of trajectories we can choose supports from the gates on the fixed trajectory and insert arbitrary single-wire matrices on those supports. Their Pauli expansions involve only patterns tested in advance, provided each slot uses at most $b$ wires.

\noindent\textbf{The four fronts.} Fix a trajectory with $K_I\ne0$ satisfying Eq. \eqref{eq-i-4} for all patterns. Assume the slot conditions of Eq. \eqref{eq-i-3}. Set
\[
c_t=b-h_t-h_{t+1},\qquad C=\sum_{t=1}^T c_t .
\]

Partition the order into five consecutive intervals $R_1,R_0,R_2,R_3,R_4$. Each $R_i$ with $i>0$ has at most $C$ wires and these four sizes sum to $\min\{N,4C\}$. This leaves $|R_0|=[N-4C]_+$, where $[x]_+=\max\{0,x\}$. Empty intervals are allowed.

\begin{figure}[!htbp]
\centering
\includegraphics[width=\linewidth,height=.53\textheight,keepaspectratio]{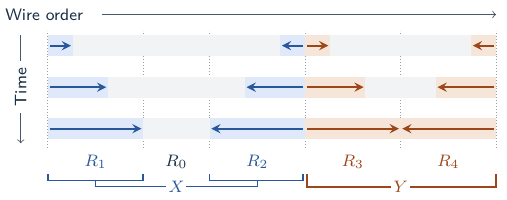}
\caption[Figure 6]{\textbf{Four simultaneous sweeps along the wire order.} Time runs downward. The sweeps advance to the right in $R_1$ and $R_3$ and to the left in $R_2$ and $R_4$. The region label changes at most five times along each row. At the last tick only $R_0$ remains unswept. The same isometry corrects erasure of either $X=R_1\cup R_2$ (blue) or $Y=R_3\cup R_4$ (orange), so $R_0$ must contain at least $k$ wires.}
\label{fig-6}
\end{figure}

A color records which region has already swept a wire. All wires start with color zero. Sweep $R_1,R_3$ from the left and $R_2,R_4$ from the right, as in \hyperref[fig-6]{Fig.~\ref*{fig-6}}. After tick $t$ the first $\min\{|R_i|,\sum_{u\le t}c_u\}$ wires encountered in the designated direction in $R_i$ have color $i$, for $i>0$. Let $\ell_t(v)$ be the color of wire $v$ at this step. No wire changes color twice. Each nonzero color gains at most $c_t$ new wires at tick $t$. The uncolored portions beside $R_0$ join it, and the uncolored portions of $R_3,R_4$ meet. After merging equal adjacent colors, the runs therefore form a subsequence of $1,0,2,3,0,4$. There are at most five changes along the order.

Assign each gate at tick $j$ the color $\ell_{j-1}$ of its rightmost operand. Each terminal identity has the final color of its wire. Let $L_j$ be the set of operands whose color before tick $j$ differs from their gate's color. For an ordinary gate, every such operand lies in $\partial I$ for a prefix ending at a color change between that operand and the rightmost one. Indeed the two are adjacent in $G$. Each additional pair contributes at most one mismatch. Hence $|L_j|\le 5p+s_j$ and $L_1=\varnothing$. Put $L_{T+1}=\varnothing$. At slot $t$ reserve
\[
G_t=L_t\cup L_{t+1},\qquad |G_t|\le h_t+h_{t+1}.
\]

These reservations cut both segments of a mismatched operand. For instance a SWAP can return an unswept input to a previously swept site through its outgoing segment.

At each reserved segment expand $I=|0\rangle\langle0|+|1\rangle\langle1|$. Some joint choice gives a nonzero trajectory operator $K$, since the sum is $K_I\ne 0$. Fix such a choice. Since $|G_t|\le b$, Eq. \eqref{eq-i-4} already gives $K^\dagger K\in\mathbb C I$. Each reserved segment now ends in two separate factors, a bra and a ket. Every remaining segment of wire $v$ at slot $t$ joins tensors of colors $\ell_{t-1}(v)$ and $\ell_t(v)$. Thus every surviving change goes from zero to some $i>0$. Denote the set of these entering segments for color $i$ by $J_i$. It contains at most $c_t$ segments at slot $t$. There is no return to zero and no segment joining distinct nonzero colors.

\noindent\textbf{Converting incoming segments into correctable output erasures.} Contract the tensors of each color. Up to the order of tensor factors,
\begin{equation}
K=(I_{R_0}\otimes B_1\otimes B_2\otimes B_3\otimes B_4) A,
 \qquad B_i:\mathcal H_{J_i}\longrightarrow\mathcal H_{R_i}.
\label{eq-i-5}
\end{equation}

Here $\mathcal H_S$ is the tensor product over the indicated qubit indices, with $\mathcal H_\varnothing=\mathbb C$. The map $A$ sends the logical input to $\mathcal H_{R_0}\otimes\bigotimes_{i=1}^4\mathcal H_{J_i}$. It includes the initial resources, the prefix before the window and all color-zero tensors. Each $B_i$ takes only the indices entering color $i$ as inputs and may be singular. Fixing the history has already determined every classically controlled tensor.

Replace one $B_i$ by $B_iP_i$ for an arbitrary matrix on $\mathcal H_{J_i}$. Expanding $P_i$ in tensor products of single-segment matrices puts the result in the span of Eq. \eqref{eq-i-4}, even when the segments occur at different times. Each term uses at most $|G_t|+c_t\le b$ wires in slot $t$. The span thus lets us act on the incoming indices of one region on each side of the inner product.

For an arbitrary output operator $O_i$ on $R_i$, put $M_i=B_i^\dagger B_i$. Since $\operatorname{im}M_i=\operatorname{im}B_i^\dagger$, we can solve
\[
M_i P_i=B_i^\dagger O_i B_i,\qquad
 P_i=M_i^+B_i^\dagger O_i B_i,
\]
where $M_i^+$ denotes the Moore--Penrose inverse. Applying the same argument to $O_j^\dagger$ and taking adjoints gives $Q_j^\dagger M_j=B_j^\dagger O_j B_j$. For $i\ne j$, use $B_iP_i$ on the ket side of Eq. \eqref{eq-i-4} and $B_jQ_j$ on its bra side. Each side pays the guard cost and the cost of one region. Equation \eqref{eq-i-5} then gives
\begin{equation}
K^\dagger(O_i\otimes O_j\otimes I_{\mathrm{rest}})K\in\mathbb C I .
\label{eq-i-6}
\end{equation}

Product matrices span the operators on each pair of regions. Since $K^\dagger K$ is a positive scalar times $I$ and $K\ne0$, the same normalized isometry corrects erasure of either $X=R_1\cup R_2$ or $Y=R_3\cup R_4$.

\noindent\textbf{Dimension bound.} Apply the isometry to half a maximally entangled state with reference $Z$. The two erasure conditions imply $\rho_{ZX}=\rho_Z\otimes\rho_X$ and $\rho_{ZY}=\rho_Z\otimes\rho_Y$, as one sees by testing matrix units on the reference and the erased system. By purity and subadditivity, the Singleton argument \cite{bib-72} in bits gives
\[
\begin{aligned}
 k+S(X)&=S(YR_0)\le S(Y)+S(R_0),\\
 k+S(Y)&=S(XR_0)\le S(X)+S(R_0).
\end{aligned}
\]

Adding yields $k\le S(R_0)\le |R_0|=[N-4C]_+$. Since $k>0$ this forces $4C\le N-k$. Substituting $C=Tb-2\sum_{j=2}^T h_j$ gives Eq. \eqref{eq-i-3}.

\noindent\textbf{All budgets, including short windows.} For $b\ge 2h$ use Eq. \eqref{eq-i-3} with $h_j\le h$ for $2\le j\le T$. For $T=1$ the same equation applies for any $b$. Suppose $T\ge2$. Reaching the full window with positive probability implies the same for every initial subwindow. If $h\le b<2h$, apply Eq. \eqref{eq-i-3} to the first two ticks, for which each slot costs at most $h$. Then $b\le (N-k)/8+h$. The right side of Eq. \eqref{eq-i-2} is the convex combination of $(N-k)/8+h$ and $2h$ with weights $2/T$ and $1-2/T$. If $b<h$ that right side is already at least $h$. This proves Theorem~I.1.\nobreak\hspace{.45em}$\square$

\noindent\textbf{Square grid.} Here $p\le m$ by \hyperlink{sec-3-1}{Sec.~3.1}. Applying Eq. \eqref{eq-i-2} to the window and its first tick yields
\begin{equation}
b\le\min\left\{\frac{N-k}{4},\
    \frac{N-k}{4T}+2\left(1-\frac1T\right)(5\sqrt N+s)\right\}.
\label{eq-i-7}
\end{equation}

This includes adaptively chosen private pairs.

\noindent\textbf{Equal-dimensional qudits.} The exact converse also holds with $N$ physical and $k$ logical systems of the same dimension $q\ge 2$, potentially depending on $N$. Use the cyclic shifts and phases and their products as the single-system operator basis, by trace orthogonality. Expand a reserved identity in $q$ rank-one projectors and use entropies in base $q$.

\subsection{A single sweep for exact storage}
\hypertarget{sec-i-3}{}%
A single moving boundary reduces the coefficient of $(1-1/T)p$ from ten to one and increases that of $(N-k)/T$ from $1/4$ to one. We first give a rank estimate for a specified trajectory. We will also use it for the fidelity bounds.

\noindent\textbf{A cut for one trajectory.} Let $\varnothing=I_0\subseteq I_1\subseteq\cdots\subseteq I_T$ be prefixes of the wire order. At each tick $t$, take a list of at most $s$ pairs containing all extra pairs used on the trajectory at that tick. Let $C_t$ consist of the endpoints in $I_{t-1}$ of listed pairs that cross from $I_{t-1}$ to its complement. Set $C_{T+1}=\varnothing$. At slot $t$ mark the newly swept wires and a set of guards $H_t$. The full set of marked segments is
\begin{equation}
S_t=(I_t\setminus I_{t-1})\cup H_t,\qquad
 H_t=\partial I_{t-1}\cup C_t\cup C_{t+1}.
\label{eq-i-8}
\end{equation}

Since $C_1=\partial I_0=\varnothing$, the guard count satisfies
\[
|H_t|\le g_t,\qquad
 g_t=(p+s)\mathbf{1}_{t>1}+s\mathbf{1}_{t<T}.
\]

The rank counting in \hyperlink{sec-a-2}{Sec.~A.2} gives rank at most $2^{N-|I_T|}$ whenever all marked segments carry rank-one matrices. For a gate of higher arity the same assignment works. Put a gate wholly inside $I_{t-1}$ on the output side and every other gate on the input side. At each crossing ordinary gate every inside operand belongs to $\partial I_{t-1}$ by the clique condition, so the two adjacent segments of each such operand are cut. As before, only unswept terminal wires can connect the sides.

\noindent\textbf{Choice of increments.} Write $h'=p+2s$. For $b\ge h'$ increase the prefix at tick $t$ by $b-g_t$ wires, stopping at size $N$. Then $|S_t|\le b$. The nominal increments sum to $Tb-(T-1)h'$, including when $T=1$, so
\[
u=N-|I_T|=[N-Tb+(T-1)h']_+ .
\]

\noindent\textbf{Exact recovery.} Under the hypotheses of Theorem~I.1, including adaptive pair choices and a window reached only with positive probability,
\begin{equation}
b\le\frac{N-k}{T}+\left(1-\frac1T\right)(p+2s).
\label{eq-i-9}
\end{equation}

For $b\ge h'$, fix a trajectory with $K_I\ne0$ on which Eq. \eqref{eq-i-4} holds for all patterns. Use the actual extra pairs on this trajectory as the lists in Eq. \eqref{eq-i-8}. Resolve the identity on every marked segment into computational-basis projectors. The terms sum to $K_I$, so some term $K$ is nonzero. Since $|S_t|\le b$, the Pauli expansion of $K$ lies in the span covered by Eq. \eqref{eq-i-4}. Thus $K^\dagger K$ is a strictly positive multiple of $I$ and $K$ has rank $2^k$. The rank estimate gives $k\le u$, which implies Eq. \eqref{eq-i-9} since $k>0$. The lists were used only to select terms in a linear span.

For $b<h'$, combine $b\le N-k$ from the first tick of Theorem~I.1 with $b<h'$ using weights $1/T$ and $1-1/T$. For at most $s$ fixed extra edges we can include them in $G$ and use no further pairs. Each added edge increases each prefix boundary by at most one vertex. This replaces $p+2s$ in Eq. \eqref{eq-i-9} by $p+s$, where $p$ is measured on the original graph.

\subsection{A single sweep at finite entanglement fidelity}
\hypertarget{sec-i-4}{}%
Let $\Phi$ be the normalized maximally entangled projector of the logical input and a reference of the same dimension. For the recovered channel $\mathcal N$ write
\begin{equation}
F_{\mathrm{e}}=\operatorname{Tr}\big[\Phi\,(\operatorname{id}\otimes\mathcal N)(\Phi)\big].
\label{eq-i-10}
\end{equation}

Undo any fixed target unitary before testing. Fidelity is evaluated separately for each attack, averaging over the processor's records and coins. In particular the guarantee need not hold on every measurement branch. We will bound the rank on each refined branch and sum at the end.

\smallskip
\noindent\hypertarget{theorem-i-2}{}\textbf{Theorem I.2 (single sweep).} Let $1\le k\le N$. Fix a window of $T$ ticks at the same positions on every execution. At each tick let the processor choose any subset of a public list of at most $s$ extra pairs specified before the run. The lists can vary with the tick. The ordinary gates and operations on the selected pairs can be adaptive. If every predetermined Pauli sequence within budget gives $F_{\mathrm{e}}>1/2$, then
\begin{equation}
b\le\frac{N-k}{T}+\left(1-\frac1T\right)(p+2s).
\label{eq-i-11}
\end{equation}

More generally, for $b\ge h'=p+2s$, put $u=[N-Tb+(T-1)h']_+$. Some predetermined Pauli sequence within budget gives
\begin{equation}
F_{\mathrm{e}}\le\min\{1,2^{u-k}\}.
\label{eq-i-12}
\end{equation}

\emph{Proof.} For $b\ge h'$, use the prefixes chosen above and the public lists in Eq. \eqref{eq-i-8}. The sets $S_t$ are now determined before the run. Completely depolarize each wire in $S_t$ at slot $t$. On a single qubit this channel has Kraus operators $|a\rangle\langle b'|/\sqrt2$ for $a,b'\in\{0,1\}$ and is also the uniform mixture of the four Pauli conjugations.

The rank estimate in Sec.~I.3 bounds the map through the window by rank $2^u$ on each refined history. Subsequent operations and recovery preserve this upper bound. On a maximally entangled input the corresponding output vector thus has Schmidt rank at most $2^u$ across the reference and output. Its squared Bell overlap after normalization is at most $2^{u-k}$ by Cauchy--Schwarz \cite{bib-18}. Averaging yields Eq. \eqref{eq-i-12} for the depolarizing channels. Since these channels are a mixture of predetermined Pauli patterns within budget, some such pattern satisfies Eq. \eqref{eq-i-12}.

If $F_{\mathrm{e}}>1/2$ is guaranteed, integrality implies $k\le u$, which gives Eq. \eqref{eq-i-11} for $b\ge h'$. For any $b$, depolarize $b$ wires in a single slot. The same rank argument with $N-b$ surviving wires forces $b\le N-k$. For $b<h'$ combine this inequality and $b<h'$ with weights $1/T$ and $1-1/T$.\nobreak\hspace{.45em}$\square$

\noindent\textbf{Fixed and announced pairs.} Including fixed pairs in $G$ as above replaces $p+2s$ by $p+s$ in Eqs. \eqref{eq-i-11} and \eqref{eq-i-12}, including the threshold on $b$. For the square with a fixed matching the geometric term is therefore at most $(1-1/T)(\sqrt N+s)$. If the lists are instead chosen during the run and the list for tick $t+1$ is disclosed before slot $t$, a causal adversary can depolarize $S_t$ because it already knows $C_t,C_{t+1}$. The same rank estimate bounds fidelity against this causal attack. Since the support can now depend on the record, we obtain Eq. \eqref{eq-i-11} here under a fidelity guarantee against causal attacks.

\subsection{A binomial refinement of the single sweep}
\hypertarget{sec-i-5}{}%
Assume the common window and public lists of Theorem~I.2. Fix $1/2<f<1$ and choose deterministic nonnegative integers $a_1,\ldots,a_T$ with $\sum_t a_t\le N$. Set
\[
g_t=(p+s)\mathbf{1}_{t>1}+s\mathbf{1}_{t<T},\qquad
 P_t=\Pr\{\operatorname{Bin}(a_t,1/2)\le b-g_t\}.
\]

For fixed pairs, use the enlarged graph and set $s=0$ in $g_t$.

\noindent\hypertarget{proposition-i-3}{}\textbf{Proposition I.3 (binomial bound).} If every admissible predetermined Pauli pattern has $F_{\mathrm{e}}\ge f$, then
\begin{equation}
f\prod_{t=1}^T P_t\le 2^{N-k-\sum_t a_t}.
\label{eq-i-13}
\end{equation}

\emph{Proof.} The auxiliary experiment below can exceed the budget. If the common window is guaranteed only for admissible patterns, replace any earlier termination by idle ticks through the window followed by a fixed output. This change has probability zero for every admissible pattern. Complete any unspecified actions on unused records in the same way.

Increase the prefix by exactly $a_t$ wires at tick $t$ and completely depolarize the guards $H_t$ at a cost of at most $g_t$. On each newly swept wire apply complete dephasing,
\[
\mathcal M(\rho)=\tfrac12(\rho+Z\rho Z).
\]

The two Kraus operators $|0\rangle\langle0|$ and $|1\rangle\langle1|$ have rank one. Composing with a guard depolarization leaves a rank-one decomposition after zero terms are discarded. The cut of Theorem~I.2 leaves $N-\sum_t a_t$ terminal wires. Its rank bound gives the right side of Eq. \eqref{eq-i-13} as an upper bound on the fidelity of the unconditional experiment.

Equivalently, sample the Pauli operators independently, including the uniform Paulis for the guards. The number of nonidentity samples from $\mathcal M$ at slot $t$ has law $\operatorname{Bin}(a_t,1/2)$. With probability $\prod_t P_t$ these counts are at most $b-g_t$ at every slot. On this event each pattern is admissible, since overlapping Pauli factors on a wire multiply to a single Pauli up to phase. The complementary patterns have nonnegative fidelity. This bounds the same unconditional fidelity below by $f\prod_t P_t$ and proves the claim.\nobreak\hspace{.45em}$\square$

\noindent\textbf{Balanced increments.} Under the hypotheses of Proposition~I.3, set $g=\max_t g_t$, $n=\lceil N/T\rceil$ and choose increments $\lfloor N/T\rfloor$ or $n$ summing to $N$. For every $k\ge1$ one has
\begin{equation}
b<g+\frac n2+\sqrt{\frac n2\ln\frac{4T}{2f-1}} .
\label{eq-i-14}
\end{equation}

For the centered binomial sum the exponential moment satisfies
\[
\cosh(u/2)^n\le\exp(nu^2/8).
\]

Optimizing the exponential Markov bound then gives
\[
\Pr\{\operatorname{Bin}(n,1/2)>n/2+x\}\le\exp(-2x^2/n)
 \quad (x\ge0).
\]

If Eq. \eqref{eq-i-14} failed, stochastic domination by $\operatorname{Bin}(n,1/2)$ and a union bound would give $\prod_t P_t\ge1-(2f-1)/4$. Multiplying by $f$ gives strictly more than $1/2$, contrary to Eq. \eqref{eq-i-13} with $\sum_t a_t=N$.

For $T=o(N)$ and $b\ge g$, let $H_2(x)=-x\log_2x-(1-x)\log_2(1-x)$ with its continuous endpoint values. Then
\begin{equation}
\frac{k}{N}\le 1-H_2\!\left(
   \min\left\{\tfrac12,\frac{(b-g)T}{N}\right\}\right)+o(1).
\label{eq-i-15}
\end{equation}

To see this, set $j_t=\min\{\lfloor a_t/2\rfloor,b-g\}$. For sufficiently large $N$ all $a_t>0$, and
\[
P_t\ge2^{-a_t}\binom{a_t}{j_t}
       \ge \frac{2^{-a_t+a_tH_2(j_t/a_t)}}{a_t+1}.
\]

The second inequality follows because $j_t$ is a mode of the binomial law with parameter $j_t/a_t$, of probability at least $1/(a_t+1)$. Uniformly in $t$, the fraction $j_t/a_t$ differs from the argument of $H_2$ in Eq. \eqref{eq-i-15} by $O(T/N)$, using $a_t=N/T+O(1)$ and the truncation at one half. Take base-two logarithms of Eq. \eqref{eq-i-13} and use uniform continuity of $H_2$ and $T\log(n+1)=o(N)$. This proves Eq. \eqref{eq-i-15}. For example, at $(b-g)T/N=0.1$ the entropy loss is $H_2(0.1)>0.46$.

\noindent\hypertarget{all-phase}{}\textbf{Dephasing the guards as well.} When the entire set of marked wire segments is known before storage, the guards themselves can be charged at half their number in expectation. In the setting of Proposition~I.3 write $S_t$ for the union of the new batch with the guard sites of \eqref{eq-i-8}. Use balanced batches covering all sites, and put $a=\max_t |S_t|$. Then
\begin{equation}
 b<\frac a2+\sqrt{\frac a2\log\frac{4T}{2f-1}} .
\label{eq-i-16}
\end{equation}

Indeed, apply a single independent fair $I/Z$ coin to each distinct site of $S_t$ in each slot. Complete dephasing has rank-one projectors as Kraus operators, so the unconditional experiment has Bell overlap at most $2^{-k}$. If \eqref{eq-i-16} failed, the binomial estimate above would give a probability of at least $1-(2f-1)/4$ that all slots are within budget. Nonnegativity of the remaining overlaps would then give unconditional overlap at least $f(1-(2f-1)/4)>1/2$.

For a square array with a public graph of $A$ additional edges, take every such edge into the ordinary graph. The column order has $p\le m+A$, and $a\le\lceil N/T\rceil+m+A$ as well as $a\le N$. Thus at $T_0=\lceil3/(4\beta)\rceil$ and any fixed $f>1/2$,
\[
 A\ge 2b-\lceil N/T_0\rceil-m-O_{\beta,f}(\sqrt N)
 \ge (2\beta/3)N-O_{\beta,f}(\sqrt N).
\]

For $f=1$ apply \eqref{eq-i-16} at any fixed smaller fidelity above $1/2$. This applies to the entire catalog, even if a protocol uses only a hidden subset of its edges. For a known fixed matching it applies to the installation itself. When the relevant hidden crossings can depend on earlier faults, Appendix J uses separate random guards and a completely positive comparison.

\section{Link counts at shorter durations}
\hypertarget{short-proof}{}%
For \hyperlink{short-time}{Corollary~2}, the constructions in \hyperlink{sec-5-3}{Sec.~5.3} and \hyperlink{sec-d-4}{Secs.~D.4--D.6} use at most $T$ groups at every duration, including a partial last group. The exact public memory supplies the linear cap. For the converse we first handle exact recovery, then compare the positive-error experiment with a faster sweep that satisfies the budget with high probability.

\noindent\textbf{Exact recovery.} The adversary may ignore all reports. At zero error the averaged channel for each prescribed Pauli sequence is the identity, so \eqref{eq-i-2} applies even to a private switch. For $T\ge (1/4+\delta)N/b$ and $T>1$, using $p\le m$ in column order gives
\[
s\ge \frac{4Tb-N+k}{8(T-1)}-5m
   \ge \frac{2\delta}{1+4\delta}\,b-5m .
\]

This is linear in $N$ at fixed $\beta,\delta>0$. Taking $\beta_0<1/4$ ensures that the duration condition gives $T>1$ for large $N$.

\noindent\textbf{A sweep with random Pauli weight.} For positive error it remains to treat
\[
w=\left\lceil(1/2+\delta)N/b\right\rceil\le T<\lceil4N/b\rceil,
 \qquad \kappa=\frac{2\delta}{1+2\delta}.
\]

Both $w$ and $T$ are bounded in terms of $\beta$. Sweep the first $w$ slots and put the remaining circuit, with identity faults, on the output side. Partition the sites into $w$ deterministic batches of sizes $a_t\le N/w+C$, where $C$ is bounded independently of $N$. On the batch for slot $t$ independently apply $I$ or $Z$ with equal probability at each site. In this auxiliary experiment each such wire undergoes complete dephasing, with rank-one Kraus operators $|0\rangle\langle0|$ and $|1\rangle\langle1|$. We also depolarize guards with a deterministic allowance $g=\lfloor\kappa b/2\rfloor$ per slot, counting even repeated sites. On histories outside the support of legal attacks, complete the controller with arbitrary operations respecting its original link and layer constraints.

Let $E$ require at most $b-g$ sampled $Z$ factors in every batch. Since $N/w\le2(1-\kappa)b$, for large $N$ we have $a_t\le2b$ and $b-g-a_t/2\ge\kappa b/4$. The binomial tail bound used in \eqref{eq-i-14} and a union bound give
\[
\Pr(E^c)\le w\exp(-\kappa^2 b/16)=q.
\]

Conditionally on $E$ the batch coins can be sampled before storage, and the guards may still use reports as they arrive. This is a legal attack. In the baseline experiment all guard sets are also sampled in advance, so the attack mixes predetermined Pauli sequences. Linearity and nonnegativity give the unconditional auxiliary fidelity bound
\begin{equation}
\overline F_{\mathrm{e}}\ge(1-\varepsilon)\Pr(E)
             \ge 1-\varepsilon-q>1/2.
\label{eq-j-1}
\end{equation}

The strict inequality holds uniformly for $\varepsilon\le\varepsilon_0$ and large $N$. We apply the rank bound to this unconditional experiment. Here the fresh batch coins are independent at every report history and implement complete dephasing (\hyperlink{sec-a-1}{Sec.~A.1}).

\noindent\textbf{Public lists.} Take successive batches in column order with $a_t\le\lceil N/w\rceil$. Guard the grid boundary and both segments of every listed crossing as in \hyperlink{sec-3-1}{Sec.~3.1}. If $s\le\kappa b/8$, their total cost $m+2s$ is at most $\kappa b/2$ for large $N$. Every transition in the cut of \hyperlink{lemma-1}{Lemma~1} is interrupted by a rank-one operation. Hence $\overline F_{\mathrm{e}}\le 2^{-k}$, contradicting \eqref{eq-j-1}. This includes a public matching.

\noindent\textbf{Private choices.} Keep the same batches and grid guards. Even with all extra crossings open, at most $2s(w-1)$ indices survive, so \eqref{eq-j-1} forces $k\le 2s(w-1)$. For reliability also depolarize independent uniform $r$-sets in each slot, with $r=\lfloor\kappa b/4\rfloor$. Again $m+r\le\kappa b/2$. Suppose $s\le r/4$, since otherwise the desired linear cap already holds. The probability of covering all crossings is at least
\[
\eta=\left(4^{-2s}\frac{\binom{r}{2s}}{\binom{N}{2s}}\right)^w
       \ge \left(\frac{r}{8N}\right)^{2sw}.
\]

For each fixed controller trajectory, pad the required inside guards in each slot to $2s$ sites. Apply the completely positive comparison of \hyperlink{sec-a-3}{Sec.~A.3} to the uniform $r$-sets, composing both sides with the same batch dephasing and grid guards. Integration over trajectories gives the bound even when earlier faults affect later gate choices. Covered histories have overlap at most $2^{-k}$, so \eqref{eq-j-1} gives
\[
\varepsilon+q\ge (1-2^{-k})\eta\ge\tfrac12\exp(-C_1s)
\]
for a constant $C_1$ depending on $\beta,\delta$. Since $\varepsilon+q\le2\max\{\varepsilon,q\}$, we have
\[
 C_1s\ge
 \begin{cases}
 \kappa^2 b/16-\log(4w),&\varepsilon\le q,\\
 \log(1/\varepsilon)-\log4,&\varepsilon>q .
 \end{cases}
\]

The first line is linear in $N$ at the fixed parameters. In the second line $k\ge1$ absorbs the additive constant through $k\le2s(w-1)$. Combining with the width bound gives $s\gtrsim_{\beta,\delta}\min\{N,k+\log(T/\varepsilon)\}$ since $k\ge1$ and $T$ is bounded. This holds for the private switch and hence for all private models. For $d\ge1$ the adversary may ignore the reports and $\lceil T/d\rceil\le T$, giving the claimed order uniformly in $d$.

\noindent\textbf{Immediate reports.} Partition the square into rectangles of side at most $D=\lceil16/(\kappa\beta)\rceil$, shortening only the last intervals. Guard both sides of each internal seam in every slot at cost at most $4N/D\le\kappa b/4$. Form the deterministic batches by assigning each whole rectangle in turn to a batch of smallest current area. Just before each assignment this area is at most $N/w$, so $a_t\le N/w+D^2$. Upon receiving the current report also depolarize every rectangle touched by a reported pair. If $s\le\kappa b/(8D^2)$ this costs at most $2sD^2\le\kappa b/4$.

On a refined history let $t_R$ be the scheduled batch slot of rectangle $R$ and set $\lambda_R=\max(\{t_R\}\cup\{t\le w:\text{a pair reported at }t\text{ touches }R\})$. At $\lambda_R$ either dephasing or depolarization cuts every wire of $R$. As in \hyperlink{sec-d-3}{Sec.~D.3}, place all seam and extra gates through layer $w$ on the input side. Each extra gate touching $R$ occurs by $\lambda_R$. Place internal gates in $R$ on the input side through layer $\lambda_R$ and on the output side thereafter. Permanent seam guards cut both segments whenever needed. Thus $\overline F_{\mathrm{e}}\le 2^{-k}$, contradicting \eqref{eq-j-1}. Since $D$ is bounded at fixed $\beta,\delta$, this proves the remaining linear lower bound.\nobreak\hspace{.45em}$\square$

\section{The number and geometry of possible connections}
\hypertarget{sec-k}{}%
A catalog lists all possible pairs, an installation selects a matching, and a report identifies pairs actually used. We first relate the size and expansion of the catalog to storage time (Secs. K.1--K.3). We then compare catalogs for prescribed and variable input regions and study the lifetime achievable with a linear catalog (Secs. K.4--K.6). Finally we count the matchings needed for secrecy (Sec. K.7) and bound the cost of delayed reports (Sec. K.8). Throughout, $A$ counts extra pairs and $\Delta$ denotes the maximum number of candidate partners at one site.

\subsection{Sweeping the catalog}
\hypertarget{cat-proof1}{}\hypertarget{sec-k-1}{}%
Consider one qubit without reports. An installation of order $\log N$ can support a polynomial lifetime. In \hyperlink{installation}{Section~5.3}, take the full virtual grid with $M=o(N)$. Each of $\Theta(M)$ virtual edges has $D^2$ possible port pairs because the addresses are independent and $D=\Theta(N/M)$. Different edges use distinct ports. Adding at most $MD$ source pairs and removing at most $2N$ grid edges leaves $\Theta(N^2/M)$ candidates. The next bound applies to every distribution of matchings.

\smallskip
\noindent\hypertarget{theorem-k-1}{}\textbf{Theorem K.1 (catalog lower bound).} Fix $0<\beta\le1$ and $0<\varepsilon_0<1/2$. For sufficiently large $N=m^2$, put $b=\lceil\beta N\rceil$, $W=\lceil4N/b\rceil$. Let $k\ge1$, $T\ge W$, $1\le s\le b/128$ and $0<\varepsilon\le\varepsilon_0$. Write $z=\log T$ and $u=\log(T/\varepsilon)$. Any secret matching memory with entanglement fidelity at least $1-\varepsilon$ against every attack satisfies
\begin{equation}
s\log(2+u)\log(2+A/N)
 \ \gtrsim_{\beta,\varepsilon_0}\ u\min\{z,\log N\}.
\label{eq-k-1}
\end{equation}

Predetermined Pauli attacks suffice. Zero error is impossible in this range of $s$ by \hyperlink{sec-a-3}{Sec.~A.3}.

\noindent\textbf{Consequences.} Since $x/\log(2+x)$ is increasing, one may replace $u$ by $z$ on both sides of \eqref{eq-k-1}. For $T\ge N^\alpha$ with any fixed $\alpha>0$, it follows that
\[
s\log(2+A/N)\ \gtrsim_{\alpha,\beta,\varepsilon_0}\
             \frac{(\log N)^2}{\log\log N}.
\]

For $s>b/128$ this last inequality holds trivially. In particular, for fixed $K>0$,
\[
\begin{array}{rcl}
 s\le K\log N &\Longrightarrow&
 A\ge N\exp\!\left(c_{\alpha,\beta,K,\varepsilon_0}
                    \log N/\log\log N\right),\\[3pt]
 A=O(N) &\Longrightarrow& s=\Omega((\log N)^2/\log\log N),\\[3pt]
 A\le N(\log N)^K &\Longrightarrow&
 s=\Omega((\log N)^2/(\log\log N)^2).
\end{array}
\]

Here $c_{\alpha,\beta,K,\varepsilon_0}>0$. If $A=O(N)$ and $\varepsilon=\exp(-(\log N)^2)$, keeping $u$ in \eqref{eq-k-1} instead gives $s=\Omega((\log N)^3/\log\log N)$ for these lifetimes.

\noindent\textbf{Why a sparse catalog is vulnerable.} Guard the seams of a tiling. In the graph of installed pairs between tiles, removing a few tiles breaks the graph into pieces of small radius. The adversary guesses the removed tiles, then sweeps balls of that radius in the public graph. One such ball contains each entire piece. A sparse catalog keeps these balls small enough to sweep many in one slot.

\emph{Proof.} First, $u=O_{\beta,\varepsilon_0}(s)$. The estimate preceding the cap in \hyperlink{sec-a-3}{Sec.~A.3} gives $J_0d_0\le4\varepsilon/(1-2\varepsilon_0)$. Here $W=O_\beta(1)$, $J_0=\lfloor T/W\rfloor\ge T/(2W)$ and $d_0\ge\exp(-C_\beta s)$, so the claim follows by taking logarithms.

Tile the square by cutting each coordinate into intervals of length $a=\lceil32/\beta\rceil$, shortening the last interval as needed. There are $n=\lceil m/a\rceil^2$ tiles, with $N/a^2\le n\le4N/a^2$ for large $N$. Guard a site by completely depolarizing it after every layer of the attack block. Guard both endpoints of all grid edges crossing tile boundaries. The cost per slot is at most $4m(\lceil m/a\rceil-1)\le4N/a\le\beta N/8$.

Form the public simple graph on tiles with an edge for every pair of distinct tiles joined by the catalog. Guard all sites in tiles of degree greater than
\[
\Delta_{\rm tile}=\max\{2,\lceil16a^2 A/(\beta N)\rceil\}.
\]

Their total cost per slot is at most $2Aa^2/\Delta_{\rm tile}\le\beta N/8$. Delete these tiles from the graph to obtain $G$ of maximum degree at most $\Delta_{\rm tile}$.

\noindent\textbf{A separator used only in the analysis.} Fix any installation. Its intertile pairs on the remaining vertices specify a subgraph $H$ of $G$ with at most $2s$ nonisolated vertices. To trade the probability of guessing a separator against the cost of sweeping its pieces, choose
\[
\delta=\min\{a^{-2},u/(8s\log(128/\beta))\},\qquad
 R=\lceil1/\delta\rceil+
       \left\lceil\frac{\log(2+2s\delta)}{\log(1+\delta)}\right\rceil.
\]

Start with the induced graph on the nonisolated vertices. From any remaining vertex, grow balls $B_i$ in the current graph. For some $i<R$, the next shell $B_{i+1}\setminus B_i$ has size at most $\delta|B_i|$. Otherwise the first $\lceil1/\delta\rceil$ steps each add at least one vertex, so the ball has size at least $1/\delta$. The remaining steps multiply its size by at least $2+2s\delta$, impossible on at most $2s$ vertices. In particular
\[
R=O(\delta^{-1}\log(2+s\delta))
   =O_{\beta,\varepsilon_0}((s/u)\log(2+u)),
\]
using $u=O_{\beta,\varepsilon_0}(s)$ and $s\delta=O(u)$. Retain $B_i$ as one piece, add the shell to a set $S$, and remove both from the current graph. Iterate to exhaustion. Take the original isolates as singleton pieces. Thus $|S|\le2\delta s$, there are no $H$-edges between distinct pieces, and each piece is contained in a radius-$R$ ball of $G$ about its chosen center.

\noindent\textbf{A block independent of the installation.} Choose a uniform $g$-subset of all $n$ tiles and guard every site in it, where $g=\lfloor\beta N/(8a^2)\rfloor$. Since $b\le 2\beta N$ for large $N$ and $s\le b/128$, $|S|\le2\delta s\le\beta N/(32a^2)\le g/2$. Also $g/(2n)\ge\beta/128$. Sampling without replacement therefore covers $S$ with probability at least
\[
(g/(2n))^{|S|}\ge (\beta/128)^{2\delta s}
 \ge (\varepsilon/T)^{1/4}=:p_0 .
\]

To sweep the pieces without learning them, list the radius-$R$ balls of $G$ in public order, one for each possible center. Each has at most $\sum_{i=0}^R\Delta_{\rm tile}^i\le2\Delta_{\rm tile}^R$ tiles. Put
\[
q=\left\lfloor\frac{\beta N}{4a^2\Delta_{\rm tile}^R}\right\rfloor.
\]

When $q\ge1$, depolarize all sites of up to $q$ successive balls per tick, using $L_{\mathrm{block}}=\lceil n/q\rceil$ ticks and padding if necessary. The three guards cost at most $3\beta N/8$ and the sweep at most $\beta N/2$ sites per tick. Intersections are charged at most once in the actual attack.

\noindent\textbf{Why coverage suffices.} If the guessed set covers $S$, a gate touching two unguarded sites stays in one piece. Assign each piece the slot that sweeps its center's ball. In the rank-one refinement of \hyperlink{sec-a}{Appendix~A} every guarded site is cut after every layer and every unguarded site is cut at its piece's slot.

Include identities on idle sites. A gate touching an unguarded site belongs to the input side through its piece's slot and to the output side thereafter. Assign gates on guarded sites alone to the input side. All first-layer gates then lie on the input side. Every change of side is cut, including at the terminal boundary. Thus the branch map has rank at most one even after composition with earlier operations and recovery. The normalized Bell overlap is at most $2^{-k}$.

\noindent\textbf{Repetition.} For $q\ge1$ run $J_{\mathrm{block}}=\lfloor T/L_{\mathrm{block}}\rfloor$ independent blocks and leave trailing slots untouched. Conditional on the installation, coverage depends only on the independently sampled sets. Averaging first over those sets and then over installations gives
\[
\varepsilon\ge 1-F_{\mathrm{e}}\ge
 \tfrac12\big(1-(1-p_0)^{J_{\mathrm{block}}}\big).
\]

The left inequality follows because all sets are sampled independently of the controller, and the depolarizations mix predetermined admissible Pauli sequences. Hence
\[
J_{\mathrm{block}}p_0\le-\log(1-2\varepsilon)
 \le\frac{2\varepsilon}{1-2\varepsilon_0},
 \qquad
 \frac{T}{L_{\mathrm{block}}}<1+
 \frac{2\varepsilon^{3/4}T^{1/4}}{1-2\varepsilon_0}.
\]

Thus $T^{3/4}\lesssim_{\varepsilon_0}L_{\mathrm{block}} \le1+32\Delta_{\rm tile}^R/\beta$, including the case of no full block. The upper bound uses $\lfloor x\rfloor\ge x/2$ for $x\ge1$. In the other case $q=0$ gives $\Delta_{\rm tile}^R>\beta N/(4a^2)$ directly. In both cases $R\log\Delta_{\rm tile}\gtrsim_{\beta,\varepsilon_0}\min\{z,\log N\}$, since $R\log\Delta_{\rm tile}\ge\log2$ absorbs a fixed additive loss. Substitute the bound on $R$ and use $\log\Delta_{\rm tile}=O_\beta(\log(2+A/N))$ to obtain \eqref{eq-k-1}.\nobreak\hspace{.45em}$\square$

\subsection{Routing one address digit at a time}
\hypertarget{cat-proof2}{}\hypertarget{sec-k-2}{}%
\noindent\hypertarget{theorem-k-2}{}\textbf{Theorem K.2 (catalog upper bound).} There is an absolute $\gamma>0$ with the following property. For each fixed integer $r\ge1$, take the positive-error range of \hyperlink{theorem-1}{Theorem~1} with $\beta\le\gamma/r$. Put $M_*=\min\{N,k+\log(T/\varepsilon)\}$. Take the constants in Theorem~1 small enough that $\rho_0\le\rho$ and $\beta_0\le c/2$ in Theorem~3. There is a secret matching memory with $\epsilon_\diamond\le\varepsilon$ and
\[
s=O_r(M_*),\qquad A=O_r\!\left(N(N/M_*)^{1/r}\right).
\]

One can use a public input on $O_r(M_*)$ sites. Alternatively, a public input distributed over the candidate sites gives the same bounds with maximum catalog degree $O_r((N/M_*)^{1/r})$.

\noindent\textbf{Construction.} Give each virtual vertex an independent secret address (\hyperref[fig-4]{Fig.~\ref*{fig-4}}). To connect two selected ports, change one digit per hop, following the address rule of a butterfly network \cite[Sec. 2]{bib-73}. Separate relay pools and distinct entry and exit sites let these paths coexist in a matching. This reduces the number of possible partners at each port. A parallel sequence of Bell measurements transfers a state along a route and back, with a clock of 17 ticks per simulated unitary layer independent of $r$. This uses distance-independent private classical feedback between layers. A circuit of SWAPs alone gives a second clock of $2r+9$ ticks.

\emph{Proof.} Apply \hyperlink{theorem-3}{Theorem~3} with allowance $M$ to a sufficiently large square of $M$ virtual wires, including all correction workspace. The memory has rate $\rho$, initial error radius $\lfloor\tau M\rfloor$, and per-layer tolerance $\lfloor cM\rfloor$. Its entire interaction graph has degree at most five. Orient each edge once and write $E$ for this edge set. The orientation sets the order of the sites on a route.

\noindent\textbf{Physical sites and installation.} Let $a_r=5r+1$. First assume $M\le N/(2a_r)$, and take $D$ to be the largest power of two at most $N/(2a_r M)$. Thus $MD\ge N/(4a_r)$. Along a grid path traversing successive rows in alternating directions, reserve $M$ public sources and a pool of $D$ consecutive six-site cells per virtual vertex. For every oriented edge, reserve a separate pool of $D$ two-site cells at each of $r-1$ intermediate positions. The pools are disjoint and
\[
M+6MD+2(r-1)|E|D\le M+a_r MD\le N.
\]

Sample an independent uniform $\log_2D$-bit label $x_u$ for each vertex $u$. Split the bits in fixed order into $r$ digits with lengths differing by at most one, allowing empty digits. In the pool of vertex $u$ select cell $x_u$. For edge $uv$ the labels along its route are
\[
y_i=(x_{v,1},\ldots,x_{v,i},x_{u,i+1},\ldots,x_{u,r}),
 \qquad 0\le i\le r .
\]

The endpoints are $x_u,x_v$. At each intermediate position $i$ select cell $y_i$ in that edge's pool. Each label is marginally uniform (\hyperref[fig-4]{Fig.~\ref*{fig-4}}).

Site zero in a vertex cell receives its source link and holds the virtual state. Assign the other five sites as distinct ports for the incident edges. An intermediate cell has a separate entry and exit joined by a grid edge. Install a pair for each transition along the route, joining the starting port or prior exit to the next entry or ending port. Omit every pair already adjacent on the grid, including any such source link. Endpoints are disjoint throughout the installation. Only the changing digit can vary given the previous label, giving at most $2^{\lceil(\log_2 D)/r\rceil}\le2D^{1/r}$ choices, also in reverse. Thus
\[
s\le M+r|E|,\qquad A\le MD+2r|E|D^{1+1/r}.
\]

\noindent\textbf{A fixed circuit clock.} The public encoder puts the virtual block at the sources, with unused sites initialized to zero. Swap all sources into the chosen cells in tick one. For a disjoint virtual unitary layer, move the paired states to their ports by local SWAPs in five parallel ticks with idle padding. Write $v_0,\ldots,v_{2r-1}$ for the successive sites from port to port. All active paths are disjoint.

For $r>1$ use three ticks to teleport the state at $v_0$ to $v_{2r-2}$ \cite{bib-63,bib-67}. In the first tick prepare fresh Bell pairs on $(v_{2i-1},v_{2i})$ for $1\le i<r$ by two-site replacement channels on the grid. In the second tick perform Bell measurements on all $(v_{2i-2},v_{2i-1})$ for $1\le i<r$, recording the outcomes privately and resetting each measured pair to zero in the measurement instrument. Use the outcomes in the third tick to correct $v_{2r-2}$. Indeed, with $|\Phi\rangle=(|00\rangle+|11\rangle)/\sqrt2$, a measurement bra $\langle\Phi|(P_i\otimes I)$ for $P_i\in\{I,X,Z,XZ\}$ gives the map $P_i/2$ to the other half of a fresh pair. Contracting the disjoint bras along the path gives $2^{-(r-1)}P_{r-1}\cdots P_1$, even for input entangled with a reference. Apply the inverse Pauli product.

Use one tick for the intended gate on $(v_{2r-2},v_{2r-1})$ and for single-wire gates on stationary states. Teleport back along the reversed path from $v_{2r-2}$ to $v_0$ in three ticks, now preparing fresh pairs on the transition edges and measuring on the grid. Undo the five ticks of local moves. For $r=1$ both transfers are idle. This gives $p=17$ ticks for any unitary layer. A reset layer uses one tick on the specified virtual scratch. All group boundaries are independent of the draw and outcomes. If storage stops inside a group, terminal recovery completes the remaining operations ideally, including any pending measurements and corrections.

One may instead advance both states inward by $r-1$ parallel SWAP steps, perform the gate on the middle edge and reverse the moves. With the same endpoint moves and single-wire timing this gives $p=2r+9$ without any Bell operations. Use either clock throughout.

\noindent\textbf{Fault support.} Use independent fresh Pauli masks on all $N$ sites at every tick as in \hyperlink{sec-5-1}{Sec.~5.1}, removing the final mask before recovery. Fold the masks into every instrument, including preparations, measurements and idles. Only a later tick or recovery uses a Bell outcome, and no measurement record reaches the adversary. This uses $2NT$ private mask bits in addition to $M\log_2D$ placement bits. Fix a Pauli path from \hyperlink{lemma-3}{Lemma~3}. Its distribution is independent of the placement and logical input. In each group of ticks simulating one layer, let $U$ be the union of the executed fault supports, so $|U|\le pb$. Count each active pair with all its intermediate cells as one job, including both endpoint cells. Every other vertex is a singleton job. Loading and reset use only singleton jobs. A job is hit if $U$ meets any of its selected cells.

At every completed group boundary, the data are back at site zero of the selected endpoint cells. Within each endpoint cell the moves permute wire labels and then undo the permutation. Spectator labels only encounter SWAPs and tensor Paulis. In the teleportation circuit the first use of every relay in the group replaces its old state. The return trip likewise replaces every measured site that it reuses. Thus old relay faults cannot enter a new transfer. In the SWAP circuit the relay spectators just return to their places. These facts hold also after ideal completion at a stop.

Consequently, on the fixed path, summing the private outcomes and discarding the spent auxiliaries gives a channel $\mathcal E_j$ on the one or two virtual operands of job $j$. The group channel factors over jobs since their quantum operations and classical corrections are local to the job. This tensor product acts on arbitrary joint inputs. For an unhit job $\mathcal E_j$ equals the intended unitary channel $\mathcal V_j$. For a hit job write $\mathcal E_j=(\mathcal E_j\circ\mathcal V_j^{-1})\circ\mathcal V_j$. The residual channel after the ideal layer therefore has Kraus operators supported on at most two virtual wires per hit, as required by \eqref{eq-1}. No inverse is needed for a reset or for loading. The fault follows the reset or the transfer out of the sources, so these groups charge at most one virtual wire per hit. At loading this is an initial deviation, covered by the initial radius.

\noindent\textbf{Sampling and parameter choice.} Within one group the jobs depend on disjoint sets of vertex draws, so their hit indicators are independent. Within a job the labels can be correlated. Each site in a relevant pool belongs to a selected cell with probability $1/D$. A union bound over the disjoint pools gives $\sum_j p_j\le |U|/D$ for the job hit probabilities $p_j$. Set $\theta=\min\{c/2,\tau,1/4\}$ and $h=\lfloor\theta M\rfloor+1$. The probability of at least $h$ hits is bounded by $(\sum_j p_j)^h/h!$ by summing over $h$-subsets. Fewer hits in every group put all errors within the virtual guarantees, including recovery at virtual time zero. Such paths and placements give the identity channel. There are at most $T$ groups. Using the input-independent mixture and a union bound, with no independence between groups required, gives
\[
\epsilon_\diamond
 \le T\left(\frac{epb}{Dh}\right)^h
 \le T\left(\frac{4ea_r p b}{\theta N}\right)^h .
\]

It suffices that $\beta\le\theta/(16ea_r p)$, making the last base at most $1/2$ for large $N$. Since $a_r\le6r$, the teleportation clock allows $\gamma=\theta/(1632e)$. The SWAP clock alone gives a sufficient threshold of order $r^{-2}$. Choose the least square $M$ at least the fixed cutoff of Theorem~3, $k/\rho$ and $\theta^{-1}\log_2(T/\varepsilon)$. The bound is then at most $\varepsilon$. In this case $M=\Theta(M_*)$, giving the stated counts. If $M>N/(2a_r)$, square rounding gives $M_*=\Omega_r(N)$. Use the exact public memory of Theorem~3 on all $N$ sites, with a single possible matching and catalog degree at most one.

\noindent\textbf{Removing the source links.} Use the \hyperlink{cat}{distributed input of Sec.~8.1} over the $D$ sites numbered zero in each pool. In layer one measure all but the chosen site in the $X$ basis. The deferred parity correction commutes through the first Pauli fault up to sign, so the loading charge is unchanged. Each remaining catalog port belongs to one digit transition, giving degree at most $2D^{1/r}$.\nobreak\hspace{.45em}$\square$

\subsection{Expansion of the catalog after grouping sites}
\hypertarget{cat-proof3}{}\hypertarget{sec-k-3}{}%
\noindent\textbf{Proof of \hyperlink{theorem-4}{Theorem~4}.} Write $G$ for the public union of the grid and the entire catalog. Write $p(H)$ for the minimum, over vertex orders of $H$, of the largest \emph{inside} prefix boundary in \eqref{eq-i-1}. Taking $G$ as the ordinary graph in Appendix I sets $s=0$ and allows all pair choices in the protocol.

First we prove $p(G)\ge c_*N$ for some $c_*>0$ depending on the fixed parameters. In the positive-error case take the first $w=\lceil(1/2+\delta)N/b\rceil$ ticks as a common window. Apply the balanced estimate \eqref{eq-i-14} at $f=1-\varepsilon_0$ to an order realizing $p(G)$. The guard cost is at most $p(G)$. As $w=O_{\beta,\delta}(1)$, we have
\[
p(G)> b-N/(2w)-O_{\beta,\delta,\varepsilon_0}(\sqrt N)
 \ge \frac{2\delta}{1+2\delta}b-O_{\beta,\delta,\varepsilon_0}(\sqrt N).
\]

For exact recovery at $w=\lceil(1/4+\delta)N/b\rceil$, \eqref{eq-i-2} instead implies $10p(G)\ge b-(N-k)/(4w)\ge 4\delta b/(1+4\delta)$. These attacks require no observation of the actual edges.

Choose $0<c_*\le1$ as above. Tile the square into squares of side $a=\lceil16/c_*\rceil$ with shorter boundary rectangles if needed. Form the simple graph of catalog pairs between distinct tiles. Remove tiles of degree above $\Delta_{\rm tile}=\max\{1,\lceil8a^2 A/(c_*N)\rceil\}$, leaving a graph $H$. The union of the removed tiles contains at most $2Aa^2/\Delta_{\rm tile}\le c_*N/4$ sites. At most $4N/a\le c_*N/4$ sites lie on the two sides of grid seams. Order these two sets of sites first. Next list each remaining tile's unlisted sites together, following a minimizing order of $H$. Between different remaining tiles only catalog edges can contribute to a new boundary. At a partial tile count its entire area and the boundary of the preceding complete tiles. Thus
\[
c_*N\le p(G)\le c_*N/2+a^2(p(H)+1).
\]

For large $N$, $p(H)\ge \xi N$ with $\xi=c_* /(4a^2)$.

Suppose a graph $H$ on $n\le N$ vertices has no induced subgraph on more than $t$ vertices with external vertex expansion at least $\eta$. Then $p(H)\le t+\eta n$. Indeed for $n\le t$ any order works. Otherwise choose a nonempty set $X$ of size at most $n/2$ whose external neighborhood $Y$ has size less than $\eta|X|$. Order $Y$ first, followed by recursive orders of $X$ and of the remaining vertices. The two latter parts have no edges between them. Their individual sizes are at most $n-|X|$, so the boundary never exceeds $|Y|+t+\eta(n-|X|)\le t+\eta n$. Taking $t=\xi N/3$ and $\eta=\xi/3$ contradicts $p(H)\ge\xi N$. The desired induced subgraph has degree at most $\Delta_{\rm tile}$.\nobreak\hspace{.45em}$\square$

\subsection{Permutation tables and a prescribed input region}
\hypertarget{sec-k-4}{}%
At the short duration in Section~3.3, a constant installation suffices for one qubit at fixed accuracy. The required number of partners at a site depends on where that qubit starts. Use the public source $U$ of area $F$ and product exterior from Section~9.

\smallskip
\noindent\hypertarget{theorem-k-3}{}\textbf{Theorem K.3 (one prescribed input region).} Use the secret matching model without reports. Fix $0<\beta\le\beta_0$ and $0<\varepsilon_0<1/2$, decreasing the constants $\beta_0,\rho_0$ of Theorem~1 if necessary. For all sufficiently large $N=m^2$, let $b=\lceil\beta N\rceil$, $1\le k\le\rho_0N$, $T\ge1$ an integer and $0<\varepsilon\le\varepsilon_0$. Put
\[
 M_*=\min\{N,k+\log(T/\varepsilon)\},\qquad
 B_*=\min\{T/\varepsilon,N/M_*\}.
\]

With unrestricted public encoding, one protocol achieves
\[
 s=O(M_*),\qquad A=O(NB_*),\qquad \Delta=O(B_*).
\]

There is a square $M=O(k+\log(T/\varepsilon))$, specified in the proof, for which the following also holds. If $N\ge96M$, then for \textbf{each} prescribed $U$ of area $M\le F\le N$, the same bounds on $s,A$ hold with
\[
 \Delta=O\bigl(\max\{B_*,N/F\}\bigr).
\]

The catalog may depend on $U$. The public isometry is common to all draws. For every causal attack in \eqref{eq-1}, the half diamond error of the averaged channel is at most $\varepsilon$ at each prescribed prefix of this protocol.

In particular, take $\varepsilon_0=1/4$ and fix
\[
 k=1,\qquad T=T_0=\lceil3/(4\beta)\rceil,\qquad \varepsilon=0.01 .
\]

For every $M\le F\le N$ one protocol attains all three orders below, and each is necessary even under the weaker requirement $F_{\rm e}\ge0.99$ at $T_0$.
\[
 s=\Theta_\beta(1),\qquad A=\Theta_\beta(N),\qquad
 \Delta=\Theta_\beta(N/F).
\]

The quantitative version of the catalog lower bound is $A\ge(2\beta/3)N-O_\beta(\sqrt N)$ by \eqref{eq-i-16}. Thus a linear catalog can serve a constant-size input region large enough for the virtual block. Some site then needs linearly many partners. A region of area proportional to $N$ permits bounded degree. The construction uses the probabilistic method to choose the public tables.

\noindent\textbf{Proof idea.} Each row of a table assigns a permutation of the candidate labels to every wire. Each port then has at most one partner per row. We show that a uniform draw of a row and a column gives a low frequency of failures simultaneously for every small fault set. This is a one-sided version of the sampling problem for position-dependent tests \cite[Definition 2]{bib-74} with a permutation constraint.

\noindent\textbf{Proof of Theorem~K.3.} Let $c,\tau,\rho$ and $M_0$ be the constants and square-size cutoff of Theorem~3. Set $\theta=\min\{c/2,\tau,1/4\}$. Take $\rho_0\le\rho$ and $\beta_0<\min\{1/4,c,\theta/(352e)\}$, so that for all large $N$,
\[
 b\le\lfloor cN\rfloor,\qquad 176eb/(\theta N)\le1/2.
\]

Choose the least square $M$ at least
\[
 \max\{M_0,k/\rho,2\theta^{-1}\log_2(eT/\varepsilon)\}.
\]

Rounding a number $x\ge1$ up to a square costs at most a factor four. Thus $M\asymp k+\log(T/\varepsilon)$. If $M>N/96$, then $M_*=\Omega(N)$. With unrestricted input, Theorem~3 on all $N$ sites with allowance $N$ gives exact recovery using just one public matching, so $s,A\le N/2$ and $\Delta\le1$. This proves the asserted bounds in that branch.

\noindent\textbf{Pools and ports.} Assume $N\ge96M$ and use Theorem~3 with allowance $M$ on the virtual block. Let
\[
 h=\lfloor\theta M\rfloor+1,\qquad B=\left\lceil\frac{64T}{\theta\varepsilon}\right\rceil .
\]

Each virtual wire $v$ has a pool of $D$ six-site cells along a grid path, all $MD$ cells disjoint, with $MD\ge N/16$. For a prescribed region reserve
\[
 R=\min\{\lfloor F/M\rfloor,\lfloor N/(48M)\rfloor\},\qquad
 D=\lfloor N/(8M)\rfloor,
\]
where $R$ counts source sites per wire in $U$. Choose $MR$ distinct sources and partition them into the $M$ groups. Divide a snake path through the grid into consecutive six-site cells and discard any cell meeting a source. At least $\lfloor N/6\rfloor-MR\ge MD$ remain, and $MD\ge N/16$. Unused sites of $U$ may host cells. In each pool assign its $D$ labels as evenly as possible to its $R$ sources. For unrestricted input we may instead use the same $D$ with no separate sources, placing the input directly on the sites numbered zero in each pool.

Assign the at most five neighbors of each virtual vertex distinct ports numbered one through five. Once a cell is chosen in each pool, connect the two designated ports for every virtual edge. With separate sources also connect each selected site zero to the source assigned to its label. These pairs form a matching, fixed throughout storage. Count a pair already on the grid only as a grid edge.

\noindent\textbf{A table uniform over fault sets.} Write $[n]=\{1,\ldots,n\}$. Independently for each $v\in[M]$ and $i\in[B]$, sample a uniform permutation $\pi_{v,i}$ of $[D]$ for the public table. In a run the only placement choice is a private uniform index $(i,j)\in[B]\times[D]$ drawn before encoding. Wire $v$ uses label $\pi_{v,i}(j)$. Indices retain their multiplicities even if they describe the same matching.

For any physical set $V$ of size at most $11b$, call an index bad if at least $h$ selected cells meet $V$. We claim there is a table for which at most an $\varepsilon/T$ fraction of indices are bad for each such $V$. Let $p_v$ be the fraction of cells meeting $V$ in pool $v$, so $\sum_v p_v\le |V|/D$. Fix
\[
 q=\lfloor\varepsilon BD/T\rfloor+1
\]
distinct indices and prescribe a witness set of $h$ hit vertices for each. Here $1\le q\le BD$ and $1\le h\le M$. For fixed $(v,i)$ the $\ell$ specified columns are distinct. With $(z)_\ell$ denoting a falling factorial, the probability that they all hit is $(Dp_v)_\ell/(D)_\ell\le p_v^\ell$ by sampling without replacement. The probability is zero if fewer than $\ell$ labels are hit. Multiplying over independent permutations and summing over witnesses bounds the probability that all $q$ indices are bad by
\[
 \left(\sum_{\substack{H\subseteq[M]\\ |H|=h}}\prod_{v\in H}p_v\right)^q
 \le \left(\frac{(\sum_v p_v)^h}{h!}\right)^q
 \le \left(\frac{e|V|}{Dh}\right)^{hq}
 \le 2^{-hq}.
\]

The last inequality uses $Dh\ge\theta N/16$. A union bound over physical sets and index sets costs at most
\[
 2^N\binom{BD}{q}2^{-hq}
 \le 2^N\left((eT/\varepsilon)2^{-h}\right)^q
 \le 2^{N-hq/2}<1,
\]
since $h\ge2\log_2(eT/\varepsilon)$ and $hq/2>\theta M\varepsilon BD/(2T)\ge32MD\ge2N$. Fix a table outside this event. This argument applies to any arrangement of disjoint cells with $MD\ge N/16$.

\noindent\textbf{Loading and correction.} Apply the public isometry $|z\rangle\mapsto |z\rangle^{\otimes R}$, $z\in\{0,1\}$, separately to each encoded virtual wire including scratch, using its $R$ sources. Initialize all remaining sites to zero. In layer one swap the designated source in each group into the chosen cell at site zero and simultaneously measure the other sources in the $X$ basis. With direct distributed input use $D$ in place of $R$ and leave the selected site zero in place. In the source version a record of minus parity $w$ gives the branch map $2^{-(R-1)/2}Z^w$ to the target, by evaluating on the two basis states. This identity extends to entangled inputs. The direct version has the same formula with $D$.

Apply fresh masks to all sites as in Lemma~3. The Pauli path law is common to all table indices and inputs. After unmasking in the next layer or at recovery, apply the parity correction, which commutes through the first Pauli fault up to sign.

At a prescribed prefix $u\le T$ fix the path $P_1,\ldots,P_u$ and test all windows
\[
 V_a=\bigcup_{t=a}^{\min\{u,a+10\}}\operatorname{supp}(P_t),
 \qquad 1\le a\le u .
\]

Each window has at most $11b$ sites, and every executed group lies in the window beginning at its first tick. This includes loading, single-tick resets and an interrupted final group. The fraction of indices bad on any window is therefore at most $u\varepsilon/T$. As in Section~5.3, complete the interrupted group ideally. In the restored wire labels a fault in a selected cell reaches at most its virtual wire and its single partner.

For every passing index, the initial deviation and each reset error have weight at most $h-1\le\min\{\lfloor\tau M\rfloor,\lfloor cM\rfloor\}$. A unitary layer incurs at most $2(h-1)\le\lfloor cM\rfloor$ new errors, by Pauli expansion on the affected wires. Apply the time-zero decoder of Appendix~B.6 after loading or Theorem~3 thereafter. Each passing path and index gives the identity after summing all outcomes. As in \eqref{eq-12}, the remaining input-independent mass bounds the half diamond error at this prefix by $u\varepsilon/T$.

\noindent\textbf{Counting and necessity.} Each port assigned to a correction edge occurs in exactly one column per $i$ and has a fixed virtual neighbor. Hence it has at most $\min\{B,D\}$ partners. Source sites, zero sites and correction ports are disjoint, giving
\[
 s\le 7M/2,\qquad A\le MD+(5M/2)D\min\{B,D\},\qquad
 \Delta\le\max\{\lceil D/R\rceil,\min\{B,D\}\}.
\]

Direct input drops the loading terms $M$, $MD$ and $\lceil D/R\rceil$, respectively. Since $R\ge F/(96M)$, $\lceil D/R\rceil\le13N/F$. Together with $M\asymp M_*$ and $D\asymp N/M$ this proves the upper bounds.

At $T_0$ in the example above, $M,B$ are constants and $T_0\ge\lceil3N/(4b)\rceil$. Theorem~4 with $\delta=1/4$ gives $A=\Omega_\beta(N)$ because a linear number of tiles in its induced subgraph each have a neighbor there. Thus $s,\Delta\ge1$. For the degree bound let $G$ be the catalog graph and let $W$ contain $U$, its grid neighbors and its neighbors in $G$, with no other sites. If $|W|\le b$, depolarize all of $W$ in slot one. Every first-layer operation touching $U$ has all its outputs in $W$. At fixed private choices and refined records, the exterior product initialization and disjoint gates leave the other outputs dependent on the input only through classical records. After depolarization the reference is separable from the processor and records. No subsequent recovery can yield Bell overlap above $1/2$. This attack is a mixture of predetermined legal Pauli sequences. Hence
\[
 b<|W|\le5F+\sum_{x\in U}\deg_G(x)\le(5+\Delta)F\le6\Delta F .
\]

The first strict inequality needs only one slot and fidelity above $1/2$. The final inequality uses $\Delta\ge1$ at the example duration.\nobreak\hspace{.45em}$\square$

\subsection{A common catalog for all input regions}
\hypertarget{sec-k-5}{}%
Suppose the hardware is chosen before the location of the input region is specified. Once $U$ is announced publicly, the controller can use an encoder and a distribution of matchings tailored to $U$. The hardware must contain every pair that could be installed for any allowed $U$. Denote its edge count and maximum degree by $A_{\rm all},\Delta_{\rm all}$, and those of the catalog for a particular $U$ by $A_U,\Delta_U$. As before these count only extra pairs.

\smallskip
\noindent\hypertarget{theorem-k-4}{}\textbf{Theorem K.4 (a common catalog).} Fix the parameters $k=1$, $T=T_0$, $\varepsilon=0.01$ and sufficiently small fixed $\beta>0$ of Theorem~K.3. There is a constant $M_{\rm c}=M_{\rm c}(\beta)$ such that for all sufficiently large squares $N$ and each $M_{\rm c}\le F\le N$, a single graph supports every $U$ of size $F$ with
\[
 s=O_\beta(1),\qquad A_U=O_\beta(N),\qquad
 A_{\rm all}=O_\beta(N^2/F),\qquad \Delta_{\rm all}=O_\beta(N/F).
\]

These orders are all necessary. In this construction $\Delta_U=\Theta_\beta(N/F)$ for each $U$. The graph also suffices for all larger regions by using an $F$-site subset. The encoder for a given $U$ is public and independent of the private draw. The error and converse criteria are those of Theorem~K.3.

The lower bound tests the $F$ least connected sites. For the upper bound, each possible group of sources must collectively reach almost all labels in its target pool, a neighborhood condition familiar from dispersers \cite[Definition 1.8]{bib-75}. Random injections control the degrees on both sides. Once $U$ is specified we discard inaccessible placements before drawing the matching.

The distinction between one prescribed region and all regions of the same area is summarized in \hyperref[table-8]{Table~\ref*{table-8}}.

\noindent\textbf{Proof of Theorem~K.4.} For necessity, take the $F$ sites of smallest degree in the common graph. Their degree sum is at most $2A_{\rm all}F/N$. The first-slot argument of Theorem~K.3 for this region gives
\[
 \beta N\le b<5F+2A_{\rm all}F/N .
\]

If $F\le\beta N/10$ then $A_{\rm all}>\beta N^2/(4F)$. Otherwise $N^2/F<10N/\beta$, and Theorem~4 already gives $A_{\rm all}\ge A_U=\Omega_\beta(N)$. The remaining lower bounds follow for each $U$ from Theorem~K.3.

\noindent\textbf{Fixed target pools.} Apply the choices of $M,B,h$ in Theorem~K.3 with error parameter $\eta=\varepsilon/2$, and take $M_{\rm c}=M$. Both $M$ and $B$ are constants. For $M\le F<2M$, the graph of all extra pairs already has the required bounds, since $F$ is bounded in terms of $\beta$. For each $U$ use Theorem~K.3 inside that graph.

Now let $F\ge2M$ and $N\ge96M$. Cut a snake path into two consecutive parts whose sizes differ by at most one. Prepare both orientations of the following construction. In each orientation one part $X$ contains possible sources and the other part $Y$ contains targets. In $Y$ fix $M$ disjoint pools of
\[
 D=\lceil N/(16M)\rceil
\]
six-site cells each. They fit since $6MD\le 3N/8+6M\le7N/16$. For each orientation fix a public table as in Theorem~K.3 on those pools. This is possible because $MD\ge N/16$. Include its correction pairs in the common graph. In each orientation they contribute at most $(5M/2)DB$ edges and degree at most $B$.

\noindent\textbf{Connections from arbitrary source sets.} Let $n=|X|$, $r=\lfloor F/(2M)\rfloor$ and $w=\lceil D/(4M)\rceil$. We require every $r$-subset of $X$ to have neighbors at site zero of all but fewer than $w$ labels in each pool. To show existence, independently sample
\[
 d=\lceil512M^3N/F\rceil
\]
uniform injections of the entire set of $MD$ target zero sites into $X$, possible since $MD\le n$. Include the pairs of these injections. For a fixed $r$-set $S\subseteq X$ and $w$ specified zero sites in a single pool, one injection avoids all connections between them with probability at most $(1-r/n)^w$ by sampling without replacement. The probability of avoidance in all $d$ rounds is at most
\[
 \exp(-drw/n)\le\exp(-2N),
\]
using $r\ge F/(4M)$, $w\ge N/(64M^2)$ and $n\le N$. There are at most $2M\,2^N$ tests over both orientations, since the two sets are on disjoint parts. Their union has probability below one for large $N$. Fix injections passing every test. Free grid pairs remain available throughout this argument. The two orientations together give
\[
 A_{\rm all}\le 2dMD+5MDB=O_\beta(N^2/F),\qquad
 \Delta_{\rm all}\le 2d+2B=O_\beta(N/F).
\]

\noindent\textbf{Using the graph after $U$ is given.} Choose the orientation with $|U\cap X|\ge F/2$. In $U\cap X$ choose disjoint $r$-sets $S_v$, one per virtual wire, possible since $Mr\le F/2$. A label in pool $v$ is accessible if its site zero has a neighbor in $S_v$ among the chosen injection pairs. Assign each accessible label one such source by a public rule. There are at most $MD$ assigned loading pairs in this orientation for this $U$.

In each pool fewer than $w$ labels are inaccessible, hence strictly fewer than $D/(4M)$. Each label occurs once per permutation row. Discard every table index that uses any inaccessible label. By a union bound the retained fraction is greater than $3/4$. This restriction depends only on the public graph, table and region. Before encoding, draw one uniform retained index and install the corresponding matching. Use the repetition isometry on each $S_v$ and the one-tick loading procedure of Theorem~K.3. Disjoint source groups prevent conflicts even when different labels in the same pool share a source.

For every physical set of size at most $11b$, the fraction of bad indices in the restricted table is at most $(4/3)\eta/T$. Lemma~3 applies to this new public law. On each fixed path the same windows as in Theorem~K.3 therefore give total bad probability at most $4\eta/3<\varepsilon$. The resulting channel has the required half diamond bound at each prescribed prefix. The installation uses at most $7M/2$ extra pairs and $A_U\le MD+(5M/2)DB=O_\beta(N)$. Unused hardware pairs may be dropped from the union over regions.\nobreak\hspace{.45em}$\square$

The same construction permits nested catalogs at different area thresholds. For each threshold $2^jM_{\rm c}\le N$, $j\ge0$, take the union of the graphs at that and all larger thresholds in this sequence. The geometric sums leave both bounds unchanged up to a constant factor. For any given area $F\ge M_{\rm c}$, the largest threshold at most $F$ exceeds $F/2$. Its catalog therefore suffices at the stated orders. A device serving the entire range pays for the union at the smallest threshold.

\subsection{Lifetime with a linear catalog}
\hypertarget{sec-k-6}{}%
\noindent\hypertarget{comparison}{}For the comparison in \hyperref[table-4]{Table~\ref*{table-4}} take $k=1$, $T=N^2$, $\varepsilon=N^{-3}$ and an installation allowance $s=\lceil K\log N\rceil$. Fix $\beta>0$ sufficiently small for Theorem~K.2 with $r=2$, and then fix $K$ large enough for both constructions. Here $u=\log(T/\varepsilon)=5\log N$.

With $A=O(N)$, \eqref{eq-k-1} forces $s=\Omega((\log N)^2/\log\log N)$ at this horizon. If instead we keep $s=\lceil K\log N\rceil$ and $\varepsilon=N^{-3}$ and let $T$ vary, \eqref{eq-k-1} gives $\log T=O(\log\log N)$ since $\log(2+u)/u$ decreases and $u\ge3\log N$. For $T<W$ the horizon is already bounded.

The exact exponent of the minimum catalog size in \hyperref[table-4]{Table~\ref*{table-4}} is open. In particular, the condition $\beta\le\gamma/r$ limits the number of hops $r$ at fixed $\beta$. For a linear catalog we can settle the lifetime question at this accuracy. A refinement of the sweep rules out even polylogarithmic growth.

\smallskip
\noindent\hypertarget{theorem-k-5}{}\textbf{Theorem K.5 (lifetime with a linear catalog).} Use the secret matching model without reports and $b=\lceil\beta N\rceil$ for a sufficiently small fixed $\beta>0$. For fixed $c_{\rm cat}>0$ let $T_{\rm lin}$ denote the maximum feasible integer horizon under the installation allowance $s$ and $A\le c_{\rm cat}N$. Let $T_{\rm free}$ impose only the same installation allowance. Both use the same $N,k,\varepsilon$ and the fidelity criterion of Section~2. The protocol may depend on the horizon.

There is a constant $\eta>0$ such that for $s\to\infty$, $\log s=o(\log N)$ and $1\le k\le\eta s$, the following hold as $N=m^2\to\infty$. Write $E=\log(1/\varepsilon)$ for $0<\varepsilon<1/2$.

\begin{itemize}
\item If $E\ge a s$ for some fixed $a>0$, then $T_{\rm lin}=\Theta(1)$.
\item If $E\le\eta s$ and $\varepsilon\le\varepsilon_0<1/2$ for a fixed $\varepsilon_0$, then $T_{\rm free}=\exp(\Theta(s))$.
\end{itemize}

In particular, for $k=1$, $\varepsilon=N^{-3}$ and $s=\lceil K\log N\rceil$ with any sufficiently large fixed $K$, one has
\[
 T_{\rm lin}=\Theta_{\beta,K,c_{\rm cat}}(1),\qquad
 N^2\le T_{\rm free}=\exp(\Theta_{\beta,K}(\log N)).
\]

The converses use final Bell overlap against prescribed Pauli sequences. The constructions meet the half diamond criterion against \eqref{eq-1} at each prescribed prefix.

\noindent\textbf{Why the horizon is bounded.} Section~K.1 sweeps the largest possible ball around every center. A piece of large radius must itself contain many tiles. We can therefore afford to guess the centers of all large pieces, leaving only balls of bounded radius to sweep when $s/u$ and $A/N$ are bounded, with $u=\log(T/\varepsilon)$.

\noindent\textbf{A bound at variable accuracy.} Under the hypotheses of Theorem~K.1, put
\[
 u=\log(T/\varepsilon),\qquad L_A=\log(2+A/N),\qquad
 x=1+s/u,\qquad X=xL_A .
\]

At least one of the following inequalities holds, with constants depending only on $\beta,\varepsilon_0$.
\begin{equation}
 \log(N/s)\lesssim X\log(2+u)
 \qquad\text{or}\qquad
 \log T\lesssim X\log(2+X).
\label{eq-k-2}
\end{equation}

\noindent\textbf{Between fixed and inverse-polynomial accuracy.} Define $E=\log(1/\varepsilon)$ and $W=\lceil4N/b\rceil$. Two consequences locate the change in the bounds. For $T\ge W$, $A\le c_{\rm cat}N$, $1\le s\le K\log N$ and $0<\varepsilon\le\varepsilon_0<1/2$, put $L_N=\log N$. Then
\[
 \log T\lesssim_{\beta,\varepsilon_0,K,c_{\rm cat}}
 \min\!\left\{\sqrt{L_N\log(2+L_N)},\,
 \frac{L_N}{E}\log\!\left(2+\frac{L_N}{E}\right)\right\}.
\]

Indeed $u=O(s)$ by \hyperlink{sec-k-1}{Appendix~K.1}, so $X=O(L_N/u)$. The first alternative in \eqref{eq-k-2} would force $u=O(1)$ since $\log(N/s)\ge L_N/2$ eventually and $\log(2+u)/u\to0$. In either case $\log T\lesssim (L_N/u)\log(2+L_N/u)$. Use $u\ge E$ for the second bound and $u\ge\log T$ for the first. At fixed positive error this gives a subpolynomial upper bound. The constant-time conclusion of Theorem~K.5 uses the stronger accuracy assumption.

Conversely, consider the catalog needed when $T\to\infty$ and $s=O(u)$ with $s\le K\log N$, still in the range of Theorem~K.1. Writing $w=\min\{\log T,\log N\}$, one has
\[
 A\ge N\exp\!\left(\Omega\!\left(\frac{w}{\log(2+w)}\right)\right).
\]

In the first alternative of \eqref{eq-k-2}, $u=O(\log N)$ gives $L_A\gtrsim\log N/\log(2+\log N)$. In the second, $\log T\lesssim L_A\log(2+L_A)$ gives $L_A\gtrsim\log T/\log(2+\log T)$ by considering $L_A\ge\log T$ and its complement. Monotonicity of $v/\log(2+v)$ gives the assertion. Thus even arbitrarily slow divergence of the horizon rules out a linear catalog in this installation range. For fixed duration and accuracy, Theorem~K.3 allows a linear catalog.

\noindent\textbf{Proof of \eqref{eq-k-2} and Theorem~K.5.} Use the tiling and guards of \hyperlink{sec-k-1}{Appendix~K.1} with side $d=\lceil32/\beta\rceil$ and $n=\lceil m/d\rceil^2\le4N/d^2$ tiles. Guard the seams and all tiles whose degree exceeds
\[
 \Delta_{\rm tile}=\max\{2,\lceil16d^2 A/(\beta N)\rceil\}.
\]

The two costs per slot are at most $4N/d$ and $2Ad^2/\Delta_{\rm tile}$, each at most $\beta N/8$. Remove the high-degree tiles, leaving a public graph $G$. Then $\log(2\Delta_{\rm tile})=O_\beta(L_A)$.

Fix an installation for analysis. On the remaining tiles its intertile links form a subgraph $H$ of $G$ with at most $2s$ nonisolated vertices. Put
\[
 \kappa=\min\{d^{-2},1/(16\log(128/\beta))\},\qquad
 \lambda=\kappa/x,\qquad
 R=\lceil1/\lambda\rceil+
 \left\lceil\frac{\log(2+2s\lambda)}{\log(1+\lambda)}\right\rceil .
\]

Set aside the original isolates as pieces of radius zero. In the current induced graph on the other vertices grow a ball from any vertex, taking the \textbf{first} radius $i$ for which the next shell has size at most $\lambda$ times the ball size. Retain the ball as a piece $P$, put the shell in a separator $S$ and delete both. Repeat until exhausted, resolving ties by a fixed order. Without a thin shell in the first $\lceil1/\lambda\rceil$ steps, each step adds at least one vertex. The remaining steps through radius $R$ would then grow the ball past $2s$ if no thin shell occurred. Thus $i<R$ and $R=O_\beta(x\log(2+u))$, since $s\lambda\le\kappa u$. Moreover,
\[
 |S|\le2\lambda s,\qquad P\subseteq B_G(v_P,i),\qquad
 |P|\ge(1+\lambda)^i\ge \exp(\kappa i/(2x)).
\]

Here $v_P$ is the center used for $P$. The lower bound on size follows from choosing the first thin shell. No edge of $H$ joins two different retained pieces.

Guard a uniform $g$-subset of all tiles throughout the block, with $g=\lfloor\beta N/(8d^2)\rfloor$. For large $N$, the assumption $s\le b/128$ gives $|S|\le g/2$, and $g/(2n)\ge\beta/128$. Sampling without replacement covers $S$ with probability at least
\[
 (g/(2n))^{|S|}\ge \exp(-2\lambda s\log(128/\beta))\ge e^{-u/8}.
\]

\noindent\textbf{Guessing the large pieces.} For $1\le i\le R$ set
\[
 g_i=\left\lfloor\frac{\beta N}{32d^2(2\Delta_{\rm tile})^i}\right\rfloor .
\]

If $g_R<4s$, then $N/s\le (160d^2/\beta)(2\Delta_{\rm tile})^R$, proving the first inequality of \eqref{eq-k-2}. Suppose henceforth that $g_R\ge4s$. For a cutoff $I$ to be chosen, independently for each $I<i\le R$ draw a uniform $g_i$-subset of all $n$ tiles, independently also of the separator guess. For sampled centers in $G$, depolarize their entire public radius-$i$ balls in the first slot of the block. Ignore other sampled centers. A ball has at most $2\Delta_{\rm tile}^i$ tiles, so the combined additional cost in that slot is at most
\[
 \sum_{i=1}^R 2d^2\Delta_{\rm tile}^i g_i\le \beta N/16 .
\]

If $m_i$ pieces have radius $i>I$, their centers are distinct and $m_i\le2s\le g_i/2$. The probability of including them all at that radius is at least $(g_i/(2n))^{m_i}$. In particular, for a constant $C_\beta$,
\[
 \log(2n/g_i)\le \log(512/\beta)+i\log(2\Delta_{\rm tile})
 \le C_\beta(i+1)L_A .
\]

Take $I=\lceil C'_\beta x\log(2+X)\rceil$ with $C'_\beta$ sufficiently large. For every $i>I$,
\[
 16x C_\beta(i+1)L_A\le \exp(\kappa i/(2x))\le |P|
\]
for each piece of that radius. Indeed, writing $y=i/x$, the left side is at most a constant times $X^2(1+y)$ because $L_A\ge\log 2$. For $y\ge C'_\beta\log(2+X)$, the factor $e^{\kappa y/4}$ can dominate a fixed constant times $X^2$ and a second such factor can dominate $1+y$. The large pieces together use at most $2s$ vertices. Consequently the probability that all their centers are included is at least
\[
 \exp\!\left(-\sum_{i>I}m_i\log(2n/g_i)\right)
 \ge e^{-2s/(16x)}\ge e^{-u/8}.
\]

The sum runs through $R$ and an empty family succeeds with probability one.

\noindent\textbf{Sweeping the smaller pieces.} Set $j=\min\{I,R\}$. In a public order sweep all radius-$j$ balls of $G$, up to
\[
 q=\left\lfloor\frac{\beta N}{4d^2\Delta_{\rm tile}^j}\right\rfloor
\]
per slot. Here $q\ge1$ by $g_R\ge4s$. The sweep costs at most $\beta N/2$ sites per slot. The three guards, the first-slot guesses and the sweep together cost at most $15\beta N/16\le b$. Padding to $n$ centers gives a fixed block length
\[
 B=\lceil n/q\rceil\le 1+32\Delta_{\rm tile}^j/\beta,\qquad
 \log B=O_\beta(X\log(2+X)).
\]

For each fixed installation both guesses succeed with probability at least $p=e^{-u/4}=(\varepsilon/T)^{1/4}$. On this event each large piece is swept in the first slot and each smaller piece in the slot for its center. No gate touches unguarded sites in different pieces. The gate assignment of Sec.~K.1 thus cuts all indices and bounds the normalized Bell overlap by $2^{-k}\le1/2$.

Repeat for $\lfloor T/B\rfloor$ blocks, leaving trailing slots untouched. Conditional on the installation the guesses in distinct blocks are independent. Since the attack mixes predetermined Pauli sequences, we obtain
\[
 \varepsilon\ge \tfrac12(1-(1-p)^{\lfloor T/B\rfloor}),\qquad
 \lfloor T/B\rfloor p\le -\log(1-2\varepsilon)
 \le\frac{2\varepsilon}{1-2\varepsilon_0}.
\]

It follows that $T/B<1+2\varepsilon^{3/4}T^{1/4}/(1-2\varepsilon_0)$ even if no block fits. Thus $T^{3/4}\lesssim_{\varepsilon_0}B$, giving the second inequality of \eqref{eq-k-2}.

\noindent\textbf{Inverting the bound.} If $T<W=\lceil4N/b\rceil$, the horizon is already bounded. Otherwise the preliminary estimate in Appendix~K.1 gives $u=O_{\beta,\varepsilon_0}(s)$ since eventually $s\le b/128$. When $E\ge as$ we may take $\varepsilon_0=1/4$ for all large $N$. With $A\le c_{\rm cat}N$ we have $X=O_{a,c_{\rm cat}}(1)$. The first inequality of \eqref{eq-k-2} would give $\log(N/s)=O(\log(2+s))$, impossible when $\log s=o(\log N)$. The second gives $T=O_{\beta,a,c_{\rm cat}}(1)$. For a matching lower bound on lifetime, idle the public encoded block for one tick with no extra links. For sufficiently small fixed $\beta$, $b\le\tau N/2$ eventually, so Appendix~B.6 gives exact recovery.

With the catalog unrestricted the same estimate $u=O(s)$ bounds $\log T$ from above. For the reverse bound, let $C$ be a uniform upper-bound constant in Theorem~1 for the secret matching, using tolerance at most $1/4$. Take $\eta>0$ so small that $3C\eta<1$. At $T=\lfloor e^{\eta s}\rfloor$ use the stronger tolerance $\min\{\varepsilon,1/4\}$. For large $s$ the sum of width and log reliability is at most $3\eta s$ when $k,E\le\eta s$. The scheme of Section~5.3 then uses at most $s$ pairs and meets the prefix guarantee. In the example with $s=\lceil K\log N\rceil$ choose $\eta K>3$ to include the claimed horizon and accuracy. This proves Theorem~K.5.\nobreak\hspace{.45em}$\square$

\subsection{Proof of the support and entropy bounds}
\hypertarget{sec-k-7}{}%
Use the notation and hypotheses of \hyperlink{theorem-5}{Theorem~5}, including the \hyperlink{leakage}{one-time disclosure rule}. We bound the probability mass of the most likely installations, then construct matching distributions that attain the support and entropy bounds separately.

For example, take $k=1$, $T=N^2$, $\varepsilon=N^{-3}$, $s=\lceil K\log N\rceil$ with $K$ large enough, and $\ell=0$. Equation \eqref{eq-14} gives $\Theta(N^6/\log N)$ distinct matchings. Here $H_0=6\log_2 N-\log_2\log N+O(1)$ and \eqref{eq-15} gives $(1+o(1))H_0$ bits. With the fixed parameters of Section~K.4 and a sufficiently large constant allowance, the support bound \eqref{eq-14} gives $\Theta(N)$ matchings. \hyperlink{entropy-additive}{Corollary~K.1} also gives an additive estimate under a further allowance condition.

\noindent\textbf{Origin of the entropy coefficient.} On a targeted matching the sweep limits the Bell overlap to $2^{-k}$ up to an exponentially small correction. Measuring the logical basis before the first fault and storing the result classically attains $2^{-k}$ exactly. Assigning this strategy to a single high-probability matching saves entropy at a cost of $1-2^{-k}$ in conditional infidelity.

\noindent\textbf{A window for each likely installation.} Write $\kappa=2\delta/(1+2\delta)$ and $g=\lfloor\kappa b/2\rfloor$. In a window of $w$ ticks, assign at most
\[
 r=\left\lfloor\frac{\kappa b}{8s}\right\rfloor
\]
matchings to the same attack. At each tick depolarize both endpoints of every assigned pair and the ordinary prefix boundary of the column sweep. This costs at most $2sr+m\le g$ for large $N$. Choose $c_*$ small enough that $r\ge 1$ and $r\asymp_{\beta,\delta} N/s$. Sweep the entire grid in $w$ balanced batches. On each new site use an independent uniform choice of $I$ or $Z$ as in \hyperlink{short-proof}{Appendix~J}. A batch of size $v$ has $v\le\lceil N/w\rceil\le 2(1-\kappa)b+1\le2b$ for large $N$. Its mean number of nonidentity samples is $v/2$, at least $\kappa b/4$ below $b-g$. By the binomial tail in Appendix~I.5 and a union bound over the $w$ batches, the probability of any overflow in this window is at most
\[
 q=w\exp(-\kappa^2 b/16).
\]

Sample each window independently from its law conditioned on staying within budget. Implement the guards by uniform Paulis. Each complete row of attacks can then be sampled in advance.

List the distinct matchings in decreasing order of probability $p_i$, padding with zeros. Assign the first
\[
 G=2^\ell\lfloor T/w\rfloor r
\]
to a table of $2^\ell$ rows, each containing $\lfloor T/w\rfloor$ disjoint windows with capacity $r$. Disclose the row of the realized matching if assigned, and a default row otherwise. Use the attacks of that row, with no faults on any trailing ticks. This is an allowed function of the matching, including when there is just one row.

Fix an assigned matching and the legal attack samples in all other windows. Restore the unconditional batch law in its designated window, extending any unspecified controller actions by legal layers. The endpoint guards close all extra crossings and the independent batch coins give complete dephasing. With the rank-one refinements of these channels, \hyperlink{lemma-1}{Lemma~1} gives Bell overlap at most $2^{-k}$ after the entire run. Nonnegativity bounds the overlap with the conditioning restored by $2^{-k}/(1-q)$. Only the designated window contributes an overflow loss.

Average over the other windows and the matching. The guarantee for every attack implies
\[
 \sum_{i\le G}p_i\le
 \mu:=\frac{\varepsilon}{1-2^{-k}/(1-q)} .
\]

For large $N$, $\mu<1$ uniformly and $\mu\asymp\varepsilon$. The support must therefore contain more than $G$ matchings. The mean of the first $G$ probabilities dominates the mean over the support. The support therefore has size at least $G/\mu=\Omega(Z_*)$. For $i>G$ each $p_i\le\mu/G$. The tail contributes at least $(1-\mu)\log_2(G/\mu)$ bits. Since $\log_2(G/\mu)=H_0+O(1)$ and $\mu=\varepsilon/(1-2^{-k})+O(q)$ uniformly in $k$, this proves the lower bound in \eqref{eq-15}.

\noindent\textbf{A table with the required support.} Use the direct distributed input of \hyperlink{sec-k-4}{Appendix~K.4}. Design for error $\varepsilon'=2^{-\ell}\varepsilon$. Instead of choosing the least admissible square, take $M=\lfloor\sqrt{s/4}\rfloor^2$. For large enough $C$ this is at least the maximum required there, with room to double its logarithmic requirement. For small enough $c_*$ it is at most $N/96$. Thus $M\asymp s$ and $7M/2\le s$. The proof of Theorem~K.3 uses only these size inequalities. There are at most
\[
 BD=O\left(\frac{T}{\varepsilon'}\frac{N}{M}\right)=O(Z_*)
\]
indices. Several indices may yield the same matching. For each possible message, apply the corresponding attack strategy hypothetically to the entire table. By \hyperlink{lemma-3}{Lemma~3} and \hyperlink{sec-k-4}{Section~K.4}, its total bad mass at a fixed prefix is at most $\varepsilon'$. Restricting to indices that yield this message only reduces the mass. The restriction keeps complete processor channels at each path and index. Summing over messages costs at most $2^\ell\varepsilon'=\varepsilon$. This proves \eqref{eq-14}.

\noindent\textbf{Achieving the entropy coefficient.} Suppose $s,H_0\to\infty$. Set $h_*=\min\{\sqrt{s},H_0\}$ and $\xi=\varepsilon/h_*$. Run the preceding construction with error $\xi$ in place of $\varepsilon$. The extra logarithmic requirement is $\log h_*=o(s)$ and $\log_2 h_*=o(H_0)$. The same $M$ still works. The support has at most $O(Z_*h_*)$ elements.

Choose the CSS logical basis of the code in \hyperlink{sec-b-3}{Appendix~B.3}. To see explicitly why it is suitable, index the computational basis strings satisfying the $Z$ checks by $\ker H_Z$. Equal superpositions over cosets of $\operatorname{row}(H_X)$ in this kernel give the logical computational basis. Choose linear coordinates on the quotient and set the unused logical coordinates to zero. The $k$ chosen coordinates are linear parities of a physical basis string. The repetition isometry in \hyperlink{sec-k-4}{Section~K.4} preserves them by taking one copy per source coordinate. Scratch and padding can be ignored. Thus the same public encoder allows either of two first layers.

With probability $1-p$ run the table protocol, and with probability
\[
 p=\frac{\varepsilon-\xi}{1-2^{-k}-\xi}
\]
install the empty matching. In the latter branch measure the physical wires in the computational basis in layer one, before the first fault. Store the logical parities in the private classical record and return their basis state at recovery. For an input entangled with a reference the induced channel is complete logical dephasing. Indeed the supports of the logical basis vectors are disjoint, and all strings from each vector give the corresponding logical label. This channel is the uniform mixture of the $2^k$ logical $Z$ words. Its half diamond distance from the identity is at most $1-2^{-k}$ by separating the identity term, with equality on the Bell input by orthogonality.

Every disclosure function on the mixed support restricts to an allowed function on the table support. The empty branch is independent of subsequent faults, even if identified by the message. The error is at most $(1-p)\xi+p(1-2^{-k})=\varepsilon$. The entropy of the matching is at most the entropy of the branch bit plus the conditional entropy, hence at most
\[
 1+(1-p)\bigl(H_0+\log_2 h_*+O(1)\bigr)
 =\left(1-\frac{\varepsilon}{1-2^{-k}}+o(1)\right)H_0 .
\]

Coincidences of matchings can only decrease this bound. This proves \eqref{eq-15}.\nobreak\hspace{.45em}$\square$

\smallskip
\noindent\hypertarget{entropy-additive}{}\textbf{Corollary K.1 (entropy to within a bounded number of bits).} Under the hypotheses of \eqref{eq-14}, let
\[
 \alpha=\frac{\varepsilon}{1-2^{-k}},\qquad J=\log_2(1+\varepsilon H_0).
\]

If $s\ge C'(k+\ell+\log(T/\varepsilon)+J)$ for a sufficiently large constant $C'$, then
\[
 \inf H_{\rm bits}(\mathsf M)=(1-\alpha)(H_0+J)+O_{\beta,\delta,\varepsilon_0}(1).
\]

For fixed $k$ and fixed positive error, the second term is $(1-\alpha)\log_2 H_0$ up to a bounded additive error. It stays bounded when $\varepsilon H_0=O(1)$.

\noindent\textbf{Proof.} It suffices to treat sufficiently large $H_0$, since \eqref{eq-14} bounds the entropy of a feasible draw when $H_0$ is bounded. Use $G,\mu$ from the window attack and write $a=1-\mu$, $L=\log_2(G/\mu)=H_0+O(1)$. Set $x=p_{G+1}>0$ and $y=Gx/\mu\le1$. Each of the first $G$ probabilities lies in $[x,\mu_0]$ for a fixed $\mu_0<1$. By concavity of $h(v)=v\log_2(1/v)$ each contributes at least $h(x)$, since $x\le2^{-L}$ and $h(\mu_0)>0$. The remaining mass is at least $a$, with each probability at most $x$. Hence
\[
 H_{\rm bits}(\mathsf M)\ge (a+\mu y)(L+\log_2(1/y))
 \ge a\bigl(L+\log_2(1+\mu L)\bigr)-O(1).
\]

For the last step put $t=(1+\mu L)y$. Then $\mu Ly=t-y\ge t-1$ and $t-1-a\log_2 t$ is bounded below uniformly for $t>0$ and $0\le a\le1$. Now $\mu\asymp\varepsilon$, $\mu=\alpha+O(q)$ and $H_0=O(N)$ by the allowance conditions. Thus $qH_0=o(1)$, giving the lower bound.

For the reverse inequality use the same mixture with $\xi=\varepsilon/(1+\varepsilon H_0)$. The additional allowance covers $\log_2(\varepsilon/\xi)=J$. The table has support at most $O(Z_*2^J)$, and the empty branch has probability $p=\alpha+O(\xi)$ uniformly since $\varepsilon_0<1/2$. The entropy is at most $1+(1-p)(H_0+J+O(1))$. Since $\xi H_0\le1$ and $J=O(H_0)$, this proves the claim.\nobreak\hspace{.45em}$\square$

\subsection{Catalog size with delayed reports}
\hypertarget{sec-k-8}{}%
\noindent\hypertarget{cat-reports}{}A report identifies the endpoints of a past gate. The catalog then lists every possible next hop. The first uses of fresh pairs determine how many successive neighborhoods the controller can cross.

\smallskip
\noindent\hypertarget{theorem-k-6}{}\textbf{Theorem K.6 (catalog size with delayed reports).} Let $b=\lceil\beta N\rceil$ for a sufficiently small fixed $\beta>0$. Take $k\ge1$ and $0<\varepsilon\le\varepsilon_0<1/2$ with $\varepsilon_0$ fixed. The following bounds hold for sufficiently large $N=m^2$ in the secret matching model. The converses require only terminal entanglement fidelity at least $1-\varepsilon$ against causal attacks with classical records.

\emph{Fixed allowance.} Let $d=1$, $T\ge T_0=\lceil3/(4\beta)\rceil$ and fix an integer $s\ge1$ independent of $N$. Put $h_0=\lceil5/(8\beta)\rceil$, $n=T_0-h_0$ and $p=\lfloor(s-1)/(nk)\rfloor$. We have $n\ge1$ for $\beta\le1/8$. Every successful protocol with at most $s$ installed pairs satisfies
\[
 p\ge1,\qquad A=\Omega_{\beta,s}\!\left(N^{1+1/p}\right).
\]

Thus $s\le nk$ is impossible, including $s=1$. For $s>nk$, the simpler bound $A=\Omega_{\beta,s}(N^{1+1/(s-1)})$ follows from $p\le s-1$. In the range $nk<s\le2nk$, $p=1$ forces a quadratic catalog whenever storage is possible.

\emph{Variable allowance.} Put $W=\lceil4N/b\rceil$, $M_0=k+\log(T/\varepsilon)$ and take $1\le s\le c_\beta N$ for a sufficiently small constant $c_\beta>0$. For $d=1$ and $T\ge W$,
\begin{equation}
 s\log(2+A/N)\gtrsim_{\beta,\varepsilon_0}
 T M_0\log(NT/s).
\label{eq-k-3}
\end{equation}

More generally, for $d\ge1$ and $T\ge B=W-1+d$, set $J_d=\lfloor T/B\rfloor$. Then
\begin{equation}
 d s\log(2+A/N)\gtrsim_{\beta,\varepsilon_0}
 J_d\bigl(k+\log(J_d/\varepsilon)\bigr)\log(NJ_d/s).
\label{eq-k-4}
\end{equation}

\emph{Construction.} There are absolute constants $C,\gamma>0$ such that for every fixed integer $r\ge1$, if $\beta\le\gamma/r$ and $TM_0\le c_r N$ for a sufficiently small $c_r>0$, one protocol for all $d\ge1$ achieves
\begin{equation}
 s\le C r T M_0,\qquad
 A\le C N(N/M_0)^{1/r},\qquad
 \Delta\le C(N/M_0)^{1/r}.
\label{eq-k-5}
\end{equation}

It uses an unrestricted public encoder and achieves half diamond error at most $\varepsilon$ against \eqref{eq-1}, including the stopping rule of \hyperlink{causal-stop}{Proposition~D.1}. The construction works for every $T\ge1$ satisfying its area condition.

\noindent\textbf{Longer runs.} For any fixed $d\ge1$, $T\ge W-1+d$ and $TM_0=o(N)$, \eqref{eq-k-4} forces $A\ge N(N/M_0)^{\Omega(1)}$ at allowance $s=O_d(TM_0)$. Indeed $J_d\asymp_{\beta,d}T$ and $k+\log(J_d/\varepsilon)\asymp_{\beta,d}M_0$. With $r=1$, \eqref{eq-k-5} gives $A=O(N^2/M_0)$. The bounds agree in the order of $\log(2+A/N)$ and leave the exact exponent open. Larger fixed $r$ reduce the sufficient degree by changing one address digit per hop, subject to $\beta\le\gamma/r$.

\noindent\textbf{Counting new pairs.} After the \hyperlink{fixed-shells}{short sweep} finishes at $h_0$, the adversary erases a neighborhood of the surviving tiles touched by reported pairs in each of the next $n$ slots. On any history, a shell crossed by fewer than $k$ pairs in one such layer certifies a cut with fewer than $k$ surviving indices. All crossings of that shell are first uses. For growing allowances we combine the least frequently crossed shell with the \hyperlink{causal-cut}{random guards of Section~D.2}.

\noindent\textbf{Proof of \eqref{eq-k-4}.} Use the notation of \hyperlink{theorem-k-6}{Theorem~K.6} and put $J=J_d$. First suppose $1\le d\le\log N$. Divide the first $JB$ ticks into consecutive windows of length $B$, leaving trailing slots untouched. In a window of layers $l+1,\ldots,t$ write $h=t-d=l+W-1$. Thus by slot $l$ the adversary has received reports through layer $l-d$, and at slot $t$ the reports extend through layer $h$. Treat nonpositive indices as an empty history.

Tile with side $a=\lceil32/\beta\rceil$ as in \hyperlink{sec-k-1}{Appendix~K.1}. Guard both endpoints of every seam edge in every slot and all sites in tiles of intertile catalog degree greater than
\[
 \Delta_{\rm tile}=\max\{2,\lceil16a^2 A/(\beta N)\rceil\}.
\]

These cost at most $b/8$ each. A guard means complete single-site depolarization. In the current window also guard throughout all tiles touched by extra pairs reported through slot $l$. Their cost is at most $2sa^2$, so choose $c_\beta\le\beta/(512a^2)$. Remove the high-degree and previously reported tiles from the public tile graph to obtain $G$ of maximum degree at most $\Delta_{\rm tile}$. Sites on seams remain guarded even in surviving tiles.

Sweep all surviving tiles once by slot $h$ in public order, using at most $\lfloor b/(3a^2)\rfloor$ whole tiles per slot. To check capacity, the number $n$ of tiles satisfies $na^2\le(\sqrt N+a)^2=(1+o(1))N$ and
\[
 (W-1)\lfloor b/(3a^2)\rfloor a^2
 \ge (4N/b-1)(b/3-a^2)> (\sqrt N+a)^2
\]
for fixed small $\beta$ and large $N$. In slots $h,\ldots,t-1$ also depolarize independent uniform sets $H_v$ of $m_0=\lfloor b/4\rfloor$ sites. Their overlap with any other operation of the attack is harmless.

At slot $t$ let $V$ consist of the surviving tiles touched by any extra pair used in any layer through $h$, even when its other end was removed. The reports now specify $V$. Use a positive integer $r$ satisfying
\begin{equation}
 \Delta_{\rm tile}^r\le \frac{\beta N J}{128a^2s}.
\label{eq-k-6}
\end{equation}

If $|V|\le 16s/J$, erase every site of the radius-$r$ neighborhood of $V$ in $G$ at slot $t$. Otherwise skip this last erasure. A ball has at most $2\Delta_{\rm tile}^r$ tiles, so the extra cost is at most $b/4$. This slot has neither a sweep nor an extra random set. In every slot all costs together fit in $b$.

\noindent\textbf{Counting on a history.} Fix a processor history, including private choices, to certify the cut. Every extra pair contributing a surviving tile to $V$ was first used in $(l-d,h]$. An earlier use would have removed both tiles. These intervals are disjoint between windows, since $h=t-d$. Consequently $\sum |V|\le 2s$, and at most $J/8$ windows skip the last erasure.

For each window with that erasure, label surviving tiles by their distance from $V$ in $G$, allowing infinity. For $i=0,\ldots,r-1$ count the extra gates during the tail $h+1,\ldots,t$ whose two surviving tiles have distances $i$ and $i+1$. Pick a minimizing $i$, breaking ties by the smallest index, and call its count $q$. No pair counted at any shell was used through $h$. A use through $l-d$ would have removed its endpoints, and a use in $(l-d,h]$ would place both endpoints in $V$. A pair first used in the tail occurs there at most $d$ times and can be charged in only one window. Each occurrence is counted at most once over the shells, because an edge joins tiles at distance difference at most one. Thus $\sum q\le ds/r$ over the windows under consideration. At least $3J/4$ windows both perform the last erasure and have $q\le 8ds/(rJ)$.

\noindent\textbf{Cutting a shell.} Fix such a window. Each surviving tile at distance at most $i$ has its cut slot at $t$, when the entire tile is erased. Every other surviving tile has its cut slot at its sweep time, at most $h$. A gate touching an unguarded site is assigned to the input side through the cut slot of its tile and to the output side later. Gates on permanently guarded sites alone go on the input side. Here permanent means throughout this window, so wires of such sites are cut after each layer. All first-layer gates are on the input side. Before the tail every extra gate touching two surviving tiles lies in $V$. Grid gates between tiles have both sites permanently guarded. During the tail the only conflict between two unguarded operands can occur on one of the $q$ gates across the chosen shell. Assign any such conflicting gate to the output side.

With the rank-one refinement of \hyperlink{sec-k-1}{Appendix~K.1}, all changes of side are now cut except possibly the incoming and outgoing wires of the inner operand of each conflicting gate. For a conflicting gate in layer $t$, the final erasure already cuts the outgoing wire of its inner operand. Thus at most $2q$ binary indices survive. For zero surviving indices it suffices that for every counted gate at layer $v$ the inner site belongs to $H_{v-1}$ and also to $H_v$ when $v<t$. This sufficient event can include redundant requirements at permanently guarded sites. Its definition uses only processor records and the sampled sets. If $k>16ds/(rJ)$, on every history a window gives rank at most $2^{k-1}$, hence Bell overlap at most $1/2$. It follows that $ds/(rJ)\ge k/16$.

\noindent\textbf{Probability of closing the cut.} Use the extra sets in their uniform Pauli representation, leaving the other depolarizations unchanged. Conditional on the corresponding Pauli words and the processor record, the spare parts of the $H_v$ outside the word supports are independent and uniform as in \hyperlink{causal-cut}{Appendix~D.2}. In particular the graph, erasure decision and shell chosen in each window are fixed by that record. The adversary uses no information about the extra sets to choose later guards. A window fails the spare count test if some $H_v$ in it has fewer than $m_0/8$ spare sites. Its unconditional failure probability is at most $d e^{-m_0/32}$. Since $d\le\log N$, with probability at least $p=(1+2\varepsilon_0)/2$ at most $J/4$ windows fail, by Markov's inequality for large $N$.

There are then at least $J/2$ windows satisfying all three tests. At most $2s\le m_0/16$ sites are required per set and at most $2q$ per window. Conditional on the words and record, the probability of meeting all requirements in each such window is at least
\[
 z=\left(\frac{m_0}{16N}\right)^{16ds/(rJ)}.
\]

The remaining draws in distinct windows are independent. Thus with probability at least $p(1-e^{-Jz/2})$ some window has zero surviving indices. Summing out the Pauli labels preserves the event probability under rank-one refinement, since the processor record and the sampled sets suffice to define the event. As in \hyperlink{causal-cut}{Appendix~D.2}, Bell overlap on these branches is at most $2^{-k}$. Consequently $Jz\le4\varepsilon/(p-2\varepsilon_0)$. Taking logarithms and using the width estimate to absorb constants gives
\[
 ds\gtrsim_{\beta,\varepsilon_0} rJ\bigl(k+\log(J/\varepsilon)\bigr).
\]

\noindent\textbf{Eliminating the radius.} Even without \eqref{eq-k-6}, \hyperref[eq-d-1]{Section D.2, Eq. (D.1)} gives $s\gtrsim_{\beta,\varepsilon_0} J(k+\log(J/\varepsilon))$, since $J=O_\beta(T/(d+1))$ and $J\le\lfloor T/W\rfloor$. Take $r$ maximal in \eqref{eq-k-6}, allowing $r=0$ if no positive value works. Then $\log(NJ/s)\lesssim_\beta (1+r)\log \Delta_{\rm tile}$. The last two estimates and $\log \Delta_{\rm tile}=O_\beta(\log(2+A/N))$ imply \eqref{eq-k-4}. For $d>\log N$ use \eqref{eq-d-1} alone, since $J=O_{\beta,\varepsilon_0}(s)$ makes $\log(NJ/s)=O_{\beta,\varepsilon_0}(\log N)$. At $d=1$, $J\asymp_\beta T$ and the bounded additive differences in the logarithms are absorbed, giving \eqref{eq-k-3}.

\noindent\hypertarget{fixed-shells}{}\textbf{The fixed allowance at $T_0$.} For $d=1$, dephasing finishes the sweep by $h_0$. Each of the $n=T_0-h_0$ remaining slots then tests a different cut. Put $p=\lfloor(s-1)/(nk)\rfloor$, allowing $p=0$.

\emph{The attack.} Throughout the first $T_0$ slots guard the seams and high-degree tiles as above, now with
\[
 a=\lceil256/\beta\rceil,\qquad
 \Delta_{\rm tile}=\max\{2,\lceil128a^2 A/(\beta N)\rceil\}.
\]

These guards cost at most $4N/a+2Aa^2/\Delta_{\rm tile}\le b/32$ per slot. Delete only the high-degree tiles from the graph to obtain $G$. Assign all tiles to $h_0$ balanced batches of at most $N/h_0+a^2$ sites each, as in \hyperlink{short-proof}{Appendix~J}. In an auxiliary experiment, apply independent fair $I,Z$ coins to the sites of batch $j$ in slot $j$. On histories outside the original support, extend the controller by legal operations on the same matching.

Suppose
\[
 \Delta_{\rm tile}^{\,p}\le \frac{\beta N}{16a^2s}.
\]

In each slot $t=h_0+1,\ldots,T_0$, let $V_t$ contain every surviving tile touched by a pair reported by that slot, including surviving ends of pairs whose other tile was deleted. These reports cover precisely the extra pairs used through layer $t-1$. Erase the radius-$p$ neighborhood of $V_t$ in $G$. Since $|V_t|\le2s$, this costs at most $4sa^2\Delta_{\rm tile}^{\,p}\le b/4$ sites per slot. No further faults are needed after $T_0$.

\emph{Counting first uses.} Fix a history. For each of the $n$ slots $t$ and each $i=0,\ldots,p$, count the extra gates in layer $t$ joining surviving tiles at distances $i$ and $i+1$ from $V_t$. A counted pair is used for the first time at $t$, since an earlier use would place both tiles in $V_t$. It contributes to only one shell. If $V_{h_0+1}$ is empty, all distances in the first of these layers are infinite and all its counts vanish. Otherwise at least one installed pair was used by $h_0$, so the sum of the $n(p+1)$ counts is at most $s-1$. Since $s-1<n(p+1)k$, in either case some count is less than $k$.

\emph{Cutting the prefix.} Choose such a count $q<k$ and its indices $t,i$ on the fixed history. The attack needs neither index. Cut tiles within distance $i$ at slot $t$ and the remaining surviving tiles at their sweep times. Even for $i=p$ the erasure at $t$ covers the entire inner side. Earlier neighborhood erasures only cut additional wires.

Assign gates as in the proof of \eqref{eq-k-4}. A gate with one permanently guarded operand follows the other operand. Every earlier extra gate between surviving tiles has both ends in $V_t$, so conflicts occur only in layer $t$. Place each conflicting gate on the output side. Its outer input is already on that side, and its inner output is erased at $t$. Only its inner input can survive the cut. This leaves at most $q$ binary indices, with every operation after $t$ on the output side.

\emph{Returning to the fault budget.} In the \textbf{unconditional} experiment, averaging the sweep coins gives complete dephasing. With rank-one refinements of the dephasings and depolarizations, each branch map has rank at most $2^q$ even after recovery. Its normalized Bell overlap is at most $2^{q-k}\le1/2$ by \hyperlink{sec-a-2}{Section~A.2}, so $F_{\rm aux}\le1/2$.

Let $E$ be the event that every batch uses at most $9b/10$ factors of $Z$. The expected count per batch is at most $4b/5+a^2/2$. A binomial tail bound and a union bound over the $h_0$ batches give $\Pr(E)\ge1-e^{-\Omega_\beta(N)}$. Drawing the coins conditional on $E$ before storage gives a legal attack that still chooses the erasures from the actual reports. By linearity and nonnegativity as in \eqref{eq-j-1}, success would imply
\[
 \tfrac12\ge F_{\rm aux}\ge\Pr(E)(1-\varepsilon_0)>\tfrac12
\]
for large $N$. Hence $\Delta_{\rm tile}^{\,p}>\beta N/(16a^2s)$. This is impossible for $p=0$. For $p\ge1$, removing the ceiling gives
\[
 A>\frac{\beta N}{128a^2}
 \left[\left(\frac{\beta N}{16a^2s}\right)^{1/p}-1\right].
\]

Since $1\le p\le s-1$ and $s$ is fixed, the implied constant is uniform in $k$.\nobreak\hspace{.45em}$\square$

\noindent\textbf{Proof of \eqref{eq-k-5}.} Combine the digit routes of \hyperlink{cat-proof2}{Appendix~K.2} with the transfers of \hyperlink{gate-transfer}{Appendix~D.5}. To keep the union a matching we sample addresses subject to a collision constraint. The old address can become public by the transfer slot, so we charge relay faults one slot earlier, while both addresses are still hidden.

Use $M$ virtual wires as in Appendix~D.5. Here $r$ is the prescribed hop count. Let $D$ be the largest power of two at most $N/((2r+6)M)$. Along a grid path reserve for each wire $D$ loading sites, $D$ seven-site gate cells and $r-1$ pools of $D$ two-site relay cells each. The total is $(2r+6)MD\le N$, and $MD\ge N/(16r)$. Split each label into $r$ binary strings whose lengths differ by at most one as in Appendix~K.2. At $r=1$ transfers are direct.

Mask all wires from the first tick onward, including idles and resources prepared for later transfers, as in \hyperlink{sec-5-1}{Section~5.1}.

At encoding apply the repetition isometry of \hyperlink{sec-k-4}{Appendix~K.4} to each virtual wire. In tick one measure all but one privately selected loading site per wire in the $X$ basis. Fold the parity correction into the next measurement or recovery. For transfers from tick two onward assign each gate to the pool of its least-indexed operand, counting idles, so each pool serves at most one gate per tick. For a wire moving from its previous label $x$ to the current gate label $y$, use the wire's own relay pools at labels
\[
 z_i=(y_1,\ldots,y_i,x_{i+1},\ldots,x_r),\qquad 1\le i<r.
\]

Prepare a fresh Bell pair on the two adjacent sites of every such relay in tick $t-1$ for transfer in tick $t$. In tick $t$ perform all $r$ Bell measurements along the transitions in parallel, from the previous output through the relays to the incoming half of the gate resource. Use the preparations of Appendix~D.5 for the gate itself, including identity in tick two and no incoming route on a reset. For a unitary gate $U$ on $q$ wires, contraction of the Bell bras gives $2^{-rq}UP$, where $P$ is the tensor product of the ordered teleportation Pauli products along the $q$ routes (\hyperlink{cat-proof2}{Appendix~K.2}). The outcome probability is $4^{-rq}$ on any normalized input. A relay fault in slot $t-1$ inserts a Pauli in this product up to phase. The measured relay halves are discarded in layer $t$, so slot $t-1$ is their only exposure. Destination faults have the same positions relative to $U$ as in \hyperlink{gate-transfer}{Section~D.5}. The resulting map is still a scaled unitary. Thus the same pending correction rule, using the ideal product, gives an output error confined to the receiving gate. All Bell preparations use grid edges and thus leave the next address hidden from reports.

\noindent\textbf{Choosing all addresses before encoding.} For $1\le i<r$ let $Q_i$ count possible prefixes through digit $i$. Every suffix beyond $i$ has a class of $Q_i$ labels. Put $\omega=1/(128r)$. By taking $c_r$ small, ensure $Q_i\ge2/\omega$ and $T\le\omega D/(16r)$. Draw the loading labels and then the gate labels in chronological order, uniformly among the following admissible choices, independently within each tick given earlier choices.

\begin{itemize}
\item In each loading or gate pool use distinct labels. For each $i$ allow at most $\lfloor\omega Q_i\rfloor$ chosen labels in any suffix class.
\item For each incoming wire exclude any choice that would reuse one of its relay cells.
\end{itemize}

In a pool with at most $T$ past draws the first rule excludes at most a fraction $T/D+2rT/(\omega D)$, by counting full classes at each $i$. For the second rule, a previous output on the given wire came from its loading pool or a gate pool indexed by its closed virtual neighborhood, at most seven pools in all. Among all earlier routes for this wire, at most $7\omega Q_i$ have the same old suffix as $x$ at position $i$. They forbid at most that many prefixes of $y$. Over two incoming wires and all intermediate positions this excludes at most a fraction $14r\omega$. Together the rules leave at least $D/2$ labels. Different gates of the same tick have disjoint destination pools and disjoint incoming wires. The selected routes therefore form a matching, since each relay and gate cell has separate incoming and outgoing sites. Omit pairs already on the grid. Each transition changes one digit, with at most $2D^{1/r}$ possibilities in either direction per partner pool. Only a bounded number of partner pools is possible at either end by the degree-five virtual graph. Thus $s\le rTM$, $\Delta=O(D^{1/r})$ and $A=O(ND^{1/r})$.

\noindent\textbf{Destination cells.} Condition on the addresses through $t-1$ and the Pauli path through slot $t$. Reports in this prefix concern only layers through $t-1$, so its likelihood is constant over all completions of the earlier assignments by \hyperlink{fresh-cells}{Appendix~D.4}. Each current label therefore has point probabilities at most $2/D$, independently across jobs given the past assignments. For the union of at most three charged fault supports, the disjoint pools give a sum of hit probabilities at most $6b/D$. Summing products over $h$-subsets bounds the chance of at least $h$ hit loading or gate cells by $(6eb/(Dh))^h$.

\noindent\textbf{Relay cells.} For a transfer in tick $t\ge2$ fix only the assignments through $t-2$ and the path through slot $t-1$. The last report in this prefix concerns at most layer $t-2$. Both the old and the new labels retain their sequential sampling law.

Form the bipartite multigraph with old jobs on one side, new jobs on the other and one edge for each transmitted wire. Its degree is at most two. Alternating colors along its paths and even cycles, including double edges, splits the wires into two classes with distinct old and distinct new jobs in each class. For $h$ wires of one class the chance of prescribed old labels is at most $(2/D)^h$. Given the entire old assignment, the same estimate holds for prescribed new labels. Thus the joint law on these $2h$ labels is bounded pointwise by $4^h$ times the independent uniform law.

Under the uniform comparison law each intermediate address is uniform, and the $h$ routes are independent. Let $u_w$ count cells meeting the slot-$t-1$ fault support in all relay pools of wire $w$. A union bound over that wire's relays costs at most $u_w/D$. Under the actual law the probability that all $h$ routes are hit is therefore at most $\prod_w(4u_w/D)$. Since $\sum_w u_w\le b$, summing over subsets bounds the probability of at least $h$ hit routes in one class by $(4eb/(Dh))^h$.

\noindent\textbf{Choosing the block.} Take $\theta=\min\{\tau/8,c_{\rm in}/8,1/4\}$ with $c_{\rm in}$ the inner per-layer tolerance, $h=\lfloor\theta M\rfloor+1$, and $\gamma$ small enough that both bases are at most $1/2$. Indeed $6eb/(Dh)\le96erb/(\theta N)\le192e\gamma/\theta$ for sufficiently large $N$. A passing tick affects at most $2(h-1)$ outputs from destination hits and $4(h-1)$ from relay hits. Loading contributes at most $h-1$ initial deviations, so the first two ticks affect at most $7(h-1)\le\lfloor\tau M\rfloor$ wires. Each subsequent layer incurs at most $6(h-1)\le\lfloor c_{\rm in}M\rfloor$ new errors. Choose the least square $M$ above the inner cutoff, $k/\rho$ and $\theta^{-1}\log_2(3T/\varepsilon)$. Then $M=O(M_0)$ and the union bound is at most $3T2^{-\theta M}\le\varepsilon$. The union bound uses each estimate averaged over its own prefix. Since $M=O(M_0)$ with an absolute constant and $D\ge N/(16rM)$, taking $c_r$ small ensures $T\le\omega D/(16r)$ and sufficiently many prefixes for every fixed suffix. Indeed the first digit alone has at least $D^{1/r}/2$ values for fixed $r$. The stopped-path padding of \hyperlink{causal-stop}{Proposition~D.1} applies separately to these two prefix estimates. This proves \eqref{eq-k-5}.\nobreak\hspace{.45em}$\square$

\par\bigskip
\pdfbookmark[0]{References}{references}


\begin{thebibliography}{99}\small\raggedright

\item[]\hspace*{-\leftmargin}\parbox{\dimexpr\linewidth+\leftmargin\relax}{When an arXiv version is listed, theorem, equation, and section numbers refer to the PDF of that version.}

\bibitem{bib-1}
P. W. Shor, \href{https://doi.org/10.1103/PhysRevA.52.R2493}{Scheme for reducing decoherence in quantum computer memory}, Phys. Rev. A \textbf{52}, R2493--R2496 (1995).

\bibitem{bib-2}
E. Dennis, A. Kitaev, A. Landahl, and J. Preskill, \href{https://doi.org/10.1063/1.1499754}{Topological quantum memory}, J. Math. Phys. \textbf{43}, 4452--4505 (2002).

\bibitem{bib-3}
S. Bravyi, D. Poulin, and B. Terhal, \href{https://doi.org/10.1103/PhysRevLett.104.050503}{Tradeoffs for reliable quantum information storage in 2D systems}, Phys. Rev. Lett. \textbf{104}, 050503 (2010), \href{https://arxiv.org/abs/0909.5200v1}{arXiv:0909.5200v1}.

\bibitem{bib-4}
S. Dai and R. Li, \href{https://doi.org/10.1145/3717823.3718113}{Locality vs quantum codes}, in \emph{Proceedings of the 57th Annual ACM Symposium on Theory of Computing (STOC)} (ACM, 2025), pp. 677--688, \href{https://arxiv.org/abs/2409.15203v1}{arXiv:2409.15203v1}.

\bibitem{bib-5}
Y. Hong, M. Marinelli, A. M. Kaufman, and A. Lucas, \href{https://doi.org/10.1103/PhysRevA.110.022607}{Long-range-enhanced surface codes}, Phys. Rev. A \textbf{110}, 022607 (2024).

\bibitem{bib-6}
N. Delfosse, M. E. Beverland, and M. A. Tremblay, \href{https://doi.org/10.48550/arXiv.2109.14599}{Bounds on stabilizer measurement circuits and obstructions to local implementations of quantum LDPC codes}, \href{https://arxiv.org/abs/2109.14599v1}{arXiv:2109.14599v1} (2021).

\bibitem{bib-7}
N. Baspin, O. Fawzi, and A. Shayeghi, \href{https://doi.org/10.48550/arXiv.2302.04317}{A lower bound on the overhead of quantum error correction in low dimensions}, \href{https://arxiv.org/abs/2302.04317v1}{arXiv:2302.04317v1} (2023).

\bibitem{bib-8}
M. A. Tremblay, N. Delfosse, and M. E. Beverland, \href{https://doi.org/10.1103/PhysRevLett.129.050504}{Constant-overhead quantum error correction with thin planar connectivity}, Phys. Rev. Lett. \textbf{129}, 050504 (2022).

\bibitem{bib-9}
S. H. Choe and R. K\"{o}nig, \href{https://doi.org/10.1103/PRXQuantum.6.010357}{How to fault-tolerantly realize any quantum circuit with local operations}, PRX Quantum \textbf{6}, 010357 (2025).

\bibitem{bib-10}
C. A. Pattison, A. Krishna, and J. Preskill, \href{https://doi.org/10.22331/q-2025-05-05-1728}{Hierarchical memories: Simulating quantum LDPC codes with local gates}, Quantum \textbf{9}, 1728 (2025).

\bibitem{bib-11}
D. Aharonov and M. Ben-Or, \href{https://doi.org/10.1137/S0097539799359385}{Fault-tolerant quantum computation with constant error rate}, SIAM J. Comput. \textbf{38}, 1207--1282 (2008).

\bibitem{bib-12}
D. Aharonov, A. Kitaev, and J. Preskill, \href{https://doi.org/10.1103/PhysRevLett.96.050504}{Fault-tolerant quantum computation with long-range correlated noise}, Phys. Rev. Lett. \textbf{96}, 050504 (2006).

\bibitem{bib-13}
M. Christandl, O. Fawzi, and A. Goswami, \href{https://doi.org/10.1103/k4cm-pp9p}{Fault-tolerant quantum computation with constant overhead for general noise}, PRX Quantum \textbf{6}, 040334 (2025).

\bibitem{bib-14}
C. Gidney and T. Bergamaschi, \href{https://doi.org/10.48550/arXiv.2502.16132}{A constant rate quantum computer on a line}, \href{https://arxiv.org/abs/2502.16132v1}{arXiv:2502.16132v1} (2025).

\bibitem{bib-15}
N. P. Breuckmann, L. Golowich, and U. Vazirani, \href{https://doi.org/10.48550/arXiv.2608.16857}{Fault-tolerant quantum computation with adversarial errors}, \href{https://arxiv.org/abs/2608.16857v2}{arXiv:2608.16857v2} (2026).

\bibitem{bib-16}
K. Bharti, T. Haug, and A. Tanggara, \href{https://doi.org/10.48550/arXiv.2608.26272}{Fault-tolerant quantum computation cannot be achieved with constant spacetime overhead}, \href{https://arxiv.org/abs/2608.26272v1}{arXiv:2608.26272v1} (2026).

\bibitem{bib-17}
K. Bharti, T. Haug, D. Khu, and A. Tanggara, \href{https://doi.org/10.48550/arXiv.2610.03684}{Single-shot error correction at optimal spacetime cost}, \href{https://arxiv.org/abs/2610.03684v1}{arXiv:2610.03684v1} (2026).

\bibitem{bib-18}
B. M. Terhal and P. Horodecki, \href{https://doi.org/10.1103/PhysRevA.61.040301}{Schmidt number for density matrices}, Phys. Rev. A \textbf{61}, 040301(R) (2000), \href{https://arxiv.org/abs/quant-ph/9911117v4}{arXiv:quant-ph/9911117v4}.

\bibitem{bib-19}
O. Fawzi, A. Grospellier, and A. Leverrier, \href{https://doi.org/10.1145/3434163}{Constant overhead quantum fault tolerance with quantum expander codes}, Commun. ACM \textbf{64}, 106--114 (2021).

\bibitem{bib-20}
P. Panteleev and G. Kalachev, \href{https://doi.org/10.1145/3519935.3520017}{Asymptotically good quantum and locally testable classical LDPC codes}, in \emph{Proceedings of the 54th Annual ACM SIGACT Symposium on Theory of Computing (STOC)} (ACM, 2022), pp. 375--388.

\bibitem{bib-21}
A. Leverrier and G. Z\'{e}mor, \href{https://doi.org/10.1109/FOCS54457.2022.00117}{Quantum Tanner codes}, in \emph{2022 IEEE 63rd Annual Symposium on Foundations of Computer Science (FOCS)} (IEEE, 2022), pp. 872--883, \href{https://arxiv.org/abs/2202.13641v3}{arXiv:2202.13641v3}.

\bibitem{bib-22}
I. Dinur, M.-H. Hsieh, T.-C. Lin, and T. Vidick, \href{https://doi.org/10.1145/3564246.3585101}{Good quantum LDPC codes with linear time decoders}, in \emph{Proceedings of the 55th Annual ACM Symposium on Theory of Computing (STOC)} (ACM, 2023), pp. 905--918, \href{https://arxiv.org/abs/2206.07750v1}{arXiv:2206.07750v1}.

\bibitem{bib-23}
S. Bravyi, A. W. Cross, J. M. Gambetta, D. Maslov, P. Rall, and T. J. Yoder, \href{https://doi.org/10.1038/s41586-024-07107-7}{High-threshold and low-overhead fault-tolerant quantum memory}, Nature \textbf{627}, 778--782 (2024).

\bibitem{bib-24}
H. Bomb\'{\i}n, \href{https://doi.org/10.1103/PhysRevX.5.031043}{Single-shot fault-tolerant quantum error correction}, Phys. Rev. X \textbf{5}, 031043 (2015).

\bibitem{bib-25}
E. T. Campbell, \href{https://doi.org/10.1088/2058-9565/aafc8f}{A theory of single-shot error correction for adversarial noise}, Quantum Sci. Technol. \textbf{4}, 025006 (2019).

\bibitem{bib-26}
S. Gu, E. Tang, L. Caha, S. H. Choe, Z. He, and A. Kubica, \href{https://doi.org/10.1007/s00220-024-04951-6}{Single-shot decoding of good quantum LDPC codes}, Commun. Math. Phys. \textbf{405}, 85 (2024), \href{https://arxiv.org/abs/2306.12470v2}{arXiv:2306.12470v2}.

\bibitem{bib-27}
A. Leverrier and G. Z\'{e}mor, \href{https://doi.org/10.1109/TIT.2023.3267945}{Decoding quantum Tanner codes}, IEEE Trans. Inf. Theory \textbf{69}, 5100--5115 (2023), \href{https://arxiv.org/abs/2208.05537v3}{arXiv:2208.05537v3}.

\bibitem{bib-28}
D. Leung and G. Smith, \href{https://doi.org/10.1109/TIT.2007.913433}{Communicating over adversarial quantum channels using quantum list codes}, IEEE Trans. Inf. Theory \textbf{54}, 883--887 (2008), \href{https://arxiv.org/abs/quant-ph/0605086v2}{arXiv:quant-ph/0605086v2}.

\bibitem{bib-29}
T. Bergamaschi, L. Golowich, and S. Gunn, \href{https://doi.org/10.1145/3618260.3649680}{Approaching the quantum Singleton bound with approximate error correction}, in \emph{Proceedings of the 56th Annual ACM Symposium on Theory of Computing (STOC)} (ACM, 2024), pp. 1507--1516, \href{https://arxiv.org/abs/2212.09935v1}{arXiv:2212.09935v1}.

\bibitem{bib-30}
H. Barnum, C. Cr\'{e}peau, D. Gottesman, A. Smith, and A. Tapp, \href{https://doi.org/10.1109/SFCS.2002.1181969}{Authentication of quantum messages}, in \emph{Proceedings of the 43rd Annual IEEE Symposium on Foundations of Computer Science (FOCS)} (IEEE, 2002), pp. 449--458.

\bibitem{bib-31}
A. Broadbent, G. Gutoski, and D. Stebila, \href{https://doi.org/10.1007/978-3-642-40084-1_20}{Quantum one-time programs}, in \emph{Advances in Cryptology -- CRYPTO 2013}, Lecture Notes in Computer Science \textbf{8043} (Springer, 2013), pp. 344--360, \href{https://arxiv.org/abs/1211.1080v1}{arXiv:1211.1080v1}.

\bibitem{bib-32}
A. Broadbent and E. Wainewright, \href{https://doi.org/10.1007/978-3-319-49175-2_4}{Efficient simulation for quantum message authentication}, in \emph{Information Theoretic Security}, Lecture Notes in Computer Science \textbf{10015} (Springer, 2016), pp. 72--91, \href{https://arxiv.org/abs/1607.03075v1}{arXiv:1607.03075v1}.

\bibitem{bib-33}
Y. Dulek and F. Speelman, \href{https://doi.org/10.4230/LIPIcs.TQC.2018.1}{Quantum ciphertext authentication and key recycling with the trap code}, in \emph{13th Conference on the Theory of Quantum Computation, Communication and Cryptography (TQC 2018)}, LIPIcs \textbf{111} (Schloss Dagstuhl, 2018), pp. 1:1--1:17, \href{https://arxiv.org/abs/1804.02237v1}{arXiv:1804.02237v1}.

\bibitem{bib-34}
A. Ambainis, M. Mosca, A. Tapp, and R. de Wolf, \href{https://doi.org/10.1109/SFCS.2000.892142}{Private quantum channels}, in \emph{Proceedings of the 41st Annual Symposium on Foundations of Computer Science (FOCS)} (IEEE, 2000), pp. 547--553.

\bibitem{bib-35}
D. Gottesman and I. L. Chuang, \href{https://doi.org/10.1038/46503}{Demonstrating the viability of universal quantum computation using teleportation and single-qubit operations}, Nature \textbf{402}, 390--393 (1999).

\bibitem{bib-36}
T. G\"{o}tte, V. Ravindran Vijayalakshmi, and C. Scheideler, \href{https://doi.org/10.1109/IPDPS.2019.00114}{Always be two steps ahead of your enemy}, in \emph{2019 IEEE International Parallel and Distributed Processing Symposium (IPDPS)} (IEEE, 2019), pp. 1073--1082, \href{https://arxiv.org/abs/1810.07077v2}{arXiv:1810.07077v2}.

\bibitem{bib-37}
N. Baspin and A. Krishna, \href{https://doi.org/10.22331/q-2022-05-13-711}{Connectivity constrains quantum codes}, Quantum \textbf{6}, 711 (2022), \href{https://arxiv.org/abs/2106.00765v4}{arXiv:2106.00765v4}.

\bibitem{bib-38}
N. Baspin, \href{https://doi.org/10.48550/arXiv.2309.16411}{On combinatorial structures in linear codes}, \href{https://arxiv.org/abs/2309.16411v1}{arXiv:2309.16411v1} (2023).

\bibitem{bib-39}
Z. Zhao, Y.-A. Chen, A.-N. Zhang, T. Yang, H. J. Briegel, and J.-W. Pan, \href{https://doi.org/10.1038/nature02643}{Experimental demonstration of five-photon entanglement and open-destination teleportation}, Nature \textbf{430}, 54--58 (2004), \href{https://arxiv.org/abs/quant-ph/0402096v1}{arXiv:quant-ph/0402096v1}.

\bibitem{bib-40}
M. Christandl and S. Wehner, \href{https://doi.org/10.1007/11593447_12}{Quantum anonymous transmissions}, in \emph{Advances in Cryptology -- ASIACRYPT 2005}, Lecture Notes in Computer Science \textbf{3788} (Springer, 2005), pp. 217--235, \href{https://arxiv.org/abs/quant-ph/0409201v2}{arXiv:quant-ph/0409201v2}.

\bibitem{bib-41}
D. Bluvstein, S. J. Evered, A. A. Geim, S. H. Li, H. Zhou, T. Manovitz, S. Ebadi, M. Cain, M. Kalinowski, D. Hangleiter, J. P. Bonilla Ataides, N. Maskara, I. Cong, X. Gao, P. Sales Rodriguez, T. Karolyshyn, G. Semeghini, M. J. Gullans, M. Greiner, V. Vuleti\'{c}, and M. D. Lukin, \href{https://doi.org/10.1038/s41586-023-06927-3}{Logical quantum processor based on reconfigurable atom arrays}, Nature \textbf{626}, 58--65 (2024).

\bibitem{bib-42}
C. Chamberland, P. Iyer, and D. Poulin, \href{https://doi.org/10.22331/q-2018-01-04-43}{Fault-tolerant quantum computing in the Pauli or Clifford frame with slow error diagnostics}, Quantum \textbf{2}, 43 (2018).

\bibitem{bib-43}
Z. Cai and S. C. Benjamin, \href{https://doi.org/10.1038/s41598-019-46722-7}{Constructing smaller Pauli twirling sets for arbitrary error channels}, Sci. Rep. \textbf{9}, 11281 (2019), \href{https://arxiv.org/abs/1807.04973v3}{arXiv:1807.04973v3}.

\bibitem{bib-44}
M. R\"{o}tteler and P. Wocjan, \href{https://doi.org/10.1109/TIT.2006.880059}{Equivalence of decoupling schemes and orthogonal arrays}, IEEE Trans. Inf. Theory \textbf{52}, 4171--4181 (2006), \href{https://arxiv.org/abs/quant-ph/0409135v1}{arXiv:quant-ph/0409135v1}.

\bibitem{bib-45}
D. Gavinsky and P. Pudl\'{a}k, \href{https://doi.org/10.14712/1213-7243.2015.169}{On the joint entropy of $d$-wise-independent variables}, Comment. Math. Univ. Carolin. \textbf{57}, 333--343 (2016), \href{https://arxiv.org/abs/1503.08154v4}{arXiv:1503.08154v4}.

\bibitem{bib-46}
Z. Liu, Y. Xiao, and Z. Cai, \href{https://doi.org/10.48550/arXiv.2412.11220}{Non-Markovian noise suppression simplified through channel representation}, \href{https://arxiv.org/abs/2412.11220v2}{arXiv:2412.11220v2} (2024, revised 2026).

\bibitem{bib-47}
J. F. Kam, A. Southwell, S. Gicev, M. Usman, and K. Modi, \href{https://doi.org/10.48550/arXiv.2603.05474}{Spatiotemporal Pauli processes: Quantum combs for modeling correlated noise in quantum error correction}, \href{https://arxiv.org/abs/2603.05474v3}{arXiv:2603.05474v3} (2026).

\bibitem{bib-48}
A. Lubotzky, B. Samuels, and U. Vishne, \href{https://doi.org/10.1016/j.ejc.2004.06.007}{Explicit constructions of Ramanujan complexes of type $\widetilde{A}_{d}$}, Eur. J. Combin. \textbf{26}, 965--993 (2005), \href{https://arxiv.org/abs/math/0406217v2}{arXiv:math/0406217v2}.

\bibitem{bib-49}
A. R. Calderbank and P. W. Shor, \href{https://doi.org/10.1103/PhysRevA.54.1098}{Good quantum error-correcting codes exist}, Phys. Rev. A \textbf{54}, 1098--1105 (1996).

\bibitem{bib-50}
A. Steane, \href{https://doi.org/10.1098/rspa.1996.0136}{Multiple-particle interference and quantum error correction}, Proc. R. Soc. Lond. A \textbf{452}, 2551--2577 (1996).

\bibitem{bib-51}
A. Lubotzky, B. Samuels, and U. Vishne, \href{https://doi.org/10.1007/BF02772543}{Ramanujan complexes of type $\widetilde{A}_{d}$}, Isr. J. Math. \textbf{149}, 267--299 (2005), \href{https://arxiv.org/abs/math/0406208v2}{arXiv:math/0406208v2}.

\bibitem{bib-52}
A. I. Badulescu and P. Roche, \href{https://doi.org/10.1093/imrn/rnw094}{Global Jacquet-Langlands correspondence for division algebras in characteristic $p$}, Int. Math. Res. Not. \textbf{2017}, 2172--2206 (2017), \href{https://arxiv.org/abs/1302.5289v2}{arXiv:1302.5289v2}.

\bibitem{bib-53}
A. Barenco, C. H. Bennett, R. Cleve, D. P. DiVincenzo, N. Margolus, P. Shor, T. Sleator, J. A. Smolin, and H. Weinfurter, \href{https://doi.org/10.1103/PhysRevA.52.3457}{Elementary gates for quantum computation}, Phys. Rev. A \textbf{52}, 3457--3467 (1995), \href{https://arxiv.org/abs/quant-ph/9503016v1}{arXiv:quant-ph/9503016v1}.

\bibitem{bib-54}
P. Selinger, \href{https://doi.org/10.1103/PhysRevA.87.042302}{Quantum circuits of $T$-depth one}, Phys. Rev. A \textbf{87}, 042302 (2013), \href{https://arxiv.org/abs/1210.0974v2}{arXiv:1210.0974v2}.

\bibitem{bib-55}
C. H. Bennett, \href{https://doi.org/10.1147/rd.176.0525}{Logical reversibility of computation}, IBM J. Res. Dev. \textbf{17}, 525--532 (1973).

\bibitem{bib-56}
E. Knill and R. Laflamme, \href{https://doi.org/10.1103/PhysRevA.55.900}{Theory of quantum error-correcting codes}, Phys. Rev. A \textbf{55}, 900--911 (1997).

\bibitem{bib-57}
N. Alon, F. R. K. Chung, and R. L. Graham, \href{https://doi.org/10.1137/S0895480192236628}{Routing permutations on graphs via matchings}, SIAM J. Discrete Math. \textbf{7}, 513--530 (1994).

\bibitem{bib-58}
A. M. Childs, E. Schoute, and C. M. Unsal, \href{https://doi.org/10.4230/LIPIcs.TQC.2019.3}{Circuit transformations for quantum architectures}, in \emph{14th Conference on the Theory of Quantum Computation, Communication and Cryptography (TQC 2019)}, LIPIcs \textbf{135} (Schloss Dagstuhl, 2019), pp. 3:1--3:24.

\bibitem{bib-59}
R. Beals, S. Brierley, O. Gray, A. W. Harrow, S. Kutin, N. Linden, D. Shepherd, and M. Stather, \href{https://doi.org/10.1098/rspa.2012.0686}{Efficient distributed quantum computing}, Proc. R. Soc. A \textbf{469}, 20120686 (2013).

\bibitem{bib-60}
P. Hall, \href{https://doi.org/10.1112/jlms/s1-10.37.26}{On representatives of subsets}, J. Lond. Math. Soc. \textbf{s1-10}, 26--30 (1935).

\bibitem{bib-61}
D. E. Gottesman, \href{https://doi.org/10.7907/rzr7-dt72}{Stabilizer codes and quantum error correction}, Ph.D. thesis, California Institute of Technology (1997), \href{https://arxiv.org/abs/quant-ph/9705052v1}{arXiv:quant-ph/9705052v1}.

\bibitem{bib-62}
S. Pallister, N. Linden, and A. Montanaro, \href{https://doi.org/10.1103/PhysRevLett.120.170502}{Optimal verification of entangled states with local measurements}, Phys. Rev. Lett. \textbf{120}, 170502 (2018), \href{https://arxiv.org/abs/1709.03353v3}{arXiv:1709.03353v3}.

\bibitem{bib-63}
D. Devulapalli, E. Schoute, A. Bapat, A. M. Childs, and A. V. Gorshkov, \href{https://doi.org/10.1103/PhysRevResearch.6.033313}{Quantum routing with teleportation}, Phys. Rev. Res. \textbf{6}, 033313 (2024), \href{https://arxiv.org/abs/2204.04185v2}{arXiv:2204.04185v2}.

\bibitem{bib-64}
M. Pant, H. Krovi, D. Towsley, L. Tassiulas, L. Jiang, P. Basu, D. Englund, and S. Guha, \href{https://doi.org/10.1038/s41534-019-0139-x}{Routing entanglement in the quantum internet}, npj Quantum Inf. \textbf{5}, 25 (2019), \href{https://arxiv.org/abs/1708.07142v2}{arXiv:1708.07142v2}.

\bibitem{bib-65}
D. Harley and R. K\"{o}nig, \href{https://doi.org/10.48550/arXiv.2604.05870}{Fault-tolerant one-shot entanglement generation with constant-sized quantum devices in the plane}, \href{https://arxiv.org/abs/2604.05870v1}{arXiv:2604.05870v1} (2026).

\bibitem{bib-66}
M. \.{Z}ukowski, A. Zeilinger, M. A. Horne, and A. K. Ekert, \href{https://doi.org/10.1103/PhysRevLett.71.4287}{``Event-ready-detectors'' Bell experiment via entanglement swapping}, Phys. Rev. Lett. \textbf{71}, 4287--4290 (1993).

\bibitem{bib-67}
C. H. Bennett, G. Brassard, C. Cr\'{e}peau, R. Jozsa, A. Peres, and W. K. Wootters, \href{https://doi.org/10.1103/PhysRevLett.70.1895}{Teleporting an unknown quantum state via dual classical and Einstein-Podolsky-Rosen channels}, Phys. Rev. Lett. \textbf{70}, 1895--1899 (1993).

\bibitem{bib-68}
N. G. Kinnersley, \href{https://doi.org/10.1016/0020-0190(92)90234-M}{The vertex separation number of a graph equals its path-width}, Inf. Process. Lett. \textbf{42}, 345--350 (1992).

\bibitem{bib-69}
S. Ghosh, H. Boche, and A. Tanggara, \href{https://doi.org/10.48550/arXiv.2610.03429}{Fault tolerance of quantum circuits with tensor networks and symplectic geometry}, \href{https://arxiv.org/abs/2610.03429v3}{arXiv:2610.03429v3} (2026).

\bibitem{bib-70}
M.-D. Choi, \href{https://doi.org/10.1016/0024-3795(75)90075-0}{Completely positive linear maps on complex matrices}, Linear Algebra Appl. \textbf{10}, 285--290 (1975).

\bibitem{bib-71}
A. Tanggara, M. Gu, and K. Bharti, \href{https://doi.org/10.48550/arXiv.2405.17567}{Strategic code: A unified spatio-temporal framework for quantum error-correction}, \href{https://arxiv.org/abs/2405.17567v1}{arXiv:2405.17567v1} (2024).

\bibitem{bib-72}
M. Grassl, F. Huber, and A. Winter, \href{https://doi.org/10.1109/TIT.2022.3149291}{Entropic proofs of Singleton bounds for quantum error-correcting codes}, IEEE Trans. Inf. Theory \textbf{68}, 3942--3950 (2022).

\bibitem{bib-73}
M. P\u{a}tra\c{s}cu, \href{https://doi.org/10.1137/09075336X}{Unifying the landscape of cell-probe lower bounds}, SIAM J. Comput. \textbf{40}, 827--847 (2011), \href{https://arxiv.org/abs/1010.3783v1}{arXiv:1010.3783v1}.

\bibitem{bib-74}
Z. Xun and D. Zuckerman, \href{https://doi.org/10.4230/LIPIcs.CCC.2025.6}{Near-optimal averaging samplers and matrix samplers}, in \emph{40th Computational Complexity Conference (CCC 2025)}, LIPIcs \textbf{339} (Schloss Dagstuhl, 2025), pp. 6:1--6:28.

\bibitem{bib-75}
D. Zuckerman, \href{https://doi.org/10.4086/toc.2007.v003a006}{Linear degree extractors and the inapproximability of Max Clique and Chromatic Number}, Theory Comput. \textbf{3}, 103--128 (2007).
\end{thebibliography}
\end{document}